\documentclass[a4paper, 11pt]{article}
\usepackage{pos}
\usepackage{enumitem}
\usepackage{amsfonts}
\usepackage{mathbbol}
\usepackage{relsize}
\usepackage[acronym]{glossaries}
\usepackage{tikz}
\usepackage{stackengine} 
\usepackage{titlesec}
\usepackage{amsthm}
\usepackage[numbers]{natbib}
\usepackage{array}
\usepackage{setspace}

\usetikzlibrary{positioning}
\usetikzlibrary{arrows.meta}
\usetikzlibrary{calc}
\usetikzlibrary{angles}
\usetikzlibrary{quotes}

\definecolor{NormalOrange}{RGB}{250, 150, 10}
\definecolor{MonzaGreen}{RGB}{22, 107, 106}
\definecolor{PlumWine}{RGB}{131, 55, 99}
\definecolor{DarkGrey}{RGB}{60, 60, 60}

\let\OLDthebibliography\thebibliography
\renewcommand\thebibliography[1]{
    \OLDthebibliography{#1}
    \setlength{\parskip}{0pt}
    \setlength{\itemsep}{0pt plus 0.3ex}
}

\makeatletter
\newcommand{\subsubsubsection}{}
\titleclass{\subsubsubsection}{straight}[\subsubsection]

\newcounter{subsubsubsection}[subsubsection]
\renewcommand{\thesubsubsubsection}{\thesubsubsection.\arabic{subsubsubsection}}

\@removefromreset{paragraph}{subsubsection}
\@addtoreset{paragraph}{subsubsubsection}
\renewcommand{\theparagraph}{\thesubsubsubsection.\arabic{paragraph}}

\titleformat{\subsubsubsection}
    {\normalfont\normalsize\bfseries}
    {\thesubsubsubsection}
    {1em}
    {}
\titlespacing*{\subsubsubsection}
    {0pt}
    {3.25ex plus 1ex minus 0.2ex}
    {1.5ex plus 0.2ex}

\titleformat{\paragraph}[runin]
    {\normalfont\normalsize\bfseries}
    {\theparagraph}
    {1em}
    {}
\titlespacing*{\paragraph}
    {0pt}
    {3.25ex plus 1ex minus 0.2ex}
    {1em}

\def\toclevel@subsubsubsection{4}
\def\toclevel@paragraph{5}

\newcommand{\l@subsubsubsection}{\@dottedtocline{4}{7.0em}{4.1em}}
\renewcommand{\l@paragraph}{\@dottedtocline{5}{10.0em}{5.0em}}
\makeatother

\newtheorem{theorem}{Theorem}
\newtheorem{corollary}{Corollary}[theorem]


\DeclareMathAlphabet{\mathpzc}{OT1}{pzc}{m}{it}

\newcommand{\dd}{\mathrm{d}}
\newcommand{\im}{\mathpzc{i}}
\newcommand{\dDim}{\mathpzc{d}}
\newcommand{\bra}[1]{\langle #1 \rvert}
\newcommand{\ket}[1]{\lvert #1 \rangle}
\newcommand{\braket}[2]{\langle #1 | #2 \rangle}
\newcommand{\braOket}[3]{\bra{#1} \, #2 \, \ket{#3}}
\newcommand{\absVal}[1]{\left| #1 \right|}

\newcommand{\nucleus}[3]{{_{#1}^{#2}\text{#3}}}
\newcommand{\nucleusM}[3]{{_{#1}^{#2}{\rm #3}}} 
\newcommand{\dprime}{{\prime \prime}}
\newcommand{\arcsinh}{\operatorname{arcsinh}}

\DeclareRobustCommand{\ostar}{\mathbin{\scalebox{0.6}{$\ensurestackMath{\stackinset{c}{0ex}{c}{0ex}{\star}{\bigcirc}}$}}}
\newcommand{\cev}[1]{\reflectbox{\ensuremath{\vec{\reflectbox{\ensuremath{#1}}}}}}

\newcommand{\bigSymbol}[1]{\mathlarger{#1}}
\DeclareMathOperator*{\Sum}{\bigSymbol{\sum}}

\DeclareMathOperator*{\Prod}{\bigSymbol{\prod}}

\newcommand{\refsec}[1]{\S\ref{#1}}
\newcommand{\refeq}[1]{eq.~\ref{#1}}
\newcommand{\refEq}[1]{Eq.~\ref{#1}}
\newcommand{\reffig}[1]{fig.~\ref{#1}}
\newcommand{\refFig}[1]{Fig.~\ref{#1}}
\newcommand{\reftab}[1]{table~\ref{#1}}
\newcommand{\refTab}[1]{Table~\ref{#1}}

\newcommand{\dvec}[1]{\overset{\scalebox{0.7}{$\leftrightarrow$}}{#1}}
\newcommand{\ipartial}{\ensuremath{\reflectbox{\ensuremath{\partial}}}}
\newcommand{\partialTwoSided}[1]{\ipartial\hspace{-#1}\partial}
\newcommand{\dpartial}{\partialTwoSided{0.2em}}

\makeglossaries

\newacronym{AI}{AI}{artificial intelligence}
\newacronym[\glslongpluralkey = {active galactic nuclei}]{AGN}{AGN}{active galactic nucleus}
\newacronym{ALP}{ALP}{axion-like particle}
\newacronym{BH}{BH}{black hole}
\newacronym{BSM}{BSM}{beyond the Standard Model}
\newacronym{CDF}{CDF}{cumulative distribution function}
\newacronym[\glslongpluralkey = {continuous energy losses}]{CEL}{CEL}{continuous energy loss}
\newacronym{CMB}{CMB}{cosmic microwave background}
\newacronym{CMZ}{CMZ}{central molecular zone}
\newacronym{CNuB}{C$\nu$B}{cosmic neutrino background}
\newacronym{CODATA}{CODATA}{Committee on Data of the International Science Council}
\newacronym{CoM}{CoM}{centre of momentum}
\newacronym{CPT}{CPT}{charge, parity, and time reversal}
\newacronym{CR}{CR}{cosmic ray}
\newacronym{CRB}{CRB}{cosmic radio background}
\newacronym{CTAO}{CTAO}{Cherenkov Telescope Array Observatory}
\newacronym{DGRB}{DGRB}{diffuse gamma-ray background}
\newacronym{DM}{DM}{dark matter}
\newacronym{DSR}{DSR}{deformed special relativity}
\newacronym{EAS}{EAS}{extensive air shower}
\newacronym{EBL}{EBL}{extragalactic background light}
\newacronym{EFT}{EFT}{effective field theory}
\newacronym{EGMF}{EGMF}{extragalactic magnetic field}
\newacronym{EM}{EM}{electromagnetic}
\newacronym{FRB}{FRB}{fast radio burst}
\newacronym{GCOS}{GCOS}{Global Cosmic-ray Observatory}
\newacronym{GCR}{GCR}{Galactic cosmic ray}
\newacronym{GDR}{GDR}{giant dipole resonance}
\newacronym{GMF}{GMF}{Galactic magnetic field}
\newacronym{GP300}{GP300}{GRANDProto300}
\newacronym{GR}{GR}{general relativity}
\newacronym{GRAND}{GRAND}{Giant Radio Array for Neutrino Detection}
\newacronym{GRB}{GRB}{gamma-ray burst}
\newacronym{GUT}{GUT}{grand unified theory}
\newacronym{GW}{GW}{gravitational wave}
\newacronym{GZK}{GZK}{Greisen-Zatsepin-Kuzmin}
\newacronym{HAWC}{HAWC}{High-Altitude Water Cherenkov observatory}
\newacronym{HE}{HE}{high energy}
\newacronym{HERON}{HERON}{Hybrid Elevated Radio Observatory for Neutrinos}
\newacronym{HESS}{H.E.S.S.}{High Energy Stereoscopic System}
\newacronym{HiRes}{HiRes}{High Resolution Fly's Eye}
\newacronym{IACT}{IACT}{imaging atmospheric Cherenkov telescope}
\newacronym{ICS}{ICS}{inverse Compton scattering}
\newacronym{IGM}{IGM}{intergalactic medium}
\newacronym{IGMF}{IGMF}{intergalactic magnetic field}
\newacronym{ISRF}{ISRF}{interstellar radiation field}
\newacronym{KM3NeT}{KM3NeT}{Cubic Kilometre Neutrino Telescope}
\newacronym{LHAASO}{LHAASO}{Large High Altitude Air Shower Observatory}
\newacronym{LHC}{LHC}{Large Hadron Collider}
\newacronym{LCDM}{$\Lambda$CDM}{$\Lambda$ cold dark matter}
\newacronym{LIPS}{LIPS}{Lorentz invariant phase space}
\newacronym{LIV}{LIV}{Lorentz invariance violation}
\newacronym{LQG}{LQG}{loop quantum gravity}
\newacronym{LSZ}{LSZ}{Lehmann-Symanzik-Zimmermann}
\newacronym{MC}{MC}{Monte Carlo}
\newacronym{MDR}{MDR}{modified dispersion relation}
\newacronym{MHD}{MHD}{magnetohydrodynamics}
\newacronym{mSME}{mSME}{minimal Standard Model Extension}
\newacronym{NRF}{NRF}{nucleus rest frame}
\newacronym{NS}{NS}{neutron star}
\newacronym{PBH}{PBH}{primordial black hole}
\newacronym{PDF}{PDF}{probability density function}
\newacronym{PDG}{PDG}{Particle Data Group}
\newacronym{PONE}{P-ONE}{Pacific Ocean Neutrino Experiment}
\newacronym{pRNG}{pRNG}{pseudo-random number generator}
\newacronym{QLT}{QLT}{quasi-linear theory}
\newacronym{QCD}{QCD}{quantum chromodynamics}
\newacronym{QED}{QED}{quantum electrodynamics}
\newacronym{QFT}{QFT}{quantum field theory}
\newacronym{QG}{QG}{quantum gravity}
\newacronym{RK}{RK}{Runge-Kutta}
\newacronym{RMS}{RMS}{root mean square}
\newacronym{RNG}{RNG}{random number generator}
\newacronym{RNOG}{RNO-G}{Radio Neutrino Observatory Greenland}
\newacronym{SDE}{SDE}{stochastic differential equation}
\newacronym{SED}{SED}{spectral energy distribution}
\newacronym[\glslongpluralkey = {stochastic energy losses}]{SEL}{SEL}{stochastic energy loss}
\newacronym{SI}{SI}{International System}
\newacronym{SIMD}{SIMD}{single instruction, multiple data}
\newacronym{SM}{SM}{Standard Model}
\newacronym{SME}{SME}{Standard Model Extension}
\newacronym[\glslongpluralkey = {supernovae}]{SN}{SN}{supernova}
\newacronym{SR}{SR}{special relativity}
\newacronym{SSC}{SSC}{synchrotron self-Compton}
\newacronym{SWGO}{SWGO}{Southern Wide-Field Gamma-ray Observatory}
\newacronym{TA}{TA}{Telescope Array}
\newacronym{UHE}{UHE}{ultra-high energy}
\newacronym{UHECR}{UHECR}{ultra-high energy cosmic ray}
\newacronym{VEV}{VEV}{vacuum expectation value}
\newacronym{VHE}{VHE}{very-high energy}
\newacronym{WIMP}{WIMP}{weakly interacting massive particle}

\title{Astroparticle propagation in Lorentz-violating theories: interaction threshold effects}
\ShortTitle{Astroparticle propagation in Lorentz-violating theories}

\author*[a,b,c]{Rafael {Alves~Batista}}

\affiliation[a]{Sorbonne Université, Institut d'Astrophysique de Paris (IAP); \\
CNRS UMR 7095, 98 bis bd Arago 75014, Paris, France}
\affiliation[b]{Sorbonne Université, Laboratoire de Physique Nucléaire et des Hautes Énergies (LPNHE);  \\ 4 place Jussieu, 75005, Paris, France}
\affiliation[c]{Universidade de São Paulo, Instituto de Física de São Carlos (IFSC-USP); \\
Av. Trabalhador São-carlense, 400. São~Carlos-SP, Brazil}

\emailAdd{ralvesbatista@ifsc.usp.br}

\abstract{
    High-energy gamma rays, neutrinos, and cosmic rays allow us to test Lorentz symmetry through their interactions and propagation over astrophysical distances. In these notes, based on lectures delivered at the school ``Searching for Quantum Gravity in the Sky'', in Bad Honnef, Germany, I present a pedagogical introduction to interaction thresholds and their role in quantum gravity phenomenology. I begin with the conventional description of particle interactions and propagation, then examine how deviations from Lorentz symmetry and special-relativistic kinematics can alter scattering thresholds, open new decay channels, or suppress otherwise allowed processes. I consider both generic models with \acrfull{LIV} and models of \acrfull{DSR}, explaining how their different treatments of the energy-momentum dispersion relation and conservation enter in these calculations. I then discuss how this affects astrophysical observations, focusing on how to connect the theoretical predictions with astrophysical observations. Ultimately, these notes explain why threshold effects can be sensitive probes of departures from standard relativity, how to compute them, and what they can (and cannot) tell us about Lorentz symmetry.
}

\FullConference{Bridging high and low energies in search of quantum gravity (BridgeQGschools)\\
February 2025\\
Bad Honnef Physics School (Germany)\\}

\tableofcontents

\begin{document}
\maketitle

\newpage
\section{Introduction}
\label{sec:intro}

High-energy photons, \glspl{CR}, and neutrinos travel vast cosmological distances before reaching detectors on Earth. During their journey, they interact with other particles and with background fields, losing energy in the process. The physics of their propagation, therefore, acts as a natural laboratory for testing fundamental symmetries of nature, and for probing modifications of their kinematics inspired by \gls{QG}.

To explore these astrophysical laboratories, these notes focus on a particular fundamental observable: \emph{interaction thresholds}. A threshold is a characteristic energy that delimits the range within which a given reaction is kinematically possible. It depends on how energy and momentum are related for each particle --- \emph{the dispersion relation} ---, and on how they are combined and conserved in a reaction --- the \emph{composition} and \emph{conservation laws} ---, but not on the details of the interaction itself. In essence, kinematics determines whether or not a certain reaction can occur, while dynamics determines how often it occurs, through the transition amplitude, intrinsically linked to the notions of cross section and lifetime. 

Therefore, arguments and constraints based on modified interaction thresholds require a minimum set of theoretical assumptions which does not include knowledge of the interaction. As I show in \refsec{sec:thresholds}, the comparison between the energy supplied by the initial state and the minimal energy required by the final state can amplify tiny departures from \gls{SR} by many orders of magnitude in a \emph{preferred frame}.

Interaction thresholds have played a central role in high-energy astrophysics since long before they were conceived as possible probes of Lorentz symmetry. For instance, already in the 1960s \citet{nikishov1962a} pointed out that high-energy gamma rays could be absorbed by the background of starlight that permeates the universe --- what is now called the \gls{EBL} --- through the production of electron-positron pairs. The discovery of the \gls{CMB}~\cite{penzias1965a} was quickly followed by the realisation that the universe should be opaque to photons above $\gtrsim 1 \; \text{PeV}$ on distance scales larger than the Galaxy~\cite{gould1966a, jelley1966a}. Shortly thereafter, \citet{greisen1966a} and, independently, \citet{zatsepin1966a} predicted that cosmic-ray protons above $\gtrsim 50 \; \text{EeV}$ ($1 \; \text{EeV} \equiv 10^{18} \; \text{eV}$) should interact with the then recently-discovered photons from the \gls{CMB} over relatively short (cosmological) distances, of $\sim 100 \; \text{Mpc}$. In all of these cases, the existence of a threshold, fixed by special-relativistic kinematics, is what determines the energy above which the universe becomes opaque.

\bigskip
These lecture notes document and extend a set of lectures I delivered at the school ``\textit{Searching for Quantum Gravity in the Sky}'' in February 2025. My objective is to provide a self-contained, pedagogical synthesis of how high-energy particles traverse the universe and how their interactions can reveal (or constrain) departures from Lorentz symmetry.

I begin these notes by reviewing some basic concepts of relativistic kinematics and scattering theory (\refsec{sec:basics}), and the standard astroparticle processes that affect cosmic messengers (\refsec{sec:propagation}). Only after establishing this conventional baseline do I turn to the central theme: the effects of Lorentz-symmetry breaking or deformation on astroparticle propagation. In \refsec{sec:qgPheno} I introduce \glspl{MDR} of energy-momentum and the theoretical frameworks that produce them. In \refsec{sec:thresholds} I develop a generic method to compute thresholds from first principles, under modified kinematics, which is then applied to the main processes relevant for astroparticle propagation illustrated in \refsec{sec:thresholds:examples}. In \refsec{sec:modelling} I discuss how these thresholds enter interaction rates, transport equations, and actual simulations, which is what ultimately enables comparison between phenomenological predictions and astrophysical observations. I close with a discussion of the observational status, of the open conceptual problems, and of the prospects in \refsec{sec:discussion}. Since these notes are based on lectures, I also include a set of exercises in \refsec{app:exercises}, to help the reader consolidate their understanding of the material.

\medskip
For clarity, I avoid natural units and write all formulas in S.I.~units unless otherwise specified. This choice is pedagogically motivated, and enables a more direct connection between theory and experiment. This may be particularly helpful for those working in experimental fields, who might require more time to retrieve all $\hbar$s and $c$s when converting from natural units ($\hbar = c = 1$). I adopt the metric signature $(-,+,+,+)$ and use Greek indices for four-vectors and Latin indices for spatial components.

\section{Basics}
\label{sec:basics}

Before delving into the phenomenology of modified thresholds due to Lorentz non-invariance, it is useful to review some basic concepts of relativistic kinematics and particle interactions. This section presents the relevant formalism, including four-vectors, Lorentz transformations, and the kinematics of scattering and decay processes. The goal is to establish a common language and notation for the subsequent discussion of threshold effects in astroparticle propagation. 

\smallskip
Readers already familiar with these concepts may want to skip this section and move directly to \refsec{sec:propagation}.

\subsection{Relativistic kinematics}

\Acrfull{SR} rests on the notion of the invariance of the spacetime interval,
\begin{equation}
    \dd s^2 = \eta_{\mu\nu} \, \dd x^\mu \, \dd x^\nu = - c^2 \, \dd t^2 + \absVal{\dd \vec{x}}^2  \,,
    \label{eq:intervalSR}
\end{equation}
where $ x^\mu \equiv \left( c t, \vec{x} \right)$, with $\eta_{\mu\nu} = \operatorname{diag}\left( -1, 1, 1, 1 \right)$. Here and throughout this whole text, Greek indices run over the spacetime coordinates $\{0,1,2,3\}$, and repeated indices are summed, following the Einstein summation convention.

Central to \gls{SR} are Lorentz transformations, which are not merely rules for translating how a measurement by one observer looks from another observer's perspective; they express the underlying geometry of spacetime itself, by preserving the invariant interval given by \refeq{eq:intervalSR}. Different inertial observers may disagree on spatial and temporal measurements taken separately, but they agree on the spacetime interval between any pair of events. Lorentz symmetry thus reveals that space and time are observer-dependent components of a single geometric structure: Minkowski spacetime with a flat Lorentzian metric. Its invariant causal structure is encoded by the light cone, defined by the null condition, $\dd s^2 = 0$, which separates time-like ($\dd s^2 < 0$) and space-like ($\dd s^2 > 0$) directions.

This picture becomes more subtle in \gls{QG}. In \gls{GR}, spacetime geometry is not a fixed background but a dynamical field whose curvature is determined by matter and energy. Conventional \gls{QFT}, in contrast, describes quantum fields and their fluctuations on a classical spacetime geometry. A quantum theory of gravity, therefore, ought to treat geometry itself in a quantum-mechanical manner, whilst preserving the symmetries and causal structure of relativistic spacetime, or recovering them in some appropriate limit. Locally, Lorentz invariance is expected to hold in freely falling frames for standard metric theories of gravity. Some approaches to \gls{QG} preserve this symmetry exactly, whereas others allow it to be broken, deformed, or treated as an emergent property. In this case, the familiar smooth-manifold description may cease to be fundamental near some high-energy scale, like the Planck scale. Whether the underlying structure is continuous, discrete, relational, emergent, or something not naturally described in geometrical terms remains unsettled~\cite{carlip2001a, carlip2023a}. In this sense, Lorentz symmetry serves both as a constraint and as a diagnostic tool: any viable theory of quantum gravity must explain why local Lorentz invariance and smooth relativistic geometry emerge with such precision at experimentally accessible scales, even if spacetime itself arises from some more primitive degrees of freedom.

A Lorentz transformation is a linear transformation of the type 
\begin{equation}
	{x'}^\mu = \Lambda_\nu^\mu \, x^\nu	
	\label{eq:lorentzTransformation_x}
\end{equation}
that preserves the metric, 
\begin{equation}
	\eta_{\alpha\beta} \, \Lambda_\mu^\alpha \, \Lambda_\nu^\beta = \eta_{\mu\nu}	\,,
\end{equation}
or equivalently in matrix notation $\Lambda^T \, \eta \, \Lambda = \eta$. Thus, it combines in a single treatment the spatial and temporal components, rather than treating them separately, whilst ensuring that the specific combination of space and time coordinates remains invariant.

\medskip
For a boost with velocity $\vec{v} = \vec{\beta} c = \beta c \, \hat{\beta}$, where $\hat{\beta}$ is a unit vector in the direction of the boost, and $\gamma \equiv (1 - \beta^2)^{-1/2}$ is the usual Lorentz factor, the coordinates transform through 
\begin{equation}
    \Lambda_\nu^\mu =
    \begin{pmatrix}
        \gamma & -\gamma \beta_j  \\[4pt]
        -\gamma \beta^i & \delta^i_{j} + \dfrac{\gamma-1}{\beta^2} \beta^i \beta_j
    \end{pmatrix} \,.
    \label{eq:lorentz-matrix}
\end{equation}

In general, \emph{any} four-vector ${\mathpzc{v}}^\mu$ transforms under a Lorentz transformation according to
\begin{equation}
	{\mathpzc{v}'}^\mu = \Lambda_\nu^\mu \, {\mathpzc{v}}^\nu \,.
\end{equation}
Energy and momentum follow suit through the four-momentum, $p^\mu = \left( \frac{1}{c} E, \vec{p} \right)$.
Their individual values change under a Lorentz transformation just like the temporal and spatial components of $x^\mu$ do (see \refeq{eq:lorentzTransformation_x}). What is preserved in the end is the so-called Minkowski norm of the four-vector: 
\begin{equation}
	p_\mu \, p^\mu = - \dfrac{E^2}{c^2} + \absVal{\vec{p}}^2 = - m^2 c^2 \,.
\end{equation}
This reduces to the familiar energy-momentum relation for a particle of mass $m$:
\begin{equation}
	E^2 = m^2 c^4 + p^2 c^2 \,,
	\label{eq:dispersionRelationSR}
\end{equation}
where $E$ is the energy of the particle, $p \equiv \absVal{\vec{p}}$ is the magnitude of its momentum, and $c$ is the speed of light in vacuum.

\bigskip
Henceforth, I will refer to $p(E)$ as the \textit{momentum} corresponding to energy $E$ according to the dispersion relation~\refeq{eq:dispersionRelationSR} (or any other dispersion relation we may consider later on). Conversely, the \textit{energy} corresponding to momentum $p$ will be denoted by $E(\vec{p})$. In the special-relativistic case, these functions are given by\footnote{There is a subtlety here: strictly speaking, from the dispersion relation alone (\refeq{eq:dispersionRelationSR}), both $p(E)$ and $E(\vec{p})$
are multivalued, if the argument of the respective functions is fixed. However, typically only positive solutions are considered, as they are deemed physically meaningful. In this case, $p(E)$ is the non-negative momentum magnitude, and $E(\vec{p})$ is the positive energy.}
\begin{equation}
	E(\vec{p}) = E = \sqrt{m^2 c^4 + p^2 c^2} \,,
	\label{eq:drSR:E_p}
\end{equation}
and
\begin{equation}
	p(E) = c^{-1} \, \sqrt{E^2 - m^2 c^4} \,,
	\label{eq:drSR:p_E}
\end{equation}
with the usual notions of momentum and energy intact, i.e., on shell $p(E) = \absVal{\vec{p}}$ and $E(\vec{p}) = E$. This notation assumes that the dispersion relation is isotropic. In some models with \glspl{MDR}, a given energy may correspond to several momentum vectors, such that $p(E)$ should be replaced by $p_{(b)}(E)$, wherein the subscript $(b)$ refers to each branch of the solution of the energy-momentum dispersion relation.

In the previous paragraph, I wrote \emph{momentum} and \emph{energy} in italics not to confuse the reader, but to highlight an important fundamental distinction that will come about when considering \gls{LIV} scenarios: the very definitions\footnote{Energy and momentum are formally defined as the generators of time and space translations, respectively.} of energy and momentum, as well as their transformation and possibly composition laws, may change 
if Lorentz symmetry is forsaken. This notation is deliberately chosen to remain agnostic about the specific form of the energy-momentum dispersion relation. 

\subsection{Scattering processes and particle decays}
\label{sec:basics:scattering}

Physical processes affecting an initial state `$\text{i}$' and leading to a final state `$\text{f}$' are generically called reactions. They are commonly written as $\text{i} \to \text{f}$, with the arrow indicating the transition from the initial to the final state. Both the initial and final states are commonly assumed to be asymptotic states, meaning that they are well-defined free particles at sufficiently long times before and after the reaction. The number of initial particles determines whether the process is called a \emph{decay} (one single particle in the initial state) or a \emph{scattering} (two or more particles in the initial state). The number of final particles is not fixed, and may vary from one to many.

A generic reaction with $\mathpzc{n}_\text{i}$ particles in the initial state and $\mathpzc{n}_\text{f}$ particles in the final state can be written as
\begin{equation}
	X_1 + \dots + X_{\mathpzc{n}_\text{i}} \to Y_1 + \dots + Y_{\mathpzc{n}_\text{f}} \,.
\end{equation}

\medskip
Scattering and decays are two of the most important processes in particle and astroparticle physics. They are the basis for the study of the interactions between particles, and are essential for modelling the production and propagation of high-energy particles in the universe.

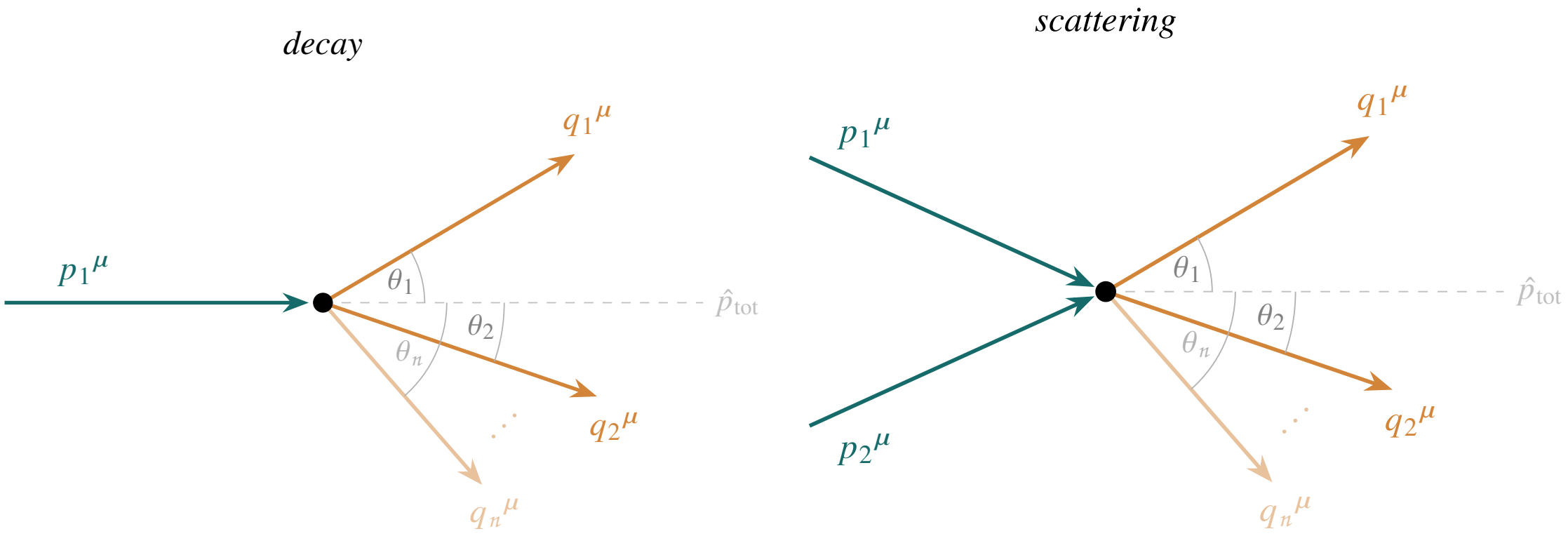
\begin{figure}[htb!]
	\centering
	\resizebox{0.495\columnwidth}{!}{

\definecolor{TheOrange}{RGB}{210, 133, 56}
\definecolor{MonzaGreen}{RGB}{22, 107, 106}

\begin{tikzpicture}[>= Stealth, scale = 1.0]


	\coordinate (axis_i) at (0.0, 0.0); 
	\coordinate (axis_f) at (4.3, 0.0); 

	\coordinate (pi_i)     at (-3.60, 0.00);
	\coordinate (pi_f)     at (-0.16, 0.00);
	\coordinate (pi_label) at (-2.70, 0.05);

	\coordinate (pOne)       at (2.85, 1.68);
	\coordinate (pOne_label) at (3.00, 1.75);

	\coordinate (pTwo)       at (3.10, -1.06);
	\coordinate (pTwo_label) at (3.30, -1.10);

	\coordinate (pNth)        at (1.80, -2.06);
	\coordinate (pNth_label)  at (1.95, -2.08);

	\coordinate (pAxis) at (1, 0);


	\colorlet{incomingColour}{MonzaGreen}
	\colorlet{outgoingColour}{TheOrange}
	\colorlet{angleColour}{gray}
	\colorlet{axisColour}{gray!50}

	\tikzset{
		angleStyle/.style={
			draw = angleColour!60,
			text = angleColour,
			angle eccentricity = 0.8
		}
	}


	\node[anchor=center] at (axis_i) [above = 2.6cm] {
		\textit{decay}
	};

	\draw[dashed, axisColour] (axis_i) -- (axis_f);
	\node[axisColour, font = \small, right] at (axis_f) {
		$\hat{p}_\text{tot}$
	};

	\draw[->, very thick, incomingColour] (pi_i) -- (pi_f);
	\node[incomingColour, above] at (pi_label) {
		${p_1}^\mu$
	};

	\draw[->, very thick, outgoingColour] (axis_i) -- (pOne);
	\node[outgoingColour, above] at (pOne_label) {
		${q_1}^\mu$
	};

	\draw[->, very thick, outgoingColour] (axis_i) -- (pTwo);
	\node[outgoingColour, below] at (pTwo_label) {
		${q_2}^\mu$
	};

	\draw[->, very thick, outgoingColour!50] (axis_i) -- (pNth);
	\node[outgoingColour!50, below] at (pNth_label) {
		${q_\mathpzc{n}}^\mu$
	};

	\pic[
		angleStyle, 
		"$\theta_1$", 
		font = \small, 
		angle radius=1.15cm] {
			angle = pAxis--axis_i--pOne
		};
	\pic[
		angleStyle, 
		"$\theta_2$"{xshift=5pt}, 
		font = \small, 
		angle radius=2.05cm] {
			angle = pTwo--axis_i--pAxis
		};
	\pic[
		angleStyle, 
		draw = angleColour!60, text = angleColour!60,
		"$\theta_\mathpzc{n}$"{xshift=-1pt, yshift=-3pt}, 
		font = \small, 
		angle radius=1.40cm] {
			angle = pNth--axis_i--pAxis
		};

	\node[rotate=45, text=outgoingColour!50] at (2.1, -1.4) {$\cdots$};

	\filldraw[black] (axis_i) circle (3pt);


\end{tikzpicture}}
	\resizebox{0.495\columnwidth}{!}{

\definecolor{TheOrange}{RGB}{210, 133, 56}
\definecolor{MonzaGreen}{RGB}{22, 107, 106}

\begin{tikzpicture}[>= Stealth, scale = 1.0]


	\coordinate (axis_i) at (0.0, 0.0); 
	\coordinate (axis_f) at (4.3, 0.0); 

	\coordinate (qOne_i)     at (-3.20,  1.45);
	\coordinate (qOne_f)     at (-0.12,  0.05);
	\coordinate (qOne_label) at (-2.60,  1.40);

	\coordinate (qTwo_i)     at (-3.20, -1.45);
	\coordinate (qTwo_f)     at (-0.12, -0.05);
	\coordinate (qTwo_label) at (-2.60, -1.40);

	\coordinate (pOne)       at (2.85, 1.68);
	\coordinate (pOne_label) at (3.00, 1.75);

	\coordinate (pTwo)       at (3.10, -1.06);
	\coordinate (pTwo_label) at (3.30, -1.10);

	\coordinate (pNth)        at (1.80, -2.06);
	\coordinate (pNth_label)  at (1.95, -2.08);

	\coordinate (pAxis) at (1, 0);


	\colorlet{incomingColour}{MonzaGreen}
	\colorlet{outgoingColour}{TheOrange}
	\colorlet{angleColour}{gray}
	\colorlet{axisColour}{gray!50}

	\tikzset{
		angleStyle/.style={
			draw = angleColour!60,
			text = angleColour,
			angle eccentricity = 0.8
		}
	}


	\node[anchor=center] at (axis_i) [above = 2.6cm] {
		\textit{scattering}
	};

	\draw[dashed, axisColour] (axis_i) -- (axis_f);
	\node[axisColour, font = \small, right] at (axis_f) {
		$\hat{p}_\text{tot}$
	};

	\draw[->, very thick, incomingColour] (qOne_i) -- (qOne_f);
	\node[incomingColour, above] at (qOne_label) {
		${p_1}^\mu$
	};

	\draw[->, very thick, incomingColour] (qTwo_i) -- (qTwo_f);
	\node[incomingColour, below] at (qTwo_label) {
		${p_2}^\mu$
	};

	\draw[->, very thick, outgoingColour] (axis_i) -- (pOne);
	\node[outgoingColour, above] at (pOne_label) {
		${q_1}^\mu$
	};

	\draw[->, very thick, outgoingColour] (axis_i) -- (pTwo);
	\node[outgoingColour, below] at (pTwo_label) {
		${q_2}^\mu$
	};

	\draw[->, very thick, outgoingColour!50] (axis_i) -- (pNth);
	\node[outgoingColour!50, below] at (pNth_label) {
		${q_\mathpzc{n}}^\mu$
	};

	\pic[
		angleStyle, 
		"$\theta_1$", 
		font = \small, 
		angle radius=1.15cm] {
			angle = pAxis--axis_i--pOne
		};
	\pic[
		angleStyle, 
		"$\theta_2$"{xshift=5pt}, 
		font = \small, 
		angle radius=2.05cm] {
			angle = pTwo--axis_i--pAxis
		};
	\pic[
		angleStyle, 
		draw = angleColour!60, text = angleColour!60,
		"$\theta_\mathpzc{n}$"{xshift=-1pt, yshift=-3pt}, 
		font = \small, 
		angle radius=1.40cm] {
			angle = pNth--axis_i--pAxis
		};

	\node[rotate=45, text=outgoingColour!50] at (2.1, -1.4) {$\cdots$};

	\filldraw[black] (axis_i) circle (3pt);


\end{tikzpicture}}
	\caption{Schematic diagram describing the kinematics of interactions. The left side represents a \emph{decay}, whereas the right diagram represents a \emph{scattering} process, both cases with $\mathpzc{n} = \mathpzc{n}_\text{f}$ final-state particles. The four-momentum of the $j$-th initial or final particle is denoted, respectively, by $p_j^\mu$ and $q_j^\mu$.}
	\label{fig:basics:interaction}
\end{figure}

In both scattering and decay processes, four-momentum conservation constrains the available phase space and dictates the kinematic conditions under which reactions may occur~\cite{byckling1973a}, shown in \reffig{fig:basics:interaction}. Here $p_j^\mu$ and $q_j^\mu$ denote, respectively, the four-momenta of the $j$-th initial- and final-state particles.

\bigskip
The dynamics of the interaction are encoded in the transition amplitude ($\mathcal{M}$), a complex function of the four-momenta and internal quantum numbers of the incoming and outgoing particles~\cite{born1926a}. Observable quantities such as cross sections and decay rates depend on the squared amplitude ($\absVal{\mathcal{M}}^2$), summed over unobserved final-state degrees of freedom and, when appropriate, averaged over the initial-state degrees of freedom, together with the relevant phase-space and normalisation factors. This is the framework of the scattering matrix, or $S$-matrix formalism~\cite{wheeler1937a, heisenberg1943a, heisenberg1943b, dyson1949b}. The connection between scattering amplitudes and time-ordered correlation functions is formalised by the Lehmann-Symanzik-Zimmermann reduction formula~\cite{lehmann1955a, lehmann1957a}. For details, see classic textbooks such as refs.~\cite{weinberg1995a, peskin1995a, schwartz2014a}.

The $S$-matrix is related to the matrix elements of the transition between initial and final states through
\begin{equation}
	\braOket{\text{f}}{S - \mathbb{1}}{\text{i}} =  \im (2\pi\hbar)^4 \, \delta^{(4)}\!\left( {p_\text{tot}}^\mu - {q_\text{tot}}^\mu \right) \, \mathcal{M}_{\text{fi}} \,,
	\label{eq:Smatrix_amplitudes}
\end{equation}
where 
\begin{equation*}
	{p_\text{tot}}^\mu = \sum\limits_{j=1}^{\mathpzc{n}_\text{i}} {p_j}^\mu 
	\qquad \text{and} \qquad
	{q_\text{tot}}^\mu = \sum\limits_{j=1}^{\mathpzc{n}_\text{f}} {q_j}^\mu 
\end{equation*}
are the total four-momenta of the initial and final states, each having $\mathpzc{n}_\text{i}$ and $\mathpzc{n}_\text{f}$ particles, respectively. Here the following normalisation convention is adopted:
\begin{equation}
	\braket{\vec{q}, b}{\vec{p}, a} = (2\pi\hbar)^3 \, \dfrac{2 E(\vec{p})}{c} \, \delta_{ab} \, \delta^{(3)}\!\left(\vec{q} - \vec{p}\right) \,,
\end{equation}
where $a$ and $b$ denote other internal quantum numbers of the particle, such as spin or helicity. 
A quick dimensional check is instructive. With this normalisation, a one-particle state has units of $\hbar^{3/2} / (\text{momentum})$, so that, for a process involving $N$ external particles (initial plus final), \refeq{eq:Smatrix_amplitudes} implies that $\mathcal{M}_{\text{fi}}$ has units of $\hbar^{3 N / 2 - 4} \, (\text{momentum})^{4 - N}$. For a two-body decay ($N = 3$) this is $\hbar^{1/2} \times \text{momentum}$, and for a $2 \to 2$ scattering ($N = 4$) it is $\hbar^2$. In natural units both reduce to the familiar mass dimension $4 - N$.
Note that there are different conventions for the normalisation of states in the literature. They may scramble signs and factors of $2\pi$, $\hbar$, and $c$ between the amplitude, the state normalisation, and the phase-space measure.

Amplitudes are usually computed using the methods of \gls{QFT}, often represented diagrammatically through Feynman diagrams~\cite{feynman1949a}, which provide a convenient way to organise the perturbative expansion of the $S$-matrix. In quantum-mechanical terms, the amplitude $\mathcal{M}$, or more precisely its squared modulus ($\absVal{\mathcal{M}}^2$) after the appropriate normalisation and inclusion of phase-space factors, determines the transition probability density that a given initial state will lead, through scattering or decay, to a specific final state. Therefore, the problem at hand is essentially how to obtain a mathematical description of a process knowing what happened before and after a reaction.

To this end, one has to start by specifying the (asymptotic) initial state for one or multiple particles at sufficiently early times, and then describe how this system evolves according to the underlying physics encoded in the Hamiltonian. The interaction states are assumed to asymptotically approach the free-particle states at sufficiently early and late times ($t \rightarrow \pm \infty$). The main difficulty is to model the transition from the initial state to the final state, including the effects of the interaction. That is exactly the role of the $S$-matrix, which relates these states without requiring a literal description of the intermediate process in terms of observable particle trajectories, which is basically to search for an acceptable description of the arrow in  $\text{i} \to \text{f}$. 

One way to do this is to apply time-dependent perturbation theory to the initial state and then compute the amplitude for the transition between the initial and final states. In the interaction picture, this can be achieved perturbatively through the time-ordered exponential of the interaction Hamiltonian ($H_\text{I}$): 
\begin{equation}
	S = \mathcal{T} \, \exp\!\left[-\dfrac{\im}{\hbar} \int\limits_{-\infty}^{+\infty} \dd t\, H_{\text{I}}(t) \right] \,,
	\label{eq:basics:Smatrix}
\end{equation}
where $\mathcal{T}$ denotes the time-ordering operator. Expanding the time-ordered exponential yields the Dyson series~\cite{dyson1949a, dyson1949b}. Applying Wick's theorem to the free interaction-picture fields then produces the usual diagrammatic expansion~\cite{wick1950a, feynman1949a}.

It is often the case that intermediate states in the transition process (i.e., internal lines in individual Feynman diagrams) are heuristically interpreted as ``virtual particles'', which do not necessarily satisfy the on-shell dispersion relation. However, they are not directly observable states, but calculational elements of the perturbative expansion; in fact, their momenta are integration variables of the perturbative calculation at loop level, whereas at tree level they are fixed by kinematics. One may be (understandably) tempted to ascribe ontological meaning to these virtual particles, interpreting them as real particles that ``appear'' and ``disappear'' during the interaction. The mathematical framework described here neither supports nor rejects such an interpretation; interested readers are referred to, e.g., refs.~\cite{shraderfrechette1977a, weingard1982a, brown1990a, weingard1990a, jaeger2019a} for philosophical discussions. \Gls{QFT} provides a consistent framework for this construction in terms of quantum fields, propagators, correlation functions, and asymptotic states. Creation and annihilation operators provide the corresponding Fock-space description of particle excitations~\cite{dirac1927c, fock1932a}.


\bigskip
For a process producing $\mathpzc{n}_\text{f}$ final-state particles with four-momenta $\{ q_j^\mu \}$ and masses $\{m_j\}$, the Lorentz-invariant phase-space element is~\cite{pdg2022a}
\begin{equation}
	\dd\Pi_{\text{ps}} = \Prod_{j=1}^{\mathpzc{n}_\text{f}} \dfrac{c\,\dd^3\!q_j} {(2\pi\hbar)^3 \, 2 E_j} \,
	(2\pi\hbar)^4 \delta^{(4)}\!
	\left(
		p_\text{tot}^\mu - \sum_{j=1}^{\mathpzc{n}_\text{f}} q_j^\mu
	\right) \,,
	\label{eq:lips}
\end{equation}
where $E_j$ is the energy of final-state particle $j$, determined by its relativistic energy-momentum dispersion relation, and the delta function enforces overall four-momentum conservation.

Each factor $\tfrac{c \, \dd^3 q}{2 E}$ in \refeq{eq:lips} is invariant under proper orthochronous\footnote{Proper orthochronous Lorentz transformations are those that preserve the orientation of space and the direction of time.} Lorentz transformations. The four-dimensional delta function is also invariant, since $\absVal{\det\Lambda} = 1$, where $\Lambda$ is given as in \refeq{eq:lorentz-matrix}. Consequently, the full phase-space element given by \refeq{eq:lips} is Lorentz invariant.

Note that if all of the $\mathpzc{n}_\text{f}$ particles in the final state of \refeq{eq:lips} are identical, the phase space needs to be divided by a symmetry factor of $\mathpzc{n}!$ to avoid counting physically indistinguishable configurations multiple times. More generally, if the final state contains $\mathpzc{n}_a$ identical particles of species $a$, the phase-space element must be divided by the product of factorials of the numbers of identical particles: $\prod\limits_a \mathpzc{n}_a!$.

\subsubsection{Particle decays}
\label{sec:basic:decays}

Consider a generic \emph{decay} process of an initial particle $X_0$ into $\mathpzc{n} \equiv \mathpzc{n}_\text{f}$ final-state particles $Y_1, Y_2, \dots, Y_\mathpzc{n}$:
\begin{equation*}
	X_0  \to Y_1 + \dots + Y_\mathpzc{n} \,,
\end{equation*}
with the kinematics given by \reffig{fig:basics:interaction}. The decay rate ($\Gamma$) of a particle with four-momentum $p_0^\mu$ is given by
\begin{equation}
	\Gamma = \dfrac{c^2}{2 E} \int \dd \Pi_{\text{ps}} \; \absVal{\mathcal{M}}^2 \,,
	\label{eq:basics:decayRate}
\end{equation}
where $E$ is the energy of the decaying particle in the frame in which the decay is being described, and the Lorentz-invariant phase-space measure, $\dd \Pi_{\text{ps}}$, accounts for all possible configurations of the final-state particles, as given by \refeq{eq:lips}. Note that this should be summed over all possible channels, 
\begin{equation}
	\Gamma_{\text{tot}} = \sum_b \Gamma_b \,,
\end{equation}
with branching ratios
\begin{equation}
	\mathfrak{B}_b = \dfrac{\Gamma_b}{\Gamma_{\text{tot}}} \,.
\end{equation}

The characteristic lifetime of the particle follows directly from the decay rate:
\begin{equation}
	\tau = \dfrac{1}{\Gamma} \,.
\end{equation}
In the rest frame of the parent particle, this is its proper lifetime ($\tau_0$). In another inertial frame, $\Gamma \propto E^{-1}$ and the observed lifetime is increased by the usual Lorentz factor, $\tau = \gamma \, \tau_0$.

Note that $\Gamma$ is often called the \emph{decay width}, which is a much less intuitive concept than \emph{decay rate}, although in natural units ($\hbar = c = 1$) they are numerically equal. Nevertheless, the term does make sense if $\Gamma$ describes the full width at half maximum of the resonance peak in the energy distribution of the decaying particle\footnote{Formally, this interpretation is only approximate. Near a resonance, the propagator has a pole with energy $E_\text{pole} = E_0 - \im\hbar \Gamma / 2$, where $E_0$ is the energy of the resonance. If the particle's self-energy varies slowly across the resonance, this leads to a Breit-Wigner distribution whose full width at half maximum is given by $\hbar \Gamma$.}, which is actually the case. To avoid confusion, I will always refer to $\Gamma$ as the decay rate, and only mention the decay width ($\Gamma_E$) when relevant.

\medskip
For the decay of a parent particle with four-momentum $p^\mu$ and invariant mass $m_0$, into $\mathpzc{n}$ particles with four-momenta $\{ q_j^\mu \}$ and masses $\{ m_j \}$, with $1 \leq j \leq \mathpzc{n}$, the invariant squared energy of the initial state is fixed:
\begin{equation}
	s_{\text{i}} = -{p_\text{tot}}^{\,\mu} {p_\text{tot}}_\mu c^2 = m_0^2 c^4 \,.
\end{equation}
Kinematics requires that
\begin{equation}
	m_0 c^2 \; \geq \; \sum\limits_{j=1}^{\mathpzc{n}} m_j c^2 \,,
\end{equation}
although a non-zero phase-space volume requires a strict inequality.

For two-body decays, in the rest frame of the parent particle, the final-state energies and momentum magnitudes of both particles are fixed, with momenta back-to-back, and the orientation of the decay axis is arbitrary. For $\mathpzc{n} \geq 3$ the energies of the daughter particles are continuously distributed over the kinematically allowed phase space.

\subsubsection{Particle scattering}
\label{sec:basic:scattering}

Particle scattering processes generally involve two particles in the initial state, represented here by $X_1$ and $X_2$. Suppose the final state consists of $\mathpzc{n}$ particles, labelled $Y_1, \dots, Y_\mathpzc{n}$, as shown in \reffig{fig:basics:interaction}. This process can be expressed as follows:
\begin{equation*}
	X_1 + X_2 \to Y_1 + \dots + Y_\mathpzc{n} \,.
\end{equation*}
Its rate of occurrence depends on the nature of the incoming messenger particles ($X_j$), as well as on details of the interaction and the kinematic configuration. The quantity that captures the interaction probability (per unit incident flux) is the cross section ($\sigma$).

Let ${p_1}^\mu$ and ${p_2}^\mu$ be the four-momenta of the incoming particles, with masses $m_1$ and $m_2$, respectively. The differential cross section is given by
\begin{equation}
	\dd \sigma 
	= \dfrac{1}{4 \, \sqrt{ \left( {p_1}^{\mu} \, {p_2}_\mu \right)^2 - m_1^2 m_2^2 c^4 }} 
	\, \absVal{\mathcal{M}_{\text{fi}}}^2 \, \dd \Pi_{\text{ps}} \,,
	\label{eq:diffCrossSection}
\end{equation}
wherein $\dd \Pi_{\text{ps}}$ is given by \refeq{eq:lips}, and the amplitude ($\mathcal{M}_{\text{fi}}$) specifies the transition from initial and final states labelled by `i' and `f', respectively.

\section{Propagation}
\label{sec:propagation}

On their way to Earth, astroparticles can decay, if they are unstable, or interact with the intervening medium, which can be composed of radiation or dilute gas, for example. The treatment of decays is straightforward, as it only requires knowledge of the particle's lifetime, already described in \refsec{sec:basic:decays}. Interactions, on the other hand, are more complex to treat, as they require not only knowledge of the relevant particle physics (see \refsec{sec:basic:scattering}), but also astrophysical ingredients such as the density of target fields.

In this section, I describe how to compute the interaction rate for a particle propagating through an arbitrary distribution of target particles. I then proceed to describing the most important interactions affecting the propagation of high-energy particles.

\subsection{Interaction rate}
\label{sec:propagation:interactionRate}

In this section, I derive the rate at which two populations of particles interact with each other, starting from scratch. I start by considering the most general situation that kinetic theory can describe, and then I invoke, one at a time, common assumptions concerning the distribution of target particles. In doing so, I introduce the relevant ingredients that enter in the computation of the interaction rate, including each assumption made along the way, and especially those that rely on Lorentz invariance.

\bigskip
Consider an interaction between two particle species, labelled $1$ and $2$, with four-momenta ${p_1}^\mu \equiv (E_1 / c, \, \vec{p}_1)$ and ${p_2}^\mu \equiv (E_2 / c, \, \vec{p}_2)$. Henceforth, for the purposes of these notes, species~1 will be considered the high-energy astroparticle --- the \emph{projectile} --- and species~2 will be considered the low-energy background particle --- the \emph{target}. 

The corresponding ensembles of these particle species can be described by kinetic theory, wherein each population is described by a classical phase-space distribution function, $f_1\!\left( t, \vec{x}, \vec{p}_1 \right)$ and $f_2\!\left( t, \vec{x}, \vec{p}_2 \right)$, which are defined such that the number of particles in a differential phase-space volume element is given by
\begin{equation}
	\dd N_a \! \left( t, \vec{x}, \vec{p}_a \right) = f_a\!\left( t, \vec{x}, \vec{p}_a \right) \, \dd^3\! x \, \dd^3\! p_a \,,
	\label{eq:numberofParticlesPS}
\end{equation}
with $a \in \{1, 2\}$. Here $\dd^3\!p_a \equiv \dd p_{a,x} \, \dd p_{a,y} \, \dd p_{a,z}$ is the differential volume element in momentum space (equivalently, in spherical coordinates, $\dd^3\!p_a = p_a^2 \, \dd p_a \, \dd \Omega$ with $p_a \equiv \absVal{\vec{p}_a}$). The number density of particle species~`a' at a given position and time is obtained by integrating the distribution function over all possible momenta:
\begin{equation}
    n_a\!\left( t, \vec{x} \right) = \int \dd^3\! p_a \; f_a\!\left( t, \vec{x}, \vec{p}_a \right) \,.
    \label{eq:propagation:numberDensity}
\end{equation}

The particle physics relevant for a given process is encoded  in the cross section, $\sigma({p_1}^\mu, {p_2}^\mu)$, usually computed with \gls{QFT} (see \refsec{sec:basic:scattering}). The task at hand is to combine these two ingredients.

\bigskip 
Consider first two monoenergetic beams of particles, as measured in a given reference frame $\mathcal{S}$. Let $n_1$ and $n_2$ be their number densities, and $\vec{v}_1$ and $\vec{v}_2$ denote their velocities in this frame, with momenta $\vec{p}_1$ and $\vec{p}_2$. Suppose first, that the target particles are at rest in $\mathcal{S}$, so that $\vec{v}_2 = 0$. In this case, the number of interactions ($N_\text{int}$) per unit volume and per unit time can be written as 
\begin{equation}
	\dfrac{\dd^2 N_\text{int}}{\dd V \, \dd t} = \sigma \, \absVal{\vec{v}_1} \, n_1 \, n_2 \,,
	\label{eq:propagation:rateOneBeam}
\end{equation}
which can be interpreted as each target particle ``collecting'' all projectiles crossing an effective area $\sigma$ per unit time. 

In general, the target particles are not necessarily at rest, such that \refeq{eq:propagation:rateOneBeam} is not really applicable. The quantity on the left side, which is the volumetric interaction rate, should be frame-independent, as it simply counts the number of interactions per unit four-volume. The right-hand side, however, is not invariant, as the densities and velocities are frame-dependent. The question is then: what is the correct generalisation of \refeq{eq:propagation:rateOneBeam} to the case of two beams moving with arbitrary velocities? 
Since the number of interactions must still be proportional to both densities, it can be written as
\begin{equation}
    \dfrac{\dd^2 N_\text{int}}{\dd V \, \dd t} = \sigma \, v_\text{M} \, n_1 \, n_2 \,,
    \label{eq:propagation:rateTwoBeams}
\end{equation}
where the velocity is no longer simply $\absVal{\vec{v}_1}$, but rather a frame-dependent quantity known as the \emph{Møller velocity}~\cite{moller1945a} ($v_\text{M}$), which reduces to $\absVal{\vec{v}_1}$ in the rest frame of the target. It is given by
\begin{equation}
	\boxed{
		v_{\text{M}}\!\left({p_{1}}^\mu, {p_{2}}^\mu\right) = c \, \sqrt{\left( {p_{1}}^\mu \, {p_{2}}_\mu \right)^2 - m_1^2 m_2^2 c^4} \, \dfrac{c^2}{E_1 \, E_2} 
	} \,.
    \label{eq:relativeVelocity}
\end{equation}
Despite its name, the Møller velocity is \emph{not} the relative speed between the two particles (the speed of one of them in the rest frame of the other), and it can exceed $c$. In fact, it is not even Lorentz-invariant; only $E_1 E_2 v_\text{M}$ is. In some sense, this is the velocity that one must use when multiplying the cross section by the densities measured in a given reference frame $\mathcal{S}$ in order to obtain an invariant collision rate\footnote{A detailed discussion on the (mis)uses of the  Møller velocity in the literature is provided by \citet{cannoni2017a}.}.

Both the left-hand side of \refeq{eq:propagation:rateTwoBeams} and the cross section, which is defined in the rest frame of the target, are invariant. The number density of a given particle species, however, grows with energy, due to Lorentz contraction, such that $n_a / E_a$ is invariant~\cite{landau1980a}. Therefore, $E_1 E_2 v_\text{M}$ must be invariant too. If this quantity is evaluated in the rest frame of the target, where $E_2 = m_2 c^2$, $v_\text{M} = \absVal{\vec{v}_1} = p_1 c^2 / E_1$, and ${p_1}^\mu {p_2}_\mu = - E_1 m_2$, one finds that
\begin{equation}
    E_1 E_2 \, v_\text{M} = m_2 \, p_1 c^4 = c^3 \sqrt{\left( {p_1}^\mu {p_2}_\mu \right)^2 - m_1^2 m_2^2 c^4} \,,
\end{equation}
where the usual special-relativistic dispersion relation for particle~1 was used in the last step. The right-hand side is manifestly invariant, so this result holds in any frame~\cite{landau1980a}. For a massless target, where the notion of a rest frame is not well defined, the same result can be obtained if $E_1 E_2 v_\text{M}$ is evaluated, instead, in the rest frame of the projectile, since the expression is symmetric in the two particles. 

The general case of two populations with arbitrary momentum distributions follows by decomposing each population into beams of density $\dd n_a \equiv \dd N_a / \dd V = f_a \, \dd^3\! p_a$ and then summing over all pairs of beams. For two particle populations, the total volumetric interaction rate ($\Upsilon$) is then given by
\begin{equation}
    \Upsilon\!\left(t, \vec{x}\right) = \iint \dd^3\! p_1 \, \dd^3\! p_2 \; f_1\!\left( t, \vec{x}, \vec{p}_1 \right) f_2\!\left( t, \vec{x}, \vec{p}_2 \right) \, v_{\text{M}}\!\left({p_{1}}^\mu, {p_{2}}^\mu\right) \, \sigma\!\left({p_{1}}^\mu, {p_{2}}^\mu\right) \,.
    \label{eq:interactionRateClassical1}
\end{equation}

\refEq{eq:interactionRateClassical1} assumes binary collisions in a dilute medium. The momenta of the colliding particles are assumed to be uncorrelated, and the particles are presumed to be unpolarised, neglecting collective effects of the medium. Note that if the two interacting particle populations are the same, a factor $1/2$ must be included in \refeq{eq:interactionRateClassical1} to prevent double counting the same pair of particles.

\bigskip
In many applications in astroparticle physics, one wishes to compute the interaction rate of a single particle of type~$1$, with momentum $\vec{p}_1$, propagating through a background of particles of species~$2$. For a collimated monoenergetic beam of particles, the function $f_1$ is a delta function, $f_1(t, \vec{x}, \vec{p}\,') = n_1(t, \vec{x}) \, \delta^3(\vec{p}\,' - \vec{p}_1)$, and \refeq{eq:interactionRateClassical1} can be written as 
\begin{equation}
    \boxed{
        \Gamma\!\left( t, \vec{x}, \vec{p}_1 \right) \equiv \int \dd^3 p_2 \; f_2\!\left( t, \vec{x}, \vec{p}_2 \right) \, v_{\text{M}}\!\left({p_{1}}^\mu, {p_{2}}^\mu\right) \, \sigma\!\left({p_{1}}^\mu, {p_{2}}^\mu\right)
    } \,.
    \label{eq:interactionRate}
\end{equation}

\refEq{eq:interactionRate} gives the number of interactions that a projectile experiences per unit time, ignoring backreactions from the background. This leads to the probability that a projectile has not undergone any interaction up to a time $t$, along its trajectory $\vec{x}(t')$:
\begin{equation}
    P(t) = \exp\!\left[ - \int\limits_{0}^{t} \dd t' \; \Gamma\!\left( t', \vec{x}\!(t'), \vec{p}_1\!(t') \right) \right] \,,
    \label{eq:propagation:survivalProbability}
\end{equation}
whose exponent relates to the definition of optical depth, discussed in \refsec{sec:propagation:opticalDepth}. 

\refEq{eq:interactionRate} is general, but it can be simplified considerably for common astrophysical backgrounds. For instance, a typical assumption is that the background is stationary, such that $f_2\!\left( t, \vec{x}, \vec{p}_2 \right) = f_2\!\left( \vec{x}, \vec{p}_2 \right)$. This is a good approximation even if the backgrounds do change in time, provided that their evolution is slow compared to the time scales of interest, such as in the case of the backgrounds discussed in \refsec{sec:propagation:backgrounds}. The hypothesis of homogeneity removes the dependence on the spatial coordinate ($\vec{x}$). Moreover, if the target field is isotropic, the integral over $\dd^3 p_2$ shown in \refeq{eq:interactionRate} can be further simplified, and the dependence on $\vec{p}_2$ becomes a dependence on $\absVal{\vec{p}_2}$ or equivalently on the energy. 

For an isotropic target background the function $f_2$ can be specified through the spectral number density in momentum space, or more conveniently, in energy space:
\begin{equation}
    f_2\!\left( p_2 \right) = \dfrac{1}{4\pi p_2^2} \, \dfrac{\dd n_2}{\dd p_2} = \dfrac{1}{4\pi p_2^2} \, \dfrac{\dd n_2\!\left( E_2 \right)}{\dd E_2} \, \dfrac{\dd E_2\!\left( p_2 \right)}{\dd p_2} \,.
    \label{eq:f2_from_dndE_tilde}
\end{equation}
Using this definition, the interaction rate for a collimated monoenergetic beam of particles propagating through a stationary, homogeneous, and isotropic background can be written in terms of the energy ($E_1$) of the projectile:
\begin{equation}
    \Gamma\!\left( E_1 \right) = \dfrac{1}{2} \int\limits_{m_2 c^2}^\infty \int\limits_{-1}^{1}  \dd E_2 \, \dd \cos\!\theta  \; \dfrac{\dd n_2\!\left( E_2 \right)}{\dd E_2} \, v_{\text{M}}\!\left({p_1}^\mu, {p_2}^\mu\right) \, \sigma\!\left({p_1}^\mu, {p_2}^\mu\right) \,,
    \label{eq:interactionRateIsotropicGeneral}
\end{equation}
where $\theta$ is the angle between $\vec{p}_1$ and $\vec{p}_2$, and the factor $1/2$ arises from the angular integration over the azimuthal part.

\bigskip
Radiation fields are arguably the most common example of isotropic backgrounds. Photons from the \gls{CMB} are ubiquitous and they are important for the propagation of most high-energy particles over some energy range. Similarly, backgrounds at other wavelengths, such as the \gls{EBL} or the \gls{CRB}, are also relevant for astroparticle propagation. Let $\varepsilon \equiv E_2$ denote the energy of an individual photon of this background, with $\varepsilon = p_2 c = {p_2}^0 c$, and $E \equiv E_1$ be the energy of the projectile. In this case, \refeq{eq:interactionRateIsotropicGeneral} becomes
\begin{equation}
	\Gamma\!\left( E \right) = \dfrac{c}{2} \int\limits_0^\infty \int\limits_{-1}^{1}  \dd \varepsilon \, \dd \cos\!\theta  \; \dfrac{\dd n\!\left( \varepsilon \right)}{\dd \varepsilon} \, \left(1 - \beta \, \cos\theta\right) \, \sigma\!\left({p_{1}}^\mu, {p_{2}}^\mu\right) \,,
	\label{eq:interactionRateIsotropicPhoton}
\end{equation}
where, for a target field composed of photons, the  Møller velocity is $v_\text{M} = c \, (1 - \beta \cos\theta)$, with $\beta = p c / E$ being the velocity of the projectile particle in units of the speed of light. 

Another version of the interaction rate is often used in the literature, which is obtained by changing the integration variable from $\cos\theta$ to the Mandelstam variable $s$, i.e., the squared centre-of-momentum energy. Under Lorentz invariance, the total cross section depends on the momenta only through $s = m^2 c^4 + 2 E \varepsilon \left( 1 - \beta \cos\theta \right)$, where $m$ is the mass of the projectile, so that $1 - \beta \cos\theta = \left( s - m^2 c^4 \right) / \left( 2 E \varepsilon \right)$ and $\dd \cos\!\theta = - \dd s / \left( 2 \beta E \varepsilon \right)$. The interaction rate can then be written as
\begin{equation}
	\boxed{
		\Gamma\!\left( E \right) = \dfrac{c}{8 \, \beta \, E^2} \, \int\limits_0^\infty  \int\limits_{s_{-}(E, \varepsilon)}^{s_{+}(E, \varepsilon)} \dd \varepsilon \, \dd s \; \dfrac{1}{\varepsilon^2} \dfrac{\dd n\!\left( \varepsilon \right)}{\dd \varepsilon}  (s - m^2 c^4) \, \sigma\!\left(s\right)
	} \,,
	\label{eq:interactionRateIsotropicPhoton_s}
\end{equation}
where $s_{\pm}$ are the minimum and maximum values of $s$ for the given energies of the projectile and target particles. Here $s_-$ and $s_+$ correspond to parallel and head-on collisions, respectively. They depend only on the kinematics of the initial state (the energies and masses of the two incoming particles), not on the details of the specific process:
\begin{align}
	s_{+}\!\left( E, \varepsilon \right) &= m^2 c^4 + 2 \varepsilon \, (1 + \beta) \,, \\
	s_{-}\!\left( E, \varepsilon \right) &= \max\!\left\{ m^2 c^4 + 2 \varepsilon \, (1 - \beta), s_\text{thr} \right\} \,.
\end{align}
Note the maximum had to be used for the lower limit of integration because the reaction may have a threshold, which restricts part of the accessible parameter space. As a consequence, only background photons with energies above
\begin{equation}
	\varepsilon_\text{thr}\left( E \right) = \dfrac{s_\text{thr} - m^2 c^4}{2 E \left( 1 + \beta \right)}
	\label{eq:propagation:epsilonThreshold}
\end{equation}
can contribute to the outer integral.

The calculation of $s_\pm$ is the first place where the threshold of a reaction clearly has an impact on an observable. Everything that can shift the threshold energy ($s_\text{thr}$), or the relation between $s$ and the laboratory energies, can also affect the integration limits, in particular the lower one, thereby affecting the energy at which the rate switches on.

The form of the interaction rate given by \refeq{eq:interactionRateIsotropicPhoton_s} is particularly useful for numerical calculations because it allows one to precompute the inner integral over $s$ for a given cross section $\sigma(s)$, and then perform the outer integral over $\varepsilon$ for different background spectra $\dd n / \dd \varepsilon$.

\subsection{Mean free path}
\label{sec:propagation:mfp}

A directly related quantity is the mean free path, $\lambda(\vec{x}, \vec{p}_1)$, defined as the average distance travelled by particle~1, in a medium permeated by particle~2, before undergoing an interaction with the latter:
\begin{equation}
	\lambda\!\left( \vec{x}, \vec{p}_1 \right) \equiv \dfrac{\beta c}{\Gamma\!\left( \vec{x}, \vec{p}_1 \right)} \,.
	\label{eq:propagation:mfp}
\end{equation}

The mean free path is a concept distinct from the energy-loss or attenuation length, even though they occasionally overlap numerically. An interaction may occur frequently while transferring only a small fraction of the projectile energy in each collision. If the average inelasticity is $\kappa \ll 1$, for example, the characteristic energy-loss length can be much larger than the interaction length, roughly scaling as $\lambda / \kappa$.

The notion of \emph{interaction horizon} for the propagation of a given particle stems exactly from the concept of mean free path. This horizon is defined as the distance beyond which the probability of a particle reaching the observer is negligible. In other words, it is the distance at which the mean free path becomes comparable to the distance travelled by the particle. However, a more appropriate quantity should take into consideration possible variations of the mean free path, and for sufficiently long times, cosmological effects. That quantity is the \emph{optical depth}, described in the next section.

\subsection{Optical depth}
\label{sec:propagation:opticalDepth}

A very useful concept that follows immediately from the definition of mean free path is that of \emph{optical depth} ($\tau$). It is defined as the distance-integrated inverse mean free path, and it is a measure of the opacity of a medium to a given particle species. 

Consider an astrophysical object located at a redshift $z_{\text{s}}$. Let $\phi(E)$ denote the spectral flux that would be observed at Earth in the absence of interactions, after accounting for geometrical and cosmological effects. Let 
\begin{equation*}
	\phi_{\text{s}}(E_{\text{s}}) \equiv \dfrac{\dd^3 N}{\dd E_{\text{s}} \, \dd t_{\text{s}} \, \dd A_{\text{s}}}
\end{equation*}
be the spectral flux of particles emitted by the source, where $\dd^3 N$ is the number of particles with energies between $E_{\text{s}}$ and $E_{\text{s}} + \dd E_{\text{s}}$ emitted by this source within a certain time interval $\dd t_{\text{s}}$, crossing an area element $\dd A_{\text{s}}$. The two fluxes, $\phi$ and $\phi_{\text{s}}$, are related by geometrical and cosmological factors such as dilution with the luminosity distance, and the redshift of energies and time intervals, none of which depend on the specificities of the interactions.

After propagation, a fraction of these particles might be absorbed through the interactions, never reaching Earth. Due to the expansion of the universe, the energy of the particles at the source ($E_{\text{s}}$) will be different from the energy of the particles observed at Earth ($E$):
\begin{equation}
	E_{\text{s}} = E \left(1 + z_{\text{s}}\right) \,.
	\label{eq:redshiftLossE}
\end{equation}

The flux of particles of energy $E$ reaching Earth ($\phi_{\text{obs}}(E)$) can be written as a function of the emitted flux ($\phi_{\text{s}}(E_{\text{s}})$), and another quantity capturing whatever interactions happened in-between --- the \emph{optical depth} ($\tau(E, z_{\text{s}})$) --- which can be written as
\begin{equation}
	\phi_{\text{obs}}(E) \propto \phi_{\text{s}}(E_{\text{s}}) \, \exp\!\left[-\tau(E, z_{\text{s}})\right] \,,
	\label{eq:fluxObservedSource}
\end{equation}
with $\tau(E, z)$ defined as
\begin{equation}
	\boxed{
		\tau(E, z_\text{s}) = \int\limits_{0}^{z_{\text{s}}} \dd z \; \beta c \, \lambda^{-1}\! \left(E(z), z\right) \left| \dfrac{\dd t}{\dd z} \right| \,
	} \, \,,
	\label{eq:opticalDepth}
\end{equation}
leading to
\begin{equation}
	\phi_{\text{obs}}(E) = \phi(E) \, \exp\!\left[ -\tau(E, z_{\text{s}}) \right] \,.
	\label{eq:fluxObserved}
\end{equation}

Note that in \refeq{eq:opticalDepth} I wrote explicitly $E(z)$, since the energy of a particle is also redshifted. If it is emitted with energy $E_\text{s}$ at redshift $z_\text{s}$, it will be observed with energy $E = E_\text{s} / (1 + z_\text{s})$ at redshift $z = 0$, with the relation between these two energies given by \refeq{eq:redshiftLossE}. The time-redshift relation, assuming a standard flat $\Lambda$CDM cosmology, is given by
\begin{equation}
	\dfrac{\dd t}{\dd z} = - \dfrac{1}{H_0 \, (1 + z) \, \sqrt{\Omega_\Lambda + \Omega_\text{m} (1 + z)^3}} \,,
	\label{eq:dt_dz}
\end{equation}
where $H_0$ is the present-day Hubble parameter, $\Omega_\Lambda$ is the dark-energy density parameter, and $\Omega_\text{m}$ is the matter density parameter. 

Physically, the optical depth (\refeq{eq:opticalDepth}) is related to the probability of a particle reaching the observer without interacting with the medium, which corresponds to a survival probability of $\exp(-\tau)$. In particular, if $\tau \ll 1$, then the medium is transparent to the particle, whereas if $\tau \gg 1$, the medium is opaque. 

\refEq{eq:fluxObserved} describes absorption, i.e., processes that remove particles from the otherwise arriving flux. Processes in which the projectile survives with a reduced energy (e.g., inverse Compton scattering or Bethe-Heitler pair production), or in which secondaries re-populate the spectrum at lower energies (electromagnetic cascades), cannot be captured by a single exponential factor; they require transport equations or \gls{MC} simulations, discussed in \refsec{sec:modelling:methods:mc}.

\subsection{Transport of particles in astrophysical and cosmological environments}
\label{sec:propagation:transport}

The optical depth (see \refsec{sec:propagation:opticalDepth}) describes the fate of a collection of particles. However, it only accounts for the removal of particles from the flux; it says nothing about the fate of the by-products of the reactions nor the fate of the particles themselves, after interaction. In fact, it is not uncommon that the particles survive the interaction but with a reduced energy. Furthermore, other effects affecting their trajectories such as magnetic or gravitational fields can be relevant and must be taken into account. To describe these situations, one needs an equation for the evolution of the whole population, which follows naturally from the kinetic-theory description introduced in \refsec{sec:propagation:interactionRate}.

\medskip
Consider a population of particles of species $a$, described by the distribution function $f_a(t, \vec{x}, \vec{p})$ of \refeq{eq:numberofParticlesPS}. Over cosmological distances, it is convenient to take $\vec{x}$ as the comoving position and $\vec{p}$ as the physical momentum measured by an observer at rest with respect to the cosmic expansion, with $f_a$ counting the particles per unit comoving volume and per unit momentum-space volume. Between interactions, each particle moves along a trajectory determined by its equations of motion:
\begin{align}
    \dfrac{\dd \vec{x}}{\dd t} &= \dfrac{\vec{v}}{a(t)} \,, \\
    \dfrac{\dd \vec{p}}{\dd t} &= q_a \left( \vec{v} \times \vec{B} \right) - H(t) \vec{p} \,,
    \label{eq:propagation:characteristics}
\end{align}
with
\begin{equation}
	\vec{v}_a \equiv \vec{\nabla}_{\!p} E_a \,,
\end{equation}
where $a(t) = (1 + z\!(t))^{-1}$ is the scale factor, $H(t) = \dot{a}(t) / a(t)$ is the Hubble parameter, $q_a$ is the electric charge of the particle, and $\vec{B}$ is the magnetic field. Notice that here I write the velocity as the gradient of the energy with respect to the momentum because this form is valid even if other energy-momentum dispersion relations are used, like those discussed in \refsec{sec:qgPheno}. The term $- H(t) \vec{p}$ expresses the cosmological redshift of the momentum, $p \propto (1 + z)$, which, for ultrarelativistic particles, directly translates into the redshift of the energy given by \refeq{eq:redshiftLossE}.

Having defined the trajectories and considered cosmological effects, the evolution of the phase-space distribution ($f_a$) follows immediately, and is given by the Boltzmann equation:
\begin{equation}
    \boxed{
        \begin{split}
            \dfrac{\partial f_a}{\partial t}
            + \dfrac{\vec{v}_a}{a(t)} \cdot \vec{\nabla}_{\!x} f_a
            + q_a \left( \vec{v}_a \times \vec{B} \right) \cdot \vec{\nabla}_{\!p} f_a
            - H(t) \, \vec{\nabla}_{\!p} \cdot \left( \vec{p} \, f_a \right) 
            = - \Gamma_{a,\text{tot}} f_a \\
            + \sum_b \int \dd^3 p' \; f_b\!\left( t, \vec{x}, \vec{p}\,' \right) \dfrac{\dd \Gamma_{b \to a}}{\dd^3 p}\!\left( \vec{p}\,' \to \vec{p} \right)
            + Q_a
        \end{split}
    } \,.
    \label{eq:propagation:boltzmann}
\end{equation}
This way of writing the Boltzmann equation makes the physical interpretation clear: the left-hand side describes the transport along the trajectories determined by \refeq{eq:propagation:characteristics}; the right-hand side contains the reactions. Here, the term $\Gamma_{a,\text{tot}}\!(t, \vec{x}, \vec{p})$ is the total rate at which particles of species $a$ leave the phase-space element. As a matter of fact, $- \Gamma_{a,\text{tot}} f_a$ describes the loss of particles of species $a$ due to some kind of reaction (interactions and decays), whereas $\Gamma_{b \to a}$ is associated with the appearance of particles of type $a$ due to reactions involving particles of type $b$, including the energy and momentum distribution of the products. Finally, $Q_a$ is a source term, referring to the injection of particles of type $a$ by sources.

\medskip
\refEq{eq:propagation:boltzmann} is linear in the distribution functions $f_a$ and $f_b$, which allows a more straightforward treatment of the problem via superposition of solutions of individual particles. This is precisely what makes Monte Carlo methods possible, as discussed in \refsec{sec:modelling}.

Since the transport terms of \refeq{eq:propagation:boltzmann} can be combined into a derivative along the trajectories of the particles, the equation can be integrated. For a trajectory $\left( \vec{x}(t), \vec{p}_a(t) \right)$ solving \refeq{eq:propagation:characteristics}, and writing $z' \equiv z(t')$,
\begin{equation}
    \boxed{
        \begin{split}
            f_a\!\left( t, \vec{x}(t), \vec{p}(t) \right) =
            \int\limits_{-\infty}^{t} \dd t' \; 
                \left( \dfrac{1 + z'}{1 + z} \right)^3 \left[ Q_a\!\left( t', \vec{x}(t'), \vec{p}(t') \right) + G_a\!\left( t', \vec{x}(t'), \vec{p}(t') \right) \right] \\
                \times \, \exp\!\left[ - \int\limits_{t'}^{t} \dd t^\dprime \; \Gamma_{a,\text{tot}}\!\left( t^\dprime, \vec{x}(t^\dprime), \vec{p}(t^\dprime) \right) \right] 
        \end{split}
    } \,,
    \label{eq:propagation:formalSolution}
\end{equation}
where $G_a$ is the gain term describing the net production of particles of species $a$ by reactions of other species, which is essentially the integral in \refeq{eq:propagation:boltzmann}.

Each factor in \refeq{eq:propagation:formalSolution} has a clear physical interpretation. The particles found at a given phase-space point ($t, \, \vec{x}(t), \, \vec{p}(t)$) were injected at an earlier time $t'$. The exponential term accounts for the probability that these particles survived the journey between $t'$ and $t$. The factor $\left[ (1 + z') / (1 + z) \right]^3$ accounts for the contraction of the momentum-space volume element due to the cosmological redshift between $t'$ and $t$, and it stems from the term $- H(t) \, \vec{\nabla}_{\!p} \cdot \left( \vec{p} \, f_a \right)$ of \refeq{eq:propagation:boltzmann}. The term $G_a$ can be understood as a ``gain'' term; however, it depends on the distribution functions themselves, so \refeq{eq:propagation:formalSolution} is not really a closed solution of the transport equation. But it does serve the purpose of motivating the different solution methods discussed in \refsec{sec:modelling:methods}.

\subsection{Astrophysical and cosmological targets}
\label{sec:propagation:backgrounds}

There are target particles at all cosmological scales, ranging from the surroundings of a source, to the intergalactic medium, and up to the cosmological scales. Depending on their density, they can be important for the propagation of astroparticles over different length scales. 

\subsubsection{Radiation fields}
\label{sec:propagation:backgrounds:radiation}

Radiation fields are the most common targets relevant for modelling the propagation of particles over all scales. They are abundantly present in the surroundings of astrophysical sources of high-energy particles, in the \gls{IGM}, on large-scale structures such as galaxy clusters, and also on cosmological scales.

\bigskip
Cosmological backgrounds are arguably the most important ones for the propagation of astroparticles with the energies of interest here. They permeate the Universe isotropically on large scales and evolve with redshift as a consequence of cosmic expansion and star-formation history. The most notable ones are the \gls{CMB}, the \gls{EBL}, and the \gls{CRB}, although they are also present at other frequencies, covering the entire electromagnetic spectrum. 

\paragraph*{Cosmic Microwave Background (CMB).} The \gls{CMB} is the dominant photon background in terms of number density. It is approximately a blackbody radiation field, with a spectral number density given by
\begin{equation}
	\dfrac{\dd n}{\dd \varepsilon} = \dfrac{8 \pi \, \varepsilon^2}{h^3 c^3} \left[ \exp\left( \dfrac{\varepsilon}{k_\text{B} T(z)} \right) - 1 \right]^{-1} \,,
	\label{eq:propagation:CMB}
\end{equation}
where $k_\text{B}$ is the Boltzmann constant, $h$ is the Planck constant, and $T(z) = T_0 (1 + z)$ is the temperature of the \gls{CMB} at redshift $z$, with $T_0 \equiv T(0) = 2.725 \; \text{K}$~\cite{planck2020a}.

\paragraph*{Extragalactic Background Light (EBL).} The \gls{EBL} is the second most important photon background in terms of number density. It is composed of the light from all stars and galaxies in the universe, integrated over cosmic history, spanning wavelengths from the ultraviolet to the far-infrared. Its spectrum is more complex than that of the \gls{CMB}, and it is less well constrained observationally. It usually features two peaks, one in the optical~/~near-infrared and another in the far-infrared, corresponding to direct starlight and dust-reprocessed emission, respectively~\cite{hauser2001a, cooray2016a, mattila2019a}. 

\paragraph*{Cosmic Radio Background (CRB).} The \gls{CRB} is the least well constrained of the three main cosmological photon backgrounds. It is composed of radio emission from various astrophysical sources, including \gls{AGN} and star-forming galaxies. Its energy density is, however, much lower than that of the \gls{CMB} and \gls{EBL}, and it is only relevant for the propagation of ultra-high-energy photons and electrons, at the highest energies.

\begin{figure}[htb!]
	\centering
	\includegraphics[width=0.8\columnwidth]{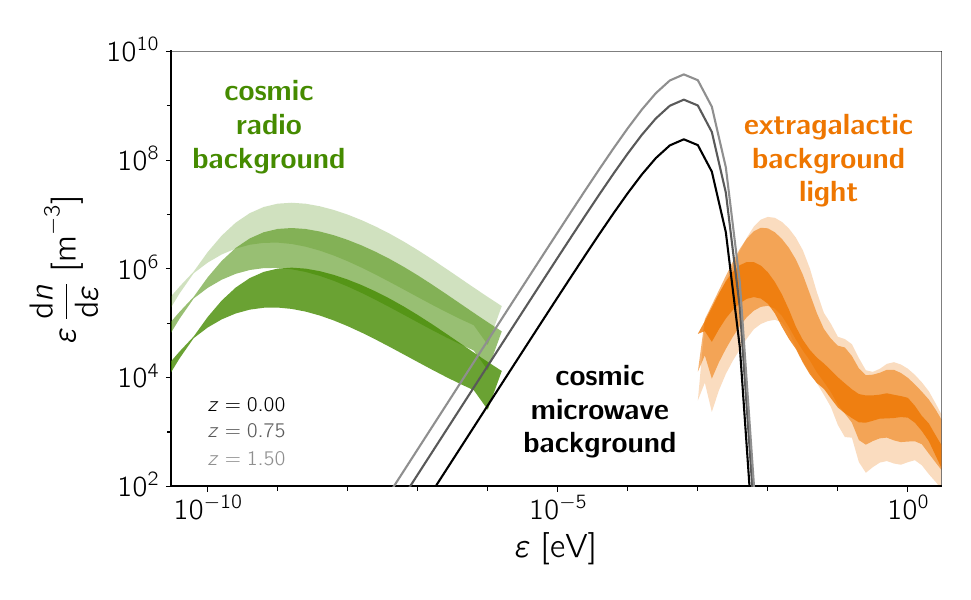}
	\caption{Comoving spectral number density of the three main cosmological photon backgrounds as a function of photon energy. The shaded regions for the \gls{EBL} and \gls{CRB} indicate the uncertainties in their spectral number densities, as inferred from different models, from refs.~\cite{dominguez2011a, gilmore2012a, saldanalopez2021a, finke2022a} for the former and from refs.~\cite{protheroe1996a, fixsen2011a, nitu2021a} for the latter.}
	\label{fig:photonFields}
\end{figure}

\bigskip
\refFig{fig:photonFields} shows the spectral number density of the three main cosmological photon backgrounds, as a function of photon energy. The shaded regions for the \gls{EBL} and \gls{CRB} indicate the uncertainties in their spectral number densities, as inferred from different models. For a detailed discussion on these backgrounds and those at other energies, see the review by \citet{cooray2016a}.  

\subsection{Interaction processes affecting astroparticle propagation}
\label{sec:propagation:interactions}

In this section, I describe the main interaction processes that affect the propagation of high-energy photons, electrons and positrons, cosmic-ray nuclei, and neutrinos. I focus on interactions with diffuse radiation fields and dilute matter backgrounds, which are ubiquitous in astrophysical environments and intergalactic space. This discussion is not meant to be exhaustive. Rather, I present the processes most commonly required in analytical transport calculations and numerical propagation codes (see \refsec{sec:modelling}).

An interaction process does not necessarily remove energy from a given population of astroparticles. Instead, it can redistribute the total energy among the individual particles, or perhaps change their nature such as nuclear composition, or transfer energy from one messenger sector to another. Pair production and inverse Compton scattering, for example, establish a connection between the photon and electron populations in the form of an electromagnetic cascade, whereas charged-pion and heavy-lepton production can transfer part of the initial energy into neutrinos through their subsequent decays. Therefore, it makes more sense to understand propagation as a set of coupled reactions, rather than as a sequence of independent attenuation processes.

In Lorentz-violating theories, one should distinguish carefully between kinematic and dynamical modifications. \Glspl{MDR} change the relation between energy and momentum of each particle and, consequently, the available phase space. They do not, by themselves, imply a modification of energy-momentum conservation; in many Lorentz-violating frameworks the usual additive conservation laws are retained, whereas in other constructions, such as some implementations of deformed relativistic symmetries, the composition laws themselves can also be modified. Likewise, even if the interaction matrix element is assumed to retain its standard form, changes in the kinematics can modify the cross section through the flux and phase-space factors. A genuine modification of the matrix element requires additional assumptions about the interaction sector. In what follows, I describe the standard Lorentz-invariant processes, leaving their possible modifications to a later discussion.

\smallskip
Each of the processes below has its own characteristic cross section and energy threshold, which can be modified in Lorentz-violating theories.

For each interaction involving a high-energy messenger, I write the reaction as $\text{projectile} + \text{target} \to \ldots$. I use the subscript `$\text{bg}$' for particles belonging to a target background. For nuclear reactions, $\nucleus{Z}{A}{X}$ denotes a nucleus with mass number $A$, atomic number $Z$, and label $X$.

\subsubsection{Photon-photon}
\label{sec:propagation:interactions:gg}

Photon-photon interactions are among the most important high-energy astrophysical processes. They govern the propagation of high-energy photons through diffuse radiation fields such as the \gls{CMB}, the \gls{EBL}, the \gls{CRB}, and radiation fields local to astrophysical sources.

The most important process of this sort is Breit-Wheeler pair production~\cite{breit1934a},
\begin{equation}
    \gamma + \gamma_\text{bg} \to e^+ + e^- \,.
    \label{reaction:gg:ee}
\end{equation}
This process converts photons into electron-positron pairs, thereby attenuating the spectra of distant sources and limiting the distance from which gamma rays of a given observed energy can reach the Earth~\cite{nikishov1962a, gould1966a, gould1967a}.

Pair production is often described as a kind of ``absorption'' of the initial photon. The initial photon is absorbed and disappears, but its energy remains largely in the electromagnetic sector. The produced electron and positron can upscatter background photons through inverse Compton scattering (see~\refsec{sec:propagation:interactions:eg}) and radiate in magnetic fields, thereby \emph{regenerating} (secondary) photons, which can subsequently undergo pair production again. Breit-Wheeler pair production and inverse Compton scattering, thus, form the two principal links of an electromagnetic cascade.

\medskip
A higher-order \gls{QED} process is double pair production,
\begin{equation}
    \gamma + \gamma_\text{bg} \to e^+ + e^- + e^+ + e^- \,.
    \label{reaction:gg:eeee}
\end{equation}
It is usually subdominant for the propagation of very-high-energy gamma rays, but it can play a substantial role in determining the particle multiplicity and energy redistribution in ultra-high-energy electromagnetic cascades, particularly over cosmological distances~\cite{brown1973a, demidov2009a}.

\medskip
The analogous production of heavier charged leptons instead of electrons is also possible, and so is the generation of charged-pion pairs, even though the electron-positron channel generally dominates. Nevertheless, the production of muon and tau pairs can be qualitatively important even when they account for only a small fraction of the interactions, as unstable leptons decay and transfer part of the electromagnetic energy into neutrinos~\cite{wang2017a, esmaeili2022a, dimarco2026a}.

\begin{figure}[h!]
	\centering
	\includegraphics[width=0.7\columnwidth]{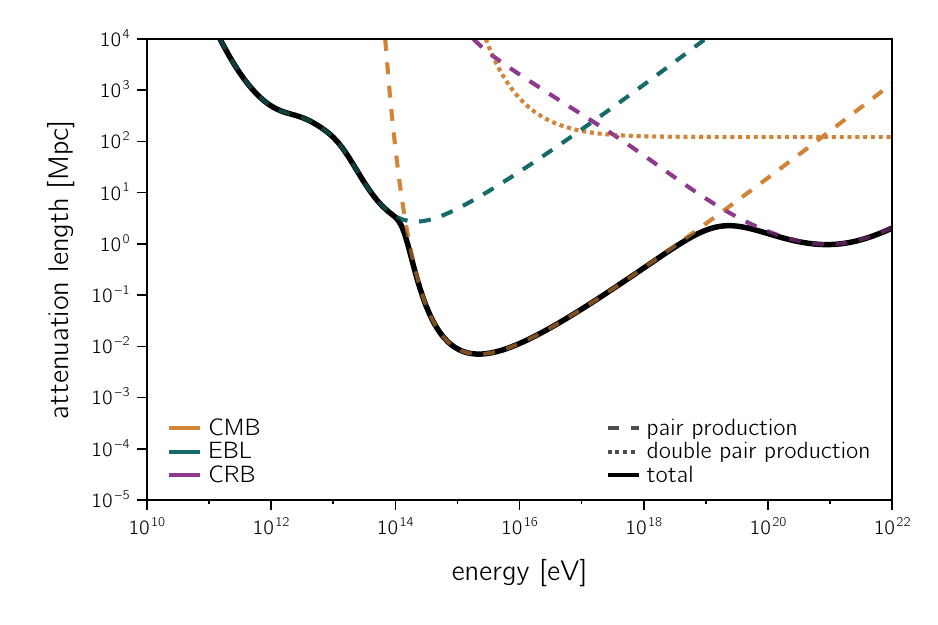}
	\caption{Characteristic attenuation length for photon-photon processes, namely Breit-Wheeler pair production (dashed line), double pair production (dotted line), and total (solid thick line), for the \gls{CMB}, \gls{EBL}~\cite{saldanalopez2021a}, and \gls{CRB}~\cite{nitu2021a} as a function of photon energy.}
	\label{fig:mfp:gg}
\end{figure}

\bigskip
\refFig{fig:mfp:gg} shows the characteristic attenuation length for Breit-Wheeler pair production and double pair production for various background fields. 


\subsubsection{Electron-photon}
\label{sec:propagation:interactions:eg}

Electron-photon interactions play a central role in modelling high-energy astrophysical processes. Although electrons and positrons are often deemed ``lesser'' messengers, as they do not bring information from specific sources --- at least not directly ---, they are crucial for understanding the total energy budget in photons due to their role in electromagnetic cascades.

The dominant process in most environments is inverse Compton scattering, in which a high-energy electron or positron transfers part of its energy to a low-energy photon:
\begin{equation}
    e^\pm + \gamma_\text{bg} \to e^\pm + \gamma \,.
    \label{reaction:eg:eg}
\end{equation}
This process is the same elementary \gls{QED} process as ordinary Compton scattering, but viewed from a different reference frame, wherein the electron is much more energetic than the photon. The full relativistic cross section is given by the Klein-Nishina result~\cite{klein1929a, blumenthal1970a}. There are two distinct regimes, depending on the energy of the incoming photon in the rest frame of the electron. 
\begin{equation}
    \sigma(s) \simeq
    \begin{cases}
        \sigma_\text{T} & \; s - m_e^2 c^4 \to 0 \; \text{  (Thomson regime)} \,, \\[6pt]
        \dfrac{3}{4} \, \sigma_\text{T} \, \dfrac{m_e^2 c^4}{s} \left[ \ln\left( \dfrac{s}{m_e^2 c^4} \right) + \dfrac{1}{2} \right] & \; s \gg m_e^2 c^4 \; \text{  (Klein-Nishina regime)} \,,
    \end{cases}
\end{equation}
wherein $\sigma_\text{T}$ is the Thomson cross section. Therefore, the low-energy regime is approximately constant while the high-energy regime decreases roughly as $\ln s / s$. Note that inverse Compton scattering has no threshold at all, in the sense that $s_\text{thr} = m_e^2 c^4$ is reached for any $\varepsilon > 0$.

\medskip
Triplet pair production is another important electron-photon channel:
\begin{equation}
    e^\pm + \gamma_\text{bg} \to e^\pm + e^+ + e^- \,.
    \label{reaction:eg:eeg}
\end{equation}
The name refers to the three charged leptons in the final state. The incoming electron or positron survives the collision, while an additional electron-positron pair is produced. In ultra-high-energy cascades, it can become an important energy-loss and particle-multiplication mechanism. Its importance depends not only on the total cross section, but also on the energy distribution among the three outgoing leptons~\cite{mastichiadis1994a, anguelov1999a}.

The production of heavier lepton pairs is likewise possible. However, these channels are rare compared with electron-positron triplet production. Nevertheless, the subsequent muon and tau decays produce neutrinos, providing another route by which an electromagnetic cascade can generate a neutrino component (see, e.g.,~\cite{dimarco2026a}). Electron-induced hadron production is also possible, but it is normally less important than the photon-photon and photonuclear channels discussed elsewhere in this section.

\begin{figure}[h!]
	\centering
	\includegraphics[width=0.7\columnwidth]{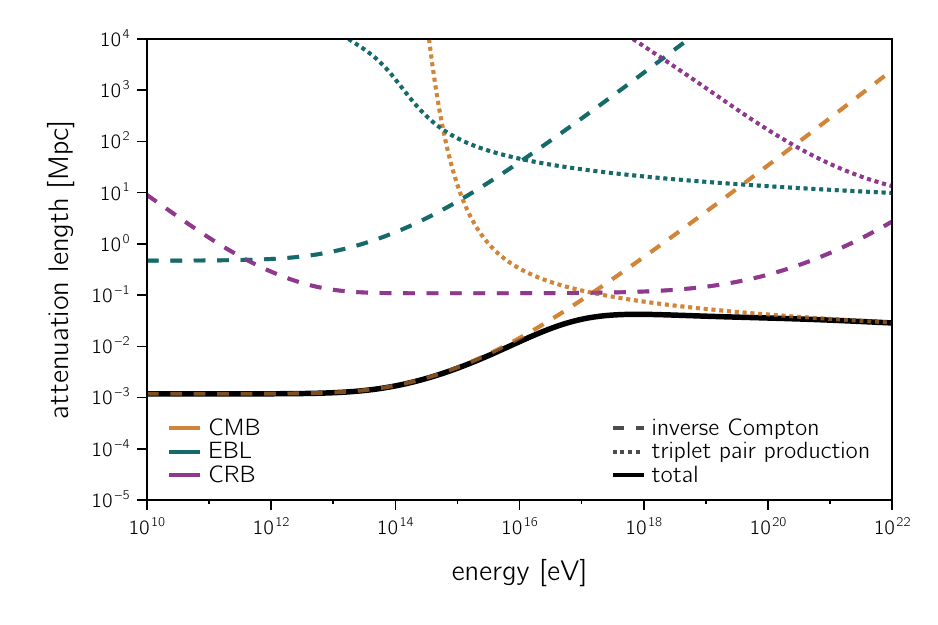}
	\caption{Characteristic attenuation length for electron-photon processes, namely inverse Compton scattering (dashed line), triplet pair production (dotted line), and total (solid thick line), for the \gls{CMB}, \gls{EBL}~\cite{saldanalopez2021a}, and \gls{CRB}~\cite{nitu2021a} as a function of electron energy.}
	\label{fig:mfp:eg}
\end{figure}

\bigskip
The typical mean free paths for inverse Compton scattering on the three dominant cosmological photon backgrounds are shown in \refFig{fig:mfp:eg}, together with the characteristic attenuation lengths for triplet pair production. Other channels are omitted for clarity, as they are subdominant in the energy range shown. 

\subsubsection{Nucleus-photon}
\label{sec:propagation:interactions:Ag}

Interactions between \gls{CR} nuclei and radiation backgrounds are extremely important for understanding the propagation of \glspl{UHECR}.

\medskip
The nuclear analogue of the Breit-Wheeler pair production, described in \refsec{sec:propagation:interactions:gg}, is Bethe-Heitler pair production~\cite{bethe1934a}:
\begin{equation}
    \nucleus{Z}{A}{X} + \gamma_\text{bg} \to \nucleus{Z}{A}{X} + e^+ + e^- \,.
    \label{reaction:Ag:Aee}
\end{equation}
The nucleus normally remains intact, while part of its energy is transferred to the produced electron-positron pair. Because the electromagnetic field of the nucleus acts coherently, the interaction rate has an approximate $Z^2$ dependence at fixed nuclear Lorentz factor. Bethe-Heitler pair production should therefore not be modelled simply as $A$ independent copies of the proton process. Finite-size, screening, and nuclear-structure effects may also become relevant in detailed calculations~\cite{chodorowski1992a}.

The energy transferred in each Bethe-Heitler interaction is generally small compared with the total nuclear energy. For this reason, propagation calculations often treat it as a continuous energy-loss process. The produced electrons and positrons subsequently feed the electromagnetic cascade through inverse Compton scattering, synchrotron radiation, and further pair-production processes.

\medskip
Photodisintegration changes the identity of the projectile rather than merely reducing its energy. A general reaction may be written as
\begin{equation}
    \nucleus{Z}{A}{X} + \gamma_\text{bg} \to \sum\limits_{j} \,\, a_{j}\; \nucleusM{Z_{j}}{A_{j}}{X_{j}} \,,
    \label{reaction:Ag:pd}
\end{equation}
where the final products may include a residual nucleus, free protons and neutrons, alpha particles, and lighter nuclear fragments, each with multiplicity $a_j$. Representative single-nucleon emission channels are
\begin{align}
	\nucleus{Z}{A}{X} + \gamma_\text{bg} &\to \nucleus{Z}{A - 1}{X} + n \,, \label{reaction:photoneutron} \\
	\nucleus{Z}{A}{X} + \gamma_\text{bg} &\to \nucleus{Z - 1}{A - 1}{X} + p \,. \label{reaction:photoproton}
\end{align}

Photodisintegration is a actually network of nuclear reactions. Depending on the photon energy in the \gls{NRF}, the interaction may proceed through collective nuclear excitations: the \gls{GDR}, at photon energies of $\sim 10$--$30 \; \text{MeV}$ in the \gls{NRF}; absorption by correlated nucleons (the quasi-deuteron regime); baryonic resonances (above the pion-production threshold, above $\sim 150 \; \text{MeV}$ in the \gls{NRF}); or, at even higher energies, bare fragmentation. Consequently, the predicted nuclear composition can depend appreciably on the adopted photodisintegration cross sections and branching ratios~\cite{puget1976a, stecker1999a, khan2005a, alvesbatista2015c, boncioli2017a, alvesbatista2019d}.

The daughter fragments typically inherit approximately the Lorentz factor of the parent nucleus, since nuclear recoil is small compared with the total momentum of the nucleus. Unstable fragments may produce secondary neutrinos. The most important example is probably neutron beta decay,
\begin{equation}
    n \to p + e^- + \bar{\nu}_e \,,
    \label{reaction:n:decay}
\end{equation}
while nuclear de-excitation can generate secondary photons:
\begin{equation}
	\nucleusM{Z}{A}{X^*} \to \nucleus{Z}{A}{X} + \gamma \,.
	\label{reaction:Ag:deexcitation}
\end{equation}

\medskip
Photoproduction of mesons transfers energy from the \gls{CR} nucleus to mesons, predominantly pions. For proton primaries, representative channels are
\begin{align*}
    p + \gamma_\text{bg} &\to p + \pi^0 \,, \\
    p + \gamma_\text{bg} &\to n + \pi^+ \,.
\end{align*}
Analogous reactions occur for neutrons. 

For \gls{UHE} protons interacting with \gls{CMB} photons, this defines the so-called \gls{GZK} effect~\cite{greisen1966a, zatsepin1966a}, which implies a strong suppression of flux of \glspl{UHECR} from distant sources, above $\sim 5 \times 10^{19}~\text{eV}$. Indeed, a suppression of the flux around these energies has been observed~\cite{hires2008a, auger2009a}, but it does not necessarily support the \gls{GZK} interpretation, given that the composition of the highest-energy \glspl{CR} seems to be dominated by heavier nuclei rather than by protons~\cite{auger2014a, auger2014j, auger2017c, auger2025e}. For details, the reader is referred to, e.g., refs.~\cite{alvesbatista2019d, anchordoqui2019a, supanitsky2022a, alvesbatista2025b}.

At higher \gls{CoM} energies, multipion production and additional hadronic channels contribute, which can be schematically written as
\begin{equation}
    \nucleus{Z}{A}{X} + \gamma_\text{bg} \to \nucleus{Z'}{A'}{X'} + a_+ \pi^+ + a_- \pi^- + a_0 \pi^0 + \text{hadrons} \,.
    \label{reaction:Ag:pmp}
\end{equation}
A common approximation treats photomeson production in a nucleus as an incoherent sum of interactions with individual nucleons inside the nucleus. Nevertheless, nuclear shadowing, intranuclear reinteractions, and fragmentation can modify this simple picture~\cite{muecke2001a}.

The pions connect \glspl{CR} propagation directly to gamma-ray and neutrino production. 
Their dominant decay channels are
\begin{align}
    \pi^0 &\to \gamma + \gamma \,, \label{reaction:neutralPionDecay} \\
    \pi^+
        &\to \mu^+ + \nu_\mu \,,
        \label{reaction:positivePionDecay}
        \\
    \pi^-
        &\to \mu^- + \bar{\nu}_\mu \,,
        \label{reaction:negativePionDecay}
\end{align}
with muons subsequently decaying through
\begin{align}
    \mu^+
        &\to e^+ + \nu_e + \bar{\nu}_\mu \,,
        \label{reaction:positiveMuonDecay}
        \\
    \mu^-
        &\to e^- + \bar{\nu}_e + \nu_\mu \,.
        \label{reaction:negativeMuonDecay}
\end{align}
This establishes the \emph{cosmogenic} connection.

\begin{figure}[ht!]
	\centering
	\includegraphics[width=0.7\columnwidth]{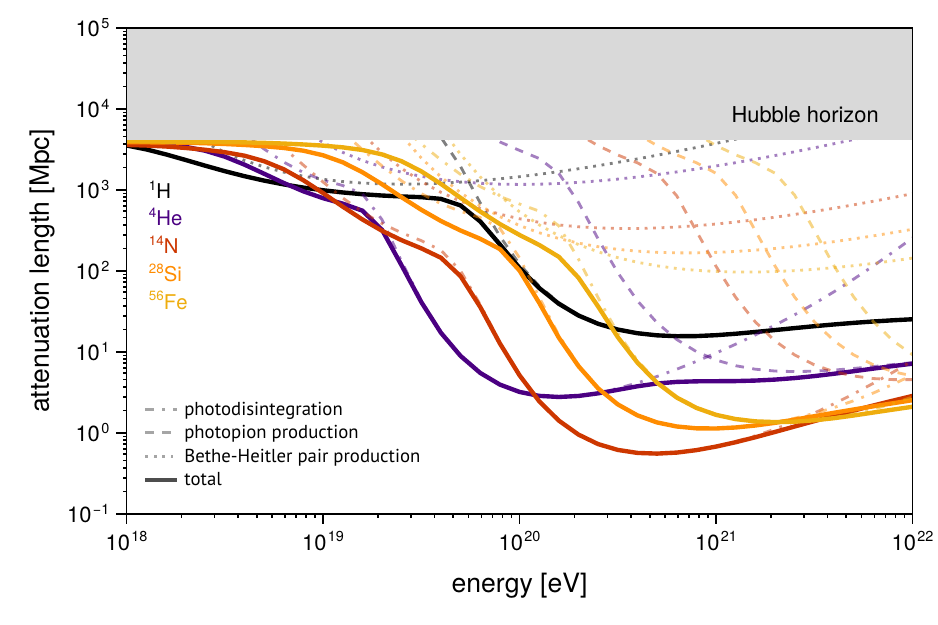}
	\caption{Attenuation lengths (at $z=0$) for the nucleus-photon interactions indicated by different line styles. Each colour represents a different nuclear species, as indicated in the legend. Figure extracted from ref.~\cite{alvesbatista2025b}.}
	\label{fig:mfp:Ag}
\end{figure}

\medskip
A summary of the typical attenuation lengths for the main nucleus-photon interactions is shown in \reffig{fig:mfp:Ag}.

\subsubsection{Nucleus-nucleus}
\label{sec:propagation:interactions:AA}

\gls{CR} nuclei can also interact with ambient matter. In most astrophysical environments, the target material is dominated by hydrogen and helium, although heavier elements are known to be present depending on the environment and the sources therein. Heavier targets can be relevant in metal-rich sources, stellar ejecta, and planetary or atmospheric media. The general inelastic reaction may be written schematically as
\begin{equation}
	\nucleusM{Z_p}{A_p}{X_p} + \nucleusM{Z_t}{A_t}{X_t} \to \text{nuclear fragments} + \text{hadrons} \,,
	\label{reaction:interactionAA}
\end{equation}
where the subscripts $\text{p}$ and $\text{t}$ denote the projectile and target, respectively. The unstable hadronic products subsequently decay into photons, electrons, positrons, and neutrinos.

A simple superposition picture treats a nucleus-nucleus collision as a collection of independent nucleon-nucleon interactions. More detailed treatments account for the geometry and multiple scattering of nucleons within the colliding nuclei, for example through Glauber-type approaches~\cite{glauber1970a, miller2007a}. Nuclear enhancement or superposition prescriptions are then often used to relate secondary gamma-ray and neutrino yields to those calculated for nucleon-nucleon collisions.

Parametrisations of the secondary spectra from proton-proton interactions are widely used in gamma-ray and neutrino calculations~\cite{kelner2006a, kafexhiu2014a}, and can be extended to nuclear projectiles and targets using appropriate nuclear models or enhancement factors.

\subsubsection{Neutrino-neutrino}
\label{sec:propagation:interactions:nunu}

Interactions involving neutrinos are only relevant at extremely high \gls{CoM} energies. Over cosmological distances it is generally more natural to describe the freely propagating neutrinos in terms of their mass eigenstates, $\nu_i$. The most common example is probably the interaction of \gls{UHE} neutrinos with the \gls{CNuB}, which can proceed as follows:
\begin{align*}
	\nu_{\ell} + \nu_{\ell'} &\to \nu_{\ell} + \nu_{\ell'} \,, \\
	\nu_\ell + \bar{\nu}_{\ell'} &\to \nu_{\ell} + \bar{\nu}_{\ell'} \,, \\
	\nu_\ell + \bar{\nu}_{\ell} &\to f + \bar{f} \,, \\
	\nu_\ell + \bar{\nu}_{\ell'} &\to \ell^- + {\ell'}^{+} \,, \\
	\nu_\ell + \bar{\nu}_{\ell} &\to W^+ + W^- \,, \\
	\nu_\ell + \bar{\nu}_{\ell} &\to Z^0 + Z^0 \,, 
\end{align*}
wherein $\ell, \ell' \; \in \; \{ e^\pm, \mu^\pm, \tau^\pm \}$, $f$ and $\bar{f}$ denote fermions and antifermions, and $W^\pm$ and $Z^0$ are the weak gauge bosons. For simplicity, the reactions are written in the flavour basis.

These processes are generally suppressed by the weak interaction, and they are only relevant for \gls{UHE} neutrinos with energies above $\sim 10^{21} \; \text{eV}$~\cite{gandhi1996a, esmaeili2022a, dimarco2026b}, which is far beyond the energies of currently observed astrophysical neutrinos (see, e.g., refs.~\cite{guepin2022b, abraham2022a, kurahashi2022a, reno2023a} for reviews of \gls{UHE} neutrino astrophysics).


\subsubsection{Neutrino-photon}
\label{sec:propagation:interactions:nug}

Neutrino-photon interactions are generally negligible for the propagation of high-energy neutrinos through the Universe, but they can be relevant in dense astrophysical environments, such as the early Universe or the surroundings of compact objects~\cite{dimarco2026a}, or within the framework of non-standard physics. The most important processes of this kind are~\cite{seckel1998a, alikhanov2015a}
\begin{align*}
	\nu_\ell + \gamma_\text{bg} &\to \ell^- + W^+ \,, \\
	\bar{\nu}_\ell + \gamma_\text{bg} &\to \ell^+ + W^- \,, 
\end{align*}
where $\ell \in \{ e, \mu, \tau \}$ refers to the type of charged lepton. At tree level, they occur if the \gls{CoM} energy is sufficiently high to produce an on-shell $W^\pm$ boson. For a head-on collision, this requires 
\begin{equation}
	E \gtrsim \dfrac{\left( m_W + m_\ell \right)^2 c^4}{4 \varepsilon} \,,
\end{equation}
in agreement with \refeq{eq:propagation:epsilonThreshold} with $m = 0$ and $\beta = 1$.

\subsection{Particle trajectories}
\label{sec:propagation:trajectories}

So far, the trajectories of the particles have played no role: interactions were described as if every particle travelled along a straight line from the source to the observer. In this section I discuss effects that can bend the trajectories of a particle during propagation, namely gravitational (\refsec{sec:propagation:gravitationalFields}) and magnetic (\refsec{sec:propagation:magneticFields}) fields.

\subsubsection{Gravitational fields}
\label{sec:propagation:gravitationalFields}

In \acrfull{GR}, gravity deflects all particles alike. For a particle passing an isolated point mass $M$ with impact parameter $b$ and asymptotic speed $v$, in the weak-deflection limit, the deflection angle ($\delta_\text{G}$) is~\cite{accioly2002a}
\begin{equation}
    \delta_\text{G} \simeq \dfrac{2 G M}{b c^2} \left( 1 + \dfrac{c^2}{v^2} \right) \,,
\end{equation}
where $G$ is Newton's gravitational constant. 

For most lines of sight, gravitational fields bend particle trajectories by too small an angle to affect the identification of their sources. For particles whose propagation histories are affected by magnetic fields at some stage, these fields generally produce much larger deflections than gravity, so they are the main concern for modelling the propagation with \refeq{eq:propagation:boltzmann}.

\subsubsection{Magnetic fields}
\label{sec:propagation:magneticFields}

Magnetic fields are ubiquitous in the universe, ranging from stars and galaxies to galaxy clusters and the filaments of the cosmic web~\cite{carilli2002a,widrow2002a, gaensler2004a, kulsrud2008a, vallee2011a, ryu2012a, vazza2017a}, and they can have a profound impact on the propagation of charged astroparticles, leaving imprints even in neutral messengers. 

The trajectory of a charged particle with charge $q_a$ propagating in a magnetic field ($\vec{B}$) with a certain velocity ($\vec{v}$) is determined by the Lorentz force,
\begin{equation}
    \vec{F} = q_a \, \vec{v} \times \vec{B} \,,
    \label{eq:lorentzForce}
\end{equation}
neglecting the effects of electric fields. The resulting motion is helical, with a gyration radius (or Larmor radius, $R_\text{L}$) given by
\begin{equation}
    R_\text{L} = \dfrac{p_\perp}{q_a B} \,,
\end{equation}
wherein $p_\perp$ denotes the component of the particle's momentum perpendicular to the magnetic field. 

The Lorentz force (\refeq{eq:lorentzForce}) enters the Boltzmann equation (\refeq{eq:propagation:boltzmann}) as a term that deflects the particle's momentum: 
\begin{equation}
    q_a \left( \vec{v} \times \vec{B} \right) \cdot \vec{\nabla}_{\!p} f_a \,.
\end{equation}
Their effects on astroparticle propagation is easy to understand: add a magnetic field and particles will travel longer between source and observer, thereby increasing the interaction rate.

\bigskip
Below, I briefly mention some of the most important aspects of cosmic magnetic fields that are relevant for modelling astroparticle propagation and which could affect the interpretation of observation. I separate it by the different scales of the magnetic fields, from the Galactic to intergalactic.

\paragraph*{\Acrfull{GMF}.} The \gls{GMF} has a total strength of a few $\times 10^{-10} \; \text{T}$ in the Milky Way disc, usually decomposed into coherent and turbulent components of comparable strength. However, there are some fundamental model uncertainties persist regarding the geometry of the field in the halo, as well as the coherence scale of the turbulent component ($\sim 10$--$100 \; \text{pc}$) and its power spectrum. As a result, different \gls{GMF} models~\cite{jansson2012a, jansson2012b, unger2024b, korochkin2025a} result in very different deflection patterns for the transport of charged particles. This makes \gls{GMF} an important source of uncertainty, especially when using \glspl{CR} as messengers. At high rigidities ($R \gtrsim 10 \; \text{EV}$), however, the deflections are relatively small despite the uncertainties~\cite{farrar2019a, eichmann2020a, shaw2022a, coleman2023a}.

\paragraph*{Large-scale structure: clusters and filaments.} Magnetic fields at the centre of galaxy clusters are relatively well constrained, having a strength of $\sim 10^{-10} \; \text{T}$~\cite{carilli2002a, vallee2011a, ryu2012a, vazza2017a}. However, their spatial profiles in the outskirts of these objects remain uncertain~\cite{bonafede2013a, feretti2012a, vanweeren2019a}. In cosmic filaments, field strengths range from $10^{-12}$ to $10^{-10} \; \text{T}$~\cite{carretti2022a, carretti2023a, carretti2025a}, and remain largely unconstrained observationally due to low thermal electron densities~\cite{akahori2010a, akahori2014a}. Consequently, predictions commonly rely heavily on numerical \gls{MHD} simulations~\cite{ryu2012a, vazza2017a}.

\paragraph*{Voids and \acrfullpl{IGMF}.} Most of the volume of the universe is occupied by voids, where \glspl{IGMF} are expected to be weakest, suffering little disturbances due to structure formation. Therefore, one could make the case that they may play an important role in the propagation of astroparticles. Current estimates of these fields range from $10^{-21} \; \text{T}$ up to $10^{-13} \; \text{T}$~\cite{jedamzik2019a, ryu2012a, vazza2017a, vachaspati2021a}, with uncertain distribution across scales~\cite{caprini2015a}. Moreover, the methods for inferring the magnetisation of voids (if they are magnetised) are not fully reliable, which makes this the dominant source of uncertainty in the propagation of charged particles over cosmological distances~\cite{alvesbatista2017c, hackstein2018a, alvesbatista2021a}.




\section{Quantum gravity phenomenology}
\label{sec:qgPheno}

\Acrfull{QG} is thought to become increasingly important at some high-energy scale, $E_\star$, often assumed to be at or near the Planck scale ($E_\text{Pl}$). However, this energy is probably far beyond the (centre-of-mass) energies attainable in current terrestrial experiments. That is why astrophysical observations are so important: they provide access to extreme conditions that would otherwise be inaccessible in the laboratory, such as high energies, long propagation distances, strong gravitational fields, and possibly coherent phases.

The idea of using astrophysical probes to access these extreme conditions has led to the development of \gls{QG} phenomenology, which attempts to bridge this energy gap by identifying effects that are suppressed at microscopic level but amplified by the high energies involved, long propagation baselines, coherence of phases, extreme gravitational fields, or exceptionally precise measurements~\cite{amelinocamelia2005c, mattingly2005a, liberati2013a, addazi2022a}. Astroparticles are particularly valuable probes because they tap into the vast natural laboratories provided by the Universe, and the high-energy scales accessible in some astrophysical processes.

Lorentz symmetry occupies a central place in the \gls{QG} programme. The reason is \emph{not} because every approach to \gls{QG} predicts its violation. In fact, many candidate theories are Lorentz-symmetric~\cite{rovelli2003a, dowker2004a}, while others produce departures for particular semiclassical states, vacuum configurations, or effective descriptions~\cite{kostelecky1989a, gambini1999a, alfaro2002a}. Nevertheless, Lorentz symmetry is sufficiently fundamental and tested well enough~\cite{mattingly2005a, tasson2014a, addazi2022a} that even a minute departure would have far-reaching consequences~\cite{laemmerzahl2005a, mattingly2005a, tasson2014a}.

There are several conceptually distinct possibilities for Lorentz symmetry to be violated. Firstly, it may be genuinely broken, in which case the effective theory contains some particular types of tensor structures such as non-zero vacuum expectation values, which define a preferred class of inertial frames~\cite{kostelecky1989a, colladay1998a}. Alternatively, the symmetry may be deformed while the relativity principle remains valid, as in \gls{DSR}~\cite{amelinocamelia2001a, amelinocamelia2002b, magueijo2002a}. A third possibility is that an apparent modification of the symmetry is merely due to a non-linear choice of energy-momentum variables, unless some additional physical structure can distinguish these variables from the conventional ones~\cite{kowalskiglikman2002a, lukierski2003a, liberati2005a}. These possibilities may lead to dispersion relations that, at first glance, may look similar to each other, but whose physical interpretations and interaction kinematics are not the same.

Specific mechanisms capable of producing effective Lorentz-violating structures have been discussed in string field theory~\cite{kostelecky1989a}, semiclassical treatments inspired by \acrlong{LQG}~\cite{gambini1999a, alfaro2000a, alfaro2002a}, non-commutative field theories~\cite{carroll2001a}, and other approaches to physics beyond the \gls{SM}~\cite{colladay1998a, myers2003a}. These examples should be regarded as existence proofs of Lorentz-symmetry breaking rather than as a universal prediction of the corresponding research programmes.

In this section, I first introduce \glspl{MDR}, the common phenomenological tools in which most departures from Lorentz symmetry are expressed, and discuss which type of information can be extracted from them. I then turn to \gls{EFT}, and in particular to the \gls{SME}~\cite{colladay1998a}, which serves as a playground for \gls{QG} phenomenology by providing a systematic and dynamically consistent way to generate \glspl{MDR} from Lorentz-violating operators. Finally, I discuss \gls{DSR}~\cite{amelinocamelia2001a, amelinocamelia2002b}, which deforms the underlying relativistic symmetry algebra whilst retaining the relativity principle, and in which the \gls{MDR} must be supplemented by composition laws describing the addition of momenta and transformation between observers.
I close the section with a brief detour into the relation between Lorentz and \gls{CPT} symmetries, which has direct consequences for the thresholds of reactions involving particles and antiparticles.

\subsection{Modified dispersion relations}

A dispersion relation describes how energy and momentum (or better, the four-momentum) of a particle relate to each other and to some intrinsic property of the particle, such as its mass. The special-relativistic case is given by the familiar relation
\begin{equation}
    - E^2 + p^2 c^2 = - m_a^2 c^4 \,,
    \label{eq:qgPheno:dispersionRelationSR}
\end{equation}
where $p = \absVal{\vec{p}}$, and the index $a$ denotes the particle species, whose mass is $m_a$. 

\Glspl{MDR} are generalisations of this relation. They appear naturally in various approaches to \gls{QG}, including \gls{LQG}~\cite{gambini1999a, alfaro2000a, alfaro2002a, alfaro2003a} (see refs.~\cite{smolin2004a, rovelli2008a, ashtekar2021a} for reviews on \gls{LQG}), some string theory models~\cite{amelinocamelia1998a, mavromatos2010a, mavromatos2023a} (see, e.g., refs.~\cite{aharony2000a, angelantonj2002a, douglas2007a} for reviews on string theory), as well as other approaches. They can also be systematically studied within the framework of \glspl{EFT}, such as the \gls{SME}~\cite{colladay1997a, colladay1998a}. In some specific theories, \glspl{MDR} are universal, affecting all particles in the same way, while in others they can change depending on the type of particle involved, leading to different modifications for different particle species.

These \glspl{MDR} can be expressed in a form like
\begin{equation}
    \mathcal{C}_a\!\left(E, \vec{p} \right) \equiv f_0\!\left( E, \vec{p} \right) + f_1\!\left( E, \vec{p} \right) \, \absVal{\vec{p}}^2 c^2 - f_2\!\left( E, \vec{p} \right) \, E^2 \,,
    \label{eq:mdr:general}
\end{equation}
where $f_0$, $f_1$, and $f_2$ are model-dependent functions, and $\mathcal{C}_a$ is the Casimir invariant\footnote{Strictly speaking, a Casimir invariant presupposes an underlying symmetry group, as in the case of \gls{SR} and the Poincaré group, or \gls{DSR}. In Lorentz-breaking theories, the Casimir ($\mathcal{C}_a$) is more loosely defined, being a function whose constant value for a given particle species defines the mass shell.} associated with particles of species $a$. The functions $f_0$, $f_1$, and $f_2$ may depend on the energy, momentum, and possibly other properties of the particle, such as its spin. The functions $f_i$ in the definition of the Casimir are not necessarily unique when expressing the Casimir as in \refeq{eq:mdr:general}; this formulation is meant to be pedagogical. They may also depend on additional background fields or tensors that break Lorentz symmetry. In the special-relativistic case, $f_0 = 0$ and $f_1 = f_2 = 1$, so that the dispersion relation reduces to the familiar form given by \refeq{eq:qgPheno:dispersionRelationSR} with $\mathcal{C}_a = - m_a^2 c^4$.

Formally, a dispersion relation must satisfy certain mathematical properties to be physically meaningful. Firstly, it must be given by a reduced equation, like a polynomial equation, without artificial squared terms or duplicate branches that would lead to non-unique solutions, in order to ensure uniqueness of solutions. Secondly, it must be bi-hyperbolic\footnote{Hyperbolicity means that the corresponding field equations admit a well-posed initial-value problem, while bi-hyperbolicity means that both the dispersion relation and its dual are hyperbolic.}, ensuring predictability, causality, and a consistent notion of observers. Finally, there is a somewhat more subtle condition that the sign of the energy must be preserved for all observers, i.e., it must be energy-distinguishing. The technical, mathematically-heavy discussion is provided by \citet{raetzel2011a}.

These criteria are not merely formalities. In fact, \citet{raetzel2011a} argued that the dispersion relations associated with two common modifications of Maxwell's theory with \glspl{MDR}, namely those by \citet{gambini1999a} and \citet{myers2003a}, do not satisfy them. In other words, although these theories do yield well-defined \glspl{MDR} at low energies, the theories are not always predictive, and they do not always provide an observer-independent notion of positive energy.

\bigskip
The velocity of a particle is commonly identified with the Hamiltonian group velocity, 
\begin{equation}
    v = \dfrac{\partial E}{\partial p} \,.
\end{equation}
Under the hypothesis of Lorentz invariance, this definition is straightforward, but in theories with non-canonical phase space, curved momentum space, or deformed translations, the velocity inferred from measurements with operators may not follow only from the familiar expression $v = \partial E / \partial p$. In such cases, additional considerations are required to determine the physical propagation speed of particles~\cite{daszkiewicz2004a, amelinocamelia2011d}.

\bigskip
One of the most common parametrisations of \glspl{MDR} is a power-series expansion in the particle momentum, which can be written as
\begin{equation}
    - m_a^2 c^4 = - E^2 + p^2 c^2 \left[ 1 + \sum\limits_{n = 0}^{\infty} \chi_{a,n} \left( \dfrac{p c}{E_\star} \right)^n \right] \,,
	\label{eq:mdr:isotropic_expansionn}
\end{equation}
where $E_\star$ is the characteristic energy scale of the new physics, and $\chi_{a, n}$ are dimensionless coefficients that characterise the strength of the Lorentz-violating effects for each particle species $a$ at order $n$. Evidently, the leading-order term in this expansion, corresponding to the smallest value of $n$ for which $\chi_{a, n} \neq 0$, typically dominates the phenomenology at energies below $E_\star$, such that this expression is often truncated to a single term:
\begin{equation}
	- m_a^2 c^4 = - E^2 + p^2 c^2 \left[ 1 + \chi_{a, n} \left( \dfrac{p c}{E_\star} \right)^n \right] \,.
\end{equation}

The \gls{MDR} is called universal if it is the same for all particle species, i.e., if $\chi_{a, n} = \chi_{n}$ for all $a$. Non-universal \glspl{MDR} can lead to a variety of interesting phenomenological consequences, such as modified thresholds for particle interactions, altered decay rates, and changes in the propagation of particles over cosmological distances.

\medskip
Typically, the \gls{SME} yields non-universal \glspl{MDR}, since its coefficients are, in general, species dependent, whereas relativity-preserving deformations such as \gls{DSR} tend to yield universal ones, since the deformed transformations must act on all particles alike. For instance, coefficients that depend on the polarisation or the helicity of the particle can produce effects like vacuum birefringence~\cite{carroll1990a, kostelecky2002a}. Moreover, flavour-dependent coefficients can modify neutrino oscillations even if velocity changes are very small~\cite{kostelecky2004c}.


I will henceforth drop the species index $a$. The reader is advised to interpret the following expressions as applying to a single particle species, with the understanding that different species may have different coefficients $\chi_{n}$.

For $p c \gg m c^2$ and $\absVal{\chi_{n}} \left( p c / E_\star \right)^n \ll 1$, one obtains
\begin{equation}
    E\left( p \right) \simeq p c + \dfrac{m^2 c^3}{2 p} + \dfrac{\chi_{n}}{2} p c \left( \dfrac{p c}{E_\star} \right)^n \,.
    \label{eq:mdr:ultrarelativistic}
\end{equation}
Note that here the mass term cannot, in general, be neglected, despite its smallness compared to the other standard terms. The reason is that this term can compete with the Lorentz-violating term and affect thresholds; dropping it would be tantamount to ignoring the very effect we are trying to study. 

If the physical propagation velocity is identified with the Hamiltonian group velocity, then
\begin{equation}
    v = \dfrac{\partial E}{\partial p} \simeq
        c \left[ 1 - \dfrac{m^2 c^2}{2 p^2} + \dfrac{n + 1}{2} \chi_n \left( \dfrac{p c}{E_\star} \right)^n \right] \,.
    \label{eq:mdr:v_group}
\end{equation}
\refEq{eq:mdr:v_group} motivates observational tests of Lorentz symmetry through time-of-flight studies~\cite{amelinocamelia1998a, jacob2007a, jacob2008a}. Nevertheless, even this apparently simple interpretation assumes that positions and momenta are canonically conjugate, and that translations are not deformed. In some frameworks, most notably \gls{DSR}, where spacetime may be non-commutative and momentum space may be curved, these commutation relations can be modified in such a way that the very existence of energy-dependent (or \emph{chromatic}) time delays would depend on other ingredients of the model, including the identification of the physical spacetime coordinates~\cite{carmona2022c}; in some realisations, despite the existence of \glspl{MDR}, there are no time delays whatsoever~\cite{amelinocamelia2011d, carmona2022c}.

The sign of $\chi_n$ is sometimes described as producing a \emph{subluminal} or \emph{superluminal} correction. This terminology is useful but incomplete. The actual observable consequences depend on details of the full theory, including whether the coefficient is helicity-dependent, whether different species have different coefficients, and whether the usual conservation laws remain valid. A superluminal group velocity in one parametrisation does not, by itself, imply a violation of causality relative to the preferred frame; propagation remains forward in time, which suffices to avoid causal loops~\cite{kostelecky2001a, jacobson2003b, lehnert2003a}. Conversely, a subluminal correction makes the four-momentum space-like at sufficiently high energies, (mathematically) allowing for observers boosted with respect to that frame to ``measure'' negative energy~\cite{kostelecky2001a, jacobson2003b, lehnert2003a}. 

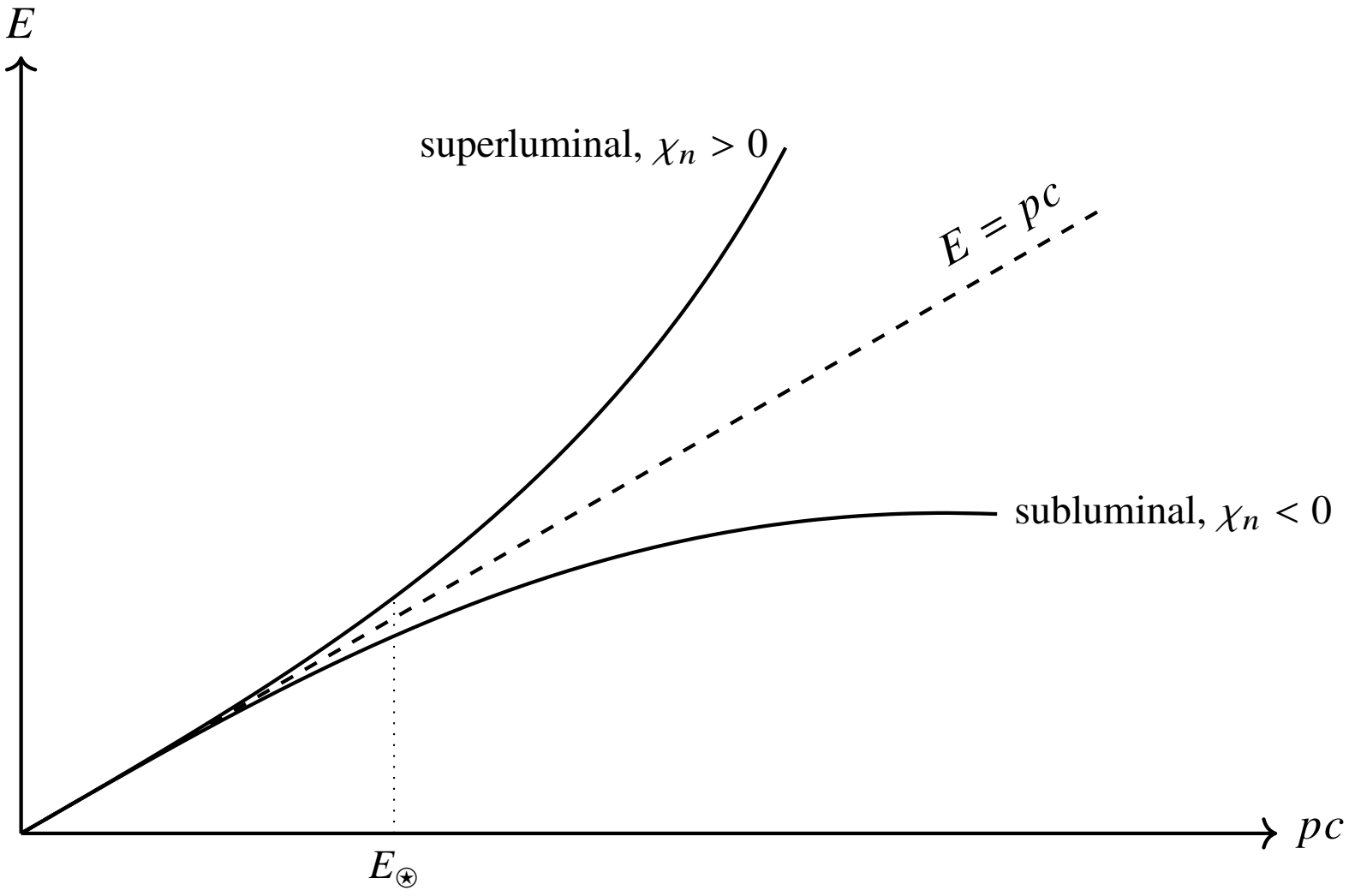
\begin{figure}[htb!]
    \centering

\begin{tikzpicture}[
		scale = 1.0, 
		every node/.style = {font = \small}
	]

	\def\xMax{9.7}
	\def\yMax{6.0}
	\def\xCurveMax{6.0}

	\def\xRefLine{1.2}
	\def\yRefLine{1.2}

	\def\lvCoeff{0.0035}
	\def\lvScale{1.0}

	\def\onsetScale{3.2}

	\def\subLabelOffset{0.25}

	\pgfmathdeclarefunction{Esuper}{1}{%
		\pgfmathparse{\lvCoeff * #1^3/\lvScale}%
	}
	\pgfmathdeclarefunction{Esub}{1}{%
		\pgfmathparse{-\lvCoeff * #1^3/\lvScale}%
	}

	\begin{scope}
		\draw[->, thick] (0, 0) -- (\xMax, 0) node[right] {$pc$};
		\draw[->, thick] (0, 0) -- (0, \yMax) node[above] {$E$};
	\end{scope}

	\begin{scope}[rotate=-60]
		\draw[dashed, thick] (0, 0) -- (0, \xMax) ;
		\node[rotate = 30, above right] at  (0, 0.85 * \xMax) {$E = pc$};
	\end{scope}

	\begin{scope}[rotate=30]
		\def\xEndSuper{0.8 * \xMax}
		\draw[thick, domain = 0:\xEndSuper, smooth, variable = \x]
			plot ({\x}, {Esuper(\x)});
		\node[left] at (\xEndSuper, {Esuper(\xEndSuper)})
			{\footnotesize superluminal, $\chi_n > 0$};
	\end{scope}

	\begin{scope}[rotate=30]
		\def\xEndSub{0.8 * \xMax}
		\draw[thick, domain = 0:\xEndSub, smooth, variable = \x]
			plot ({\x}, {Esub(\x)});
		\node[right] at (\xEndSub, {Esub(\xEndSub)})
			{\footnotesize subluminal, $\chi_n < 0$};
	\end{scope}


	\begin{scope}
		\def \xOnset{\onsetScale * 0.90}
		\def \yOnset{\onsetScale * 0.58}

		\draw[dotted] (\xOnset, 0) -- (\xOnset, \yOnset);
		\node[below] at (\xOnset, 0.) {\footnotesize $E_{\ostar}$};
	\end{scope}


\end{tikzpicture}
    \caption{Schematic modified dispersion curves for a massless particle with an $n = 1$ correction, $E^2 = p^2 c^2 \left[ 1 + \chi_1 \left( pc / E_{\star} \right) \right]$. The deviation from the Lorentz-invariant line (dashed) has been exaggerated by many orders of magnitude for visibility. The upper branch lies above the line $E = pc$  (superluminal; time-like four-momentum) and the lower branch below it (subluminal; space-like four-momentum); for the Myers-Pospelov~\cite{myers2003a} photon operator the two helicities occupy the two branches simultaneously, which is precisely vacuum birefringence. Threshold anomalies arise because reactions forbidden by the exact conical relation become kinematically allowed if the curves are bent.}
    \label{fig:dispersionCurves}
\end{figure}

Graphically, the notions of superluminal and subluminal are shown in \reffig{fig:dispersionCurves}. In \gls{SR}, a massless particle would be represented by the diagonal dashed line labelled $E = pc$. The upper branch of the modified dispersion curve lies above this line (superluminal), while the lower branch lies below it (subluminal). 
It is because of this bending of the dispersion curves that some new interactions, such as certain decays, become kinematically allowed. In momentum space, the superluminal branch corresponds to a time-like four-momentum, whereas the subluminal branch corresponds to a space-like one. This explains why a superluminal particle can, in some cases, decay into lighter states, like a massive particle. In fact, the photon could decay into an electron-positron pair (see \refsec{sec:examples:pd}) if it is superluminal, or an electron could radiate away a photon through vacuum Cherenkov emission (see \refsec{sec:examples:vc}).

This plot is instructive because it illustrates the energy above which one could expect to see deviations from the Lorentz-invariant behaviour. This onset energy scale ($E_{\ostar}$) can be loosely thought of as the energy scale of interest in experimental searches.
Take, for instance, the \gls{MDR} given by \refeq{eq:mdr:ultrarelativistic}. A useful way to think of it is to consider when the correction term becomes comparable to the mass term:
\begin{equation}
    \absVal{\chi_n} p^2 c^2 \left(\dfrac{p c}{E_\star}\right)^n \sim m^2 c^4 \,,
\end{equation}
which yields
\begin{equation}
    E_{\ostar} \sim \left( \dfrac{m^2 c^4 E_\star^n}{\absVal{\chi_n}} \right)^{\tfrac{1}{n + 2}} \,.
    \label{eq:onsetEnergy}
\end{equation}
For $n=1$, assuming a coefficient $\absVal{\chi_1} \sim 1$ and $E_\star \sim E_\text{Pl}$, this gives $E_{\ostar} \sim 10^{13} \; \text{eV}$ for electrons, which is well below the Planck scale. 

\subsection{Effective field theories leading to modified dispersion relations}

The logic of \gls{EFT} is that of a Taylor expansion, but in terms of operators. Suppose there is some new physics at an energy scale $E_\star$, which may or may not be the Planck energy. At energies $E \ll E_\star$, it is virtually impossible to infer phenomena operating over those energies; what can be done is to write down the most general local Lagrangian (actually Lagrangian density) built out of the fields that can be resolved and that are not incompatible with the assumed symmetries, ordering its terms by mass dimension, and accepting that each higher-order term successively included is suppressed by an additional power of $E / E_\star$~\cite{weinberg1979b, burgess2007a}. Note that, while seemingly natural, the suppression of higher-dimensional operators is put into the theory by hand.

In fact, for Lorentz violation, this assumption is seemingly in tension with the very logic of \gls{EFT}. \citet{collins2004a} argued that if Lorentz symmetry is not preserved at some energy scale, loop corrections involving ordinary particle interactions could make the Lorentz-violating contribution affect operators of lower dimension ($n = 0$ here), producing noticeable effects. In order for this not to happen, the bare parameters of the theory must be fine-tuned to an ``unnatural'' degree --- yet another fine-tuning problem~\cite{sloan2020a}. Some of the proposed ``solutions'' to this --- presuming the existence of a real problem --- include some additional symmetry that forbids the problematic lower-dimensional operators, such as supersymmetry~\cite{grootnibbelink2005a}, although its breaking reintroduces the problem~\cite{bolokhov2005a}, or the confinement of Lorentz violation to the gravitational sector~\cite{pospelov2012a, hees2016a}.

\bigskip
One of the seminal ideas for building Lorentz-violating theories using \glspl{EFT} was the work by \citet{kostelecky1989a}, who noted that the non-trivial dynamics of the string field can destabilise the Lorentz-invariant vacuum, leading to a Lorentz-tensor field that acquires a non-zero \gls{VEV}, thereby spontaneously breaking Lorentz symmetry. This relates to the idea of \emph{spontaneous} (as opposed to \emph{explicit}) Lorentz symmetry breaking. In this case, a constant background tensor $\langle T^{\mu \ldots} \rangle$ appears, but the observer covariance of the underlying theory is preserved: physics is invariant under \emph{observer} Lorentz transformations but \emph{not} under \emph{particle} Lorentz transformations. The background tensor then defines a preferred class of inertial frames that break Lorentz symmetry for particles (localised fields), by virtue of the non-vanishing \gls{VEV} of the tensor.

Here it is worth pausing to elucidate a fundamental distinction that is usually a major cause of confusion: the difference between \emph{observer} and \emph{particle} Lorentz transformations. The former (\emph{observer Lorentz transformation}) is simply a change of coordinates under rotations and~/~or boosts, which implies that everything transforms accordingly, including fields  and background tensors --- which is not really surprising, since it is just a relabelling of axes. The latter (\emph{particle Lorentz transformation}), by contrast, applies to a localised physical system, redescribing it in a different inertial frame, while leaving the background fixed --- and this is precisely the operation under which the symmetry is broken. 

If the ultraviolet theory does not respect Lorentz symmetry, then the coefficients multiplying those operators do not need to be Lorentz scalars --- they may be constant tensors. A constant background tensor ($\left\langle T^{\mu\nu\ldots} \right\rangle$) can be interpreted as precisely this: the vacuum has a preferred orientation or a preferred state of motion.

\bigskip
What gives \gls{EFT} its predictive power for \gls{LIV} studies is the potential deviations from Lorentz symmetry in the ultraviolet theory.
The strategy to adopt here is similar to the one that has been adopted for over half a century. Instead of trying to guess what the ultraviolet theory looks like, one can simply investigate its behaviour at lower energies. The result is an \gls{EFT} that may include \gls{LIV}. The coefficients and operators of these \glspl{EFT} are physical parameters that can be measured or constrained in experiments~\cite{kostelecky2011a}. 

In the context of Lorentz-violating theories, the \gls{SME} provides a systematic framework for constructing such an \gls{EFT}, allowing for the study of Lorentz violation in a controlled and predictive manner. It is described in the next subsection.

\subsubsection{The Standard-Model Extension}
\label{sec:qgPheno:SME}

The \gls{SME} is a comprehensive framework that extends the \acrlong{SM} of particle physics to include all possible Lorentz-violating terms up to a given order. It is constructed by adding to the \gls{SM} Lagrangian ($\mathcal{L}_{\text{SM}}$) a Lorentz-violating one ($\mathcal{L}_{\text{LV}}$) with these operators:
\begin{equation}
    \mathcal{L}_{\text{SME}} = \mathcal{L}_{\text{SM}} + \mathcal{L}_{\text{LV}} \,,
\end{equation}
where 
\begin{equation}
    \mathcal{L}_{\text{LV}} = \sum\limits_{\dDim} k_{\mu\nu \dots}^{(\dDim)} \, {\mathcal{O}}^{\mu\nu \dots (\dDim)} \,,
    \label{eq:sme:lagrangian}
\end{equation}
with $k$ denoting a background tensor, and ${\mathcal{O}}$ representing an operator of dimension $\dDim$. The \gls{SME} is constructed in such a way that it respects observer Lorentz covariance, gauge invariance, and locality~\cite{colladay1997a, colladay1998a}, and it can be extended to include gravity~\cite{kostelecky2004a}.

\medskip
The \gls{mSME} is a subset of the \gls{SME} that includes only power-counting renormalisable operators up to $\dDim=4$. It is essentially an exhaustive list of all possible Lorentz-violating terms that can be added to the \gls{SM} Lagrangian that:
\begin{itemize}[noitemsep, nolistsep]
    \item do not change the field content of the \gls{SM} Lagrangian: if they are quadratic in the fields, they remain quadratic; if they are quadratic in the gauge fields, they remain quadratic; and so on;
    \item contain no operators of mass dimensions higher than $\dDim = 4$, ensuring that the theory remains power-counting renormalisable;
    \item preserve the gauge invariance of the \gls{SM}, i.e., they respect the $SU(3)_c \times SU(2)_L \times U(1)_Y$ gauge symmetry;
    \item are Hermitian, ensuring that the Lagrangian is real and the theory is unitary;
    \item respect observer Lorentz covariance, meaning that the coefficients transform as tensors under observer Lorentz transformations;
    \item reduce to the usual \gls{SM} Lagrangian when all Lorentz-violating coefficients are set to zero.
\end{itemize}

\subsubsubsection{The Minimal Standard-Model Extension}

To get an idea of how the \gls{SME} works, consider the fermion sector, whose \gls{SM} Lagrangian density is
\begin{equation}
    \mathcal{L}_\text{\,fermion}^\text{\,SM} =  
    \im \hbar c \, \bar{\psi} \, \gamma^\mu \, \partial_\mu \psi - m c^2 \, \bar{\psi} \, \psi \,,
    \label{eq:sm:lagrangian_fermion}
\end{equation}
where $m$ is the mass of the free fermion, and $\{\gamma^\mu\}$ refer to the Dirac gamma matrices, which obey 
\begin{equation}
    \left\{ \gamma^\mu, \gamma^\nu \right\} = - 2 \, \eta^{\mu\nu} \mathbb{1} \,,
\end{equation}
with $\mathbb{1}$ denoting the ($4 \times 4$) identity matrix. 

Now, for the \gls{mSME}, consider all renormalisable operators up to $\dDim = 4$ (see \refeq{eq:sme:lagrangian}). For fermions, this means  that all terms quadratic in the fermionic fields ($\psi$) containing at most one derivative can be included. 
The field $\psi$ remains itself, and so do the constants. However, the gamma matrices and the notion of mass can, at least mathematically, be affected by background tensors, and so can the derivative. Therefore, the following replacement ought to be made to these terms: $\partial_\mu \to \dpartial_\mu$ (see the meaning of $\dpartial$ in the next paragraph), $\gamma^\mu \to \Gamma^\mu$ and $m \to M$, where $\Gamma^\mu$ and $M$ are generalised and redefined as:
\begin{equation}
    M = m + \dfrac{1}{c} \left( a_\mu \gamma^\mu + b_\mu \gamma_5 \gamma^\mu + \dfrac{1}{2} H^{\mu\nu} \sigma_{\mu\nu} \right) \,,
\end{equation}
and 
\begin{equation}
    \Gamma^\nu = \gamma^\nu + c^{\mu\nu} \gamma_\mu + d^{\mu\nu} \gamma_5 \gamma_\mu + e^\nu + \im f^\nu \gamma_5 + \dfrac{1}{2} g^{\lambda\mu\nu} \sigma_{\lambda\mu} \,.
    \label{eq:lagrangian_fermion:Gamma}
\end{equation}
Here a few new symbols appeared, namely $\{a, b, c, d, e, f, g, H\}$ --- the Lorentz-violating coefficients. Imposing hermiticity to the Lagrangian, one finds that all coefficients are real. Moreover, $c^{\mu\nu}$ and $d^{\mu\nu}$ are traceless, and $H^{\mu\nu}$ is antisymmetric. 
A closer inspection also reveals that $a_\mu$, $b^\mu$, $e^\mu$, $f^\mu$, and $g^{\lambda\mu\nu}$ are odd under \gls{CPT} transformations, while $c^{\mu\nu}$, $d^{\mu\nu}$, and $H^{\mu\nu}$ are \acrshort{CPT}-even.

The partial derivative, in this case, should be replaced by a kind of two-sided derivative, referred to here as $\dpartial_\mu$\footnote{Another widely-used notation is%
\begin{equation*}%
    \dvec{\partial}_\mu = \vec{\partial}_\mu - \cev{\partial}_\mu \equiv \partial_\mu - \cev{\partial}_\mu  \,, 
\end{equation*}%
where the backward arrow indicates the derivative acting on the preceding field.}, which can be written as $\dpartial_\mu = \partial_\mu - \ipartial_\mu$, where the inverted partial derivative ($\ipartial_\mu$) is defined such that it acts on whatever comes before it. In other words, 
\begin{equation*}
    \bar{\psi} \, \Gamma^\mu \dpartial_\mu \psi \equiv \bar{\psi} \, \Gamma^\mu \left( \partial_\mu \psi \right) - \left( \partial_\mu \bar{\psi} \right) \Gamma^\mu \psi   \,.
\end{equation*}
In the absence of Lorentz violation, this symmetrisation changes the Lagrangian only by a total derivative, but with general $\Gamma^\mu$ it is what makes the Lagrangian manifestly Hermitian, which is essential to treat the problem when coefficients vary in spacetime, as in the case of the \gls{SME}~\cite{kostelecky2004a}.

Therefore, the \gls{mSME} Lagrangian for a single fermion species can be written as~\cite{colladay1998a}
\begin{equation}
    \mathcal{L}_\text{\,fermion}^\text{\,mSME} =
    \dfrac{\im}{2} \hbar c \, \bar{\psi} \, \Gamma^\mu \, \dpartial_\mu \psi - c^2 \, \bar{\psi} \, M \, \psi \,.
\end{equation}
This Lagrangian leads to a generalised Dirac equation of the form
\begin{equation}
    \left( \im \hbar \, \Gamma^\nu \partial_\nu - c \, M \right) \psi = 0 \,,
    \label{eq:generalisedDirac}
\end{equation}
which admits plane-wave solutions of the form
\begin{equation}
    \psi \left( x \right) = u \left( p \right) \, \exp \left( \dfrac{\im}{\hbar} p_\mu x^\mu \right)
\end{equation}
where $u \left( p \right)$ is a spinor, are solutions to the generalised Dirac equation. The derivative brings down a factor of $\im p_\nu / \hbar$, and the equation becomes purely algebraic, considering the constant spinor $u\!\left( p \right)$:
\begin{equation}
    \underbrace{\left( - \Gamma^\nu p_\nu - c M \right)}_{\displaystyle \equiv \; \mathcal{D} \left( p \right)} u \left( p \right) = 0 \,.
    \label{eq:algebraicDirac}
\end{equation}
Here I defined $\mathcal{D}\!\left( p \right)$, a $4 \times 4$ matrix in spinor space whose entries are functions of $p_\mu$. If this matrix is singular, there is a non-trivial solution ($u \neq 0$):
\begin{equation}
    \boxed{\;
        \det \mathcal{D} \left( p \right) = 0
    \;} \,,
    \label{eq:determinantCondition}
\end{equation}
which is the mathematical representation of a dispersion relation. 

Since $\mathcal{D}$ is $4 \times 4$ and its entries are linear in momentum ($p$) within the \gls{mSME}, the determinant yields a quartic polynomial in $p_\mu$, instead of the familiar quadratic one from ordinary Dirac theory. The four roots have a clear meaning: they are the two spin states for particles and the two for antiparticles. In the Lorentz-invariant case, the roots are degenerate, $\det \mathcal{D} \propto \left( p^\mu p_\mu + m^2 c^2 \right)^2 = 0$, which means that both spin states as well as particles and antiparticles, propagate identically. For \gls{LIV} the solutions are no longer degenerate.

To understand the phenomenology of the \gls{mSME}, consider a case where only the $b^{\mu}$ coefficient is non-zero. Assume also that $b^{\mu}$ is purely time-like, i.e., $b^{\mu} = (b^0, \vec{0})$. In this case, the determinant condition \refeq{eq:determinantCondition} leads to a modified dispersion relation of the form
\begin{equation}
    E_\pm^2 = m^2 c^4 + c^2 \left( p \pm b_0 \right)^2 = p^2 c^2 + m^2 c^4 + b_0 c^2 \left( b_0 \pm 2 p  \right)\,.
\end{equation}
Here the two signs correspond to the projection of the spin along the direction of motion, which defines the helicity. The presence of the $b_0$ term leads to a splitting of the energy levels for different helicities, resulting in different propagation speeds for particles with opposite helicities. Interestingly, this effect decreases with energy, as the $b_0$ term becomes negligible compared to the $p$ term at high energies, which means that laboratory experiments at low energies are more sensitive to this type of Lorentz violation than high-energy astrophysical observations. 
By the same reasoning, it is possible to show that the coefficient $a_\mu$ is not observable at all for a single free fermion, so that it can be removed by a redefinition of the phase of the field~\cite{colladay1997a}, and only differences between the $a_\mu$ of different species have physical meaning in flat spacetime, although couplings to gravity can make it observable~\cite{kostelecky2009b}.

As a second example, consider the case in which only $c^{\mu\nu}$ is non-zero. To first order in this coefficient, \refeq{eq:determinantCondition} yields a \acrlong{MDR} of the form
\begin{equation}
    \left( \eta^{\mu\nu} + 2 c^{\mu\nu} \right) p_\mu p_\nu + m^2 c^2 
    \equiv 
    \tilde{\eta}^{\mu\nu} p_\mu p_\nu + m^2 c^2 
    = 0 \,,
\end{equation}
where $\tilde{\eta}^{\mu\nu}$ is an effective metric that depends on the Minkowski metric ($\eta^{\mu\nu}$) and on the Lorentz-violating coefficient $c^{\mu\nu}$. This \gls{MDR} is the archetype used in many phenomenological studies of \gls{LIV} with astrophysical probes~\cite{coleman1999a}. Physically, it means that the particle propagates as if the spacetime geometry depended on itself, through the background tensor $c^{\mu\nu}$. Therefore, if $c^{\mu\nu}$ differs between particle species, their maximal attainable speeds will also differ. This is basically the $n = 0$ case of \refeq{eq:mdr:isotropic_expansionn}. Note that only the differences between the coefficients of different species are actually observable; any common effective metric could be simply absorbed into a redefinition of the coordinates, potentially moving a $c$-type coefficient from one sector of the theory into another~\cite{lehnert2003a}.

\bigskip
Similarly, for electrodynamics, the \gls{mSME} Lagrangian is obtained by adding to the standard Maxwell Lagrangian ($\mathcal{L}_\text{\,photon}^\text{\,SM}$)
all possible gauge-invariant Lorentz-violating terms that can be constructed from the electromagnetic field strength tensor $F_{\mu\nu}$ and its derivatives, which depend on the four-potentials $A_\mu$. The resulting Lagrangian takes the form
\begin{equation}
    \mathcal{L}_\text{\,photon}^\text{\,mSME} = \mathcal{L}_\text{\,photon}^\text{\,SM} +
    - \dfrac{1}{4 \mu_0} \left( \kappa_F \right)_{\rho\sigma\mu\nu} F^{\rho\sigma} F^{\mu\nu}
    + \dfrac{1}{2 \mu_0} \left( \kappa_{AF} \right)^{\rho} \epsilon_{\rho\sigma\mu\nu} A^{\sigma} F^{\mu\nu} \,,
\end{equation}
with $\epsilon_{\rho\sigma\mu\nu}$ being the Levi-Civita symbol, and $\mu_0$ the vacuum permeability constant. The coefficients $\left( \kappa_F \right)_{\rho\sigma\mu\nu}$ and $\left( \kappa_{AF} \right)^{\rho}$ are the Lorentz-violating parameters for the photon sector, which can lead to modifications of the propagation of light, such as birefringence and dispersion~\cite{kostelecky2002a, carroll1990a}.

\bigskip
The \gls{mSME} has been extensively studied and provides a rich phenomenology for testing Lorentz symmetry in various sectors of the \gls{SM}. The non-renormalisable operators (with $\dDim > 4$) are also of interest, as they can lead to higher-order corrections to the dispersion relations and other physical effects. The main requirement is that these additional terms must be invariant under \emph{observer} Lorentz transformations, together with gauge invariance and locality.

\subsubsubsection{Non-minimal Standard-Model extensions}
\label{sec:qgPheno:nonMinimalSME}

So far, the operators discussed have been limited to the \gls{mSME}: quadratic in a given field, gauge invariant, and of mass dimension $\dDim \leq 4$. The key insight from this treatment is probably that there is a way to write down a Lorentz-violating \gls{EFT} with a finite number of operators, which can be systematically studied and constrained by experiments~\cite{kostelecky2011a, addazi2022a}. However, the corrections induced by these operators do not grow with energy relative to the standard terms, and are not suppressed by $E / E_\star$. Those of dimension $\dDim = 3$ even become relatively less important as the energy increases, and are therefore best constrained with laboratory experiments~\cite{kostelecky2011a}. Those of dimension $\dDim = 4$ are an interesting case: although they do not grow with energy, near a threshold they compete with mass terms, as discussed in \refsec{sec:thresholds} in the context of reaction thresholds, such that they are extremely sensitive to high-energy astrophysical probes~\cite{coleman1999a, bertolami2000a, addazi2022a}. For $\dDim \geq 5$, corrections grow with energy and are suppressed by powers of $E / E_\star$, such that they are best probed with astrophysical observations such as time-of-flight studies and threshold modifications~\cite{stecker2017a, terzic2021a, addazi2022a, perezdelosheros2023a}.

\citet{myers2003a} extended the \gls{mSME} to include non-renormalisable operators of mass dimension $\dDim = 5$, which are suppressed by an additional factor of $E / E_\star$ compared to the renormalisable operators. For simplicity, they assumed that Lorentz symmetry is broken by a time-like four-vector, $\varrho^\mu$, associated with a preferred frame; rotational invariance is assumed to be preserved in this frame. Restricting the calculation to operators that are quadratic in a single field and gauge invariant, they found only three operators, which compose the Lagrangian\footnote{Here I follow the normalisation of ref.~\cite{jacobson2006a}; ref.~\cite{myers2003a} has no factors of $1/2$, which doubles the coefficients of the resulting \glspl{MDR}. Note that these two references adopted different sign conventions for the photon term.}
\begin{equation}
    \mathcal{L}_5 = 
        - \dfrac{\xi \, \hbar c}{2 \mu_0 E_\star} \, \varrho^\alpha F_{\alpha\gamma} \left( \varrho \cdot \partial \right) \varrho_\beta \widetilde{F}^{\beta\gamma}
        + \dfrac{\hbar^2 c^2}{2 E_\star} \, \varrho^\alpha \overline{\psi} \gamma_\alpha \left( \zeta_1 + \zeta_2 \gamma_5 \right) \left( \varrho \cdot \partial \right)^2 \psi \,,
    \label{eq:myersPospelovLagrangian}
\end{equation}
where 
\begin{equation}
    \widetilde{F}^{\mu\nu} \equiv \frac{1}{2} \epsilon^{\mu\nu\rho\sigma} F_{\rho\sigma} \,
\end{equation}
is the dual field-strength tensor, and the $\zeta$'s are dimensionless quantities. All three operators, with coefficients $\xi$, $\zeta_1$, and $\zeta_2$, are \acrshort{CPT}-odd~\cite{myers2003a, jacobson2006a}.

Using \refeq{eq:determinantCondition}, as done for the \gls{mSME}, and requiring non-trivial plane-wave solutions of the corresponding field equations in the preferred frame, this framework leads to the following \glspl{MDR} for photons:
\begin{equation}
    E_\pm^2 = p^2 c^2 \left( 1 \pm \xi \dfrac{pc}{E_\star}  \right) \,,
\end{equation}
which essentially translates into vacuum birefringence, as the two circular polarisations (helicities) of the photon propagate at different speeds. As a consequence, the polarisation plane rotates by an angle that depends on the energy, which, for distant sources, depolarises the signal. In fact, this has been used to constrain $\absVal{\xi}$ well below unity~\cite{gleiser2001a, maccione2008a, lin2016a, wei2019a, gerasimov2021a, caloni2023a}. Similarly, for fermions, one finds
\begin{equation}
    E_\pm^2 = m^2 c^4 + p^2 c^2 \left[ 1 + \left( \zeta_1 \pm \zeta_2 \right) \, \dfrac{p c}{E_\star} \right] \,,
\end{equation}
where the subscripts $\pm$ refer to the helicity of the fermion. Since the operators are \acrshort{CPT}-odd and \gls{CPT} flips the helicity, the \glspl{MDR} for antiparticles are obtained by flipping the sign of the $\zeta_1$ term, i.e., the coefficient of the positive-helicity antiparticle equals minus that of the negative-helicity particle, and vice-versa~\cite{jacobson2006a}.
%

This \gls{MDR} is mathematically simple but poses several complications because there is then no kinematical threshold for helicity-changing decays. In other words, this opens up the possibility that a fermion with a given helicity transitions into the opposite helicity through the emission of a photon, which is kinematically forbidden in the Lorentz-invariant case --- a process known as \emph{helicity decay} and forbidden in the \gls{SM}. Its rate is, however, extremely small at low energies, and this only becomes effective above a ``certain threshold'' comparable to the threshold for vacuum Cherenkov radiation (see \refsec{sec:examples:vc}), i.e., to the onset energy of \refeq{eq:onsetEnergy}~\cite{jacobson2006a}.

\bigskip
The formulation by Myers and Pospelov is just one among many possible \gls{SM} extensions. Kosteleck\'y and Mewes~\cite{kostelecky2009a, kostelecky2012a, kostelecky2013b, kostelecky2018a} systematically constructed the \gls{SME} to include all possible Lorentz-violating operators of arbitrary mass dimension, sector by sector.

A theoretically well-motivated Lorentz-violating framework was proposed by Hořava~\cite{horava2009a, horava2009c}. What now is known as Hořava-Lifshitz gravity is essentially a \gls{SME} of sorts for the gravitational sector which sacrifices Lorentz invariance in exchange for improved ultraviolet behaviour (power-counting renormalisability), including the gravitational sector. This is achieved by introducing a scaling through a parameter $b$ that transforms time as $t \mapsto b^z \, t$, and space as $\vec{x} \mapsto b \, \vec{x}$, with a critical exponent $z$. The Lorentz-invariant case, $z=1$, is obtained as the infrared limit of the ultraviolet theory, which in $3+1$~dimensions is renormalisable for $z=3$. The high-energy \gls{MDR} obtained in this case is
\begin{equation}
    E^2 \simeq p^2 c^2 \left[  1 + \sum\limits_{j = 2}^{z} \chi_{2j - 2} \left( \dfrac{pc}{E_\star}\right)^{2j - 2} \right]  \; \overset{\text{UV}}{\longrightarrow} \; \chi_{2z - 2} \, \dfrac{(pc)^{2z}}{E_\star^{2z - 2}} \,.
\end{equation}
It is easy to see that this equation takes the form of the general \gls{MDR} given by \refeq{eq:mdr:isotropic_expansionn}. Its high-energy behaviour is sixth-order in momentum\footnote{This statement holds for parity-even contributions. The theory also allows, in principle, for a parity-odd term proportional to the fifth power of the momentum, related to tensor-graviton dispersion~\cite{horava2009a}.}, hence $n = 4$ in my notation. The literature on this topic is extensive; for details the reader is referred to, e.g., refs.~\cite{mukohyama2010a, clifton2012a, wang2017d, ishak2019a, herrerovalea2023a}.


Some types of non-commutative geometry~\cite{doplicher1995a, szabo2003a} also lead to \glspl{MDR}. The canonical case is $\left[ x^\mu, x^\nu \right] = \im \theta^{\mu\nu}$, wherein $\theta^{\mu\nu}$ is a constant antisymmetric tensor that describes, at a microscopic level, the degree of smoothness of spacetime and its preferred directions. Such structures can arise, for instance, in string theory~\cite{connes1998a, douglas1998a, seiberg1999a}; moreover, non-commutative field theories can generate Lorentz-violating operators that can be mapped onto the \gls{SME}~\cite{mocioiu2000a, carroll2001a, schreck2014a}. An interesting feature of this class of models is that, for the canonical case, the free part of the action is not really affected by the non-commutativity, such that \glspl{MDR} arise through interactions, like loop corrections with ultraviolet-infrared mixing~\cite{minwalla2000a}.

However, depending on the specific non-commutative structure, the whole framework can be substantially different, leading, for instance, to non-trivial composition laws and phenomenology that are not fully captured by the \gls{SME}. For example, in $\kappa$-Minkowski spacetime, the non-commutativity is encoded in a Lie algebra structure, leading to a deformed Poincaré symmetry and, in typical formulations, to \glspl{MDR} and non-linear momentum-composition laws that depend on the deformation scale ($\kappa$)~\cite{lukierski1991a, lukierski1994a, majid1994a, amelinocamelia2000a}. Some of these cases are relevant for theories such as \gls{DSR}, discussed in \refsec{sec:qgPheno:dsr}.

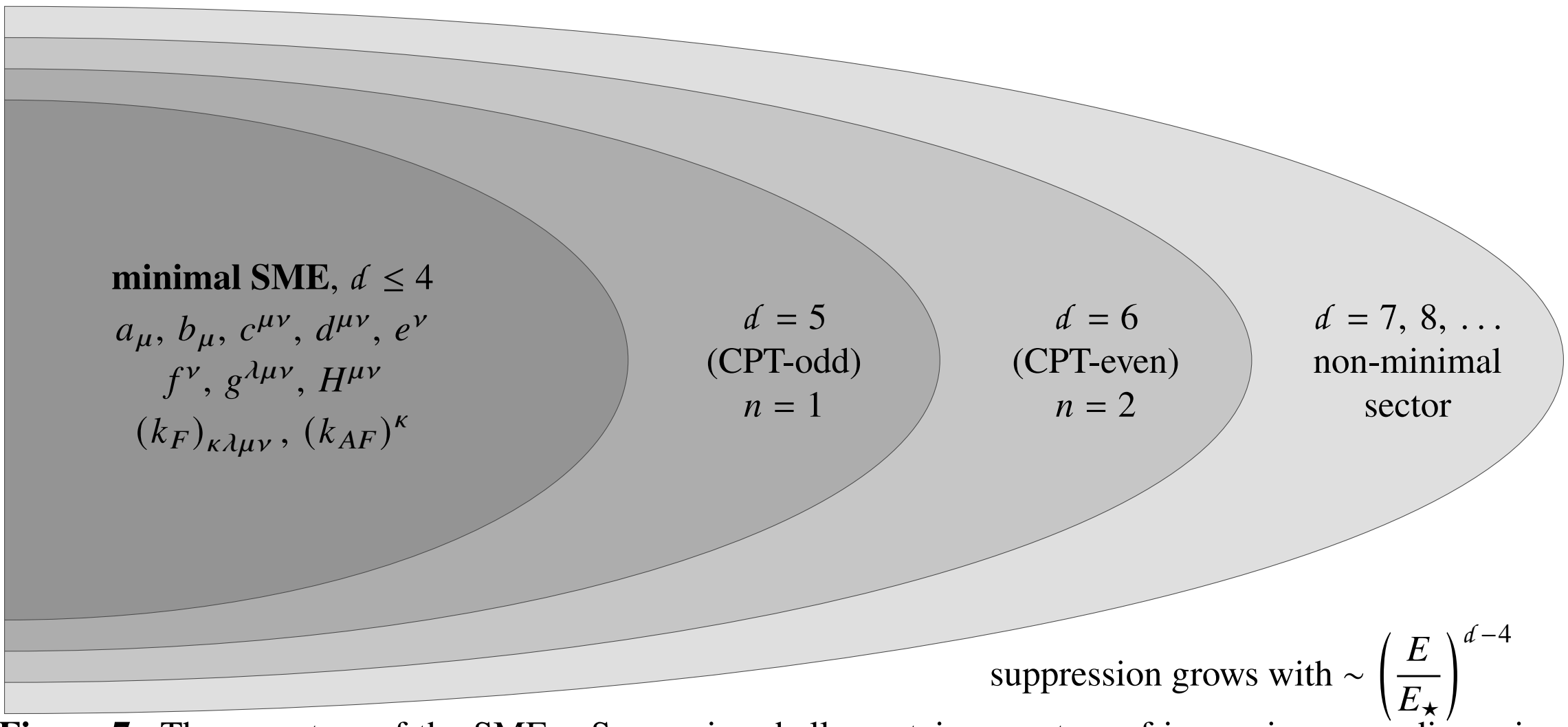
\begin{figure}[htbp]
    \centering

\begin{tikzpicture}[
		scale = 1.0,
        font = \small,
        shell/.style = {draw = black!70!white, very thin},
    ]

    \def\Nshell{4}        		
    \def\ax{6.0}          		
    \def\by{2.5}          		
    \def\dax{3.0}         		
    \def\dby{0.3}         		
    \def\tint{60}         		
    \def\dtint{14}        		
	\def\dColour{black!70!white}  
    %

    \foreach \i in {\Nshell, ..., 1} {
        \pgfmathsetmacro{\A}{\ax + (\i - 1) * \dax}
        \pgfmathsetmacro{\B}{\by + (\i - 1) * \dby}
        \pgfmathsetmacro{\T}{\tint - (\i - 1) * \dtint}
        \draw[shell, fill = \dColour!\T]
            (0, -\B) arc[start angle = -90, end angle = 90, x radius = \A, y radius = \B] -- cycle;
    }

    \foreach \i/\txt in {%
        2/{$\dDim = 5$ \\ (CPT-odd) \\ $n = 1$},
        3/{$\dDim = 6$ \\ (CPT-even) \\ $n = 2$},
        4/{$\dDim = 7, \, 8, \, \ldots$ \\ non-minimal \\ sector}%
    } {
        \pgfmathsetmacro{\X}{\ax + (\i - 1.5) * \dax}
        \node[align = center] at (\X, 0) {\txt};
    }

    \node[align = center] at (0.43 * \ax, 0) {%
        \textbf{minimal SME}, $\dDim \leq 4$ \\[2pt]
        $a_\mu, \, b_\mu, \, c^{\mu\nu}, \, d^{\mu\nu}, \, e^\nu$ \\[2pt]
        $f^\nu, \, g^{\lambda\mu\nu}, \, H^{\mu\nu}$ \\[2pt]
        $\left( k_F \right)_{\kappa\lambda\mu\nu}, \, \left( k_{AF} \right)^\kappa$};

    \pgfmathsetmacro{\Aout}{\ax + (\Nshell - 1) * \dax}
    \pgfmathsetmacro{\Bout}{\by + (\Nshell - 1) * \dby}
    \pgfmathsetmacro{\Ybar}{-\Bout - 0.4}

    \node[above] at (0.8 * \Aout, \Ybar + 0.2)
        {suppression grows with $\sim \left( \dfrac{E}{E_\star} \right)^{\dDim-4}$};

\end{tikzpicture}
    \vspace{-1cm}
    \caption{The operators of the \glspl{SME}. Successive shells contain operators of increasing mass dimension, alternating in \gls{CPT} parity (with some exceptions, discussed at the end of this section), and generating \glspl{MDR} with $n = \dDim - 4$ at leading order.}
    \label{fig:SMEShells}
\end{figure}

\bigskip
Overall, the general idea of \glspl{SME} can be summarised as follows: the operators of the \gls{SME} are organised in successive shells, each containing operators of increasing mass dimension, and generating \glspl{MDR} with $n = \dDim - 4$ at leading order, as shown in \reffig{fig:SMEShells}.

\subsection{Alternative kinematics leading to \glspl{MDR}}
\label{sec:qgPheno:alternativeKinematics}

\subsubsection[Deformed special relativity]{Deformed (or doubly) special relativity}
\label{sec:qgPheno:dsr}

\glspl{MDR} are also provided by deformed (or doubly) special relativity (\acrshort{DSR})~\cite{amelinocamelia2001a, amelinocamelia2002a, magueijo2002a}. In this class of frameworks Lorentz symmetry is not really broken, but systematically deformed in specific ways, depending on the underlying algebra. In this case, the relativistic transformations themselves are deformed so that, in addition to the invariant speed $c$, there is an additional observer-independent invariant scale such as a minimal length ($\ell_\star$) or a maximal energy ($E_\star$). The relativity principle is thus retained: all inertial observers remain equivalent; but the transformations relating their measurements of energy and momentum become non-linear.

This distinction is important for the interpretation of \glspl{MDR}. In Lorentz-violating \glspl{EFT}, such as the \gls{SME}, the modified mass shell arises because particle propagation takes place relative to background tensors that select preferred directions or frames. In \gls{DSR}, by contrast, an \gls{MDR} can arise because the invariant Casimir of the relativistic symmetry itself is deformed (see \refeq{eq:mdr:general}). Consequently, an \gls{MDR} in \gls{DSR} ought to be considered together with the composition laws governing the composition of energy and momentum~\cite{judes2003a, kowalskiglikman2002a, addazi2022a}.


For \gls{DSR}, the \gls{MDR} is not everything. It is important to understand how the generators of momentum and energy will act on systems with more than one particle. For any two particles with four-momenta $p_1^\mu$ and $p_2^\mu$, there is no reason to expect that they commute, i.e., the generalised composition law may take the form
\begin{equation}
    p_1^\mu \oplus p_2^\mu \neq p_2^\mu \oplus p_1^\mu \,.
    \label{eq:nonCommutativeComposition}
\end{equation}
More generally, the non-linearity of the composition law implies that whether an interaction is local --- whether the worldlines of all particles involved meet at a single spacetime point --- becomes an observer-dependent statement: the notion of relative locality~\cite{amelinocamelia2011a, amelinocamelia2011c}.

\bigskip
\textit{Why should the combination of energy and momentum be non-linear, instead of additive?} This can be understood by resorting to a comparison between Galilean and special relativity~\cite{amelinocamelia2005b, magueijo2003a, amelinocamelia2011a}. 
In Galilean relativity, there is no special velocity, and velocities simply add directly:
\begin{equation}
    v_1 \oplus v_2 = v_1 + v_2 \,.
    \label{eq:velocityAddition:galilean}
\end{equation}
Once the speed of light is taken as an observer-independent scale, the addition of velocities can no longer be linear, or else velocities below the speed of light could add up to a value that exceeds $c$. For any pair of collinear velocities, the familiar result in \gls{SR} is
\begin{equation}
    v_1 \oplus v_2 = \dfrac{v_1 + v_2}{1 + \dfrac{v_1 v_2}{c^2}} \,.
    \label{eq:velocityAddition:SR}
\end{equation}
It follows that for any two velocities $v_1 < c$ and $v_2 < c$, the composition $v_1 \oplus v_2$ is also less than $c$, saturating at this value. Since there is no special energy or momentum scale in \gls{SR}, the composition of energy and momentum (or better, the four-momentum) is additive:
\begin{equation}
    p_1^\mu \oplus p_2^\mu = p_1^\mu + p_2^\mu  \qquad \Rightarrow \qquad
    \begin{cases}
        E_1 \oplus E_2 &= E_1 + E_2 \,, \\
        \vec{p}_1 \oplus \vec{p}_2 &= \vec{p}_1 + \vec{p}_2 \,.
    \end{cases}
\end{equation}

In \gls{DSR}, there is a second observer-independent scale, which can be associated with a maximal energy $E_\star$ or a minimal length $\ell_\star$, for example --- hence the name ``doubly special relativity''. By the same logic used to go from Galilean to special relativity, if there is another invariant scale, the composition laws must also be non-linear, otherwise there could be two energies adding up to a value that exceeds the maximal scale ($E_\star$). In this case, if one insisted on preserving the ordinary linear conservation law of \gls{SR}, the conservation law would become frame-dependent~\cite{amelinocamelia2005b, magueijo2003a}. In other words, an oversimplification of this argument can be summarised as: either the composition law is non-linear, or the relativity principle has to be abandoned, in which case the simple, additive, and linear composition law holds only in a preferred frame. 

\paragraph*{Composition laws.} Any candidate composition law must satisfy three requirements. Firstly, even if things are changed at high energies, Einsteinian and Galilean relativity must be recovered at low energies. Secondly, covariance must be preserved, meaning that if $p_1 \oplus p_2 = p_3 \oplus p_4$ holds for one observer, it must hold for all of them. Thirdly, there must be a well-defined algebra to describe the composition of (four-)momenta, with definitions for usual properties like additivity, commutativity, and associativity, as well as the existence of an inverse $\ominus p$ such that $p \oplus \left( \ominus p \right) = 0$. These properties are not merely decorative; they ascribe a geometric meaning if momentum space is treated as a manifold~\cite{amelinocamelia2011a, gubitosi2013a}. 

In this picture, the \gls{MDR} is encoded in a metric\footnote{Note that, in momentum space, the mass of a particle can be seen simply as the geodesic distance from the point $p$ corresponding to its momentum to the origin of momentum space.}, whereas the composition law defines a connection. At the origin of the momentum space, this connection reads
\begin{equation}
    \Gamma_\rho^{\mu\nu} = - \left. \dfrac{\partial^2 \left( p \oplus q \right)_\rho}{\partial p_\mu \, \partial q_\nu} \right|_{p = q = 0} \,.
    \label{eq:connectionFromComposition}
\end{equation}
The antisymmetric part of $\Gamma_\rho^{\mu\nu}$ is the \emph{torsion}, which measures the non-commutativity of $\oplus$, while the curvature of the connection measures the non-associativity of $\oplus$~\cite{amelinocamelia2011a, gubitosi2013a}. This reduces to the usual case in \gls{SR}, where $p \oplus q = p + q$, so that $\Gamma_\rho^{\mu\nu} = 0$, and momentum space is nothing more than a flat Minkowski space in Cartesian coordinates.

\bigskip
\textit{How should energy and momentum be composed?} There are several possibilities, which can lead to different physical predictions. In fact, it is perfectly plausible to have a single \gls{MDR} with different composition laws, and vice versa. This is why it is important to consider the full kinematical structure of a \gls{DSR} model, including both the \gls{MDR} and the composition law, when making predictions for experiments or observations.

In what follows I will consider a couple of examples of \gls{DSR} models that illustrate these ideas, in particular the Magueijo-Smolin~\cite{magueijo2002a} and $\kappa$-Poincaré~\cite{lukierski1991a, lukierski1994a, majid1994a} models. I choose these two models because they are fundamentally very distinct from each other: the Magueijo-Smolin model is deep down a flat momentum space, while the $\kappa$-Poincaré model in the bicrossproduct basis has a curved (de Sitter) momentum space and a composition law with torsion~\cite{kowalskiglikman2005a, gubitosi2013a}.

\paragraph*{The Magueijo-Smolin realisation.}
Magueijo and Smolin~\cite{magueijo2002a, magueijo2003a} constructed a \gls{DSR} model with an invariant energy ($E_\star$) by combining each boost with a dilatation in momentum space. I will skip over the details of the construction, which can be found in the original papers, and focus on the resulting \gls{MDR} and composition law. Before I explicitly give these expressions, it is useful to introduce the auxiliary energy ($\mathcal{E}$) and auxiliary momentum ($\vec{\mathcal{P}}$), often called pseudo-energy and pseudo-momentum, which are related to the physical energy and momentum through a non-linear transformation~\cite{magueijo2002a, magueijo2003a}\footnote{A word on notation, which I keep throughout these notes. Calligraphic symbols ($\mathcal{E}$, $\vec{\mathcal{P}}$, and $\mathcal{P} \equiv \absVal{\vec{\mathcal{P}}}$) denote the auxiliary variables of a given \gls{DSR} realisation, $\mathcal{U}$ the map from the physical to the auxiliary four-momentum, and $\mathpzc{m}$ the invariant (Casimir) mass parameter, which need not coincide with the measured rest mass, $m \equiv E_0 / c^2$. The tilde is reserved for the Lorentz-violating quantities of \refsec{sec:thresholds:liv}, namely the Mandelstam-like variable $\tilde{s}$ and the effective mass $\tilde{m}(p)$.}:
\begin{align}
    \mathcal{E} &= E \left( 1 - \dfrac{E}{E_\star} \right)^{-1} \,, \\
    \vec{\mathcal{P}} &= \vec{p} \left( 1 - \dfrac{E}{E_\star} \right)^{-1} \,,
    \label{eq:dsr:ms:map}
\end{align}
which are easily inverted to give
\begin{align}
    E &= \mathcal{E} \left( 1 + \dfrac{\mathcal{E}}{E_\star} \right)^{-1} \,, \\
    \vec{p} &= \vec{\mathcal{P}} \left( 1 + \dfrac{\mathcal{E}}{E_\star} \right)^{-1} \,.
    \label{eq:dsr:ms:mapInverse}
\end{align}
Let this map be denoted by $\mathcal{U}$, so that $\mathcal{P}^\mu = \mathcal{U}^\mu(p) \equiv \left( \mathcal{E} / c, \vec{\mathcal{P}} \right)$. The auxiliary four-momentum transforms as in \gls{SR}.

The Casimir invariant of the Magueijo-Smolin model is exactly like the ordinary one in \gls{SR}, but expressed in terms of the auxiliary variables:
\begin{equation}
    -\mathpzc{m}^2 c^4 = - \mathcal{E}^2 + \mathcal{P}^2 c^2 \,,
\end{equation}
wherein $\mathpzc{m}$ is the invariant mass parameter which, in this case, does not correspond to the familiar notion of rest energy:
\begin{equation*}
    E_0 = \mathpzc{m} c^2 \left( 1 + \dfrac{\mathpzc{m} c^2}{E_\star} \right)^{-1} \,.
\end{equation*}
When this is expressed in terms of the physical energy and momentum, it leads to the \gls{MDR}
\begin{equation}
    -\mathpzc{m}^2 c^4 = \left( -E^2 + p^2 c^2 \right) \left( 1 - \dfrac{E}{E_\star} \right)^{-2} \,.
    \label{eq:dsr:ms:mdr}
\end{equation}
For massless particles, $\mathpzc{m} = 0$ and the \gls{MDR} reduces to $E = p c$, as in \gls{SR}. Therefore, the Magueijo-Smolin model does not predict any energy-dependent speed of light, which is usually presumed to be a common feature of \glspl{MDR} and Lorentz non-invariance.

Now, it is possible to write down a composition law for energy and momentum that is compatible with the \gls{MDR} in \refeq{eq:dsr:ms:mdr}.
\begin{align}
    E_1 \oplus E_2 &= \left( E_1 + E_2 - \dfrac{2 E_1 E_2}{E_\star} \right) \left( 1 - \dfrac{E_1 E_2}{E_\star^2} \right)^{-1} \,, \\
    \vec{p}_1 \oplus \vec{p}_2 &= \left( \vec{p}_1 + \vec{p}_2 - \dfrac{E_1 \vec{p}_2}{E_\star} - \dfrac{E_2 \vec{p}_1}{E_\star} \right) \left( 1 - \dfrac{E_1 E_2}{E_\star^2} \right)^{-1} \,.
    \label{eq:MS:compositionComplete}
\end{align}
To first order in $E / E_\star$, this composition law reduces to~\cite{judes2003a}
\begin{equation}
    \boxed{
        \begin{aligned}
            E_1 \oplus E_2 &\simeq E_1 + E_2 - \dfrac{2 E_1 E_2}{E_\star} \\
            \vec{p}_1 \oplus \vec{p}_2 &\simeq \vec{p}_1 + \vec{p}_2 - \dfrac{E_2 \, \vec{p}_1 + E_1 \, \vec{p}_2}{E_\star}
        \end{aligned}
    } \,.
    \label{eq:dsr:ms:composition}
\end{equation}

Note that the composition law of \refeq{eq:MS:compositionComplete} is just the ordinary addition of auxiliary momenta, mapped back onto the physical variables: 
\begin{equation}
    p_1 \oplus p_2 = \mathcal{U}^{-1}\!\left[ \mathcal{U}\!\left( p_1 \right) + \mathcal{U}\!\left( p_2 \right) \right]  \,,
\end{equation}
where $\mathcal{U}$ is the map of \refeq{eq:dsr:ms:map}~\cite{judes2003a}. It is, thus, by construction, commutative, associative, and covariant. For the same reason, physical four-momenta are conserved in this realisation if, and only if, auxiliary momenta are conserved~\cite{heyman2004a}. Kinematically, the Magueijo-Smolin model is \gls{SR} written in non-linear coordinates on momentum space --- unless some other process identifies the usual energy-momentum variables, $E$ and $\vec{p}$, as the variables actually being measured by detectors~\cite{lukierski2003a, liberati2005a}. 

\paragraph*{The $\kappa$-Poincaré realisation in the bicrossproduct basis.}
The $\kappa$-Poincaré algebra is a quantum deformation of the Poincaré algebra, originally obtained by contracting a quantum-deformed anti--de-Sitter algebra~\cite{lukierski1991a, lukierski1992a}. I will skip over the underlying mathematical details of the algebra\footnote{The $\kappa$-Poincaré algebra is technically a Hopf algebra~\cite{hopf1941a}, with a well-defined set of commutators, an antipode ($S$) which is an inverse operator of sorts, and a coproduct operator ($\Delta$), which tells how each generator acts on a two-particle state. The coproduct in this case is non-commutative, leading to a non-commutative momentum composition law~\cite{majid1994a, kowalskiglikman2005a}.}, and focus on the resulting \gls{MDR} and composition law.

There are many equivalent ways of writing the generators of $\kappa$-Poincaré, i.e., the bases. The bicrossproduct basis, introduced by \citet{majid1994a}, is arguably one of the most widely used in the literature~\cite{amelinocamelia2001a, amelinocamelia2002a, bruno2001a}. Its Casimir is
\begin{equation}
    \left[ 2 E_\star \sinh\left( \dfrac{E}{2 E_\star} \right) \right]^2 - \exp\left( \dfrac{E}{E_\star} \right) p^2 c^2 = \mathpzc{m}^2 c^4 \,.
    \label{eq:dsr:kappa_bcp:casimir}
\end{equation}
Usually these equations use $\kappa$ instead of $E_\star$; I adopt the latter for consistency.

As in the previous example, it is useful to introduce auxiliary variables that transform linearly under Lorentz transformations. I denote them by the same symbols, $\mathcal{E}$ and $\vec{\mathcal{P}}$, since they play the same role, although the map is different from that of \refeq{eq:dsr:ms:map}. One possible choice is~\cite{kowalskiglikman2002a}
\begin{align}
    \mathcal{E} &= E_\star \sinh\left( \dfrac{E}{E_\star} \right) + \dfrac{p^2 c^2}{2 E_\star} \exp\left( \dfrac{E}{E_\star} \right) \,, \\
    \vec{\mathcal{P}} &= \vec{p} \exp\left( \dfrac{E}{E_\star} \right) \,.
    \label{eq:dsr:kappa_bcp:map}
\end{align}
These relations can be inverted to give
\begin{align}
    E &= E_\star \log\left( \mathcal{E} + \sqrt{E_\star^2 + \mathcal{E}^2 - \mathcal{P}^2 c^2} \right) - E_\star \log \left( E_\star \right) \,, \\
    \vec{p} &= \dfrac{E_\star}{\mathcal{E} + \sqrt{E_\star^2 + \mathcal{E}^2 - \mathcal{P}^2 c^2}} \vec{\mathcal{P}} \,.
    \label{eq:dsr:kappa_bcp:mapInverse}
\end{align}
Note that, unlike in the preceding Magueijo-Smolin construction, the quadratic norm of these auxiliary variables is a non-linear function of the Casimir in \refeq{eq:dsr:kappa_bcp:casimir}:
\begin{equation}
    -\mathcal{E}^2 + \mathcal{P}^2 c^2 = -\mathpzc{m}^2 c^4 \left( 1 + \dfrac{\mathpzc{m}^2 c^4}{4 E_\star^2} \right) \,.
    \label{eq:dsr:kappa_bcp:casimir_aux}
\end{equation}
These variables linearise the one-particle Lorentz transformations, but their ordinary addition does not reproduce the $\kappa$-Poincaré composition law given below.

The Casimir parameter ($\mathpzc{m}$), which plays the role of the mass, also differs here from the rest energy divided by $c^2$. Setting $p = 0$ in \refeq{eq:dsr:kappa_bcp:casimir}, this gives
\begin{equation}
    E_0 = 2 E_\star \arcsinh\left( \dfrac{\mathpzc{m} c^2}{2 E_\star} \right) \simeq \mathpzc{m} c^2 \left[ 1 - \dfrac{\mathpzc{m}^2 c^4}{24 E_\star^2} \right] \,.
    \label{eq:kappaPoincare:restEnergy}
\end{equation}
Unlike in the Magueijo-Smolin case, the difference appears only at second order in $1 / E_\star$, so that, in first-order calculations within this realisation, $\mathpzc{m}$ can be identified with the measured mass $m$.

In \gls{DSR} represented in the bicrossproduct basis of $\kappa$-Poincaré, the corresponding (invariant) Casimir of the algebra is no longer the same as the familiar Minkowski norm, which ultimately leads to an \gls{MDR} of the form of \refeq{eq:mdr:isotropic_expansionn}. To leading order in $E / E_\star$, the \gls{MDR} reads
\begin{equation}
    -\mathpzc{m}^2 c^4 \approx -E^2 + p^2 c^2 + \dfrac{E}{E_\star} p^2 c^2 + \mathcal{O}\left( E_\star^{-2} \right) \,.
    \label{eq:dsr:kappa_bcp:mdr}
\end{equation}

For massless particles, $\mathpzc{m} = 0$, the positive-energy branch of \refeq{eq:dsr:kappa_bcp:casimir} gives
\begin{align}
    p c &= E_\star \left[ 1 - \exp\left( -\dfrac{E}{E_\star} \right) \right] \,, \\
    E &= -E_\star \log\left( 1 - \dfrac{p c}{E_\star} \right) \,.
    \label{eq:dsr:kappa_bcp:massless}
\end{align}
Thus, $p$ approaches $E_\star / c$ as $E \to \infty$. The velocity given through the canonical Hamiltonian relation is:
\begin{equation}
    v = \dfrac{\dd E}{\dd p} = c \exp\left( \dfrac{E}{E_\star} \right) \simeq c \left( 1 + \dfrac{E}{E_\star} \right) \,.
    \label{eq:dsr:kappa_bcp:velocity}
\end{equation}
However, it is not possible to immediately interpret this derivative as a physical propagation speed, because the phase-space structure is non-trivial (see the discussion following \refeq{eq:mdr:v_group}).

In this basis, the coproduct affects (actually, deforms) only the composition of spatial momenta, and the composition law reads, exactly
\begin{align}
    E_1 \oplus E_2 &= E_1 + E_2 \,, \\
    \vec{p}_1 \oplus \vec{p}_2 &= \vec{p}_1 + \exp\left( -\dfrac{E_1}{E_\star} \right) \vec{p}_2 \,,
\end{align}
which, to first order in $E / E_\star$, becomes
\begin{equation}
    \boxed{
        \begin{aligned}
            E_1 \oplus E_2 &= E_1 + E_2  \\
            \vec{p}_1 \oplus \vec{p}_2 &\simeq \vec{p}_1 + \vec{p}_2 - \dfrac{E_1 \, \vec{p}_2}{E_\star}
        \end{aligned}
    } \,.
    \label{eq:dsr:kappa_bcp:composition}
\end{equation}
This composition law is associative, but generally non-commutative. That is to say: if the two particles are exchanged, the total momentum will also change. Owing to the tensorial nature of torsion, this non-commutativity cannot be removed by a simple redefinition of the momentum variables, as in the Magueijo-Smolin composition law~\cite{amelinocamelia2011a, gubitosi2013a}.

From a geometrical perspective, the \gls{MDR} in the bicrossproduct basis can be described within the framework of Finsler geometry~\cite{finsler1918a, finsler1951a, girelli2007a, amelinocamelia2014a}, which provides a more intuitive physical interpretation. Unlike the familiar Lorentzian geometry, on which the metric definitions are based, in Finsler geometry the metric depends also on the direction of the tangent vector, which is a proxy for the momentum of a particle. This has particular phenomenological implications for lifetimes of particles~\cite{lobo2017a, lobo2021a, lobo2022a, lobo2024a, morais2024a}.

\paragraph*{A comment about other bases.} The reader must be wondering by now if physical predictions depend on the choice of basis. Ultimately, for the purposes of these notes, the goal is to interpret observations in terms of the underlying fundamental theory. This depends on the generators of the algebra. Ref.~\cite{kowalskiglikman2002a} argued that \gls{DSR} models like the ones mentioned above can be understood as different bases of the same underlying algebra --- the $\kappa$-Poincaré algebra ---, and they are, therefore, mathematically equivalent; whether they are physically equivalent is a more subtle question.
\citet{kowalskiglikman2005a} contemplated the possibility that physical predictions of a \gls{DSR} theory should be the same regardless of the basis in which the theory is formulated. A geometrical interpretation of \gls{DSR} seems to support this view, considering that, in momentum space, torsion and curvature are basis-independent whereas the \gls{MDR} and composition law are not\footnote{This statement requires a consistent transformation of the full theory, including the coproduct. In particular, the commutative composition law adopted above for the Magueijo-Smolin model is a separate multiparticle prescription. In this case, it cannot be converted into the non-commutative bicrossproduct composition law by simply redefining the momentum.}. 

Regardless of the basis, perhaps the most important lesson is that, in \gls{DSR} (and probably in other frameworks that preserve the relativity principle), threshold effects are likely not as pronounced as in \gls{LIV}~\cite{amelinocamelia2005b, addazi2022a}. The reason for this is simple: if a version of the relativity principle is valid and all inertial observers are equivalent, a threshold condition like those discussed in \refsec{sec:thresholds} must be a comparison between invariants, and unlike in the case of \gls{LIV}, the large amplification of the corrections due to the ratio between the energies of the projectile and of the target cannot be built from them~\cite{amelinocamelia2005b}. For the same reason, a decay forbidden in \gls{SR} remains forbidden in \gls{DSR}, regardless of the threshold, since this energy would itself be observer-dependent. In fact, explicit calculations have demonstrated that modifications can occur, but they are minuscule, and that no process forbidden in \gls{SR} becomes allowed~\cite{heyman2004a}; I return to these points in \refsec{sec:thresholds:dsr:theorem}.

\subsection{Some thoughts on Lorentz and CPT symmetries}
\label{sec:qgPheno:cpt}

A pattern arises in what has been discussed above: operators of different dimensionality are odd or even under \gls{CPT} transformations, depending on whether $\dDim$ (or equivalently the \gls{LIV} order $n$) is odd or even. \textit{Is this a coincidence?}

The \gls{CPT} theorem~\cite{schwinger1951b, lueders1954a, pauli1955a, jost1957a, lueders1957a} states that in any local, unitary, Lorentz-invariant quantum field theory with a Hermitian Hamiltonian and a stable vacuum, the combined operation of charge conjugation ($\text{C}$), parity transformation ($\text{P}$), and time reversal ($\text{T}$) is an exact symmetry. Leaving aside the heavy jargon, the theorem essentially says that, for a given process, if the particles are replaced by their antiparticles (or vice-versa), the spatial coordinates are mirrored, and the direction of time is reversed, the resulting process is an equally valid physical process, occurring with the same probability as the original one. In other words, the laws of physics are completely invariant under the combined operation of \gls{CPT}. This has been confirmed experimentally to a very high degree of precision, providing strong support for the validity of the \gls{CPT} theorem. For instance, the charge-to-mass ratios of protons and antiprotons agree to 16 parts per trillion~\cite{borchert2022a}, and the masses of the neutral kaon and its antiparticle agree to better than one part in $10^{18}$~\cite{pdg2022a}. An extensive compilation of laboratory and astrophysical tests of both Lorentz and \gls{CPT} symmetries was provided by \citet{kostelecky2011a}.

The answer to the question put forth above is hidden in the structure of the proof of the theorem. Assuming \gls{CPT} symmetry, a local (bosonic, Hermitian) operator carrying $k$~spacetime indices transforms with a factor $(-1)^k$, besides the reflection $x^\mu \to -x^\mu$ of its argument~\cite{jost1957a}. A Lorentz-invariant Lagrangian contains only scalars ($k = 0$), and is therefore automatically \acrshort{CPT}-even. In the \gls{SME}, the background coefficients are \emph{not} transformed by \gls{CPT}, so each term inherits the factor $(-1)^k$ of the operator to which its coefficient is contracted: coefficients with an odd number of indices are \acrshort{CPT}-odd, those with an even number are \acrshort{CPT}-even~\cite{colladay1997a, colladay1998a}. In the photon sector, and for the coefficients that control the spin-independent part of the fermion dispersion relations ($a$, $c$, and their higher-dimensional generalisations), the number of indices has the same parity as $\dDim$, and hence as $n = \dDim - 4$. This is the origin of the pattern. It is not, however, a universal rule: in the \gls{mSME} fermion sector, $H^{\mu\nu}$ has $\dDim = 3$ but is \acrshort{CPT}-even, while $e^\nu$, $f^\nu$, and $g^{\lambda\mu\nu}$ have $\dDim = 4$ but are \acrshort{CPT}-odd (cf.~\refeq{eq:lagrangian_fermion:Gamma}).

An immediate consequence of the \gls{CPT} theorem for astroparticle propagation is, for instance, that particles and antiparticles must have the same mass and lifetime, and that their charges and magnetic moments must be equal in magnitude but opposite in sign. But if \gls{CPT} is violated, thresholds for reactions involving a particle or antiparticle $X_1$ interacting with another particle or antiparticle $X_2$ --- $X_1 + X_2 \to Y_1 + Y_2 + \dots$ --- need not be equivalent to those of $\bar{X}_1 + \bar{X}_2 \to \bar{Y}_1 + \bar{Y}_2 + \dots$, where the bar over a symbol represents the \gls{CPT} conjugate of the particle in question. Therefore, the kinematics of a process and its \acrshort{CPT}-conjugate can differ, leaving measurable imprints on the propagation of cosmic particles. For odd $n$, this is not an exotic possibility but the generic situation, as illustrated by the electron and positron coefficients of the Myers-Pospelov model (\refsec{sec:qgPheno:nonMinimalSME}).

The most important aspect of \gls{CPT} symmetry is arguably its fundamentality. It is a direct consequence of the underlying structure of relativistic \gls{QFT}. But if one of the pillars upon which the \gls{CPT} theorem rests is broken, then \gls{CPT} symmetry may no longer hold. 

One of the hypotheses built into the \gls{CPT} theorem is Lorentz invariance. If Lorentz symmetry is violated, then the \gls{CPT} theorem no longer applies, and \gls{CPT} symmetry can be violated as well. This is related to the so-called anti-CPT theorem, which states that in any local, unitary \gls{QFT} with interacting fields, \gls{CPT} violation implies Lorentz violation~\cite{greenberg2002a}. However, the converse is not true. Take, for instance, the $c^{\mu\nu}$ term in \refeq{eq:lagrangian_fermion:Gamma}; it violates Lorentz symmetry while preserving \gls{CPT}.

Another important argument invoked in the theorem is that of locality. However, \citet{greenberg2002a} noted that \acrshort{CPT}-violating theories whose particles and antiparticles have different masses must be non-local; and non-locality is a difficult problem to handle within the framework of \gls{QFT}~\cite{marnelius1974a}. Therefore, a fair reading of the anti-CPT theorem is that, within local \gls{QFT}, \gls{CPT} violation implies \gls{LIV}, but the reverse is not necessarily true. Even the first implication has been contested beyond local \gls{QFT}. \citet{chaichian2011a}, for instance, constructed non-local, Lorentz-invariant field theories in which \gls{CPT} is violated, and argued more generally that the two symmetries can be broken independently~\cite{chaichian2011a, chaichian2012a, chaichian2013a}.

\bigskip
For the purposes of these lecture notes, these brief divagations into the relationship between Lorentz and \gls{CPT} symmetries serve a purpose: to warn the reader that particles and antiparticles may behave differently in the presence of \gls{QG} effects, and that \gls{CPT}-violating operators might be present, thereby providing additional channels to probe this phenomenology. 

\section{Thresholds in particle interactions}
\label{sec:thresholds}

\subsection{Computing interaction thresholds: a generic approach}
\label{sec:thresholdComputation}

In standard \acrlong{SR}, the kinematics of an interaction process like a scattering with two incoming particles and $\mathpzc{n} \ge 2$ outgoing particles is conveniently described in terms of the Lorentz-invariant Mandelstam variable $s$:
\begin{equation}
    s \equiv -( {p_1}^\mu + {p_2}^\mu ) \,( {p_1}_\mu + {p_2}_\mu ) \, c^2 \,.
\end{equation}
With the metric signature $(-,+,+,+)$, this definition ensures that $s \ge 0$ for time-like total four-momentum.

The kinematic condition for this process is
\begin{equation}
    s \ge s_{\text{thr}} \,,
    \label{eq:thresholds:SR:condition}
\end{equation}
where the squared \gls{CoM} energy at the threshold, $s_{\text{thr}}$, is given by
\begin{equation}
    s_\text{thr} = \left[ \sum\limits_{j \, \in \, \text{final}} m_{j} c^2 \right]^2 \,.
    \label{eq:thresholds:SR:threshold}
\end{equation}
where the summation runs over all final-state particles. Equality corresponds to an allowed process only if the threshold configuration is physically attainable. Since $s$ and $s_{\text{thr}}$ are relativistic invariants, they can be evaluated in any reference frame. In the \gls{CoM} frame, the threshold corresponds to the configuration in which all massive outgoing particles are produced at rest. If massless particles are present, this may instead correspond to a limiting configuration in which their energies vanish.

\medskip
This invariant formulation relies on the standard Lorentz-invariant dispersion relations and additive energy-momentum conservation. In Lorentz-violating theories, or more generally in theories with \glspl{MDR}, the quantity $s$ alone generally does not determine whether a process is kinematically allowed, even when it remains well-defined. The threshold condition must then be formulated directly in terms of energy-momentum conservation and the specific dispersion relations of the particles involved.

Consider an arbitrary dispersion relation which may or may not be Lorentz invariant. Assume that energy and momentum remain additive and conserved, and work in a fixed reference frame, which may be a preferred frame. An interaction process is kinematically allowed if there exists a set of final momenta, say $\{\vec{q}_j\}$, that simultaneously satisfy the energy and momentum conservation equations:
\begin{equation}
    {p_\text{tot}}^\mu = {q_\text{tot}}^\mu
    \quad \Longrightarrow\quad
    \begin{cases}
        \Sum\limits_{j \,\in\, \text{initial}} \, E_j\!\left(\vec{p}_j\right) &= \Sum\limits_{j \,\in\, \text{final}} \, E_j\!\left(\vec{q}_j\right) \,, \\[8pt]
        \Sum\limits_{j \,\in\, \text{initial}} \, \vec{p}_j &= \Sum\limits_{j \,\in\, \text{final}} \, \vec{q}_j \,.
    \end{cases}
\end{equation}

The conservation of total momentum can be expressed as
\begin{equation}
    \vec{p}_\text{tot} \equiv
    \sum_{j \,\in\, \text{initial}} \vec{p}_j = \sum_{j \,\in\, \text{final}} \vec{q}_j \equiv \vec{q}_\text{tot} \,.
\end{equation}
For a certain specific initial configuration, its total energy is
\begin{equation}
    E_{\text{tot,i}} \equiv E_1\!\left( \vec{p}_1 \right) + E_2\!\left( \vec{p}_2 \right) \,.
\end{equation}
For a one-particle initial state (decay), this becomes
\begin{equation}
    E_{\text{tot,i}} = E_1\!\left( \vec{p}_1 \right) \,.
\end{equation}
For either type of process, the minimal final energy compatible with this total momentum is
\begin{equation}
    \boxed{
        E_{\text{tot,f}}\!\left( \vec{p}_{\text{tot}} \right) \equiv \inf\!
        \left\{\;
            \sum_{j \,\in\, \text{final}} E_j\!\left( \vec{q}_j \right) \;\; \middle\vert{} \;\; \sum_{j \,\in\, \text{final}} \vec{q}_j = \vec{p}_{\text{tot}}
        \;\right\} 
    } \,.
    \label{eq:threshold:generic_Ef}
\end{equation}

Note that I use an infimum ($\inf$) instead of the more familiar minimum ($\min$) because the lowest final-state energy does not necessarily need to be attained. For instance, a final-state photon with infinitesimally small momentum would have an energy approaching zero, but a massless final state with zero energy would not be admissible.

A necessary condition for the process to be kinematically allowed is
\begin{equation}
    E_{\text{tot,i}} \ge E_{\text{tot,f}}\!\left( \vec{p}_\text{tot} \right) \,.
\end{equation}
This condition is also sufficient, with strict inequality, if the accessible final energies at fixed total momentum form an interval unbounded above. Equality is allowed only if the infimum is attained. More generally, the process is kinematically allowed if and only if the specified initial energy belongs to the set of accessible final energies at the same total momentum.

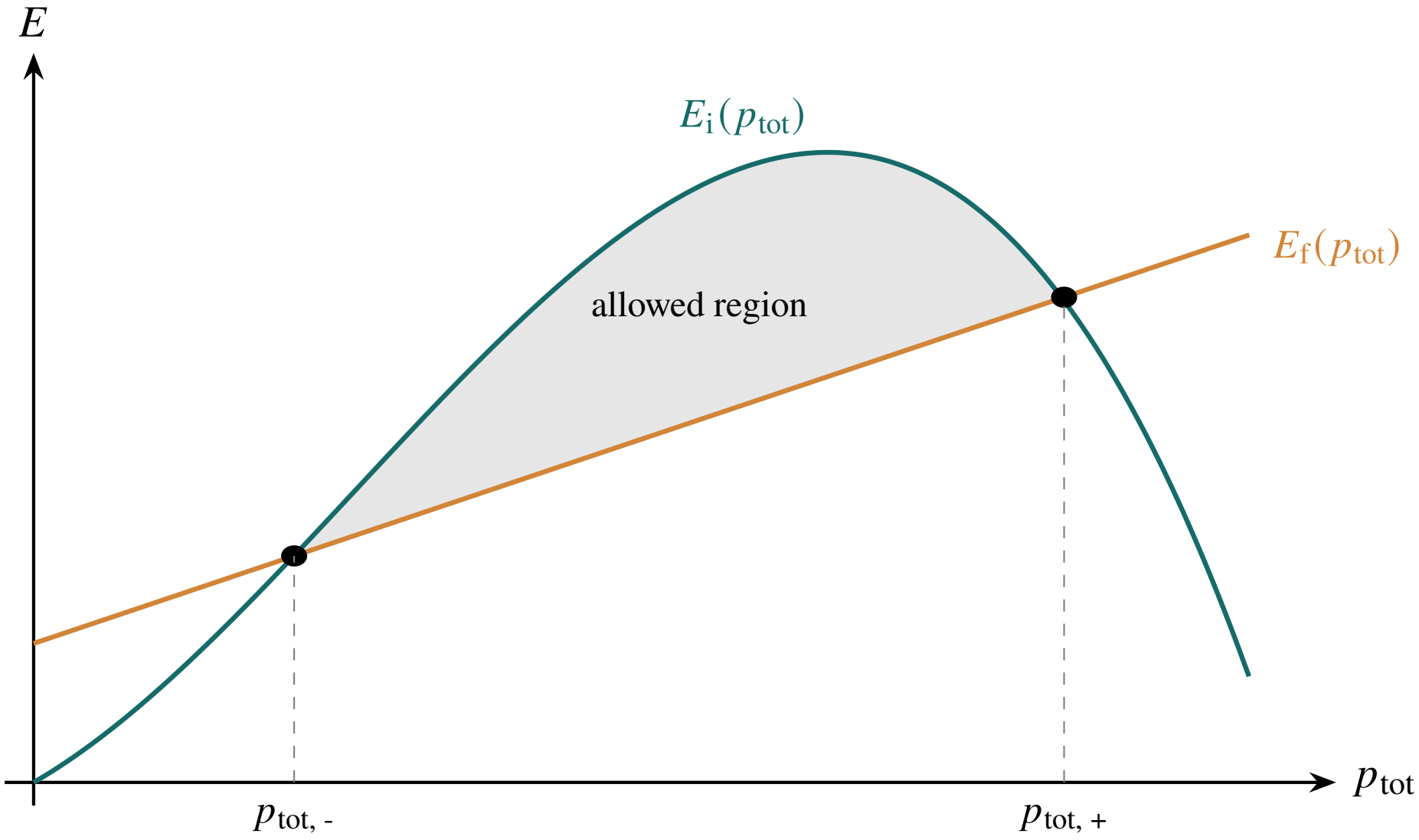
\begin{figure}[ht!]
    \centering

\definecolor{TheOrange}{RGB}{210, 133, 56}
\definecolor{MonzaGreen}{RGB}{22, 107, 106}

\begin{tikzpicture}[>=Stealth, xscale=1.25, yscale=1.0]

    \begin{scope}
        \clip (1.80, 0.0) rectangle (7.12, 6.3);
        \fill[black!10!white] (0.0, 1.2) -- (8.4, 4.728) -- plot[smooth, samples=220, domain=8.4:0]
            (\x, {0.72 * \x + 0.28 * \x * \x - 0.042 * \x * \x * \x}) -- cycle;
        \node[font=\small] at (4.6, 4.1) {\footnotesize allowed region};
    \end{scope}

    \draw[->, thick] (-0.2, 0.0) -- (9.0, 0.0) node[right] {$p_\text{tot}$};
    \draw[->, thick] (0.0, -0.2) -- (0.0, 6.3) node[above] {$E$};

    \draw[very thick, TheOrange] (0.0, 1.2) -- (8.4, 4.728);
    \node[TheOrange, font=\small, right] at (8.45, 4.62) {$E_\text{f}(p_\text{tot})$};

    \draw[very thick, MonzaGreen, smooth, samples=220, domain=0:8.4] plot (\x, {0.72 * \x + 0.28 * \x * \x - 0.042 * \x * \x * \x});
    \node[MonzaGreen, font=\small] at (4.9,5.75)  {$E_\text{i}(p_\text{tot})$};

    \filldraw[black] (1.80, 1.956) circle (2.4pt);
    \filldraw[black] (7.12, 4.190) circle (2.4pt);

    \draw[dashed, gray] (1.80, 0.0) -- (1.80, 1.956);
    \draw[dashed, gray] (7.12, 0.0) -- (7.12, 4.190);

    \node[below, font=\small] at (1.80, -0.06) {$p_\text{tot, -}$};
    \node[below, font=\small] at (7.12, -0.06) {$p_\text{tot, +}$};

\end{tikzpicture}
    \caption{Schematic representation of interaction thresholds for Lorentz-violating dispersion relations, with the direction of the total momentum fixed. The orange line is the minimal final-state energy, $E_\text{tot,f}(p_\text{tot})$, following \refeq{eq:threshold:generic_Ef}. The green curve represents the total energy actually supplied by the initial state. The reaction can proceed in the shaded region, where the initial-state line is above the final-state one, assuming that the accessible final energies form an interval unbounded above. Here $p_\text{tot,+}$ and $p_\text{tot,-}$ represent, respectively, the upper and lower thresholds for the interaction.}
    \label{fig:thresholds:allowedRegion}
\end{figure}

If the infimum is not attained, the equality describes a limiting configuration rather than a physical final state. This is illustrated in \reffig{fig:thresholds:allowedRegion}. In either case, the threshold associated with the minimal required final energy is given by
\begin{equation}
    E_{\text{tot,i}} = E_{\text{tot,f}}\!\left( \vec{p}_\text{tot} \right) \,.
    \label{eq:generic_EThr}
\end{equation}
If the accessible final energies are bounded from above, i.e., if there is a maximal final-state energy at a fixed total momentum, additional boundaries may arise and restrict the allowed phase space.

\smallskip
Now, it is possible to formulate the threshold condition in a more practical way.
Forget about explicitly tracking angles and how the total momentum is shared among secondaries, and focus on a single question: \textit{given that the final state must carry a total momentum $\vec{p}_\text{tot} = \vec{q}_\text{tot}$, what is the minimal total energy ($E_{\text{tot,f}}$) it can have?}

\medskip
It is useful to introduce a Mandelstam-like quantity, defined as
\begin{equation}
    \tilde{s} \equiv
    \left[\sum E_j\!\left(\vec{p}_j\right) \right]^2 - \left[ \absVal{\sum \vec{p}_j} c \right]^2 \,,
    \label{eq:s_tilde}
\end{equation}
which applies to both the initial and final states in the chosen reference frame. This quantity reduces to the usual Mandelstam variable $s$ in special relativity, but it may not be an invariant under modified kinematics. For positive total energy, $\tilde{s}$ increases with total energy at fixed total momentum ($p_\text{tot}$). Therefore, when the accessible final energies are not bounded from above, the same minimum-energy comparison can be written:
\begin{equation}
    \boxed{
        \tilde{s}_\text{i} \ge \tilde{s}_\text{f,thr}
    } \,,
    \label{eq:thresholdCondition}
\end{equation}
where $\tilde{s}_{\text{f,thr}}$ is determined by the minimal final-state energy under the \glspl{MDR}, subject to \refeq{eq:threshold:generic_Ef}. As before, equality corresponds to a physically allowed configuration only if the infimum is attained.

\subsection{Thresholds in LIV}
\label{sec:thresholds:liv}

The overwhelming majority of \gls{LIV} studies using anomalous thresholds of high-energy astroparticles boil down to the following question: \textit{at which energy is a given reaction allowed?} In \gls{SR}, the answer is trivial and requires simple kinematical calculations. For instance, if the final state has two massive particles, it is obvious that the initial-state particles should have at the very least the same total energy as the rest energy of the final-state particles. If Lorentz symmetry is violated, however, the situation is more complicated. 

In this subsection I address the assumptions that are usually made in the literature to compute thresholds for a certain set of scenarios. To this end, I discuss a few theorems in the context of specific \glspl{MDR}, drawing largely from refs.~\cite{lehnert2003a, mattingly2003a, baccetti2012b}.

\bigskip
In \gls{SR}, Lorentz symmetry is preserved, which makes threshold calculations virtually trivial. The underlying reasons for this seeming simplicity are three-fold~\cite{mattingly2003a}. 
\begin{enumerate}[noitemsep, nolistsep, label=(\roman*)]
    \item The total four-momentum of an initial state at the threshold for the production of massive final states is time-like. Therefore, a \gls{CoM} frame must exist. \label{item:thresholdTheorems:SR:1}
    \item The energy of each outgoing particle is minimised at zero momentum in the \gls{CoM} frame. \label{item:thresholdTheorems:SR:2}
    \item For fixed non-zero target energy and head-on incidence, the initial \gls{CoM} energy increases monotonically and without bound, as the projectile momentum increases. \label{item:thresholdTheorems:SR:3}
\end{enumerate}
In other words, \ref{item:thresholdTheorems:SR:1} ensures the existence of a \gls{CoM} frame, \ref{item:thresholdTheorems:SR:2} fixes the threshold configuration, and \ref{item:thresholdTheorems:SR:3} makes the available \gls{CoM} energy grow with the momentum of the projectile. For a head-on collision ($\theta = \pi$) with fixed target energy $E_2$ and momentum magnitude $p_2$, this last statement follows from
\begin{align}
    s_\text{i} &= m_1^2 c^4 + m_2^2 c^4 + 2 \left( E_1 E_2 + p_1 p_2 c^2 \right) \,, \\
    \dfrac{\text{d} s_\text{i}}{\text{d} p_1} &= 2 \left( E_2 \dfrac{p_1 c^2}{E_1} + p_2 c^2 \right) > 0 \,,
\end{align}
for $p_1 > 0$. In particular, for a photon target of energy $\varepsilon \equiv E_2 = p_2 c$, with $\varepsilon > 0$,
\begin{equation}
    s_\text{i} = m_1^2 c^4 + 2 \varepsilon \left( E_1 + p_1 c \right) \,.
    \label{eq:thresholds:SR:si_ultraRel}
\end{equation}
This value increases monotonically with $p_1$. For a final state containing at least two particles, the available phase space extends to arbitrarily large invariant energies above the threshold, given by \refeq{eq:thresholds:SR:threshold}.
As a consequence, once a channel becomes kinematically allowed, a simple increase in the projectile momentum cannot close it again. Therefore, it follows as a corollary that photoproduction-type reactions (i.e., $\text{projectile} + \gamma \to \dots$) have no upper kinematic threshold in \gls{SR} for head-on collisions. In \gls{LIV} theories, each one of these properties may be violated.

\medskip
\textit{Can a \gls{CoM} frame be defined in \gls{LIV} theories?} In general, the answer is no, but something akin to it can actually be defined, at least mathematically. In \gls{EFT}-based \gls{LIV}, \emph{observer} Lorentz invariance is retained, as discussed in~\refsec{sec:qgPheno:SME}. This means that coordinates, four-momenta, and the background tensors that could potentially define a preferred frame (e.g., a time-like unit vector $\varrho^\mu$) all transform in the usual, special-relativistic way, under boosts. Nothing prevents one from treating the problem in a frame where the total momentum vanishes. But this also creates difficulties.

Firstly, such a frame exists only if the total four-momentum is time-like, i.e., if $\tilde{s} > 0$. In the presence of \gls{LIV}, this may or may not be true. A subluminal photon ($\chi_{\gamma,n} < 0$) has a negative squared effective mass (see \refeq{eq:thresholds:effectiveMass}), so that, for instance, a high-energy photon colliding head-on with a soft one has
\begin{equation}
    \tilde{s}_\text{i} \simeq 4 p c \, \varepsilon - \absVal{\chi_{\gamma,n}} \left( \dfrac{p c}{E_\star} \right)^n p^2 c^2 \,,
\end{equation}
which becomes negative for sufficiently high momenta. As a consequence, it is not possible to find an observer wherein the pair is at rest. Secondly, even if such a zero-momentum frame does exist, it is not special. In this frame, $\varrho^\mu$ picks up a spatial contribution through the boost, and the \glspl{MDR} become anisotropic, thereby acquiring terms odd in the momentum. This implies that the energy of each particle in this frame can no longer be minimised at zero momentum, which means that property~\ref{item:thresholdTheorems:SR:2} no longer holds.

In this case, the closest to a \gls{CoM} frame is the notion of a centre-of-velocity frame. At an interior threshold, all outgoing particles would move with a common velocity (theorem~\ref{theorem:comotion}, stated below), and in a frame comoving with them all products have zero group velocity, i.e., each of them sits at a stationary point of its \gls{MDR} (a minimum, for a convex \gls{MDR}); but the total momentum would not vanish regardless. Nevertheless, there is also no guarantee that such a frame exists. In fact, for superluminal final-state particles, their velocities can exceed $c$ and no Lorentz boost can bring them to rest. For this reason, it is more practical to work directly in the preferred frame, as I do in what follows.

Note that this also, incidentally, adds a physical meaning to $\tilde{s}$. If Lorentz violation does not occur at the level of observers, then $\tilde{s}$ is an invariant, and it is the Minkowski norm of the total four-momentum --- a convincing generalisation of the Mandelstam variable $s$ to \gls{LIV} scenarios. What is frame-dependent, in this case, is the threshold value of the final state ($\tilde{s}_\text{f,thr}$), which depends on the components of the total momentum in this preferred frame. Which frame is the preferred one is, of course, an assumption. Throughout these notes, as in most of the literature, I identify it with the rest frame of the \gls{CMB}, in which the photon backgrounds are (statistically) isotropic.

\subsubsection{Some assumptions}

For a generic phenomenological Lorentz-violating framework, the following assumptions are usually made in the literature to compute thresholds for a certain set of scenarios~\cite{mattingly2003a, baccetti2012b}. They are listed below.
\begin{enumerate}[noitemsep, nolistsep, label=\textbf{A\arabic*}]
    \item \textit{Spacetime is homogeneous.}  Spacetime is approximately flat and invariant under spatio-temporal translations. This implies, from Noether's theorem~\cite{noether1918a}, that energy and momentum are conserved. \label{item:thresholdTheorems:LV:homogeneity}
    \item \textit{Energy and momentum are additive.}  The total energy and momentum of a multiparticle state are the sums of the individual energies and momenta, respectively. This is a crucial assumption in many \gls{LIV} frameworks, but generally does not hold in non-commutative spacetimes or in other frameworks like \gls{DSR} (see \refsec{sec:qgPheno:dsr}). \label{item:thresholdTheorems:LV:additivity}
    \item \textit{The \glspl{MDR} are smooth.}  The \glspl{MDR} are (at least twice) differentiable functions of the momentum, such that velocities and Hessians are well defined, and a Taylor expansion in $\vec{p}$ up to second order exists\footnote{Analyticity is not, counterintuitively, not a strict requirement here. In fact, it is not satisfied at $\vec{p} = \vec{0}$ by some rather common \glspl{MDR}. Take, for instance, \refeq{eq:mdr:isotropic_expansionn} for odd values of $n$. The correction $\propto \absVal{\vec{p}}^{n+2}$ is not a polynomial in the components of $\vec{p}$ (for $n = 1$ it is twice, but not three times, differentiable at the origin). Moreover, the relation for massless particles, $E = p c$, is not even differentiable there. While this is seemingly harmless for the ultrarelativistic particles of interest, this requires final-state configurations in which a massless product carries a small momentum to be treated as endpoints (as opposed to stationary points), as discussed in  the context of the infimum in \refsec{sec:thresholdComputation}.}
    \label{item:thresholdTheorems:LV:analyticity}
    \item \textit{The Hamiltonian formalism is applicable.}  The definitions of some familiar quantities follow from the Hamiltonian formalism. The particle velocity, in particular, is $\vec{v}=\vec{\nabla}_{\!p}E$, as in \refeq{eq:mdr:v_group}. For a free particle, $\dot{\vec{p}}=0$, as expected. \label{item:thresholdTheorems:LV:hamiltonian}
    \item \textit{Isotropy can be defined.}  The \glspl{MDR} are isotropic in a preferred frame, meaning that $E(\vec{p}) = E(\absVal{\vec{p}}) = E(p)$ at least in this frame. \label{item:thresholdTheorems:LV:isotropy}
    \item \textit{Energy is a monotonic function of momentum.}  The energy of each particle increases with momentum ($\absVal{\vec{p}} = p > 0$),  thus implying $\dd E / \dd p > 0$; or equivalently, the group velocity is positive, $\vec{v} \cdot \vec{p} > 0$. \label{item:thresholdTheorems:LV:monotonicity}
    \item \textit{The momentum is uniquely defined by the velocity.}  This condition can be called \emph{convexity}: the Hessian ($\partial^2 E_a / \partial \vec{p} \partial \vec{p}$) is positive definite; or equivalently, for the isotropic momentum case and together with monotonicity (\ref{item:thresholdTheorems:LV:monotonicity}), $\dd^2 E_a / \dd p^2 > 0$. In other words, it is always possible to do $\vec{p} \mapsto \vec{v}$ and $\vec{v} \mapsto \vec{p}$ uniquely. \label{item:thresholdTheorems:LV:convexity}
\end{enumerate}

\subsubsection{Theorems}
\label{sec:thresholds:LIV:theorems}

Here I present a few threshold-related theorems, largely drawn from refs.~\cite{mattingly2003a, baccetti2012b}. The proofs are omitted for brevity, but they can be found in the original references.

\begin{theorem}[Extremal configuration]
    A threshold configuration has an incoming total energy lying on the boundary of the range of possible final-state energies compatible with the conserved total momentum. If this boundary energy is attained, the corresponding configuration minimises or maximises the total final-state energy, subject to momentum conservation. 
    Under assumptions \ref{item:thresholdTheorems:LV:homogeneity}--\ref{item:thresholdTheorems:LV:analyticity}, an interior extremum of the final-state energy is stationary under variations of the final momenta that preserve their sum.
    \label{theorem:extremalConfiguration}
\end{theorem}


This theorem is rather tautological as it just restates the definition of a threshold. However, it is important because it formalises the problem mathematically.
Moreover, it defines two distinct types of thresholds. An \emph{enabling threshold} is the lowest energy at which a reaction becomes kinematically allowed. By contrast, a \emph{disabling threshold} indicates the highest energy at which a reaction is still kinematically allowed.

Both upper and lower thresholds can arise from the minimum final-state energy compatible with momentum conservation. The minimum itself depends on the total momentum: as the projectile momentum increases, the incoming energy can first exceed this minimum, opening up the reaction channel, and later, at higher energies, cross below it, closing the reaction. An upper threshold therefore does not require a maximum of the final-state energy.

\begin{theorem}[Constrained motion of products at threshold]
    At a threshold corresponding to an attained, differentiable, interior extremum of the final-state energy, under assumptions \ref{item:thresholdTheorems:LV:homogeneity}--\ref{item:thresholdTheorems:LV:hamiltonian}, all outgoing particles move with the same velocity.
    \label{theorem:comotion}
\end{theorem}


This theorem is essentially the statement that, at the threshold, there is no extra kinetic energy left to allow relative motion of the outgoing particles. In other words, the outgoing particles are comoving at the threshold. This is a generalisation of the familiar result in \gls{SR} that all outgoing particles are at rest in the \gls{CoM} frame at threshold.


A useful way of understanding this theorem is to consider the final-state particles as a composite system, which also explains the edge cases of the allowed kinematical window. At a lower threshold, the curve of the initial energy crosses that of the composite system from below, so that the projectile moves at least as fast as the composite system would move as a whole. At an upper threshold, by contrast, it crosses the curve of the composite system from above, and the projectile is the slower of the two~\cite{baccetti2012b}. Where the two thresholds merge, as at the tangency point of \reffig{fig:thresholds:budget}, the two curves touch, and the projectile moves exactly with the velocity of the products.

It is important to mention that this theorem constrains velocities; it says nothing, by itself, about the momenta being equal or (anti-)parallel for a two-particle final state. While velocity and momentum are parallel in \gls{SR}, this cannot be generalised to Lorentz-violating theories without invoking additional assumptions.

\begin{corollary}[Directions of outgoing particles at threshold]
    Assuming isotropy (\ref{item:thresholdTheorems:LV:isotropy}), the momentum of one of the outgoing particles and the sum of the remaining ones are collinear (parallel or anti-parallel) at the threshold, provided their group velocities are non-zero.
    \label{corollary:parallelMomenta}
\end{corollary}


An even simpler argument that requires neither differentiability nor an interior threshold was presented by \citet{mattingly2003a}. Suppose, for the sake of argument, that the final-state momenta are not parallel. In this case, they would have a non-zero component transverse to their sum, whose values could be reduced by the same amount, keeping the total momentum fixed. By invoking isotropy and monotonicity (assumptions~\ref{item:thresholdTheorems:LV:isotropy} and~\ref{item:thresholdTheorems:LV:monotonicity}), this implies a reduction of the total final-state energy. Therefore, a configuration describing a pair of final-state particles whose momenta are not parallel cannot be a minimum-energy one.

\begin{theorem}[Identical particles carry the same momentum at the threshold]
    If all assumptions \ref{item:thresholdTheorems:LV:homogeneity}--\ref{item:thresholdTheorems:LV:convexity} are satisfied, identical outgoing particles carry the same momentum at an interior threshold.
    If convexity (\ref{item:thresholdTheorems:LV:convexity}) is not satisfied, the final state may be asymmetric, with the particles having different momenta and the same velocity.
    \label{theorem:identicalParticles}
\end{theorem}


To understand this result, consider transferring a small momentum $\delta \vec{p}$ from one outgoing particle to another. This keeps the total momentum constant, whilst changing the total final-state energy, to first order, by
\begin{equation}
    \delta E_\text{f} = \left( \vec{v}_a - \vec{v}_b \right) \cdot \delta \vec{p} \,,
\end{equation}
where $\vec{v}_a = \vec{\nabla}_{\vec{p}_a} E_a$ is the velocity of particle $a$. At an interior threshold, the final-state energy is stationary under this type of redistribution. Since $\delta \vec{p}$ is arbitrary, this requires $\vec{v}_j$ for $j \; \in \; \{\text{final states}\}$ to be all the same for all particles.

Identical particles obey the same dispersion relation. A positive-definite Hessian on a convex momentum domain makes the relation between momentum and velocity one-to-one, so their equal velocities imply equal momenta. For a final state consisting of two identical particles, each therefore carries half the total momentum. Without this convexity condition, different momenta may correspond to the same velocity, allowing an asymmetric threshold configuration. The loss of convexity permits this asymmetry, but does not require it.

\begin{theorem}[Collinearity of the momenta of initial and final states]
    For a two-particle initial state, if assumptions \ref{item:thresholdTheorems:LV:homogeneity}--\ref{item:thresholdTheorems:LV:monotonicity} hold, then at any threshold the initial momenta are collinear. If the threshold is non-degenerate and interior, the final-state momenta are also collinear with the total momentum.
    \label{theorem:colinearity}
\end{theorem}


The incoming configuration can be understood by varying the collision angle ($\theta$) while keeping the incoming momentum magnitudes ($p_1$ and $p_2$) fixed. The hypothesis of isotropy (\ref{item:thresholdTheorems:LV:isotropy}) leaves the incoming energy unchanged, but the total momentum $\vec{p}_\text{tot} = \vec{p}_1 + \vec{p}_2$ changes according to
\begin{equation}
    p_\text{tot}^2 = p_1^2 + p_2^2 + 2 p_1 p_2 \cos \theta \,.
\end{equation}
Monotonicity makes the minimum final-state energy a non-decreasing function of $p_\text{tot}$: rescaling all final momenta by a factor $\lambda < 1$ reduces the total momentum and, at the same time, the energy of every particle. A head-on collision therefore minimises the energy required by the final state, since it gives the smallest $p_\text{tot}$. Consequently, thresholds associated with this minimum-energy boundary have anti-parallel incoming momenta, which is stronger than collinearity alone. Since the argument does not distinguish the lower from the upper end of an allowed window, this holds for enabling and disabling thresholds alike~\cite{mattingly2003a}. For the outgoing particles, isotropy and monotonicity imply
\begin{equation*}
    \vec{v}_a = \dfrac{\text{d} E_a}{\text{d} p_a} \dfrac{\vec{p}_a}{p_a} \,,
    \qquad
    \dfrac{\text{d} E_a}{\text{d} p_a} > 0 \,,
\end{equation*}
for non-zero $p_a$. Each momentum therefore points along its corresponding velocity. Since all outgoing velocities coincide at an interior threshold, the outgoing momenta are parallel and point along their sum, $\vec{q}_\text{tot}$. This fixes their directions, but does not require equal magnitudes. Cases with vanishing velocities or $\vec{q}_\text{tot} = \vec{0}$ require separate treatment because this directional argument becomes degenerate.

\begin{corollary}
    Assuming isotropy (\ref{item:thresholdTheorems:LV:isotropy}) and energy-momentum monotonicity (\ref{item:thresholdTheorems:LV:monotonicity}), the momenta of the outgoing particles are parallel to each other at an interior threshold.
    \label{corollary:colinearityParallel}
\end{corollary}

This corollary follows from the equality of the outgoing velocities at an interior threshold: isotropy (\ref{item:thresholdTheorems:LV:isotropy}) makes each velocity collinear with its corresponding momentum, whilst monotonicity (\ref{item:thresholdTheorems:LV:monotonicity}) ensures that they point in the same direction. The outgoing momenta must therefore be parallel to one another, although their magnitudes need not be equal.

\begin{corollary}
    Assuming isotropy (\ref{item:thresholdTheorems:LV:isotropy}) and energy-momentum monotonicity (\ref{item:thresholdTheorems:LV:monotonicity}), the initial momenta are anti-parallel to each other at a threshold associated with the minimum final-state energy.
    \label{corollary:colinearityAntiparallel}
\end{corollary}

This corollary describes the geometry of the incoming configuration at a threshold. If the magnitudes of the incoming momenta are kept fixed, a change in the collision angle ($\theta$) does not change the incoming energy, but it does change the total momentum that the final state must carry, $p_\text{tot}^2 = p_1^2 + p_2^2 + 2 p_1 p_2 \cos\theta$. A head-on collision ($\theta = \pi$) minimises this total momentum and, as a consequence, the minimum energy of the final state, provided that $E_\text{tot,f}$ is a non-decreasing function of $p_\text{tot}$ (monotonicity, assumption~\ref{item:thresholdTheorems:LV:monotonicity}).


\subsubsection{Threshold computation in isotropic \acrshort{LIV}}
\label{sec:thresholdsComputation}

In this section I apply the generic threshold condition derived in \refsec{sec:thresholdComputation} to some specific interactions of interest in astroparticle physics. 
In what follows, I will adopt the commonly-used phenomenological form of the \gls{MDR} given by \refeq{eq:mdr:isotropic_expansionn}, which is a simple power series expansion in momentum, truncated at leading order. Moreover, unless otherwise stated, a few simplifying assumptions will be made, in particular \ref{item:thresholdTheorems:LV:homogeneity}--\ref{item:thresholdTheorems:LV:monotonicity}. 

\subsubsection{Scatterings into two-particle final states}

The theorems of \refsec{sec:thresholds:LIV:theorems} describe what a threshold configuration looks like; by themselves, they do not give the threshold energies. This is what I address in this section.

Consider a simple decay or scattering with two particles in the final state, with each particle independently described by an \gls{MDR} as in \refeq{eq:mdr:isotropic_expansionn}.

The calculation has three acts, mirroring the structure of \refeq{eq:thresholds:thresholdFull} below. Firstly, a generalised variable $\tilde{s}_{\text{i}}$ associated with the initial state is computed. Secondly, the smallest possible value of the final-state $\tilde{s}_{\text{f}}$ is found. Thirdly, these two quantities are compared as in \refeq{eq:thresholdCondition}.

To this end, consider the form of the \gls{MDR} given by \refeq{eq:mdr:isotropic_expansionn}, truncated at a given order $n$, presumed to be the leading-order correction. Let the subscript `$a$' denote the particle species, and let $\chi_{a,n}$ be the \gls{LIV} parameter for that species. I transcribe this \gls{MDR} below for clarity:
\begin{equation}
    E^2 = m_a^2 c^4 + p^2 c^2 + \chi_{a,n} \, p^2 c^2 \left( \dfrac{p c}{E_\star} \right)^n \,.
\end{equation}
It is convenient to define the (squared) \emph{effective mass} of a particle as
\begin{equation}
    \tilde{m}_{a}^2(p) \equiv  m_a^2 + \chi_{a,n} \, \dfrac{p^2}{c^2} \left( \dfrac{p c}{E_\star} \right)^n \,,
    \label{eq:thresholds:effectiveMass}
\end{equation}
so that the \gls{MDR} can be rewritten in a more familiar form:
\begin{equation}
    E^2 = \tilde{m}_{a}^2 c^4 +  p^2 c^2  \,,
\end{equation}
which resembles the familiar notion of effective mass in the context of photon propagation in a plasma. Note that the effective squared mass for particle $a$, given by $\tilde{m}_{a}^2$, can be negative depending on the sign and value of $\chi_{a,n}$. This is a kinematical definition and does not necessarily imply that the particle has an imaginary physical rest mass. 

A common case in astroparticle physics is a scattering of two particles with one particle much softer than the other, such as a high-energy photon scattering off a low-energy background photon. In this case, the \gls{MDR} can be simplified to
\begin{equation}
    \boxed{
        E \simeq p c + \dfrac{c}{2}\left[ \dfrac{m_a^2 c^2}{p} + \chi_{a,n} \, p \left( \dfrac{p c}{E_\star} \right)^n \right]
    }
\end{equation}
if two conditions are met: (i) the usual ultrarelativistic approximation holds ($m_a c^2 \ll p c$); (ii) the \gls{LIV} correction is small, i.e., $\absVal{\chi_{a,n}} \left( p c / E_\star \right)^n \ll 1$. It is important to stress that both conditions (i) and (ii) must hold, but there is no requirement that the \gls{LIV} correction be smaller than the mass term. In fact, that is what makes threshold tests interesting: the Lorentz-violating corrections can dominate over the mass term within the effective mass term ($\tilde{m}_a$; see \refeq{eq:thresholds:effectiveMass}), even if both of these terms are small in comparison with the leading term of the particle energy ($pc$).

This gives a rough estimate of the energy range in which Lorentz-violating effects can be probed with a given particle species, which can be obtained by equating the two terms:
\begin{equation}
    p_{\ostar, a} c \sim \left( \dfrac{m_a^2 c^4 \, E_\star^n}{\absVal{\chi_{a,n}}} \right)^{\tfrac{1}{n+2}} \,.
\end{equation}
\refTab{tab:onsetEnergy} provides some values for $n=1,2$.
\begin{table}[htb]
    \centering
    \caption{Approximate energy scale ($E_{\ostar, a} \equiv p_{\ostar, a} c$) at which the \gls{LIV} term becomes comparable to the mass term in the effective mass in \refeq{eq:thresholds:effectiveMass}, for $\absVal{\chi_{a,n}} = 1$ and $E_{\star} = E_{\text{Pl}}$. For these estimates a neutrino mass of $m_{\nu} c^2 = 0.1 \; \text{eV}$ is assumed.}
    \begin{tabular}{lcc}
        \hline\hline
        particle & $n = 1$             & $n = 2$             \\
        \hline
        photon   & $0$                 & $0$                 \\
        neutrino & $500 \; \text{MeV}$ & $35  \; \text{TeV}$ \\
        electron & $15  \; \text{TeV}$ & $80  \; \text{PeV}$ \\
        proton   & $2   \; \text{PeV}$ & $3   \; \text{EeV}$ \\
        nitrogen & $12  \; \text{PeV}$ & $13  \; \text{EeV}$ \\
        iron     & $32  \; \text{PeV}$ & $25  \; \text{EeV}$ \\
        \hline\hline
    \end{tabular}
    \label{tab:onsetEnergy}
\end{table}

It is equally important to compute the group velocity of the particle, which is given by \refeq{eq:mdr:v_group}. In the ultrarelativistic limit, it can be approximated as
\begin{equation}
    \boxed{
        v_a = \dfrac{\dd E}{\dd p} \simeq c \left[ 1 - \dfrac{1}{2} \dfrac{m_a^2 c^2}{p^2} + \chi_{a,n} \dfrac{n+1}{2} \left( \dfrac{p c}{E_\star} \right)^n \right]
    } \,  \,.
    \label{eq:thresholds:groupVelocity}
\end{equation}
Note in this equation that the leading velocity correction has the \emph{same} sign as $\chi_{a,n}$.

\bigskip
The initial state is composed of two particles, one with momentum $p_1$ and the other with momentum $p_2$. The total momentum is $\vec{p}_\text{tot} = \vec{p}_1 + \vec{p}_2$, and the total energy is $E_\text{tot} = E_1 + E_2$. The generalised initial-state squared \acrshort{CoM}-like quantity is then, based on \refeq{eq:s_tilde}, given by:
\begin{equation}
    \tilde{s}_\text{i} = \tilde{m}_{1}^2 c^4 + \tilde{m}_{2}^2 c^4 + 2\left(E_1 E_2 - p_1 p_2 c^2\cos\theta\right) \,.
\end{equation}

If particle~1 is ultrarelativistic and particle~2 is soft, then $E_2 \ll p_1 c$, $\vec{p}_\text{tot} \approx \vec{p}_1$, and $E_1 E_2 \simeq \left[ p_1 c + \tilde{m}_{1}^2 c^4 / (2 p_1 c) \right] E_2$, which leads to
\begin{equation}
    \boxed{
        \tilde{s}_\text{i} \simeq m_1^2 c^4 + \chi_{1,n} \left( \dfrac{p_1 c}{E_\star} \right)^n p_1^2 c^2 + m_2^2 c^4 + 2p_1c \left(E_2 - p_2c \cos\theta\right)
    } \,.
    \label{eq:thresholds:si}
\end{equation}
Note that for a truly soft background field, its \gls{LIV} contribution is virtually negligible, so $\tilde{m}_{2} \simeq m_2$. Moreover, for a head-on collision, $\theta = \pi$ according to corollary~\ref{corollary:colinearityAntiparallel}, so that 
\begin{equation*}
    E_2 - p_2 c \, \cos\theta = E_2 + p_2 c   \,.
\end{equation*}

The approximation given by \refeq{eq:thresholds:si} neglects terms suppressed by $m_1^2 c^2 / p_1^2$, $\absVal{\chi_{1,n}}(p_1c/E_\star)^n$ in the cross term of the initial state, as well as the \gls{LIV} contribution of the target. It is, thus, convenient to define the \emph{effective background energy} as
\begin{equation}
    \boxed{
        \varepsilon_\text{eff}(\theta) \equiv \dfrac{1}{2} \left( E_2 - p_2 c \, \cos\theta \right) \; \Rightarrow \;
        \begin{cases}
            \dfrac{E_2}{2} \left( 1 - \cos\theta \right) & \text{if target is massless } \,, \\
            \dfrac{m_2 c^2}{2} & \text{if target is massive and at rest} \,, \\
            0 & \text{if there is no target $\rightarrow$ decay case} \,.
        \end{cases}
    }
    \label{eq:thresholds:effectiveBackground}
\end{equation}
The most remarkable feature of this definition is that it is independent of the \gls{LIV} parameters of the target particle; moreover, it unifies the treatment of scattering and decay processes, as it can be applied to both cases by simply setting $\varepsilon_\text{eff} = 0$ for decays.

Therefore, $\tilde{s}_\text{i}$ can be rewritten as
\begin{equation}
    \boxed{
        \tilde{s}_\text{i} \simeq \tilde{m}_{1}^2 c^4 + m_2^2 c^4 + 4 p_1 c \, \varepsilon_\text{eff}(\theta)
    } \,.
    \label{eq:thresholds:siEffective}
\end{equation}
At the threshold, for a fixed projectile momentum, the maximum of $\tilde{s}_\text{i}$ is reached for a head-on collision, i.e., $\theta = \pi$. Recall that, at the lower production threshold, under assumptions \ref{item:thresholdTheorems:LV:homogeneity}--\ref{item:thresholdTheorems:LV:monotonicity}, the initial momenta are anti-parallel, according to corollary~\ref{corollary:colinearityAntiparallel}.

The corresponding final-state configuration minimises the total energy, $E_\text{tot} = E_3 + E_4$, subject to momentum conservation, $\vec{p}_3 + \vec{p}_4 = \vec{p}_\text{tot} = \vec{q}_\text{tot}$. At an interior minimum, the outgoing particles share the same velocity, according to theorem~\ref{theorem:comotion}. Isotropy (\ref{item:thresholdTheorems:LV:isotropy}) and monotonicity (\ref{item:thresholdTheorems:LV:monotonicity}) then require their momenta to be parallel, as stated in corollary~\ref{corollary:colinearityParallel}. Therefore, the final momenta at the threshold are parallel to each other, which makes the problem effectively one-dimensional.

\bigskip
Let $y$ denote the fraction of the total momentum carried by particle~3, so that $\vec{p}_3 = y \, \vec{p}_\text{tot}$ and $\vec{p}_4 = (1-y) \, \vec{p}_\text{tot}$, with $0 < y < 1$. The final-state squared \gls{CoM}-like quantity is then
\begin{equation*}
    \begin{aligned}
        \tilde{s}_\text{f}
        &= \left[ E_3 + E_4 \right]^2 - \absVal{\vec{p}_3 + \vec{p}_4}^2 c^2  \,, \\ 
        &= \tilde{m}_{3}^2 c^4 + \tilde{m}_{4}^2 c^4 + 2 \left( E_3 E_4 - p_3 p_4 c^2 \right) \,, 
    \end{aligned}    
\end{equation*}
which for ultrarelativistic particles, after expanding $E_3 E_4$ as
\begin{equation}
    E_3 E_4
        \approx \left[ p_3 c + \dfrac{\tilde{m}_{3}^2 c^4}{2 p_3 c} \right] \left[ p_4 c + \dfrac{\tilde{m}_{4}^2 c^4}{2 p_4 c} \right]
        \approx p_3 p_4 c^2 + \dfrac{1}{2}\dfrac{p_4}{p_3} \tilde{m}_{3}^2 c^4 + \dfrac{1}{2}\dfrac{p_3}{p_4} \tilde{m}_{4}^2 c^4 \,,
\end{equation}
leads to
\begin{equation}
    \boxed{
        \tilde{s}_\text{f} = \tilde{s}_\text{f}(y; p_\text{tot}) \simeq
        \dfrac{m_3^2 c^4}{y} + \dfrac{m_4^2 c^4}{1-y} +
        \left[ \chi_{3,n} y^{n+1} + \chi_{4,n} (1-y)^{n+1} \right]
        \left( \dfrac{p_\text{tot} c}{E_\star} \right)^n p_\text{tot}^2 c^2
    } \,.
    \label{eq:thresholds:generic:sf}
\end{equation}
For $y \rightarrow 0$ and $y \rightarrow 1$, if both final-state particles are massive, the generalised Mandelstam-like quantity ($\tilde{s}_\text{f}$) diverges within the ultrarelativistic approximation: $\tilde{s}_\text{f} \rightarrow \infty$. This means that creating a massive particle that carries only a tiny fraction of the momentum is energetically very costly.

At the threshold, the final-state Mandelstam-like quantity ($\tilde{s}_\text{f,thr}$) is minimised with respect to $y$, which is equivalent to minimising the total energy of the final state for a fixed total momentum:
\begin{equation}
    \boxed{
        \tilde{s}_\text{f,thr} = \inf_{y \in (0, 1)} \{ \tilde{s}_\text{f}(y; p_\text{tot}) \} \;
    } \,.
    \label{eq:thresholds:sf_generalThreshold}
\end{equation}

\refEq{eq:thresholds:sf_generalThreshold} provides a general solution under the approximations made throughout this section. In fact, this same minimisation approach can also be applied if the final state has more than two particles, in which case $y$ becomes a vector of momentum fractions, and the minimisation is performed over all allowed momentum configurations.

For a two-particle final state, the minimum is obtained for 
\begin{equation}
    \dfrac{\partial \tilde{s}_\text{f}}{\partial y} = - \dfrac{m_3^2 c^4}{y^2} + \dfrac{m_4^2 c^4}{(1-y)^2}
    + (n+1) \left[ \chi_{3,n} y^n - \chi_{4,n} (1-y)^n \right] \left( \dfrac{p_\text{tot} c}{E_\star} \right)^n p_\text{tot}^2 c^2 = 0 \,,
    \label{eq:thresholds:sf}
\end{equation}
which can be rearranged as
\begin{equation*}
    2 E_\text{tot,f} \, p_\text{tot} \left( v_3 - v_4 \right) = 0
\end{equation*}
if the group velocity defined in \refeq{eq:thresholds:groupVelocity} is employed.

In summary, the threshold condition for a two-particle final state, with particle~2 much softer than particle~1, is given by
\begin{equation}
    \boxed{
        \begin{aligned}
            4 p c \, \varepsilon_\text{eff} \ge \inf_{0 < y < 1} 
            \Bigg\{ &
                \dfrac{m_3^2 c^4}{y} + \dfrac{m_4^2 c^4}{1 - y} - m_1^2 c^4 - m_2^2 c^4 \\ 
                &+ \left[ \chi_{3,n} \, y^{n+1} + \chi_{4,n} \, (1-y)^{n+1} - \chi_{1,n} \right]
            \left( \dfrac{pc}{E_\star} \right)^n p^2 c^2
            \Bigg\}
        \end{aligned}
    } \,.
    \label{eq:thresholds:thresholdFull}
\end{equation}
This result holds, under the approximations made, for both scattering and decay processes, with the effective background energy $\varepsilon_\text{eff}$ defined in \refeq{eq:thresholds:effectiveBackground}. The inequality determines the regions of the kinematic space accessible, whereas the equality indicates the threshold boundary, for a fixed total momentum. Note that this result is valid only if the final-state energies at fixed total momentum are unbounded from above.

\paragraph*{A perturbative evaluation.} Given the assumptions made so far and the type of problem, it is reasonable to search for a perturbative solution to the threshold condition. To this end, it is convenient to write
\begin{equation}
    \tilde{s}_\text{f}(y; p_\text{tot}) =
        \underbrace{\dfrac{m_3^2 c^4}{y} + \dfrac{m_4^2 c^4}{1 - y}}_{f_\text{SR}\!(y)}
        + \underbrace{\left[ \chi_{3,n} y^{n+1} + \chi_{4,n} (1-y)^{n+1} \right] \left( \dfrac{p_\text{tot} c}{E_\star} \right)^n p_\text{tot}^2 c^2}_{f_\text{LIV}\!(y; p_\text{tot})} \,,
\end{equation}
where $f_\text{SR}$ refers to the special relativistic part, and $f_\text{LIV}$ to the Lorentz-violating part.

If the final-state particles are both massive, the special-relativistic part has a unique minimum at 
\begin{equation}
    y_\text{SR} = \dfrac{m_3}{m_3 + m_4} \,.
    \label{eq:thresholds:ySR}
\end{equation}
If the \gls{LIV} contribution is sufficiently small, the minimiser shifts by a small amount $\delta y$, to $y_\text{SR} + \delta y$. However, since $f_\text{SR}$ is already minimised at $y_\text{SR}$, this displacement only affects the minimum value at second order in the perturbation. Consequently, to first order, the correction to the minimum is simply the \gls{LIV} contribution evaluated at the unperturbed minimiser:
\begin{equation}
    \tilde{s}_\text{f,thr}(p_\text{tot}) \simeq
    f_\text{SR}(y_\text{SR}) + f_\text{LIV}(y_\text{SR};p_\text{tot}) \,.
\end{equation}
This resembles the arguments commonly employed in the usual first-order perturbation theory of quantum mechanics, where the first-order correction to the energy is given by the expectation value of the perturbation in the unperturbed state. Consequently,
\begin{equation}
    \boxed{
        \tilde{s}_\text{f,thr}(p_\text{tot}) \simeq
        (m_3 + m_4)^2 c^4 + \left[ \chi_{3,n} y_\text{SR}^{n+1} + \chi_{4,n} (1-y_\text{SR})^{n+1} \right] \left( \dfrac{p_\text{tot} c}{E_\star} \right)^n p_\text{tot}^2 c^2
    } \,.
    \label{eq:thresholds:pert:sf_thr}
\end{equation}


It is important to stress that this approximation requires the displacement to be small, 
\begin{equation*}
    \absVal{\delta y} \ll \min\left\{ y_\text{SR}, 1 - y_\text{SR} \right\}   \,,
\end{equation*}
and the perturbed minimum to remain the global minimum. In other words, this condition essentially controls by how much the minimum is displaced. However, it does not guarantee that the perturbed stationary point is actually the global minimum. In fact, there may be multiple minima even if the first-order displacement vanishes. 

The displacement can be estimated by expanding \refeq{eq:thresholds:sf} to first order in $\delta y$ around the special-relativistic minimum ($y_\text{SR}$), and by using
\begin{equation}
    \delta y \simeq - \dfrac{f'_\text{LIV}(y_\text{SR})}{f''_\text{SR}(y_\text{SR})}
    = - (n + 1) \left[ \chi_{3,n} y_\text{SR}^n - \chi_{4,n} (1 - y_\text{SR})^n \right] \dfrac{m_3 m_4}{2 (m_3 + m_4)^4 c^4} \left( \dfrac{p_\text{tot} c}{E_\star} \right)^n p_\text{tot}^2 c^2 \,.
    \label{eq:thresholds:pert:deltaY}
\end{equation}
The corresponding second-order correction to the minimum is then $ - \left[ f^\prime_\text{LIV}(y_\text{SR}) \right]^2 / \left[ 2 f^\dprime_\text{SR}(y_\text{SR}) \right] \le 0$.
Note that $\delta y$ involves the individual coefficients, not only the combination $\Delta\chi_n$ defined in \refeq{eq:thresholds:pert:deltaChi} below, so that the validity of the perturbative evaluation must be checked case by case. Near an upper threshold, where the \gls{LIV} term is comparable to the mass term, $\delta y$ need not be small at all. The sign of the correction points to a rather interesting fact and provides a very useful insight. \refEq{eq:thresholds:pert:sf_thr} is a rigorous upper bound on $\tilde{s}_\text{f,thr}$, within the ultrarelativistic approximation, regardless of how large the \gls{LIV} terms are. Therefore, if the perturbative condition (\refeq{eq:thresholds:pert:threshold}) guarantees that a reaction is allowed, then it is indeed allowed. However, the converse is not necessarily true: if the perturbative condition forbids a reaction, it might still be allowed. This implies that whatever constraints are obtained by using the non-occurrence of a reaction (e.g., photon decay, etc) are generally conservative, whereas those obtained by using the occurrence of a reaction (e.g., pair production, etc) are not necessarily so.

Three particular cases are especially relevant to understand this perturbative evaluation.
\begin{itemize}[noitemsep, nolistsep]
    \item \textit{Identical products with $\chi_n < 0$.}
    If particles~3 and~4 have the same mass ($m_3 = m_4 = m$) and \gls{LIV} coefficients ($\chi_{3,n} = \chi_{4,n}$), then $y=1/2$ is always a stationary point. However, for sufficiently large negative corrections, this configuration may cease to be the global minimum, and the threshold may become asymmetric, even though the particles are identical. This illustrates the importance of the convexity assumption discussed in theorem~\ref{theorem:identicalParticles}~\cite{jacobson2003b,mattingly2003a}. The explicit solution for electron-positron pairs is given in \refsec{sec:examples:bwpp}.
    \item \textit{A massless product.} If $m_4=0$, the unperturbed minimiser lies at $y_\text{SR}=1$, on the boundary of the allowed domain and the perturbative calculation cannot be employed. Therefore, the endpoint must be analysed separately, as done, for instance, for inverse Compton scattering in \refsec{sec:examples:ics}.
    \item \textit{Upper thresholds.} At an upper threshold, the \gls{LIV} contributions responsible for the disappearance of the reaction channel can become comparable to the mass-dependent terms in the threshold equation. This does not necessarily invalidate the perturbative approximation, but if the momentum partition ($y$) changes appreciably, or a competing minimum becomes energetically favourable, the full minimisation of \refeq{eq:thresholds:thresholdFull} is required instead. Examples are discussed in \refsec{sec:examples:bwpp} and \refsec{sec:examples:ppp}.
\end{itemize}

\paragraph*{A universal threshold condition.}  Under the hypotheses considered to perform the perturbative expansion, the threshold condition can be cast in a universal form, which is particularly useful for numerical computations. From the general threshold condition, \refeq{eq:thresholds:thresholdFull}, the corresponding quantity for the perturbative case simplifies to 
\begin{equation}
    \boxed{
        4 p c \, \varepsilon_\text{eff} \ge \Delta m^2 c^4 + \Delta\chi_n \,  \left( \dfrac{p c}{E_\star} \right)^n p^2 c^2
    } \,,
    \label{eq:thresholds:pert:threshold}
\end{equation}
after applying the perturbative expansion of \refeq{eq:thresholds:pert:sf_thr}, with
\begin{equation}
    \Delta m^2 \equiv (m_3 + m_4)^2 - m_1^2 - m_2^2
    \label{eq:thresholds:pert:deltaM}
\end{equation}
and
\begin{equation}
    \Delta\chi_n \equiv \chi_{3,n} \, y_\text{SR}^{n+1} + \chi_{4,n} \, (1-y_\text{SR})^{n+1} - \chi_{1,n} \,.
    \label{eq:thresholds:pert:deltaChi}
\end{equation}
Remarkably, the whole kinematics can be summarised in a single effective coefficient $\Delta\chi_n$, which is a weighted combination of the \gls{LIV} coefficients of the initial and final particles. The weights are determined by the special-relativistic momentum partition, $y_\text{SR}$, given by \refeq{eq:thresholds:ySR}, which is independent of the \gls{LIV} parameters.
If the final state is heavier than the initial one, i.e., if $\Delta m^2 > 0$, and $\varepsilon_\text{eff}>0$ is fixed, \refeq{eq:thresholds:pert:threshold} can be cast in a form that does not depend on which process is being treated. 

Let $\eta$ be the ratio between the momentum of the incoming particle and the corresponding special-relativistic threshold momentum:
\begin{equation}
    \eta \equiv \dfrac{p}{p_\text{thr,SR}} \,,
    \label{eq:thresholds:pert:y}
\end{equation}
with
\begin{equation}
    p_\text{thr,SR} c \equiv \dfrac{\Delta m^2 c^4}{4 \varepsilon_\text{eff}} \,.
\end{equation}
In this case, any Lorentz violation will be determined by the ratio between the \gls{LIV} term and the mass term at that specific momentum, which is captured by the dimensionless parameter $\delta_n$:
\begin{equation}
    \delta_n \equiv \dfrac{\Delta\chi_n}{\Delta m^2 c^4} \left( \dfrac{p_\text{thr,SR} c}{E_\star} \right)^n p_\text{thr,SR}^2 c^2 \,.
    \label{eq:thresholds:pert:delta}
\end{equation}
Dividing \refeq{eq:thresholds:pert:threshold} by $\Delta m^2 c^4$, the threshold condition becomes
\begin{equation}
    \boxed{
        \mathcal{G}(\eta) \equiv
        \eta - \delta_n \, \eta^{n+2} \ge 1
    } \,,
    \label{eq:thresholds:pert:universal}
\end{equation}
where $\mathcal{G}(\eta)$ is a dimensionless function that represents the net energy ``budget'' of the initial state, normalised to the mass term of the reaction.

In conclusion, under the hypotheses invoked in this section, \emph{any reaction} with two massive final-state particles can be described by the same family of curves which has just one parameter, $\delta_n$, given by \refeq{eq:thresholds:pert:delta}. The entire dependence on the particle
masses, the \gls{LIV} coefficients, and the background energy is thus absorbed into this parameter and the definition of $\eta$.

Three cases can be identified, depending on the value of $\delta_n$:
\begin{itemize}[noitemsep, nolistsep]
    \item $\delta_n = 0$: the threshold is the same as in special relativity, $\eta_\text{thr} = 1$.
    \item $\delta_n < 0$: the function $\mathcal{G}(\eta) = \eta + \absVal{\delta_n} \eta^{n+2}$ grows monotonically, and faster than in \gls{SR}. Therefore, there is a single lower threshold, $\eta_\text{thr} < 1$, and no upper threshold. For $\absVal{\delta_n} \gg 1$, the threshold coefficient is $\eta_\text{thr} \simeq \absVal{\delta_n}^{-\tfrac{1}{n+2}}$, which corresponds to a momentum of the order of the onset scale of \reftab{tab:onsetEnergy}, independently of $\varepsilon_\text{eff}$;
    \item $\delta_n > 0$: the function $\mathcal{G}(\eta)$ initially increases, but eventually decreases, reaching a maximum at $\eta_0 = \left[ (n + 2) \, \delta_n \right]^{-\tfrac{1}{n+1}}$, where $\mathcal{G}(\eta_0) = \eta_0 \, (n + 1) / (n + 2)$. If this maximum exceeds unity, then the reaction has both a lower (enabling) and an upper (disabling) threshold. Otherwise, the reaction is not allowed, except for the particular case wherein the maximum equals unity. The condition $\mathcal{G}(\eta_0) \ge 1$ can be translated as
    \begin{equation}
        \delta_n \le \delta_{n,\text{c}} \equiv \dfrac{(n + 1)^{n + 1}}{(n + 2)^{n + 2}} \,,
        \label{eq:thresholds:pert:deltaCritical}
    \end{equation}
    i.e., $\delta_{1,\text{c}} = 4/27$ for $n = 1$ and $\delta_{2,\text{c}} = 27/256$ for $n = 2$. Above this critical value the reaction is forbidden at all energies.
\end{itemize}

\paragraph*{Asymptotics of the two thresholds.} The two thresholds for the case $0 < \delta_n < \delta_{n,\text{c}}$ are very different from each other. For $0 < \delta_n \ll 1$, they are
\begin{equation}
    \eta_- \simeq 1 + \delta_n + (n + 2) \, \delta_n^2
    \label{eq:thresholds:pert:windowAsymptotics_minus}
\end{equation}
and
\begin{equation}
    \eta_+ \simeq \delta_n^{-1/(n+1)} - \dfrac{1}{n + 1} \,.
    \label{eq:thresholds:pert:windowAsymptotics_plus}
\end{equation}
The lower threshold is a small, perturbative shift of the \gls{SR} result, linear in $\delta_n$. The upper threshold, on the other hand, is a genuinely new feature. It scales with a negative power of $\delta_n$, and there the \gls{LIV} term has grown to the size of the whole energy budget available, $\delta_n \eta^{n+2} \sim \eta$. As $\delta_n \to \delta_{n,\text{c}}$ from below, the two thresholds approach each other as
\begin{equation}
    \eta_+ - \eta_- \simeq \dfrac{2}{(n + 1)^{3/2}} \sqrt{2 (n + 2) \left( 1 - \dfrac{\delta_n}{\delta_{n,\text{c}}} \right)} \,,
\end{equation}
which is the generic square-root behaviour of two roots of an equation that are about to merge.

\begin{figure}[htb!]
    \centering
    \hspace{-1.1cm}
    \includegraphics[width=0.55\columnwidth]{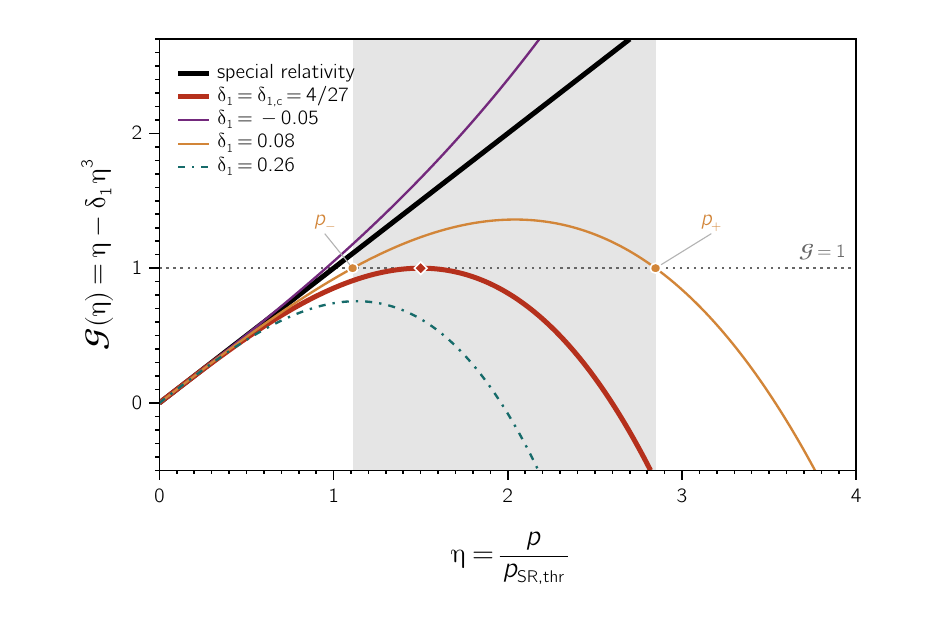}
    \hspace{-0.7cm}
    \includegraphics[width=0.55\columnwidth]{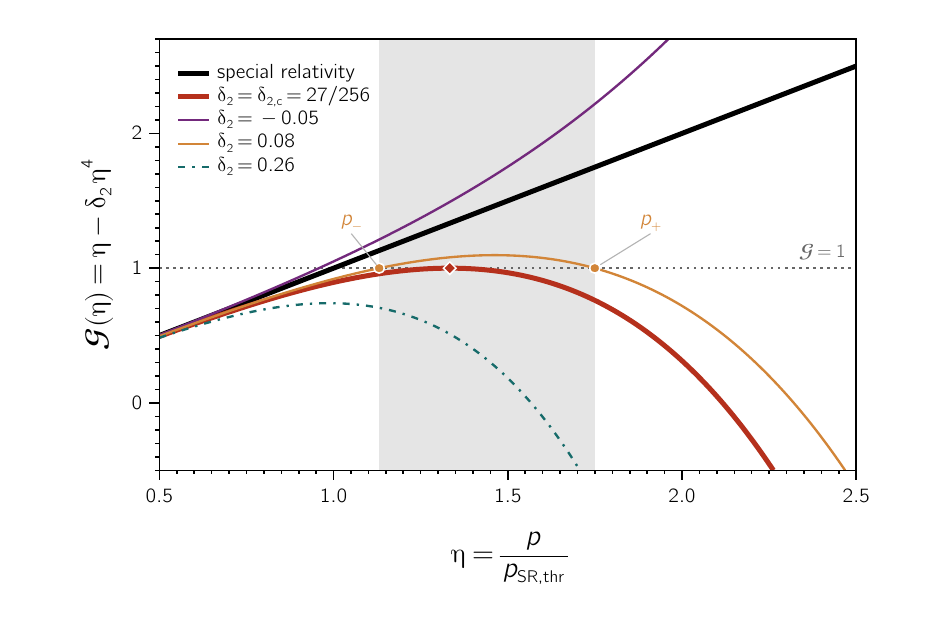}
    \caption{Universal form of the threshold condition in the perturbative limit, as given by \refeq{eq:thresholds:pert:universal}, for $n = 1$ (left) and $n = 2$ (right). Each curve is the net budget of the initial state, in units of the special-relativistic cost of the final state, $\Delta m^2 c^4$, as a function of the momentum in units of the special-relativistic threshold, $\eta \equiv p / p_\text{thr,SR}$ (\refeq{eq:thresholds:pert:y}). The horizontal line marks the cost, and the reaction proceeds wherever a curve lies above it. The curves are the same for every reaction $1 + 2 \to 3 + 4$ with $\Delta m^2 > 0$; the process enters only through $\delta_n$. For $\delta_n < 0$ the lower threshold moves below $\eta = 1$ and there is no upper threshold. For $0 < \delta_n < \delta_{n, \text{c}}$ a lower ($p_-$) and an upper ($p_+$) threshold appear, and the reaction is confined to a window (shaded region). At $\delta_1 = \delta_{1, \text{c}} = 4 / 27$ and  $\delta_2 = \delta_{2, \text{c}} = 27 / 256$, the thresholds merge at the tangency point, $\eta_0 = (n + 2)/(n + 1)$ (see \refeq{eq:thresholds:pert:deltaCritical}), represented by a diamond. For larger $\delta_n$ the reaction is forbidden at all energies. The curves assume the perturbative configuration of \refeq{eq:thresholds:pert:threshold}, which can fail near upper thresholds.}
    \label{fig:thresholds:budget}
\end{figure}

A graphical representation of the universal threshold condition for $n=1$ and $n=2$ is shown in \reffig{fig:thresholds:budget}.

\subsubsection{Decays into two-particle final states}

A decay is the simplest reaction of all and, perhaps surprisingly, the one in which Lorentz violation produces its most dramatic effects. In \gls{SR}, whether a particle can decay has nothing to do with its energy: in the rest frame of the parent, the decay $1 \to 3 + 4$ is allowed if and only if $m_1 \ge m_3 + m_4$.

The occurrence of a decay is a matter of kinematics that has a binary answer: either it is always allowed or never allowed, regardless of the parent energy; it has no threshold. Under \gls{LIV}, the usual rest-frame argument is no longer sufficient to guarantee this, and decays can have energy-dependent thresholds.

The formalism of the previous subsection applies with the appropriate modifications to the case of a decay by considering that the problem is essentially a scattering with no target; this is mathematically equivalent to omitting particle~2, or formally setting $m_2 = 0$, $\chi_{2,n} = 0$, and $\varepsilon_\text{eff}=0$. In this case, however, the approximation employed in the previous section for the momentum, $p_\text{tot}\approx p_1$, is no longer needed, since the total momentum is simply the momentum of the parent particle.

The initial state is a single particle whose $\tilde{s}_\text{i}$ is its squared effective mass,
\begin{equation}
    \tilde{s}_\text{i} = \tilde{m}_{1}^2  c^4 = m_1^2 c^4 + \chi_{1,n} \left( \dfrac{pc}{E_\star} \right)^n p^2 c^2 \,.
    \label{eq:thresholds:decay:si}
\end{equation}

The final state is unchanged: it is given by \refeq{eq:thresholds:generic:sf} with $p_\text{tot} = p$. Under the assumptions made previously concerning the possible values of the final energies, the decay is allowed if and only if
\begin{equation}
    \boxed{
        \tilde{m}_{1}^2(p) \, c^4 \ge \tilde{s}_\text{f,thr}(p)
    } \,.
    \label{eq:thresholds:decay:m_eff}
\end{equation}

Within the perturbative treatment presented before, if it is applicable, \refeq{eq:thresholds:decay:m_eff} becomes
\begin{equation}
    - \Delta\chi_n \, \left( \dfrac{pc}{E_\star} \right)^n p^2 c^2 \ge \Delta m^2 c^4 \,,
    \label{eq:thresholds:generic:decayPert}
\end{equation}
with $\Delta m^2$ and $\Delta\chi_n$ given by equations~\ref{eq:thresholds:pert:deltaM} and~\ref{eq:thresholds:pert:deltaChi}, respectively. This is simply \refeq{eq:thresholds:pert:threshold} with $\varepsilon_\text{eff} = 0$ and $m_2 = 0$. 

Two situations arise.
\begin{itemize}[noitemsep, nolistsep]
    \item \textit{A forbidden decay channel opens.} If $\Delta m^2 > 0$, the decay is forbidden in \gls{SR}. It becomes allowed if $\Delta\chi_n < 0$ above
    \begin{equation}
        p_\text{thr} c = \left( \dfrac{\Delta m^2 c^4 \, E_\star^n}{\absVal{\Delta\chi_n}} \right)^{\tfrac{1}{n + 2}} \,,
        \label{eq:thresholds:decay:threshold}
    \end{equation}
    assuming that the perturbative minimum remains valid. This is the case, for instance, of photon decay into an electron-positron pair, which is forbidden in \gls{SR} but can occur in \gls{LIV} for suitable relative photon and lepton coefficients.
    \item \textit{An allowed decay channel closes.} If $\Delta m^2 < 0$, the decay is allowed in \gls{SR}. But if $\Delta\chi_n > 0$, it is forbidden above 
    \begin{equation*}
        p_\text{thr} c = \left( \dfrac{\absVal{\Delta m^2} c^4 \, E_\star^n}{\Delta\chi_n} \right)^{\tfrac{1}{n + 2}} \,
    \end{equation*}
    meaning that the parent becomes stable at high energies.

    Note that the most relevant decays of this type, such as $\pi^0 \to \gamma + \gamma$ and $\pi^\pm \to \mu^\pm + \nu_\mu$, have at least one massless (or nearly massless) product, for which $y_\text{SR}$ lies at the boundary of the domain, or very close to it. Then the perturbative approach cannot be applied, and a detailed treatment of the endpoint must be done, as shown in \refsec{sec:examples:pidec}.
\end{itemize}

\subsection{Thresholds in DSR}
\label{sec:thresholds:dsr}

The preceding expressions assume standard additive conservation of energy and momentum. This assumption is natural in \glspl{EFT} with Lorentz violation, where the \glspl{MDR} are commonly defined with respect to a preferred frame. It is not, however, a generic property of deformed (or doubly) special relativity.

A reaction threshold demarcates a boundary separating states that are kinematically allowed from those that are kinematically forbidden. In \gls{DSR}, it is not possible to determine this boundary from an \gls{MDR} alone, as done in the case of \gls{LIV}, studied in \refsec{sec:thresholds:liv}. This happens because an \gls{MDR}, on its own, describes a single individual particle, while a reaction like scattering or decay involves multiple particles and their interactions. 

To fully describe the threshold in \gls{DSR}, one must, in addition to the \gls{MDR}, also specify how energy and momentum are composed, and how boosts from one inertial frame to another act on the combined system with multiple particles.

In \gls{DSR}, Lorentz symmetry is not forsaken altogether; it is just deformed. The principle of relativity implies that all inertial observers must agree on whether a reaction is kinematically allowed, and there is an underlying (deformed) symmetry that is preserved. Therefore, if one observer sees a reaction, another observer must necessarily also see a reaction taking place; this means that the measurements and conservation laws should be compatible with each other. This is a crucial requirement for maintaining the principle of relativity in \gls{DSR}, as highlighted in works such as \cite{judes2003a, carmona2018b}.

In particular, the conservation laws generally involve a non-trivial composition of energy and momentum, which can be represented schematically by a (generally non-linear) composition operator, $\oplus$. For a scattering process, the conservation condition may take the form
\begin{equation}
    p_1 \oplus p_2 = p_3 \oplus p_4 \,,
\end{equation}
or, for an associative composition law with a two-sided inverse, equivalently,
\begin{equation}
    p_1 \oplus p_2 \oplus \left( \ominus p_4 \right) \oplus \left( \ominus p_3 \right) = 0 \,,
    \label{eq:thresholds:dsr:conservation}
\end{equation}
where the symbol $\ominus$ denotes the inverse under the deformed composition law. The precise ordering and grouping of momenta must be specified by the model. This operation must transform consistently under the deformed boosts.

At leading order, the composition laws above can be written as:
\begin{align}
    E_1 \oplus E_2 = E_1 + E_2 + \mathcal{O}\left( \dfrac{p_1^{\mu} p_2^{\nu}}{E_\star} \right) \,, \\
    \vec{p}_1 \oplus \vec{p}_2 = \vec{p}_1 + \vec{p}_2 + \mathcal{O}\left( \dfrac{p_1^{\mu} p_2^{\nu}}{E_\star} \right) \,.
    \label{eq:thresholds:dsr:compositionExpansion}
\end{align}
The explicit corrections depend on the specific realisation, or something akin to the basis chosen to describe the \gls{DSR} algebra. 

For phenomenological purposes, it is important to understand one of the main differences between \gls{DSR} and \gls{LIV}. In \gls{LIV}, the threshold is determined by the \gls{MDR} alone, whereas in \gls{DSR}, the threshold depends on the \gls{MDR}, the composition laws for energy and momentum, and the rules to transform from one inertial frame to another. This means that two different \gls{DSR} models with the same \gls{MDR} but different composition laws can have different thresholds for the same reaction. Nevertheless, they must always be compatible with the relativity principle, which is now deformed~\cite{heyman2004a, lehnert2003a, carmona2012b}. In other words, one cannot simply introduce a \gls{DSR} dispersion relation into
\refeq{eq:thresholds:thresholdFull} whilst using ordinary energy-momentum conservation, since the resulting kinematics would generally not correspond to a consistent \gls{DSR} model.

Some studies have shown that modified conservation laws can change the threshold behaviour substantially, for instance, by removing some reactions that would appear kinematically allowed if the usual additive composition laws were used~\cite{heyman2004a}.

\subsubsection{Why additive conservation is not an option}
\label{sec:thresholds:dsr:additivity}

It is instructive to see what goes wrong if the recipe of \refsec{sec:thresholds:liv} is blindly applied to \gls{DSR}. Take, for instance, the Magueijo-Smolin realisation, discussed in~\refsec{sec:qgPheno:dsr}. In this case, a (deformed) boost is done in three steps: the physical four-momentum is mapped onto the auxiliary four-momentum, $\mathcal{P}^\mu = \mathcal{U}^\mu(p)$, through \refeq{eq:dsr:ms:map}; then it is boosted with an ordinary Lorentz transformation as in \gls{SR}; finally, the result is mapped back to the physical momentum with \refeq{eq:dsr:ms:mapInverse}.

Let $\Lambda$ be an ordinary Lorentz transformation, and denote by $E_\Lambda \equiv c \, (\Lambda p)^0$ the energy that \gls{SR} would assign to the particle in the new frame. A few lines of algebra then give
\begin{equation}
    {p^\prime}^\mu = \left( \Lambda p \right)^\mu \, \left[ 1 + \dfrac{E_\Lambda - E}{E_\star} \right]^{-1} \,.
    \label{eq:thresholds:dsr:msBoost}
\end{equation}
Notice that, if $E = E_\star$, then $E' = E_\Lambda / (E_\Lambda / E_\star) = E_\star$, and the energy scale ($E_\star$) is the same for all observers, as it should be. Moreover, note that the transformation is not linear, since the denominator depends on the very momentum being transformed. As a consequence, a sum of various momenta does not transform as a momentum. To first order in $1 / E_\star$,
\begin{equation}
    \sum_j p_j'^\mu \simeq \Lambda^\mu{}_\nu \sum_j p_j^\nu - \dfrac{1}{E_\star} \sum_j \left( E_{\Lambda, j} - E_j \right) (\Lambda p_j)^\mu \,.
    \label{eq:thresholds:dsr:sumNotCovariant}
\end{equation}

Now, suppose that an observer finds $\sum_\text{in} p_j^\mu = \sum_\text{out} p_j^\mu$. In this case, the first term on the right-hand side is the same for the initial and final states, but the second is quadratic in the individual momenta and is not necessarily so. Another observer would thus conclude that energy and momentum are \emph{not} conserved, which violates one of the most sacrosanct principles of physics: that energy and momentum are conserved.

Possible ways out of this apparent conundrum are to retain additivity of energy and momentum and define a preferred frame --- like what is done in \gls{LIV} ---, or to give up additivity and keep the relativity principle --- like what is done in \gls{DSR}. In the Magueijo-Smolin case, the second option is implemented by declaring that the auxiliary momenta are additive and conserved, not the usual energy and momentum (see~\refeq{eq:MS:compositionComplete}).

\subsubsection{The threshold recipe in DSR}
\label{sec:thresholds:dsr:recipe}

The generic formulation of \refsec{sec:thresholdComputation} carries over to \gls{DSR}, provided that sums are replaced by compositions. For two final-state particles, composed in a given order, the minimal final-state energy compatible with a total momentum $\vec{p}_\text{tot}$ is
\begin{equation}
    E_{\text{tot,f}}^{\oplus}\!\left( \vec{p}_\text{tot} \right) \equiv \inf\!
    \left\{\;
        E_3 \oplus E_4 \;\; \middle\vert{} \;\; \vec{q}_3 \oplus \vec{q}_4 = \vec{p}_\text{tot}
    \;\right\} \,,
    \label{eq:thresholds:dsr:Ef}
\end{equation}
with $\vec{p}_\text{tot} = \vec{p}_1 \oplus \vec{p}_2$ for a scattering. This minimisation can be performed in the laboratory frame by brute force, as done, for example, in \refsec{sec:examples:bwpp:dsr}. But this is a bit complicated --- unless one uses the relativity principle.

\medskip
In a consistent \gls{DSR} model, boosts act on a multi-particle system in such a way that the composed momentum, $p_\text{tot} = p_1 \oplus p_2$, transforms \emph{exactly} as the momentum of a single particle. This is what the coproduct of the boost generators guarantees in $\kappa$-Poincaré, at the expense of a ``back-reaction'' of the momentum of each particle on the boost acting on the other particle~\cite{gubitosi2013a}. Let $\mathcal{M}^2(p_\text{tot})$ denote the invariant mass function of the model:
\begin{equation}
    \mathcal{M}^2\!\left( E, \vec{p} \right) c^4 =
    \begin{cases}
        \left[ 2 E_\star \sinh\left( \dfrac{E}{2 E_\star} \right) \right]^2 - \exp\left( \dfrac{E}{E_\star} \right) p^2 c^2 & \text{($\kappa$-Poincaré, bicrossproduct basis)} \,, \\[12pt]
        \left( E^2 - p^2 c^2 \right) \left( 1 - \dfrac{E}{E_\star} \right)^{-2} & \text{(Magueijo-Smolin)} \,.
    \end{cases}
\end{equation}
On the mass shell, $\mathcal{M}^2$ simply returns the invariant mass parameter of each realisation, $\mathcal{M}^2(p) = \mathpzc{m}^2$ (\refsec{sec:qgPheno:dsr}), and it is related to the Casimir function of \refeq{eq:mdr:general} through $\mathcal{M}^2 c^4 = - \mathcal{C}$. From these equations, there are two immediate consequences. Firstly, $\mathcal{M}^2(p_1 \oplus p_2)$ is an invariant, exactly like the Mandelstam variable $s$ in \gls{SR}. Secondly, if $\mathcal{M}^2(p_\text{tot}) > 0$ and the deformed boosts act transitively on the mass shell (which is the case for the two realisations considered here; see the caveats at the end of this section), it is possible to boost to a frame in which the total spatial momentum vanishes; note that, unlike in \gls{LIV}, a \gls{CoM} frame now exists. In this frame, if monotonicity of the total energy (assumption~\ref{item:thresholdTheorems:LV:monotonicity}) is invoked, the final state with the lowest total energy is the one in which all products are at rest. The threshold condition is therefore a comparison between two invariants,
\begin{equation}
    \boxed{
        \mathcal{M}^2\!\left( p_1 \oplus p_2 \right) \ge \mathcal{M}^2\!\left( q_3^\text{rest} \oplus q_4^\text{rest} \right)
    } \,,
    \label{eq:thresholds:dsr:casimirThreshold}
\end{equation}
where $q_j^\text{rest} = (E_{0,j} / c, \vec{0})$, and $E_{0,j}$ is the rest energy of particle $j$. This is the \gls{DSR} counterpart of $s \ge s_\text{thr}$ (\refeq{eq:thresholds:SR:condition}), and it confirms the statement that, in a relativistic theory, a threshold condition must be a comparison between invariants~\cite{amelinocamelia2005b}.

\subsubsection{The relativity principle as a threshold theorem}
\label{sec:thresholds:dsr:theorem}

In \refsec{sec:thresholds:liv}, I had to write down a few theorems because of Lorentz-symmetry breaking, which forced me to abandon the usual \gls{CoM} reasoning. In \gls{DSR}, although additivity of (four-)momentum is lost due to non-trivial composition laws, the notion of a \gls{CoM} frame is regained, and the relativity principle becomes, itself, a theorem. Three of its consequences are particularly useful (and particularly unfortunate for phenomenologists).

\paragraph*{The effective mass is frozen.} In \gls{LIV}, the squared effective mass given by \refeq{eq:thresholds:effectiveMass} changes with momentum, because the momentum is measured with respect to the preferred frame. In \gls{DSR}, its role is played by the Casimir of the algebra ($\mathcal{M}^2$), which is the same for all observers. Therefore, decays are either allowed or forbidden, as in conventional \gls{SR}, and not momentum-dependent with thresholds, as in \gls{LIV}.

In this case, a particle can decay if, and only if, $\mathcal{M}^2(p_1) \ge \mathcal{M}^2(q_3^\text{rest} \oplus q_4^\text{rest})$. This rules out immediately processes like photon decay (\refsec{sec:examples:pd}), vacuum Cherenkov radiation (\refsec{sec:examples:vc}), among other processes --- which are some of the most constraining effects of \gls{LIV}. This was argued by \citet{amelinocamelia2005b} and mathematically confirmed by \citet{heyman2004a} for photon decay and vacuum Cherenkov radiation, for the realisations studied. This same argument can also be used to directly test \gls{DSR}: the observation of decays at high energies but not at lower energies could be used to rule out \gls{DSR} altogether~\cite{amelinocamelia2005b}.

\paragraph*{No amplification.} Since the zero momentum is the neutral element of $\oplus$, it follows that $\mathcal{M}^2(p \oplus 0) = \mathcal{M}^2(p)$. For two photons of energies $E$ and $\varepsilon$, this means that $\mathcal{M}^2(\gamma_E \oplus \gamma_\varepsilon)$ must vanish if one of the two energies is zero, so that it can only have the form
\begin{equation}
    \mathcal{M}^2\!\left( \gamma_E \oplus \gamma_\varepsilon \right) c^4 = 4 E \varepsilon \left[ 1 + \alpha_1 \dfrac{E}{E_\star} + \alpha_2 \dfrac{\varepsilon}{E_\star} + \dots \right] \,,
\end{equation}
where $\alpha_1$ and $\alpha_2$ are coefficients of order unity that depend on the model and on the ordering of the calculation. 


\paragraph*{No upper thresholds.} In both realisations of \gls{DSR} considered here, the Magueijo-Smolin and the $\kappa$-Poincaré, $\mathcal{M}^2(\gamma_E \oplus \gamma_\varepsilon)$ increases monotonically with the energy of the projectile ($E$) and of the target ($\varepsilon$), as long as $E \ll E_\star$. As a consequence, a channel cannot be closed by increasing the energy of the projectile. This is in line with the so-called ``golden rule'' of first-order relativistic deformations, a relation between the coefficients of the \gls{MDR} and those of the composition law, which \citet{carmona2012b} showed to be a necessary (but not sufficient) condition for preserving the relativity principle within this kinematical framework. When it holds, the large corrections responsible for the upper thresholds found in \gls{LIV} cancel out.

\medskip
These conclusions come with three caveats. Firstly, the ambiguity arising from the fact that the composition laws are not necessarily commutative (i.e., from the ordering of the momenta) is of the same order as the effects being sought. Therefore, at present, even the sign of the leading-order correction is model-dependent. Secondly, the shifts rely on identifying the actual energy ($E$) and momentum ($\vec{p}$) with what detectors actually measure. For the Magueijo-Smolin realisation, which is basically \gls{SR} written in non-linear variables, a different identification of energy and momentum would remove the threshold modification altogether~\cite{lukierski2003a, liberati2005a}. Thirdly, there is also an argument that requires boosting to a frame in which the relevant energies are small, which requires ordering the particles involved in the reaction; but this presupposes that the deformed boosts can actually do so. While this is true for the two realisations discussed here, I am not sure this statement can be generalised and, most importantly, I am not aware of a general proof\footnote{I think a model in which it fails would probably be in tension with the relativity principle itself.}. In any case, the rather robust (phenomenological) bottom line is that threshold anomalies are, first and foremost, probes of preferred-frame physics, and the strong threshold-based constraints on \gls{LIV} discussed in \refsec{sec:thresholds:examples} do not translate into constraints on \gls{DSR}, even if the two share the same \gls{MDR}.

\section{Thresholds in astroparticle propagation: examples}
\label{sec:thresholds:examples}

In this section, I apply the general threshold conditions of \refsec{sec:thresholds} to processes relevant for astroparticle propagation. The standard interactions and transport quantities have already been introduced in \refsec{sec:propagation}. Here I retain only the special-relativistic benchmarks needed to understand how thresholds are modified,  and concentrate on how much of the initial energy and momentum is transferred to the final state, which existing reaction channels acquire a threshold, which new channels open up, and the connection to observations.

For isotropic \gls{LIV}, I use \refeq{eq:thresholds:thresholdFull} and, whenever its minimisation remains valid, the perturbative condition of \refeq{eq:thresholds:pert:threshold} and its universal form given by \refeq{eq:thresholds:pert:universal}. For \gls{DSR}, I specify both the dispersion relation and the composition law, as required in \refsec{sec:thresholds:dsr}.

Throughout this section, I assume the projectile particle is ultrarelativistic and the target is a soft background with energy much smaller than that of the projectile ($\varepsilon \ll E$), using the approximations outlined in \refsec{sec:thresholdsComputation}. The coefficients of the \gls{MDR} are also assumed to obey
\begin{equation*} 
    \absVal{\chi_{a, n}} \left( \dfrac{pc}{E_\star} \right)^n \ll 1
\end{equation*}
for every particle $a$ involved in the reaction. Note, once again, that the value of this term with respect to the squared-mass term ($m_a^2 c^4$) need not be small.

\subsection{Breit-Wheeler pair production}
\label{sec:examples:bwpp}

Breit-Wheeler pair production ($\gamma + \gamma_\text{bg} \to e^+ + e^-$), described in \refsec{sec:propagation:interactions:gg}, is arguably the most important interaction channel for high-energy gamma rays propagating over cosmological distances. 

In the special-relativistic case, for a head-on collision, the threshold follows from the initial and final squared \gls{CoM} energies, $s_\text{i} = 4 E \varepsilon$ and $s_\text{thr} = 4 m_e^2 c^4$, or equivalently from \refeq{eq:thresholds:pert:threshold}, with $\Delta m^2 = 4 m_e^2$ and $\Delta\chi_n = 0$. The projectile must therefore have at least an energy
\begin{equation}
    E_\text{thr,SR} = \dfrac{m_e^2 c^4}{\varepsilon} \,,
    \label{eq:examples:bwpp:SR}
\end{equation}
This corresponds to approximately $260 \; \text{GeV}$ for $\varepsilon = 1 \; \text{eV}$ and $260 \; \text{TeV}$ for $\varepsilon = 1 \; \text{meV}$. These are monochromatic benchmarks; the background spectra and the calculation of the interaction rate are discussed in \refsec{sec:propagation:backgrounds} and \refsec{sec:propagation:interactionRate}.


\subsubsection[Isotropic LIV]{Breit-Wheeler pair production: Isotropic LIV}
\label{sec:examples:bwpp:liv}

I now revisit the threshold condition for Breit-Wheeler pair production in the presence of isotropic \gls{LIV}. For the initial state, the Mandelstam-like variable $\tilde{s}_\text{i}$ is given by \refeq{eq:thresholds:si}, which for head-on collisions ($\theta = \pi$, corollary~\ref{corollary:colinearityAntiparallel}) simplifies to
\begin{equation}
    \tilde{s}_\text{i} = \chi_{1,n} \left( \dfrac{p_1 c}{E_\star} \right)^n p_1^2 c^2 + 2 \varepsilon \left[ E_1\!\left( p_1 \right) + p_1 c \right] \simeq \chi_{1,n} \left( \dfrac{p_1 c}{E_\star} \right)^n p_1^2 c^2 + 4 \varepsilon p_1 c \,.
    \label{eq:examples:bwpp:si}
\end{equation}  
Now, the energy-momentum relation for the high-energy photon gives $E_1 \simeq p_1 c$, and the background soft photon is assumed to have energy $\varepsilon$. For the final state, whose momenta are parallel at the threshold (corollary~\ref{corollary:colinearityParallel}), let $y$ be the fraction of $p_\text{tot}$ carried by the electron, so that the positron carries $1 - y$. Then \refeq{eq:thresholds:generic:sf} becomes
\begin{equation}
    \tilde{s}_\text{f}\!\left( y; p_\text{tot} \right) \simeq \dfrac{m_e^2 c^4}{y \left( 1 - y \right)} + \left[ \chi_{e^-,n} y^{n + 1} + \chi_{e^+,n} \left( 1 - y \right)^{n + 1} \right] \left( \dfrac{p_\text{tot} c}{E_\star} \right)^n p_\text{tot}^2 c^2 \,.
    \label{eq:examples:bwpp:sf}
\end{equation}
This reaction is kinematically allowed if the initial-state kinematics has an $\tilde{s}_\text{i}$ that is greater than or equal to the minimum of $\tilde{s}_\text{f}$ for a fixed total momentum, over the allowed range of $y$ (\refeq{eq:thresholds:sf_generalThreshold}).

Therefore, using $p_\text{tot} \simeq p_1 \equiv p$ and writing $\chi_{\gamma,n} \equiv \chi_{1,n}$, the general threshold condition is
\begin{equation}
    4 \varepsilon p c \ge \min_{0 < y < 1}
    \Bigg\{
		\dfrac{m_e^2 c^4}{y \left( 1 - y \right)} + \left[ \chi_{e^-,n} y^{n + 1} + \chi_{e^+,n} \left( 1 - y \right)^{n + 1} - \chi_{\gamma,n} \right] \left( \dfrac{p c}{E_\star} \right)^n p^2 c^2
    \Bigg\} \,.
    \label{eq:examples:bwpp:threshold}
\end{equation}
This expression is valid for arbitrary \gls{LIV} coefficients for the photon, electron, and positron, within the ultrarelativistic and soft-target approximations. The threshold itself corresponds to equality. In general, the minimum must be found numerically, but for some special cases it can be solved analytically. 

Two cases can be derived from the general expression given by \refeq{eq:examples:bwpp:threshold}. The first is the case of symmetric outgoing particles, where the electron and positron have the same mass and the same \gls{LIV} coefficients. The second is the case of antisymmetric outgoing particles, where the electron and positron have opposite \gls{LIV} coefficients. 

If the electron and positron have the same mass $m_e$ and the same \gls{LIV} coefficients, $\chi_{e^-,n} = \chi_{e^+,n} = \chi_{e,n}$, then, by symmetry, $y = 1 / 2$ is a stationary configuration. If this value is indeed the global minimum of \refeq{eq:examples:bwpp:sf}, then the threshold condition is
\begin{equation}
    \tilde{s}_\text{f,thr}\!\left( p_\text{tot} \right) = 4 E_e^2\!\left( \dfrac{p_\text{tot}}{2} \right) - p_\text{tot}^2 c^2 = 4 m_e^2 c^4 + \dfrac{\chi_{e,n}}{2^n} \left( \dfrac{p_\text{tot} c}{E_\star} \right)^n p_\text{tot}^2 c^2 \,,
    \label{eq:examples:bwpp:symmetricExact}
\end{equation}
which, for a soft photon of energy $\varepsilon$, in the ultrarelativistic limit, gives
\begin{equation}
	4 \varepsilon p_1 c \simeq 4 m_e^2 c^4 + \left( \dfrac{\chi_{e,n}}{2^n} - \chi_{\gamma,n} \right) \left( \dfrac{p_1 c}{E_\star} \right)^n p_1^2 c^2 \,.
    \label{eq:examples:bwpp:symmetric}
\end{equation}
This is the perturbative condition of  \refeq{eq:thresholds:pert:threshold} and hence the universal condition of \refeq{eq:thresholds:pert:universal}, with $\Delta m^2 = 4 m_e^2$ (\refeq{eq:thresholds:pert:deltaM}), $y_\text{SR} = 1/2$ (\refeq{eq:thresholds:ySR}), and 
\begin{equation}
    \Delta\chi_n = \dfrac{\chi_{e,n}}{2^n} - \chi_{\gamma,n} \,.
    \label{eq:examples:bwpp:deltaChi}
\end{equation}
This symmetric configuration is a global minimum if $\chi_{e,n} \geq 0$. For sufficiently negative $\chi_{e,n}$, with $n \geq 1$, this configuration may become asymmetric (theorem~\ref{theorem:identicalParticles}), with a solution approaching that of the photon decay case, presented in \refsec{sec:examples:pd}.

Numerical results stemming from \refeq{eq:examples:bwpp:symmetric} can be instructive. Assuming $E_\star = E_\text{Pl}$, consider a subluminal photon with $\chi_{\gamma,1} = -1$ and Lorentz-invariant electrons ($\chi_{e,n} = 0$). Then, according to \refeq{eq:examples:bwpp:deltaChi}, $\Delta\chi_1 = 1$, and the $\delta_1$ parameter from \refeq{eq:thresholds:pert:delta} becomes
\begin{equation}
    \delta_1 = \dfrac{\left( E_\text{thr,SR} \right)^3}{4 m_e^2 c^4 \, E_\text{Pl}} = \dfrac{m_e^4 c^8}{4 \varepsilon^3 E_\text{Pl}} \approx 1.4 \times 10^{-6} \left( \dfrac{\varepsilon}{1 \; \text{eV}} \right)^{-3} \,.
\end{equation}
For \gls{EBL} photons with $\varepsilon \simeq 1 \; \text{eV}$, the lower threshold is practically unchanged, but an upper threshold appears at $\eta_+ \simeq \delta_1^{-1/2} \approx 850$, i.e., $E_\text{+} \approx 220 \; \text{TeV}$. For targets with energies below $\varepsilon_\text{c} \approx 20 \; \text{meV}$, which corresponds to $\delta_1 > \delta_{1,\text{c}} = 4/27$ (\refeq{eq:thresholds:pert:deltaCritical}), pair production is forbidden at all energies. In other words, a subluminal photon of this sort becomes blind to the whole \gls{CMB}, and only the more energetic part of the \gls{EBL} can still absorb it, within a finite window of photon energies. A similar argument can be applied to a superluminal photon with $\chi_{\gamma,1} = +1$. In this scenario, the sign of $\delta_1$ changes and the threshold energy decreases. For targets with energies much lower than $\sim 10 \; \text{meV}$ (for which $\absVal{\delta_1} = 1$), the threshold is basically fixed, approaching $E_{\ostar} \approx 23 \; \text{TeV}$, which is independent of $\varepsilon$ and coincides with the threshold for photon decay (see \refeq{eq:thresholds:decay:threshold}); above this energy, the photon can decay spontaneously (\refsec{sec:examples:pd}).

Kinematics, however, is only half of the story. The mean free path (or conversely, the interaction rate) also depends on the cross section, which must itself be modified consistently with the \glspl{MDR}. A first-principles derivation was presented by \citet{rubtsov2012a}. \citet{carmona2024b} compared several approximations used in the literature with an explicit calculation from a Lagrangian with a quadratic ($n = 2$) subluminal correction for photons. They found for the specific cases studied that the common practice of using the special-relativistic cross section with the modified kinematic variable underestimates the effect of \gls{LIV}, yielding bounds weaker by about $20$--$25\%$.

\begin{figure}[htb!]
    \centering
    \includegraphics[width=0.495\columnwidth]{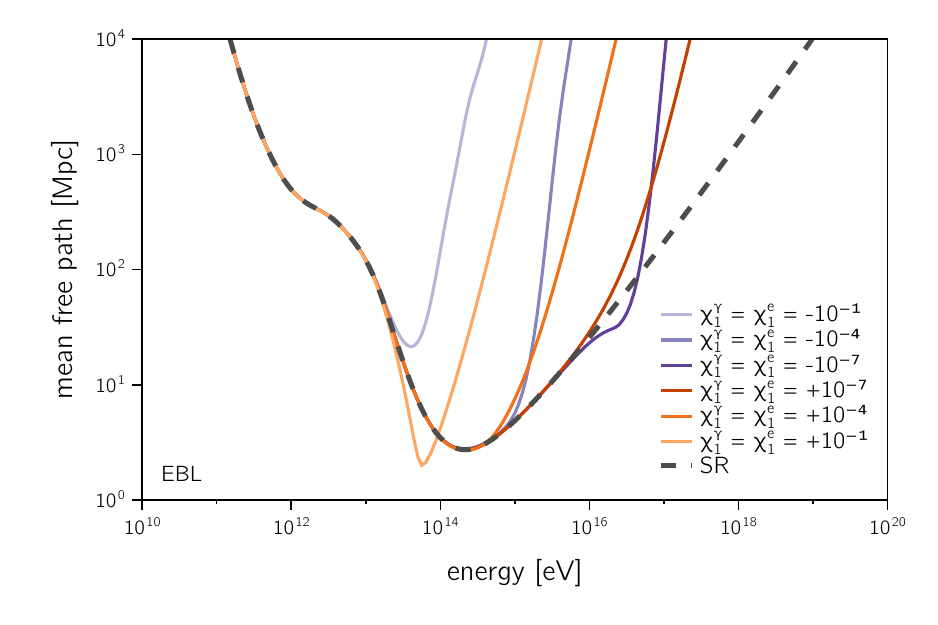}
    \includegraphics[width=0.495\columnwidth]{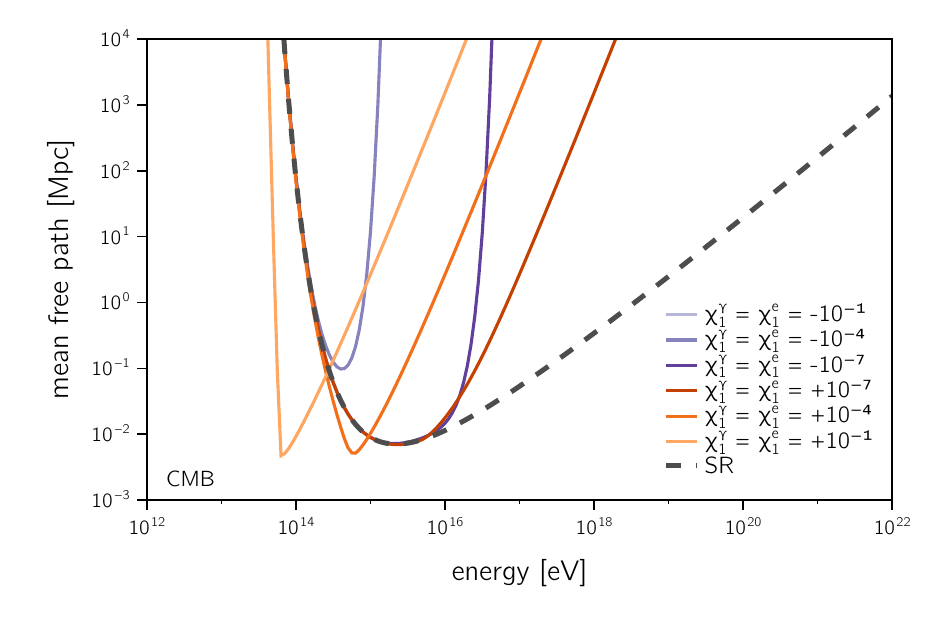}
    \includegraphics[width=0.495\columnwidth]{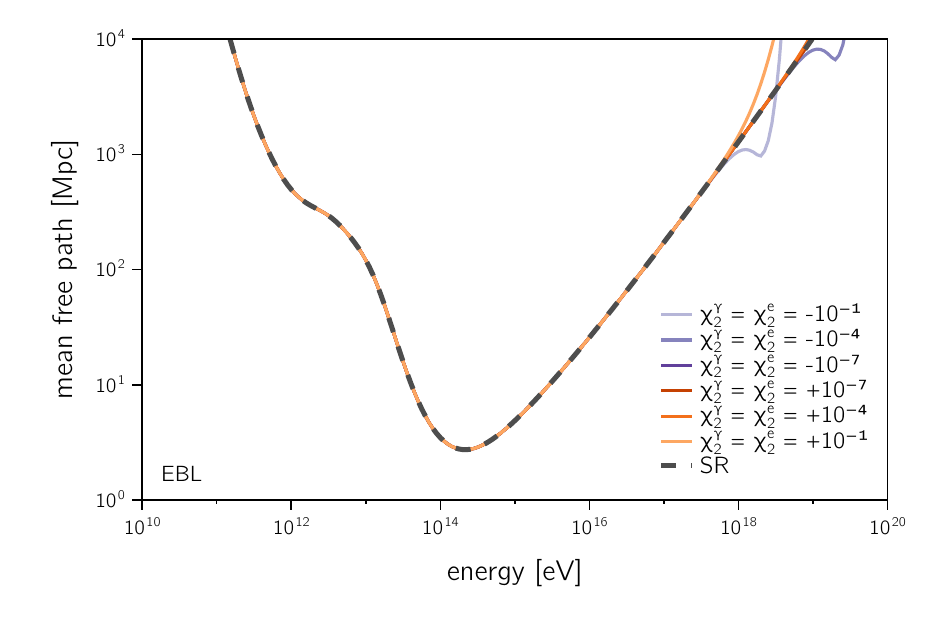}
    \includegraphics[width=0.495\columnwidth]{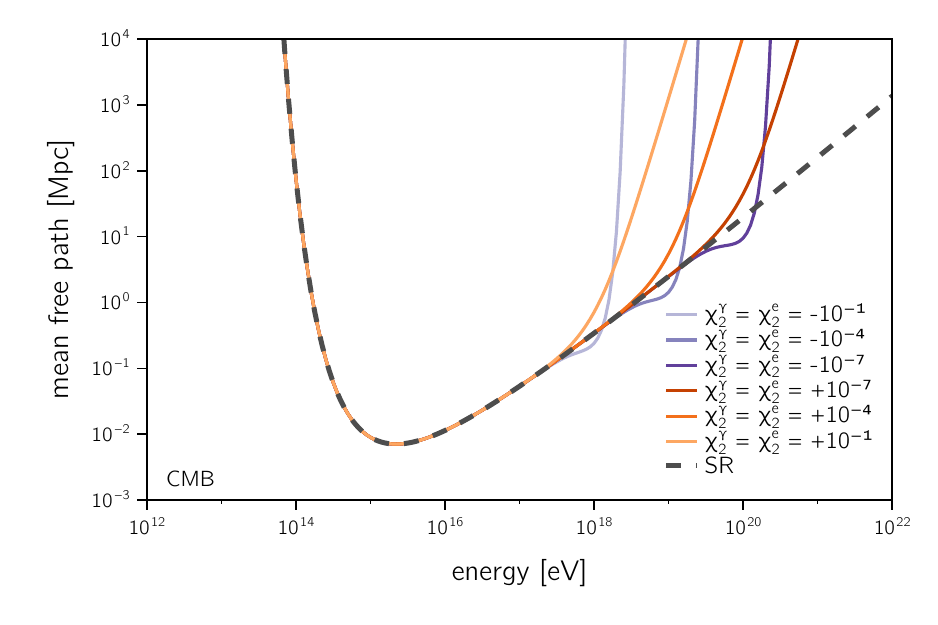}
    \caption{Mean free paths calculated at $z=0$ for pair production in the presence of isotropic \gls{LIV} of order $n = 1$ (upper row) and $n = 2$ (lower row), assuming universal \gls{LIV} coefficients (the same for electrons, positrons, and photons). The left panels show the mean free path for interactions with the \gls{EBL}, assuming the model from ref.~\cite{saldanalopez2021a}, while the right panels show the mean free path for interactions with the \gls{CMB}. Solid lines correspond to the \gls{LIV} scenarios indicated in the legend. The special-relativistic case is shown as a black dashed line. Figure adapted from ref.~\cite{alvesbatista2026a}.}
    \label{fig:examples:bwpp_LIV}
\end{figure}

An illustration of the effect of \gls{LIV} on the mean free path of high-energy gamma rays is shown in \reffig{fig:examples:bwpp_LIV}.

\medskip
Another case occurs when the electron and positron have opposite \gls{LIV} coefficients, i.e., $\chi_{e^-,n} = -\chi_{e^+,n} \equiv \chi_{e,n}$. In this case, \refeq{eq:examples:bwpp:sf} becomes
\begin{equation}
    \tilde{s}_\text{f}\!\left( y; p_\text{tot} \right) \simeq \dfrac{m_e^2 c^4}{y \left( 1 - y \right)} + \chi_{e,n} \left[ y^{n + 1} - \left( 1 - y \right)^{n + 1} \right] \dfrac{\left( p_\text{tot} c \right)^{n + 2}}{E_\star^n} \,.
\end{equation}
The \gls{LIV} term vanishes for $y = 1 / 2$, but now its derivative does not, so the minimum is generally asymmetric. 
If 
\begin{equation*}
    \dfrac{\left| \chi_{e,n} \right| \left( p_\text{tot} c \right)^{n + 2}}{E_\star^n} \ll m_e^2 c^4 \,,
\end{equation*}
the minimum remains close to the symmetric configuration, and the momentum fraction shifts by
\begin{equation}
    y_\text{thr} \simeq \dfrac{1}{2} - \dfrac{\left( n + 1 \right) \chi_{e,n}}{2^{n + 4} m_e^2 c^4} \left( \dfrac{p_\text{tot} c}{E_\star} \right)^n p_\text{tot}^2 c^2 \,.
\end{equation}
Note that this displacement affects the minimum only at second order, such that, at first order, the electron and positron \gls{LIV} contributions cancel, yielding a threshold
\begin{equation}
    4 \varepsilon p c \simeq 4 m_e^2 c^4 - \chi_{\gamma,n} \left( \dfrac{p c}{E_\star} \right)^n p^2 c^2 \,,
    \label{eq:examples:bwpp:oppositeChi}
\end{equation}
which, remarkably, does not depend on the electron and positron \gls{LIV} coefficients at first order in $\chi_{e,n}$, in the approximation used.  If $\chi_{\gamma,n} = 0$, the threshold remains unchanged regardless of how large the electron and positron \gls{LIV} coefficients are, as long as they are opposite. Nevertheless, corrections do enter at second order; since the displacement $\delta y$ lowers the minimum by an amount $\propto \chi_{e,n}^2$, the threshold is always slightly lowered.

The case of opposite \gls{LIV} coefficients is physically motivated. It arises in some \glspl{EFT} with \acrshort{CPT}-odd Lorentz-violating operators including dimension-five operators of the type introduced by \citet{myers2003a}, briefly discussed in \refsec{sec:qgPheno:nonMinimalSME}. These can yield different dispersion relations for electrons and positrons, with coefficients related by $\chi_{e^+,1} = - \chi_{e^-,1}$, for opposite helicities~\cite{jacobson2006a}. If the modifications are helicity-independent, this simplifies to $\chi_{e^+,1} = - \chi_{e^-,1}$.

In general, conservation of angular momentum restricts which combinations of helicity can be produced in a given configuration, depending on the helicities of the incoming photons. For helicity-independent coefficients, however, the electron and positron coefficients are opposite regardless.

\subsubsection[DSR]{Breit-Wheeler pair production: DSR}
\label{sec:examples:bwpp:dsr}

In \gls{DSR} the threshold cannot be determined from the \gls{MDR} alone, since the energy-momentum composition laws must also be considered. To illustrate this, I consider two realisations of \gls{DSR}.

\paragraph*{Magueijo-Smolin DSR.} In the Magueijo-Smolin realisation~\cite{magueijo2002a}, the \gls{MDR} is given by \refeq{eq:dsr:ms:mdr}, and the composition law is given by \refeq{eq:MS:compositionComplete}. The threshold calculation proceeds as in \gls{SR}, but using the auxiliary variables of \refeq{eq:dsr:ms:map}. For head-on collisions, the condition becomes
\begin{equation*}
    4 \, \mathcal{E} \, \mathcal{E}_\varepsilon \ge 4 \mathpzc{m}_e^2 c^4 \,,
\end{equation*}
where $\mathcal{E}$ and $\mathcal{E}_\varepsilon$ are the auxiliary energies (\refeq{eq:dsr:ms:map}) of the high-energy and of the background photon, respectively, and $\mathpzc{m}_e$ is the invariant mass parameter of the electron (\refsec{sec:qgPheno:dsr}), related to its measured rest energy, $m_e c^2$, by
\begin{equation*}
    \mathpzc{m}_e \equiv \dfrac{m_e}{1 - \dfrac{m_e c^2}{E_\star}} \,.
\end{equation*}
Note that photons obey the undeformed relations $\mathcal{E} = \absVal{\vec{\mathcal{P}}} c$ and $E = p c$ in this realisation.

Substituting \refeq{eq:dsr:ms:map}, the threshold condition in terms of the physical photon energies is
\begin{equation}
    \dfrac{E \varepsilon}{ \left( 1 - \dfrac{E}{E_\star} \right) \left( 1 - \dfrac{\varepsilon}{E_\star} \right)} \ge \mathpzc{m}_e^2 c^4
    \,.
    \label{eq:examples:bwpp:DSR2threshold}
\end{equation}
Therefore, the threshold energy is
\begin{equation}
    E_\text{thr} =
    \dfrac{\mathpzc{m}_e^2 c^4 \left( 1 - \dfrac{\varepsilon}{E_\star} \right)}{\varepsilon + \dfrac{\mathpzc{m}_e^2 c^4}{E_\star} \left( 1 - \dfrac{\varepsilon}{E_\star} \right)} \,.
\end{equation}
The special-relativistic result is recovered for $E_\star \rightarrow \infty$. Expanding to first order in $1 / E_\star$, and using $\varepsilon \ll m_e c^2 \ll E_\text{thr}$,
\begin{equation}
    E_\text{thr} \simeq \dfrac{m_e^2 c^4}{\varepsilon} \left[ 1 - \dfrac{m_e^2 c^4}{\varepsilon \, E_\star} + \mathcal{O}\left( \dfrac{m_e c^2}{E_\star} \right) \right] = E_\text{thr,SR} \left[ 1 - \dfrac{E_\text{thr,SR}}{E_\star} + \ldots \right] \,.
    \label{eq:thresholds:bwpp:DSR2firstOrder}
\end{equation}
It follows that the threshold is lowered, but only by a relatively small amount $\sim E_\text{thr,SR} / E_\star$. This is roughly $\sim 10^{-14}$ for pair production on the \gls{CMB} ($E_\text{thr,SR} \approx 260 \; \text{TeV}$). \gls{LIV}, by contrast, would lead to a relative shift with respect to the \gls{SR} case of $\delta_1 \sim (E_\text{thr,SR} / E_\star) (E_\text{thr,SR} / 2 m_e c^2)^2$ --- much larger than \gls{DSR}.

This example illustrates how the threshold can be modified even though the reaction is described by the usual special-relativistic conservation equations in the auxiliary variables. The physical composition laws are non-linear, and must be treated consistently with the deformed transformations.

\paragraph*{$\kappa$-Poincaré.} In the $\kappa$-Poincaré algebra and expressed in the bicrossproduct basis, the dispersion relation is given by \refeq{eq:dsr:kappa_bcp:mdr}, and the composition law by \refeq{eq:dsr:kappa_bcp:composition}. For Breit-Wheeler pair production, the conservation equations consequently become
\begin{equation}
    \begin{cases}
        E_1 + E_2 = E_3 + E_4 \,,\\[4pt]
        \vec{p}_1 + \exp\left( -\dfrac{E_1}{E_\star} \right)\vec{p}_2
        =
        \vec{p}_3 + \exp\left( -\dfrac{E_3}{E_\star} \right)\vec{p}_4 \,,
    \end{cases}
\end{equation}
for this particular ordering. These equations must be solved together with the dispersion relations. Since in this realisation the invariant mass parameter and the measured rest mass coincide up to corrections of order $(m c^2 / E_\star)^2$ (\refeq{eq:kappaPoincare:restEnergy}), I do not distinguish between $\mathpzc{m}$ and $m$ below.

Let me open this calculation to illustrate how the cancellation works. Consider a head-on, collinear configuration, with the high-energy photon of energy $E$ moving towards the background photon of energy $\varepsilon$. The electron and positron will move essentially parallel to the projectile. From \refeq{eq:dsr:kappa_bcp:casimir}, for a massless particle,
\begin{equation}
    p c = E_\star \left[ 1 - \exp\left( - \dfrac{E}{E_\star} \right) \right] \simeq E - \dfrac{E^2}{2 E_\star} \,,
\end{equation}
whereas for a massive one
\begin{equation}
    p c \simeq \left( E - \dfrac{m^2 c^4}{2 E} \right) \left( 1 - \dfrac{E}{2 E_\star} \right) \,.
\end{equation}
The total momentum of the initial state is
\begin{equation}
    p_\text{tot} = p_1 - \exp\left( - \dfrac{E}{E_\star} \right) p_2 \,,
\end{equation}
with $p_1 c \simeq E - E^2 / (2 E_\star)$. For a fixed total energy $E_\text{tot} = E + \varepsilon$, the largest total momentum that the pair can carry is obtained for $E_3 = E_4 = E_\text{tot} / 2$, and, to first order in $1 / E_\star$, it is
\begin{equation}
    p_\text{max} c \simeq E_\text{tot} - \dfrac{E_\text{tot}^2}{2 E_\star} - \dfrac{2 m_e^2 c^4}{E_\text{tot}} + \dfrac{m_e^2 c^4}{E_\star} \,.
\end{equation}
The reaction is possible if $p_\text{max} \geq p_\text{tot}$. The large terms of order $E^2 / E_\star$ appear on both sides and will cancel out due to the fact that the composition of two parallel massless momenta in this realisation is, itself, a massless momentum,
\begin{equation}
    p_1 c + \exp\left( - \dfrac{E_1}{E_\star} \right) p_2 c = E_\star \left[ 1 - \exp\left( - \dfrac{E_1 + E_2}{E_\star} \right) \right]  \,.
\end{equation}
What is left is
\begin{equation}
    2 \varepsilon - \dfrac{2 E \varepsilon}{E_\star} - \dfrac{2 m_e^2 c^4}{E} + \dfrac{m_e^2 c^4}{E_\star} \geq 0
    \quad \Longrightarrow \quad
    E_\text{thr} \simeq \dfrac{m_e^2 c^4}{\varepsilon} \left( 1 + \dfrac{E_\text{thr,SR}}{2 E_\star} \right) \,,
    \label{eq:thresholds:bwpp:kappaThreshold}
\end{equation}
where I used $m_e^2 c^4 \simeq E \varepsilon$ at the threshold. 

Had the target (low-energy) photon been written first in the composition law, the initial momentum would have been
\begin{equation}
    p_\text{tot} = -p_2 + \exp\left( - \dfrac{\varepsilon}{E_\star} \right) p_1 \,,
\end{equation}
and the threshold would have been
\begin{equation}
    E_\text{thr} \simeq \dfrac{m_e^2 c^4}{\varepsilon} \left( 1 - \dfrac{E_\text{thr,SR}}{2 E_\star} \right) \,.
    \label{eq:thresholds:bwpp:kappaThresholdReversed}
\end{equation}
Note that both expressions are consistent with the Casimir from \refeq{eq:dsr:kappa_bcp:casimir} and the composition law from \refeq{eq:dsr:kappa_bcp:composition}. 

Interestingly, in this realisation the leading high-energy correction to the Breit-Wheeler threshold cancels when both the \gls{MDR} and the composition law are taken into account. Consequently, in the soft-target approximation, the threshold remains, to leading order, the same as in \gls{SR}, even though the dispersion relations themselves are modified. The corrections are of order $E_\text{thr,SR} / E_\star$, as in the Magueijo-Smolin case, but with a sign that depends on the ordering of the composition law: swap the two  particles of the initial state when writing down the composition law, and the sign of the correction flips. This apparent ambiguity has no counterpart in \gls{SR} and not even in \gls{LIV}, and it is a consequence of the non-commutativity of the composition law due to the fact that $\oplus \neq +$. Since there is no obvious criterion to choose one particle ordering over the other when writing the composition law, a reasonable approach seems to be to take both orderings as equally probable, and to take the average of the two results when studying photon propagation, as done in refs.~\cite{carmona2022a, carmona2025a}. For further details, see, e.g., refs.~\cite{amelinocamelia2001d, amelinocamelia2005b}.

It is instructive to examine more closely what is the actual role played by the composition law. To first order, the \gls{MDR} of \refeq{eq:dsr:kappa_bcp:mdr} is the same for photons and electrons alike. Inserted into the \gls{LIV} formulae with additive conservation, it would correspond to universal coefficients $\chi_{\gamma,1} = \chi_{e,1} = 1$, i.e., $\Delta\chi_1 = -1/2$ in \refeq{eq:examples:bwpp:deltaChi}: photons would decay above $\approx 30 \; \text{TeV}$, and the threshold on a $1 \; \text{meV}$ target would drop from $\approx 260 \; \text{TeV}$ to $\approx 28 \; \text{TeV}$. However, the consistent $\kappa$-Poincaré kinematics gives, instead, no photon decay at all and a relative shift of the threshold of order $\sim 10^{-14}$ --- this means that the same \gls{MDR} leads to very different threshold modification.  A shortcut to the result of \refeq{eq:thresholds:bwpp:kappaThreshold}, which avoids having to perform the minimisation, is to compare the Casimir of the composed initial momentum with that of the products at rest, as explained in \refsec{sec:thresholds:dsr}. This results, to first order, in $4 E \varepsilon \left( 1 \mp E / 2 E_\star \right) \geq 4 m_e^2 c^4$, for the two orderings (see \refeq{eq:thresholds:dsr:casimirThreshold}).

\subsection{Inverse Compton scattering}
\label{sec:examples:ics}

Inverse Compton scattering, described in \refsec{sec:propagation:interactions:eg}, deserves special attention, not because it possesses an interesting threshold, but precisely because it does not --- and because the reason it does not is illuminating. In \gls{SR}, the final state consists of an electron and a photon. Its minimal \gls{CoM} energy is approached when the two are collinear and the outgoing photon is arbitrarily soft, so that the invariant energy of the pair approaches the rest energy of an electron: $s_\text{thr} = m_e^2 c^4$. The initial state, however, already contains an electron, so
\begin{equation}
    s_\text{i} = m_e^2 c^4 + 2 E \varepsilon \left( 1 - \beta\cos\theta \right) \; \geq \; m_e^2 c^4
\end{equation}
for any electron energy ($E$) and any background photon of energy $\varepsilon$. The threshold condition $s_\text{i} \geq s_\text{thr}$ is, therefore, always satisfied.

Both inverse Compton and pair production (together with pair annihilation) are governed by the same \gls{QED} amplitude and related by crossing --- the symmetry that exchanges an incoming particle for an outgoing antiparticle. While pair production must necessarily create two units of electron rest mass, $s_\text{thr} = 4 m_e^2 c^4$, inverse Compton scattering only has to provide an infinitesimally small amount of energy to an electron that is already there, exceeding the electron's rest mass. The two thresholds are thus two sides of one single relation, distinguished only by which particles are assigned to the initial and final states.

This is where Lorentz-symmetry breaking causes a dramatic conceptual disruption. The crossing symmetry, mentioned above, is actually a theorem of (Lorentz-invariant) field theory; it relies on the amplitudes for the scattering to occur (see \refsec{sec:basics:scattering}) being analytic functions of the Mandelstam variables. In the Lorentz-violating case, the crossing relation could hold, but there is no guarantee. Now, amplitudes may depend on other properties such as the contractions of the momenta with the background tensors, and crossing symmetry replaces an outgoing particle with four-momentum $q^\mu$ by an incoming antiparticle with four-momentum $-q^\mu$. For \acrshort{CPT}-odd operators, the antiparticle obeys a different \gls{MDR} (see discussion in \refsec{sec:qgPheno:nonMinimalSME}).

If one compares Breit-Wheeler pair production and inverse Compton scattering in a Lorentz-violating theory, one finds that the two processes are physically different, despite the crossing symmetry. Pair production can acquire an upper threshold and an asymmetric final-state configuration, as discussed in \refsec{sec:examples:bwpp}. Inverse Compton scattering, by contrast, remains kinematically allowed, as shown below (see \refsec{sec:examples:ics:liv}), but the range of accessible final states, in particular the maximum energy that can be transferred to the outgoing photon, can change. Depending on the \gls{LIV} coefficients of the electron and of the photon, the process can continuously transition towards spontaneous photon emission (vacuum Cherenkov radiation, \refsec{sec:examples:vc}).

\subsubsection[Isotropic LIV]{Inverse Compton scattering: Isotropic LIV}
\label{sec:examples:ics:liv}

The kinematics of inverse Compton in the presence of isotropic Lorentz violation can be analysed in a manner similar to Breit-Wheeler pair production.

From the theorems described in \refsec{sec:thresholds:LIV:theorems}, the threshold configuration occurs for a head-on collision (corollary~\ref{corollary:colinearityAntiparallel}), for which
\begin{equation}
    \tilde{s}_\text{i} \simeq m_e^2 c^4 + \chi_{e,n} \left( \dfrac{pc}{E_\star} \right)^n p^2 c^2 + 4 \varepsilon pc \,.
    \label{eq:thresholds:ics:si}
\end{equation}
Here, again, the contribution of the target photon is neglected, since its energy is assumed to be much smaller than that of the incoming electron. For the final state, if $y$ is the fraction of the total momentum carried by the electron and $1 - y$ the fraction carried by the photon, \refeq{eq:thresholds:generic:sf} becomes
\begin{equation}
    \tilde{s}_\text{f}\!\left(y;p_\text{tot}\right) \simeq \dfrac{m_e^2c^4}{y} + 
		\left[ 
			\chi_{e,n}y^{n+1} + \chi_{\gamma,n}(1-y)^{n+1} 
		\right] 
		\left( \dfrac{p_\text{tot}c}{E_\star} \right)^n p_\text{tot}^2 c^2 \,.
    \label{eq:thresholds:ics:sf}
\end{equation}
The final state now contains a massless particle. Therefore, for $y \rightarrow 1$, the energy of the outgoing photon can be made arbitrarily small, and the special-relativistic minimiser ($y_\text{SR} = 1$) lies on the boundary of the domain. In this case, the perturbative approach of \refsec{sec:thresholdsComputation} is no longer valid (see the discussion for a massless product after \refeq{eq:thresholds:pert:sf_thr}). In this limit, the final-state energy approaches that of a single electron. Consequently, there is no minimum incoming electron energy required for the reaction to occur. In particular, in the limit $y \rightarrow 1$, the outgoing photon becomes arbitrarily soft, and
\begin{equation}
    \tilde{s}_\text{f}(y\rightarrow1;p_\text{tot}) \simeq m_e^2c^4 + \chi_{e,n} \left( \dfrac{p_\text{tot} c}{E_\star} \right)^n p_\text{tot}^2 c^2 \,.
    \label{eq:thresholds:ics:softLimit}
\end{equation}
This is an important difference with respect to the \gls{SR} case: the minimum final-state quantity is no longer necessarily $m_e^2 c^4$. Depending on the sign of $\chi_{e,n}$, it may be smaller or larger than this value. 

Therefore, using $p_\text{tot} \simeq p$, the threshold condition becomes
\begin{equation}
        \begin{aligned}
            4\varepsilon pc \ge \inf_{0<y<1}
            \Bigg\{
                & m_e^2 c^4 \left( \dfrac{1 - y}{y} \right) \\
                & + \left[
					\chi_{e,n}(y^{n + 1} - 1) + \chi_{\gamma,n}(1 - y)^{n + 1}
                \right] \left( \dfrac{pc}{E_\star} \right)^n p^2 c^2
            \Bigg\}
        \end{aligned} \,.
    \label{eq:thresholds:ics:threshold}
\end{equation}

At first sight, this expression resembles the general Breit-Wheeler threshold condition (\refeq{eq:examples:bwpp:threshold}). However, there is an important distinction: as $y \rightarrow 1$, the right-hand side of \refeq{eq:thresholds:ics:threshold} approaches zero. Its infimum is thus never positive, within the approximations considered.

Since $\varepsilon > 0$, the inequality is always satisfied. So, even though $\tilde{s}_\text{i}$ may become smaller than $m_e^2 c^4$, the final-state minimum changes as well, and inverse Compton scattering remains kinematically allowed. If the infimum is strictly negative, the inequality is satisfied even for $\varepsilon \rightarrow 0$, meaning that the electron can then emit a photon even if no target is present --- precisely vacuum Cherenkov radiation (\refsec{sec:examples:vc}). Inverse Compton scattering and vacuum Cherenkov (see \refsec{sec:examples:vc}) radiation are, in this sense, related processes, with and without a target photon.

In fact, this result holds independently of the approximations used above. Because the same electron and photon appear in the initial and final states, the unchanged initial momenta are always a possible final-state configuration. Consequently, the initial-state energy cannot be smaller than the true minimum final-state energy if the total momentum is fixed. Nevertheless, not every final-state configuration is necessarily allowed, which may ultimately affect the fraction of the primary's energy transferred to the outgoing photon. 

\bigskip
In the context of astroparticle propagation, this means that inverse Compton scattering is always kinematically allowed, even in the presence of isotropic \gls{LIV}. But this does not imply that the effect leaves no imprints on the resulting photon spectra. In fact, these changes directly impact the interaction rate of electrons with background photons, such as those of the \gls{CMB}. To compute it, \refeq{eq:interactionRateIsotropicPhoton_s} must be generalised, since the relation between $s$ and the energies of the incoming particles, the flux factor, and the phase space are all modified. Nevertheless, it remains a standing challenge to compute the cross section in a Lorentz-violating theory (see, e.g., refs.~\cite{rubtsov2012a, carmona2024a}), and the interaction rate is often estimated using the \gls{SR} cross section, but with the modified kinematics.

\begin{figure}[htb!]
    \centering
    \includegraphics[width=0.495\columnwidth]{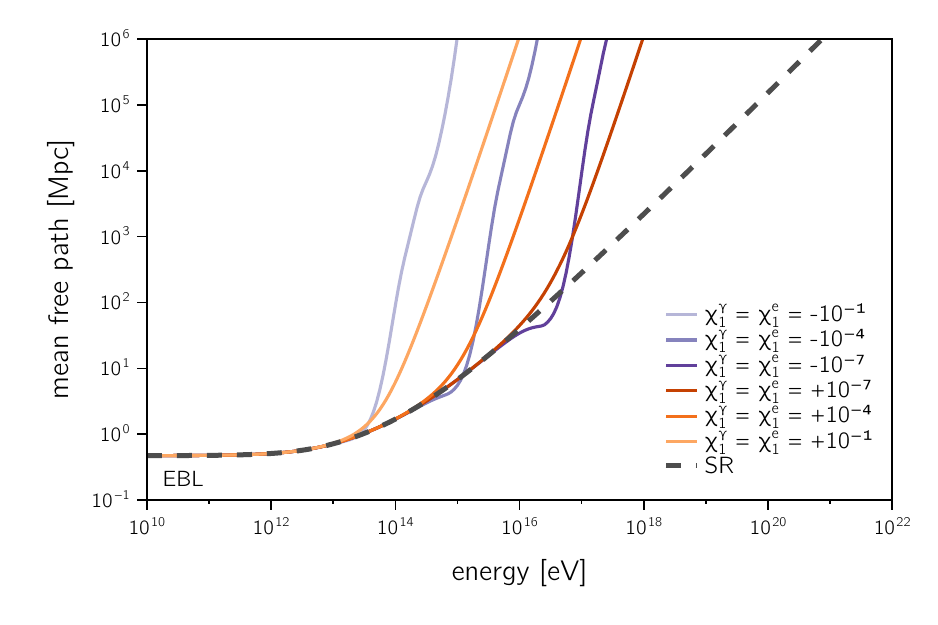}
    \includegraphics[width=0.495\columnwidth]{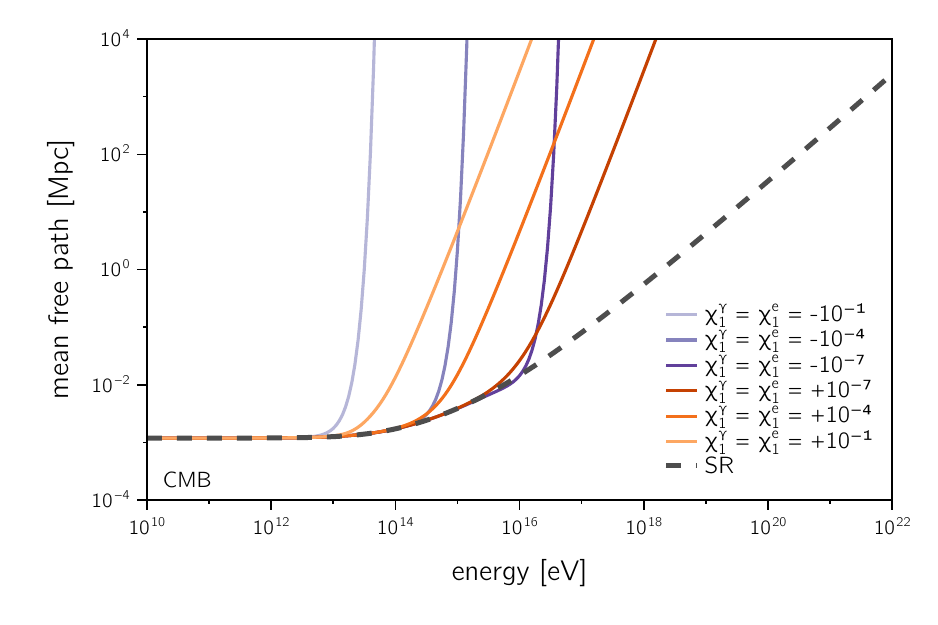}
    \includegraphics[width=0.495\columnwidth]{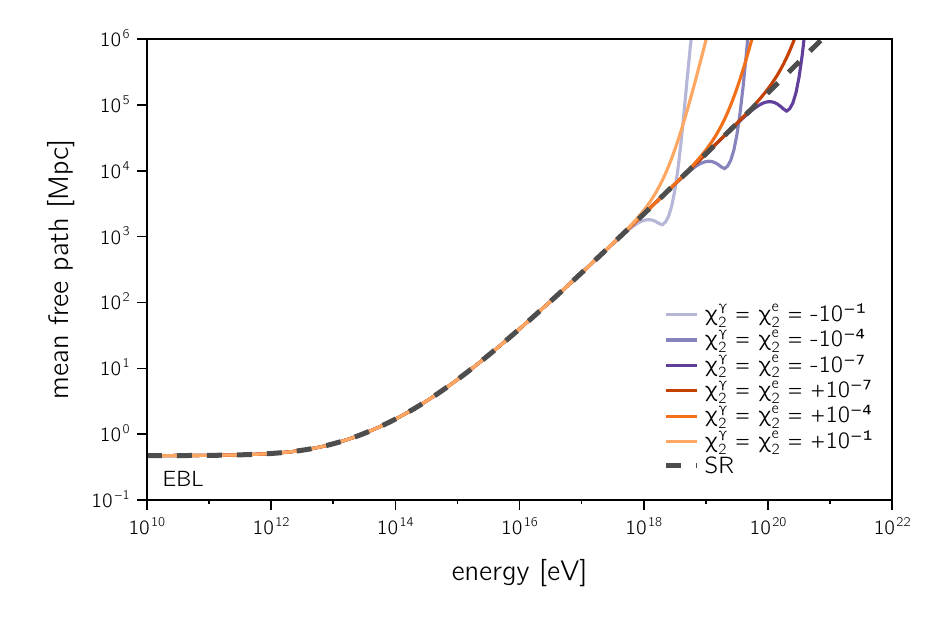}
    \includegraphics[width=0.495\columnwidth]{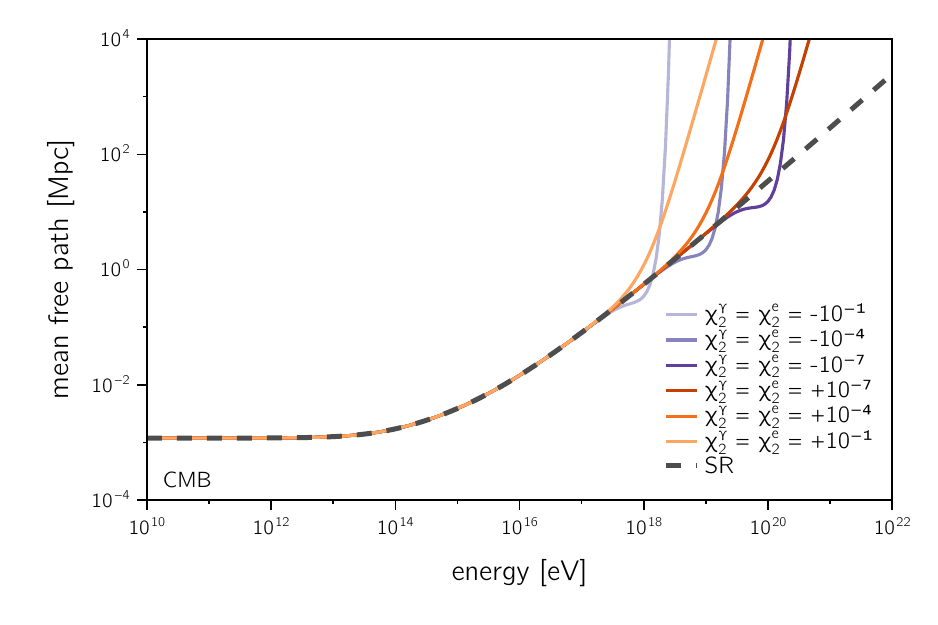}
    \caption{Mean free paths calculated at $z=0$ for inverse Compton scattering in the presence of isotropic \gls{LIV} of order $n = 1$ (upper row) and $n = 2$ (lower row), assuming universal \gls{LIV} coefficients (the same for electrons, positrons, and photons). The left panels show the mean free path for interactions with the \gls{EBL}, assuming the model from ref.~\cite{saldanalopez2021a}, while the right panels show the mean free path for interactions with the \gls{CMB}. Solid lines correspond to the \gls{LIV} scenarios indicated in the legend. The special-relativistic case is shown as a black dashed line. Figure adapted from ref.~\cite{alvesbatista2026a}.}
    \label{fig:examples:ics_LIV}
\end{figure}

An illustration of the impact of inverse Compton scattering in the presence of \gls{LIV} on the mean free path of high-energy electrons is shown in \reffig{fig:examples:ics_LIV}.

\subsubsection[DSR]{Inverse Compton scattering: DSR}
\label{sec:examples:ics:dsr}

In \gls{SR}, inverse Compton scattering has no threshold, because the electron that must appear in the final state is already present in the initial state. The question is whether this survives a deformation of the composition law. To answer this, the composition laws for energy and momentum must be considered in addition to the \glspl{MDR}, as done for Breit-Wheeler pair production (\refsec{sec:examples:bwpp:dsr}). 

Since the same species appear on both sides of the reaction, I will label them with subscripts `$i$' and `$f$' to distinguish the initial- and final-state particles. I label the four-momenta of the incoming electron and photon by $p_{e_\text{i}}$ and $p_{\gamma_\text{i}}$, and those of the outgoing electron and photon by $p_{e_\text{f}}$ and $p_{\gamma_\text{f}}$. The corresponding physical energies are $E_{e_\text{i}}$, $E_{\gamma_\text{i}} \equiv \varepsilon$, $E_{e_\text{f}}$, and $E_{\gamma_\text{f}}$, and the auxiliary energies (see \refeq{eq:dsr:ms:map}) are $\mathcal{E}_{e_\text{i}}$, $\mathcal{E}_{\gamma_\text{i}}$, $\mathcal{E}_{e_\text{f}}$, and $\mathcal{E}_{\gamma_\text{f}}$.

Already from the beginning, one result will hold regardless of the composition law. The configuration in which nothing happens, $p_{e_\text{f}} = p_{e_\text{i}}$ and $p_{\gamma_\text{f}} = p_{\gamma_\text{i}}$, trivially satisfies $p_{e_\text{i}} \oplus p_{\gamma_\text{i}} = p_{e_\text{f}} \oplus p_{\gamma_\text{f}}$, provided that both sides are composed in the same order. This example is instructive because scatterings with a tiny momentum transfer are close to this trivial configuration. Therefore, as in the Lorentz-violating case (\refsec{sec:examples:ics:liv}), inverse Compton scattering has no threshold in \gls{DSR}. What can change is the range of accessible final states, in particular the maximum energy of the scattered photon.

\paragraph*{Magueijo-Smolin DSR.} In this realisation, the auxiliary four-momenta obey the special-relativistic dispersion relation. The invariant of the initial state (\refsec{sec:thresholds:dsr:recipe}) can, therefore, be computed as in the case of \gls{SR}:
\begin{equation}
    \mathcal{M}^2\!\left( p_{e_\text{i}} \oplus p_{\gamma_\text{i}} \right) c^4
    = \left( \mathcal{E}_{e_\text{i}} + \mathcal{E}_{\gamma_\text{i}} \right)^2 - \left| \vec{\mathcal{P}}_{e_\text{i}} + \vec{\mathcal{P}}_{\gamma_\text{i}} \right|^2 c^2 
    = \mathpzc{m}_e^2 c^4 + 2 \, \mathcal{E}_{e_\text{i}} \, \mathcal{E}_{\gamma_\text{i}} \left( 1 - \beta_{e_\text{i}} \cos\theta_\text{i} \right) \,,
    \label{eq:examples:ics:dsr:Mi}
\end{equation}
where $\left| \vec{\mathcal{P}}_{\gamma_\text{i}} \right| c = \mathcal{E}_{\gamma_\text{i}}$ for the photon, $\mathpzc{m}_e$ is the invariant mass parameter of the electron defined in \refsec{sec:examples:bwpp:dsr}, and $\theta_\text{i}$ is the angle between the momenta of the incoming electron and photon ($\theta_\text{i} = \pi$ for a head-on collision). This is the same expression as in \gls{SR}, but with pseudo-energy and pseudo-momentum instead of the corresponding physical quantities. However, the angle and the velocity do not need replacement. The map of \refeq{eq:dsr:ms:map} rescales energy and momentum by the same factor, $(1 - E / E_\star)^{-1}$. Hence, auxiliary and physical momenta are parallel, $\theta_\text{i}$ is the same in both sets of variables, and the velocity entering \refeq{eq:examples:ics:dsr:Mi} is the physical one.

The auxiliary energy of the background photon ($\mathcal{E}_{\gamma_\text{i}}$) is the quantity denoted by $\mathcal{E}_\varepsilon$ in \refsec{sec:examples:bwpp:dsr}. For the \gls{CMB} and the \gls{EBL}, $\varepsilon / E_\star \lesssim 10^{-27} \ll 1$, so that
\begin{equation*}
    \mathcal{E}_{\gamma_\text{i}} \equiv \mathcal{E}_\varepsilon = \varepsilon \left( 1 - \dfrac{\varepsilon}{E_\star} \right)^{-1} \simeq \varepsilon
\end{equation*}
for all practical purposes. I use this from now on.

The same expression holds for the final state, with $\theta_\text{f}$ the angle between the outgoing electron and photon:
\begin{equation}
    \mathcal{M}^2\!\left( p_{e_\text{f}} \oplus p_{\gamma_\text{f}} \right) c^4 = \mathpzc{m}_e^2 c^4 + 2 \, \mathcal{E}_{e_\text{f}} \, \mathcal{E}_{\gamma_\text{f}} \left( 1 - \beta_{e_\text{f}} \cos\theta_\text{f} \right) \geq \mathpzc{m}_e^2 c^4 \,.
\end{equation}
As in \gls{SR}, the minimum is approached for an arbitrarily soft outgoing photon. Conservation of the auxiliary four-momenta implies that the two invariants are equal. This is possible because, for any $\varepsilon > 0$, the invariant of the initial state is strictly larger than $\mathpzc{m}_e^2$. In other words, the deformation does not preclude the occurrence of the reaction.

The maximum energy of the scattered photon follows from the same reasoning. In the auxiliary variables, the kinematics is that of \gls{SR}, so, for an ultrarelativistic electron in a head-on collision,
\begin{equation}
    \mathcal{E}_{\gamma_\text{f}}^{\max} \simeq \dfrac{4 \, \mathcal{E}_{e_\text{i}}^2 \, \varepsilon}{\mathpzc{m}_e^2 c^4 + 4 \, \mathcal{E}_{e_\text{i}} \, \varepsilon} \,.
\end{equation}
The physical endpoint of the reaction can be obtained by going back from the auxiliary to the physical variables, using the inverse map given by \refeq{eq:dsr:ms:mapInverse}:
\begin{equation}
    E_{\gamma_\text{f}}^{\max} = \mathcal{E}_{\gamma_\text{f}}^{\max} \left( 1 + \dfrac{\mathcal{E}_{\gamma_\text{f}}^{\max}}{E_\star} \right)^{-1} \,.
    \label{eq:examples:ics:dsr:endpoint}
\end{equation}
The \gls{SR} result is recovered for $E_\star \rightarrow \infty$. Note that the inverse map preserves the ordering of energies, and that no physical energy can exceed $E_\star$ in this realisation. Since $\mathcal{E}_{\gamma_\text{f}}^{\max} < \mathcal{E}_{e_\text{i}}$, the endpoint, therefore, always satisfies $E_{\gamma_\text{f}}^{\max} < E_{e_\text{i}} < E_\star$, as it should.

To first order in $E_{e_\text{i}} / E_\star$, with $\mathcal{E}_{e_\text{i}} \simeq E_{e_\text{i}} \left( 1 + E_{e_\text{i}} / E_\star \right)$ and $\mathpzc{m}_e \simeq m_e$, two regimes can be distinguished. In the Thomson regime ($4 E_{e_\text{i}} \varepsilon \ll m_e^2 c^4$), the electron loses only a small fraction of its energy, so that $\mathcal{E}_{e_\text{f}} \simeq \mathcal{E}_{e_\text{i}}$, and
\begin{equation}
    E_{\gamma_\text{f}}^{\max} \simeq \dfrac{4 E_{e_\text{i}}^2 \varepsilon}{m_e^2 c^4} \left( 1 + \dfrac{2 E_{e_\text{i}}}{E_\star} \right) \,.
\end{equation}
In the Klein-Nishina regime ($4 E_{e_\text{i}} \varepsilon \gg m_e^2 c^4$), on the other hand, the photon can carry away almost all of the energy away with it. The electron, however, has to retain some energy to ensure its existence, which is
\begin{equation}
    E_{e_\text{i}} - E_{\gamma_\text{f}}^{\max} \simeq \dfrac{m_e^2 c^4}{4 \varepsilon} \left( 1 - \dfrac{2 E_{e_\text{i}}}{E_\star} \right) \,.
\end{equation}

Therefore, in both cases the relative modification is of $\mathcal{O}\!\left(E_{e_\text{i}} / E_\star\right)$. For a $10 \; \text{TeV}$ electron and $E_\star = E_\text{Pl}$, this is $\sim 10^{-15}$. Unlike the isotropic \gls{LIV} case discussed in \refsec{sec:examples:ics:liv}, there is no amplification factor affecting the final observables, thus making the kinematic signatures of \gls{DSR} suppressed by the full Planck scale.

\paragraph*{$\kappa$-Poincaré.} The general argument at the beginning of this section guarantees that inverse Compton scattering is also allowed in the $\kappa$-Poincaré realisation, for either ordering of the composition. The endpoint, however, cannot be obtained with the shortcut used above. In the bicrossproduct basis, the auxiliary energy depends on both $E$ and $p$ (\refeq{eq:dsr:kappa_bcp:map}). Moreover, since the composition law is non-commutative, it cannot be additive in any set of variables. The maximum energy of the scattered photon must, therefore, be found by maximising $E_{\gamma_\text{f}}$ subject to the deformed conservation laws, with a specified ordering, as done for Breit-Wheeler pair production in \refsec{sec:examples:bwpp:dsr}.

\subsection{Photoproduction of pions}
\label{sec:examples:ppp}

One of the most important interactions for \glspl{CR} is the photoproduction of mesons, with pions being the dominant by-products. This process is explained in \refsec{sec:propagation:interactions:Ag}.

The minimum \gls{CoM} energy of the outgoing state corresponds to the proton (or neutron) and the pion produced at rest in the \gls{CoM} frame, that is, with parallel three-momenta ($\theta_\text{f} = 0$). Employing \refeq{eq:thresholds:SR:condition}, the threshold condition reads
\begin{equation}
    s_\text{thr} = \left( m_p c^2 + m_\pi c^2 \right)^2 \,,
\end{equation}
where $m_p$ and $m_\pi$ are the proton and pion masses, respectively. For an ultra-relativistic proton ($\beta \to 1$) colliding head-on ($\theta = \pi$) with a photon of energy $\varepsilon$, by invoking \refeq{eq:thresholds:SR:si_ultraRel} and setting $s_\text{i} = s_\text{thr}$, the threshold energy of the proton is
\begin{equation}
    E_\text{thr} = \dfrac{m_\pi \left( 2 m_p + m_\pi \right) c^4}{4 \, \varepsilon} \,.
    \label{eq:thresholds:SR:ppp:Ethr}
\end{equation}
Note that the proton rest mass term ($m_p^2 c^4$) has cancelled out with the final-state squared mass, leaving a threshold controlled by the pion mass and the target photon energy.

\subsubsection[Isotropic LIV]{Photoproduction of pions: Isotropic LIV}
\label{sec:examples:ppp:liv}

With \gls{LIV}, the initial state is given by \refeq{eq:thresholds:si}, which for a head-on collision reads
\begin{equation}
    \tilde{s}_\text{i} \simeq m_p^2 c^4 + \chi_{p,n} \left( \dfrac{pc}{E_\star} \right)^n p^2 c^2 + 4 \varepsilon p c \,,
\end{equation}
where $p$ is the proton momentum and $\chi_{p,n}$ its \gls{LIV} coefficient. As usual, the background photon is assumed to have very low energy and negligible \gls{LIV} effects. For the final state, \refeq{eq:thresholds:generic:sf}, with particle~3 being the outgoing nucleon $r$ (proton or neutron), carrying a fraction $y$ of the total momentum, and particle~4 the pion,
\begin{equation}
    \tilde{s}_\text{f}(y; p) \simeq \dfrac{m_r^2 c^4}{y} + \dfrac{m_\pi^2 c^4}{1 - y} + \left[ \chi_{r,n} y^{n + 1} + \chi_{\pi,n} (1 - y)^{n + 1} \right] \left( \dfrac{pc}{E_\star} \right)^n p^2 c^2 \,.
    \label{eq:thresholds:ppp:sf}
\end{equation}
Therefore, the exact minimisation within this expansion gives
\begin{equation}
    4 \varepsilon p c \geq \min_{0 < y < 1} \tilde{s}_\text{f}(y; p) - m_p^2 c^4 - \chi_{p,n} \left( \dfrac{pc}{E_\star} \right)^n p^2 c^2 \,.
    \label{eq:thresholds:ppp:threshold}
\end{equation}
If the final-state minimiser remains close to $y_\text{SR} = m_r / (m_r + m_\pi)$ (\refeq{eq:thresholds:ySR}), which is $0.874$ for a $p$-$\pi^0$ final state and $0.871$ in the case of $n$-$\pi^+$, the perturbative form of \refeq{eq:thresholds:pert:threshold} can be used:
\begin{equation}
    4 \varepsilon p c \simeq \left[ (m_r + m_\pi)^2 - m_p^2 \right] c^4 + \Delta\chi_n \, \left( \dfrac{pc}{E_\star} \right)^n p^2 c^2 \,,
    \label{eq:thresholds:ppp:pertThreshold}
\end{equation}
with
\begin{equation}
    \Delta\chi_n = \chi_{r,n} y_\text{SR}^{n + 1} + \chi_{\pi,n} (1 - y_\text{SR})^{n + 1} - \chi_{p,n} \,.
    \label{eq:thresholds:ppp:coefficient}
\end{equation}

\bigskip
The reader might now be wondering about the \gls{LIV} coefficients of the protons, neutrons, and pions. These are composite particles, and it is far from clear that the general phenomenological strategy of applying \glspl{MDR} to the processes, as we write them, is adequate. In fact, \gls{CR}-based constraints on \gls{LIV} are justifiably criticised for this reason (see, e.g., ref.~\cite{alvesbatista2026a}). In fact, the form of \refeq{eq:thresholds:ppp:coefficient} indicates that the exact coefficient of these composite particles matter.

There are a few possible roads to take, depending on the coefficients of the proton with respect to the neutron. A common approach is to assume universal hadronic coefficients, $\chi_{\pi,n} = \chi_{p,n} = \chi_{r,n} = \chi_n$, for all hadrons. Then 
\begin{equation}
    \Delta\chi_n = \chi_n \left[ y_\text{SR}^{n + 1} + (1 - y_\text{SR})^{n + 1} - 1 \right] \,.  
\end{equation}
Another common assumption employed, for example, by the Pierre Auger Collaboration~\cite{auger2022a}, is that $\chi_{\pi,n} = 2 \chi_n$  and $\chi_{X,n} = \chi_n / A_X^n$.

For $\Delta\chi_n > 0$, and provided that the minimiser remains sufficiently close to its special-relativistic value ($y_\text{SR}$), \refeq{eq:thresholds:ppp:pertThreshold} is of the universal form of \refeq{eq:thresholds:pert:universal} and the threshold is increased. 
Take, for instance, universal coefficients with $\chi_1 = -1$, for which $\Delta\chi_1 = 2 y_\text{SR} (1 - y_\text{SR})$. Consider a \gls{CMB} photon with $\varepsilon \sim 1 \; \text{meV}$. This gives $\delta_1 \sim 10^{14} \gg \delta_{1,\text{c}}$, according to \refeq{eq:thresholds:pert:deltaCritical}. In this case, the reaction would be forbidden at all energies, the \gls{GZK} suppression would not exist, and the universe would be transparent to \glspl{UHECR}.  

Strictly speaking, for such a large $\delta_1$, the minima are no longer close to $y_\text{SR}$. In this case, for example, it is so costly to produce a subluminal photon that the cheapest final state is one in which the pion carries only a tiny fraction of the momentum, $1 - y \approx m_\pi c^2 / \sqrt{2 \absVal{\chi_1} p^3 c^3 / E_\star}$. The full minimisation of \refeq{eq:thresholds:ppp:threshold} then gives $\tilde{s}_\text{f,thr} - \tilde{s}_\text{i} \approx 2 m_\pi c^2 \sqrt{2 \absVal{\chi_1} p^3 c^3 / E_\star} - 4 \varepsilon p c$; this grows as $p^{3/2}$ and is positive at all relevant energies, so that the conclusion remains unchanged.

For $\Delta\chi_n < 0$, the threshold is reduced, and for $\absVal{\delta_n} \gg 1$, it approaches the onset energy $E_{\ostar}$ (see \refeq{eq:onsetEnergy}, with $m^2$ and $\absVal{\chi_n}$ replaced by $\Delta m^2$ and $\absVal{\Delta\chi_n}$), independently of the value of $\varepsilon$; this follows from the decay threshold given by \refeq{eq:thresholds:decay:threshold}. Assuming $\chi_1 = +1$ for all particles involved in this process, this value is $E_{\ostar} \approx 2.5 \; \text{PeV}$ for the first-order case ($n = 1$). Above this energy, the reaction can proceed even in the absence of a target photon: spontaneous pion emission, $p \to p + \pi^0$ and $p \to n + \pi^+$, becomes allowed.

\subsubsection[DSR]{Photoproduction of pions: DSR}
\label{sec:examples:ppp:dsr}

\paragraph*{Magueijo-Smolin DSR.} The threshold for photoproduction of pions is essentially the \gls{SR} one, but written in terms of the auxiliary variables given by \refeq{eq:dsr:ms:map}, with all masses replaced by the corresponding auxiliary masses $\mathpzc{m}$:
\begin{equation}
    \mathpzc{m}_p^2 c^4 + 4 \, \mathcal{E} \, \mathcal{E}_\varepsilon \geq \left( \mathpzc{m}_r + \mathpzc{m}_\pi \right)^2 c^4\,,
\end{equation}
where $r$ denotes the outgoing nucleon. Using $\mathcal{E} \simeq E (1 + E / E_\star)$, the physical threshold is, to first order,
\begin{equation}
    E_\text{thr} \simeq E_\text{thr,SR} \left[ 1 - \dfrac{E_\text{thr,SR}}{E_\star} + \mathcal{O}\!\left( \dfrac{m_p c^2}{E_\star} \right) \right] \,.
\end{equation}
For $\varepsilon \sim 1 \; \text{meV}$, typical of the \gls{CMB}, the threshold value decreases, in agreement with the first-order results of ref.~\cite{heyman2004a}, but for $E_\star \sim E_\text{Pl}$ the effect remains unobservable due to the suppression by $E_\star$.

\paragraph*{$\kappa$-Poincaré.} The calculation for photoproduction of pions proceeds as in \refsec{sec:examples:bwpp}, using the dispersion relation for massive particles and a specified ordering. Using the strategy of comparing invariants (see \refsec{sec:thresholds:dsr}), it is possible to estimate the threshold for the interaction.  For an ultrarelativistic proton of energy $E \gg m_p c^2$ scattering off a soft background photon of energy $\varepsilon$, the Casimir given by \refeq{eq:dsr:kappa_bcp:casimir}, considering the appropriate composition law (\refeq{eq:dsr:kappa_bcp:composition}), is, to first order in $1 / E_\star$,
\begin{equation}
    \mathcal{M}^2\!\left( p_p \oplus p_\gamma \right) c^4 \simeq m_p^2 c^4 + 4 E \varepsilon \left( 1 \mp \dfrac{E}{2 E_\star} \right) \,,
    \label{eq:examples:ppp:kappaCasimir}
\end{equation}
where the upper sign corresponds to the proton being written first in the composition law, and the lower sign to the reverse ordering.
The terms of order $E^3 / E_\star$ contained in the dispersion relation of the proton, which corresponds to the term $\chi_{p,1} p^3 c^3 / E_\star$ of \refsec{sec:examples:ppp:liv}, have cancelled with the corresponding terms of the composition law. At the threshold, the nucleon and the pion are at rest in the \gls{CoM} frame, whose existence is guaranteed by the relativity principle (see discussion in \refsec{sec:thresholds:dsr}). The total Casimir of the composite system is then $\left( m_r + m_\pi \right)^2 c^4 + \mathcal{O}\!((m c^2 / E_\star)^2)$, since the rest energy of each particle, given by \refeq{eq:kappaPoincare:restEnergy}, differs from the usual expression ($m c^2$) only at second order. Therefore,
\begin{equation}
    E_\text{thr} \simeq E_\text{thr,SR} \left( 1 \pm \dfrac{E_\text{thr,SR}}{2 E_\star} \right) \,.
\end{equation}
For the \gls{GZK} effect, this is a relative shift $\sim 10^{-9}$, which is much less than that for \gls{LIV} ($\delta_1 \sim 10^{14}$ for the corresponding Lorentz-violating case of \refsec{sec:examples:ppp:liv}). Only corrections of relative order $E / E_\star$ survive, which is in agreement with ref.~\cite{amelinocamelia2005b}.

\subsection{Photodisintegration of nuclei}
\label{sec:examples:pdA}

For nuclei, the dominant loss process is photodisintegration, in which a background photon strips one or more nucleons from a nucleus $\nucleus{Z}{A}{X}$. 
In this subsection I will analyse the specific case of single-nucleon emission:
\begin{equation*}
    \nucleus{Z}{A}{X} + \gamma_\text{bg} \to \nucleus{Z'}{A'}{X'} + r \,,
\end{equation*}
wherein $r \in \{ p, n \}$ refers to a nucleon, either a proton or a neutron. The daughter element ($X'$) depends on whether $r$ is a proton or a neutron: if $r$ is a proton, $\nucleus{Z'}{A'}{X'} = \nucleus{Z-1}{A-1}{X'}$; if $r$ is a neutron, $\nucleus{Z'}{A'}{X'} = \nucleus{Z}{A-1}{X'}$.

Here, unlike in the previously studied processes, it makes sense to work in a frame that is neither the laboratory frame nor the \gls{CoM} frame, but rather the \acrfull{NRF}. Since the nucleus is rather heavy, the \gls{CoM} frame is very close to the \gls{NRF}, and recoil effects are small. Note that the \gls{NRF} is a convenient frame for this type of analysis because nuclear excitation energies and cross sections are usually tabulated in this frame.

\medskip
In \gls{SR}, the one-nucleon channel becomes kinematically viable for \gls{NRF} photon energies ($\varepsilon'$) above
\begin{equation}
    \varepsilon'_\text{thr} = \dfrac{\left[ (m_Y + m_r)^2 - m_X^2 \right] c^2}{2 m_X} = Q + \dfrac{Q^2}{2 m_X c^2} \,,
    \label{eq:examples:pd:restThreshold}
\end{equation}
where 
\begin{equation}
    Q \equiv (m_{X'} + m_r - m_X) c^2
\end{equation}
is the energy required to strip a nucleon off the nucleus. The small term $Q^2 / (2 m_X c^2)$ is the recoil energy that the nucleus must take to conserve momentum. For $\nucleus{26}{56}{Fe}$, $Q \approx 11.2 \; \text{MeV}$ for neutron emission and $Q \approx 10.2 \; \text{MeV}$ for proton emission. The same threshold follows from \refeq{eq:thresholdCondition}: for $E_X \simeq p_X c$ and a head-on photon,
\begin{equation}
    4 \varepsilon E_X \simeq \left[ (m_{X'} + m_r)^2 - m_X^2 \right] c^4 \simeq 2 m_X c^2 \, Q \,,
    \label{eq:examples:pd:SRthreshold}
\end{equation}
so that 
\begin{equation}
    E_\text{thr} \simeq \dfrac{m_X c^2 Q}{2 \varepsilon} \,,   
\end{equation}
which is essentially $E_\text{thr} \sim 10^{20} \; \text{eV}$ for neutron emission by an iron nucleus on a photon background with $\varepsilon = 1 \; \text{meV}$ (see also \reffig{fig:mfp:Ag}). The energetic cost of this reaction is now set by the binding of the nucleus.

\subsubsection[Isotropic LIV]{Photodisintegration: Isotropic LIV}
\label{sec:examples:pdA:liv}

In a preferred-frame \gls{LIV} scenario, it is not possible to simply perform the calculation in the usual (and convenient) \gls{NRF}, since there is no longer a Lorentz transformation relating the laboratory to the rest frame of the nucleus. The procedure is then to identify the preferred frame where the \gls{MDR} is defined, and to compute the threshold condition in that frame. To this end, \refeq{eq:thresholds:si} and \refeq{eq:thresholds:generic:sf} can be applied directly. Their combination yields
\begin{equation}
    \begin{split}
        4 \varepsilon p_X c \geq \min_{0 < y < 1} \left\{ \dfrac{m_{X'}^2 c^4}{y} + \dfrac{m_r^2 c^4}{1 - y} + \left[ \chi_{X',n} y^{n + 1} + \chi_{r,n} (1 - y)^{n + 1} \right]  \left( \dfrac{p_X c}{E_\star} \right)^n p_X^2 c^2 \right\} \\ 
        - m_X^2 c^4 - \chi_{X,n} \left( \dfrac{p_X c}{E_\star} \right)^n p_X^2 c^2 \,,
    \end{split}
    \label{eq:pd:LIVthreshold}
\end{equation}
where $y$ is the fraction of the momentum carried by the daughter nucleus. If the minimiser remains close to $y_\text{SR} = m_{X'} / (m_{X'} + m_r)$ (\refeq{eq:thresholds:ySR}), the first-order approximation of \refeq{eq:thresholds:pert:threshold} becomes
\begin{equation}
    4 \varepsilon p_X c \geq \left[ (m_{X'} + m_r)^2 - m_X^2 \right] c^4 + \left[ \chi_{X',n} \, y_\text{SR}^{n + 1} + \chi_{r,n} (1 - y_\text{SR})^{n + 1} - \chi_{X,n} \right] \left( \dfrac{p_X c}{E_\star} \right)^n p_X^2 c^2 \,.
    \label{eq:pd:LIVpert}
\end{equation}
So far, the parent, daughter, and nucleon coefficients have been kept independent. A relation between them requires an additional model of how nuclear \gls{LIV} follows from the constituent particles (if it does at all), as discussed by \citet{saveliev2011a}.

Suppose, first, that only the parent is affected ($\chi_{X',n} = \chi_{r,n} = 0$). For iron with $\varepsilon = 1 \; \text{meV}$ and $\chi_{X,1} = -1$, the parameter of the universal form is $\delta_1 \approx 2 \times 10^{15}$, so that photodisintegration on the \gls{CMB} would be forbidden. However, this assignment makes little physical sense: the parent, the daughter, and the free nucleon are made of the same nucleons, and a model in which the nucleons feel \gls{LIV} only while they belong to the parent is, a priori, hardly justifiable.

\paragraph*{The superposition model.} A natural alternative is to assume that the energy and momentum of a nucleus are, to a good approximation, the sums of those of its constituents~\cite{saveliev2011a}. A nucleus of mass number $A$ and momentum $p$ is then a combination of $A$ nucleons, each with momentum $p / A$, and its \gls{LIV} term is essentially the \gls{LIV} term for individual nucleons times the number of nucleons composing the nucleus ($A$). Since $\tilde{s} \simeq 2 p c \, (E - p c)$, this corresponds to
\begin{equation}
    \chi_{X,n} = \dfrac{\chi_{r,n}}{A_X^n}
    \label{eq:pd:superposition}
\end{equation}
for a nucleus $X$ of mass number $A_X$, with $\chi_{r,n}$ the coefficient of a single nucleon (for $n = 2$, this is the prescription $\eta_A = \eta / A^2$ of ref.~\cite{saveliev2011a}; it is also the one adopted in ref.~\cite{auger2022a}). The free nucleon then has $\chi_{r,n}$, and the daughter $\chi_{X',n} = \chi_{r,n} / (A - 1)^n$, with $A \equiv A_X$. Inserting these into the curly braces of \refeq{eq:pd:LIVthreshold}, 
the Lorentz-violating part of the condition reads
\begin{equation}
    f_\text{LIV}(y) = \chi_{r,n} \, \left( \dfrac{p_X c}{E_\star} \right)^n p_X^2 c^2 \, g_n(y) \,, 
\end{equation}
where
\begin{equation}
    g_n(y) \equiv \dfrac{y^{n + 1}}{(A - 1)^n} + (1 - y)^{n + 1} - \dfrac{1}{A^n} \,.
\end{equation}
At $y_0 = (A - 1) / A$, both $g_n$ and its derivative are zero. This is simple to interpret: in this configuration, every nucleon carries a momentum $p / A$ before and after the reaction, so that the Lorentz-violating energy of the collection of nucleons identified as a nucleus is the same whether or not one nucleon has been stripped off the nucleus. Moreover, $g_n$ is convex, meaning that $y_0$ is the global minimum of $g_n$, with $g_n(y_0) = 0$. Had the nuclei been bound by nothing, $y_\text{SR}$ would coincide with $y_0$ and the threshold would be exactly the same as in \gls{SR}. But the binding makes the daughter nuclei slightly lighter than $(A - 1) m_r$, thus implying that $y_\text{SR}$ differs from $y_0$ only by $\sim E_{\text{b},Y} / (A m_X c^2)$, where $E_{\text{b},Y}$ is the binding energy of the daughter nucleus. 

\paragraph*{Superluminal nucleons ($\chi_{r,n} > 0$).} Since $f_\text{LIV} \geq 0$, the minimum in \refeq{eq:pd:LIVthreshold} cannot be smaller than in \gls{SR}. For $f_\text{LIV}(y_0) = 0$, it cannot be larger than its value at $y_0$. Therefore, for any momentum and any positive $\chi_{r,n}$,
\begin{equation}
    \Delta m^2 c^4 \leq \Delta m^2_\text{LIV}(p_X) \, c^4 \leq \Delta m^2 c^4 + \dfrac{\left[ m_Y - (A - 1) m_r \right]^2 c^4}{A - 1} \,,
    \label{eq:thresholds:pdn:bindingBound}
\end{equation}    
where $\Delta m^2_\text{LIV}$ denotes the right-hand side of \refeq{eq:pd:LIVthreshold}. The last term can be understood as the (special-relativistic) cost of forcing the products into the configuration $y_0$.

\paragraph*{Subluminal nucleons ($\chi_{r,n} < 0$).} Now $f_\text{LIV} \leq 0$, with a maximum at $y_0$. The comoving composite system (theorem~\ref{theorem:comotion}) is no longer the cheapest way of carrying the momentum. The physical reason is that the dispersion relation of a subluminal nucleon becomes concave at high momenta (i.e., assumption \ref{item:thresholdTheorems:LV:convexity} fails), and for a concave $E(p)$ the optimal configuration is found if the momentum is concentrated in a few particles. Above a critical energy, the nucleus can spontaneously release a fast nucleon, without the need for any target photon --- which by now is clear to the reader as the analogue of vacuum Cherenkov radiation, but for a nucleus-photon interaction instead of inverse Compton scattering.
Solving \refeq{eq:pd:LIVthreshold} with $\varepsilon = 0$ for neutron emission from iron with $\chi_{r,n} = -1$ gives $p_\text{thr} c \sim 50 \; \text{PeV}$ for $n = 1$ ($p_\text{thr} c \simeq 40 \; \text{EeV}$ for $n = 2$). The final state is thus strikingly different from the \gls{SR} result: at the threshold, the neutron carries half of the total momentum for $n = 1$ (and about two thirds for $n = 2$), rather than the $\sim 2\%$ of $y_\text{SR}$. Indeed, a closer inspection reveals that the daughter nucleus and the neutron do have the same group velocity in this configuration, as theorem~\ref{theorem:comotion} demands: the nucleus is slowed down by its mass, the neutron by its subluminal \gls{LIV} term, and the two effects balance each other. For $n = 2$, the threshold coincides with $40 \; \text{EeV}$, translating into the observational bound of \citet{saveliev2011a}: $\chi_{2} \gtrsim -1$ for an energy scale equal to the Planck energy.

\begin{figure}
    \centering
    \includegraphics[width=0.495\columnwidth]{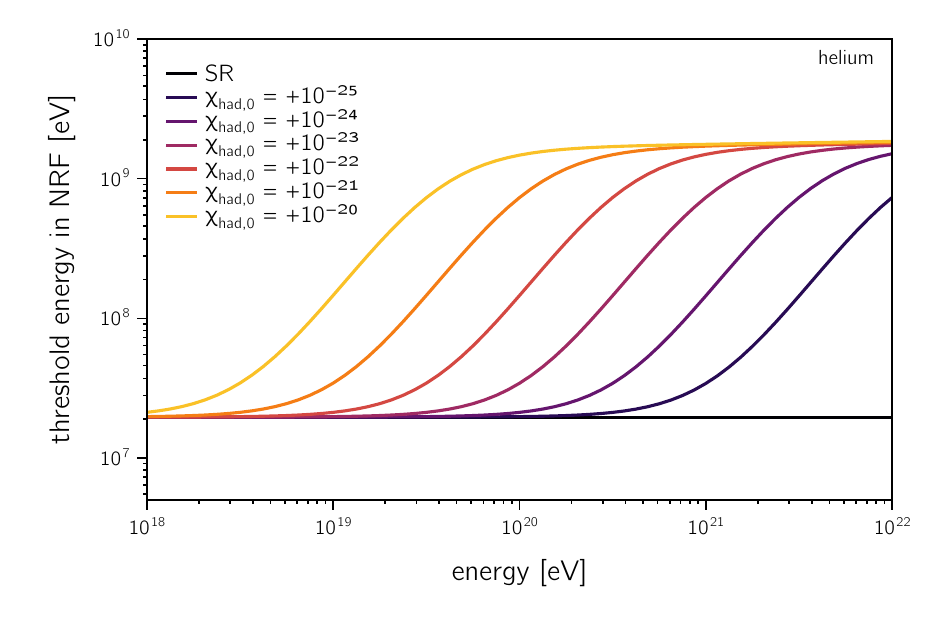}
    \includegraphics[width=0.495\columnwidth]{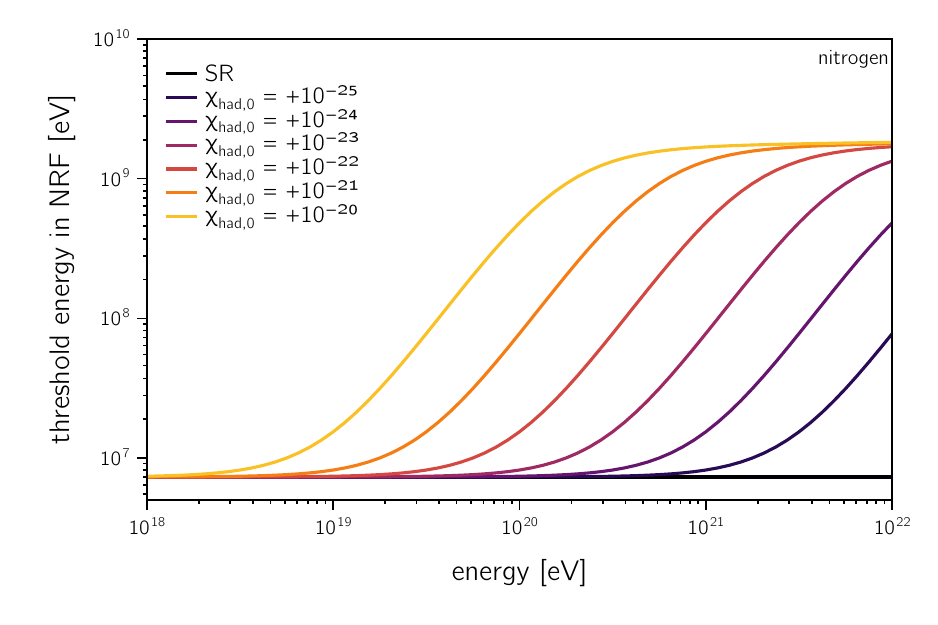}
    \caption{Threshold energy for photodisintegration of helium (left) and nitrogen (right) nuclei, in the \gls{NRF}, as a function of the \gls{LIV} coefficient, for the case $n=0$. The special-relativistic case is represented by the black line.}
    \label{fig:pd:thresholds}
\end{figure}

\smallskip
The Pierre Auger Collaboration~\cite{auger2022a} derived bounds on \gls{LIV} for the case $n=0$, assuming that the coefficients follow a superposition model for a nucleus $\nucleus{A}{Z}{X}$, with $\chi_{\text{had},n} \equiv \chi_{r,n} = \chi_{\pi,n} / 2 = A^n \chi_{X,n}$. The impact of \gls{LIV} on the threshold energies of the background photons are shown in \reffig{fig:pd:thresholds} for helium and nitrogen nuclei. 

Two further remarks are in order. First, the robustness of the threshold does not imply that the rate is unaffected. The rate depends on how the \gls{GDR} cross section, which is a function of the \gls{NRF} photon energy in \gls{SR}, is evaluated for a nucleus that moves with respect to the preferred frame; with the prescription of ref.~\cite{saveliev2011a}, the mean free path changes by at least an order of magnitude at the highest energies. Second, the superposition model is just a model. The relation between the coefficients of a composite system and those of its constituents depends on how the binding interactions themselves violate Lorentz symmetry, and different assumptions lead to different conclusions; see, e.g., refs.~\cite{alvesbatista2026a, auger2022a} and the discussion in \refsec{sec:discussion}. For multinucleon channels, the minimisation must be extended to all outgoing momentum fractions.

\subsubsection[DSR]{Photodisintegration: DSR}
\label{sec:examples:pdA:dsr}

In \gls{DSR}, the calculation can proceed normally in the \gls{NRF}, because the relativity principle guarantees that the nucleus rest frame is as good as any other. 


At this stage, rather than presenting results specific to \gls{DSR}, it is worth going back one step and trying to understand the physical meaning of what is being done. A feature of many formulations of \gls{DSR} is that energy and momentum obey a non-linear composition law. Applied to a nucleus $\nucleus{Z}{A}{X}$ containing $A$ nucleons, the situation would become messy because it would not be clear if the composition should be applied to the nucleons or to the nucleus as a whole. For instance, for a nucleus $\nucleus{Z}{A}{X}$ containing $A$ nucleons, one might be tempted to write
\begin{equation}
    p_X^\mu = \left( p_1 \oplus p_2 \oplus \dots \oplus p_A \right)^\mu \,.
\end{equation}
Blindly apply this prescription to a large nucleus and the deformation terms which are normally suppressed by $E / E_\star$ could combine in non-trivial ways, potentially becoming extremely large. This is the so-called \emph{soccer-ball problem}~\cite{hossenfelder2007a, hossenfelder2014a}, which I revisit in \refsec{sec:discussion}. 

It suffices to say that there have been several attempts to solve this ``problem'', including, for instance, an effective deformation scale that grows with the number of constituents~\cite{girelli2005a, amelinocamelia2011a}. For a nucleus, this would suggest $E_{\star,A} \sim A E_\star$, which, for a deformation of order $n$, corresponds to something like
\begin{equation}
    \chi_{X,n} \sim \dfrac{\chi_{r,n}}{A^n} \,,
\end{equation}
where approximately equal contributions from protons and neutrons are assumed. This resembles the prescription adopted for \gls{LIV} in \refeq{eq:pd:superposition}, but it is not at all a general prediction of \gls{DSR}. In fact, some approaches distinguish the non-linear composition law governing interactions from the physical total momentum of a composite system, which does not necessarily need to obey the same law~\cite{amelinocamelia2017c, carmona2023a}.

\subsection{Photon decay}
\label{sec:examples:pd}

In Lorentz-violating theories, photons can decay into an electron-positron pair,
\begin{equation}
    \gamma \to e^- + e^+ \,,
\end{equation}
depending on the value of $\chi_{\gamma, n}$. As already hinted in the discussion in \refsec{sec:examples:bwpp}, this process can be treated similarly to the Breit-Wheeler process, but with the target photon removed. From \refeq{eq:thresholds:decay:si}, with $m_\gamma = 0$, the initial state has
\begin{equation}
    \tilde{s}_\text{i} = \tilde{m}_{\gamma}^2 c^4 = \chi_{\gamma, n} \left( \dfrac{p c}{E_\star} \right)^{n} p^2 c^2 \,,
    \label{eq:gdec:si}
\end{equation}
where $p$ is the momentum of the decaying photon and $\tilde{m}_{\gamma}$ its effective mass (\refeq{eq:thresholds:effectiveMass}).

The superluminal example presented in \refsec{sec:examples:bwpp:liv} contains the foundations for treating photon decay. For $\delta_n < 0$, the (perturbative) universal condition, $\eta + \absVal{\delta_n} \eta^{n + 2} \geq 1$, has just one root, which separates two regimes:
\begin{equation}
    \eta_- \simeq
    \begin{cases}
        1 - \absVal{\delta_n} & \text{for } \; \absVal{\delta_n} \ll 1 \,, \\[6pt]
        \absVal{\delta_n}^{-\tfrac{1}{n + 2}} \left[ 1 - \dfrac{\absVal{\delta_n}^{-\tfrac{1}{n + 2}}}{n + 2} \right] & \text{for } \; \absVal{\delta_n} \gg 1 \,.
    \end{cases}
    \label{eq:examples:bwpp:transition}
\end{equation}
The second line reads
\begin{equation*}
    p_- \simeq p_\text{dec} \left[ 1 - \dfrac{4 \varepsilon \, p_\text{dec} c}{(n + 2) \, \Delta m^2 c^4} \right] \,,
\end{equation*}
where $p_\text{dec}$ is the threshold for photon decay, which follows from \refeq{eq:thresholds:decay:threshold}. As the target becomes softer, the threshold of pair production transitions continuously toward $p_\text{dec}$, and, for $p > p_\text{dec}$, the threshold condition is satisfied for $\varepsilon = 0$. In this case, the target is no longer needed, and the photon decays spontaneously.

\medskip
\textit{Is this interpretation of the transition really reliable?} \textit{Does it occur where the \gls{LIV} term is as large as the mass term?} For identical leptons with $\chi_{e,n} \geq 0$ the answer is yes, because the symmetric configuration is then the true minimum, so that the universal condition, and hence \refeq{eq:examples:bwpp:transition}, applies. For $\chi_{e,n} < 0$, the transition still takes place, but towards the asymmetric decay threshold given by \refeq{eq:gdec:asym}, which I derive below.

In \gls{SR} this process is forbidden because $\tilde{s}_\text{i} = 0 < 4 m_e^2 c^4$, and a photon cannot decay, no matter how energetic it is. A superluminal photon ($\chi_{\gamma,n} > 0$), on the other hand, behaves in a way similar to a massive particle whose mass grows with its momentum. The decay condition, \refeq{eq:thresholds:decay:m_eff}, is \refeq{eq:examples:bwpp:threshold} with $\varepsilon = 0$:
\begin{equation}
    \chi_{\gamma,n} \left( \dfrac{pc}{E_\star} \right)^n p^2 c^2 \geq \min_{0 < y < 1} \left\{ \dfrac{m_e^2 c^4}{y (1 - y)} + \left[ \chi_{e^-,n} y^{n + 1} + \chi_{e^+,n} (1 - y)^{n + 1} \right] \left( \dfrac{pc}{E_\star} \right)^n p^2 c^2 \right\} \,.
    \label{eq:gdec:chi_n}
\end{equation}
It takes two forms, depending on how the pair shares the momentum.

As done in \refsec{sec:examples:bwpp}, I take $\chi_{e^+, n} = \chi_{e^-, n} \equiv \chi_{e,n}$, and two cases can be distinguished: symmetric pairs, in which the electron and the positron share the momentum equally at threshold, and asymmetric pairs, in which one of them carries most of it.

\paragraph*{Symmetric pairs.} If $\chi_{e^\pm,n} = \chi_{e,n}$ and the symmetric configuration is the minimum, \refeq{eq:examples:bwpp:symmetricExact} gives
\begin{equation}
    \chi_{\gamma,n} \left( \dfrac{pc}{E_\star} \right)^n p^2 c^2 \ge 4 m_e^2 c^4 + \dfrac{\chi_{e,n}}{2^n} \left( \dfrac{pc}{E_\star} \right)^n p^2 c^2 \,,
\end{equation}
that is,
\begin{equation}
    p_\text{thr} c = \left( \dfrac{4 m_e^2 c^4 \, E_\star^n}{\chi_{\gamma,n} - \dfrac{\chi_{e,n}}{2^n}} \right)^{\tfrac{1}{n + 2}} \,,
    \label{eq:gdec:sym}
\end{equation}
with
\begin{equation}
    \chi_{\gamma,n} > \dfrac{\chi_{e,n}}{2^n} \,.
\end{equation}
This is the same as \refeq{eq:thresholds:decay:threshold} with $\Delta m^2 = 4 m_e^2$ and $\Delta\chi_n = \chi_{e,n}/2^n - \chi_{\gamma,n}$. For $n = 1$, $\chi_{\gamma,1} = 1$, and $\chi_{e,1} = 0$, photons decay above $p c \simeq 23 \; \text{TeV}$; for $n = 2$, above $110 \; \text{PeV}$. 

Therefore, the observation of photons with a given energy $E_\text{obs}$ is, in principle, sufficient to set a bound on the $n$-th order \gls{LIV} coefficient of photons with respect to electrons (and positrons):
\begin{equation}
    \chi_{\gamma,n} - \dfrac{\chi_{e,n}}{2^n} < \dfrac{4 m_e^2 c^4 E_\star^n}{E_\text{obs}^{n + 2}} \,.
\end{equation}
In the absence of \gls{LIV} in the electron sector, this gives direct bounds on the photon coefficient. 

\paragraph*{Asymmetric pairs.} For $\chi_{e,n} < 0$, the symmetric configuration may no longer be the minimum before the threshold is reached (theorem~\ref{theorem:identicalParticles}). For $n = 1$ and $n = 2$, the calculation can be done analytically, because $y^{n + 1} + (1 - y)^{n + 1} = 1 - (n + 1) u$, with $u \equiv y (1 - y) \in (0, 1/4]$. The right-hand side of \refeq{eq:gdec:chi_n} becomes
\begin{equation}
    \min_{0 < u \leq 1/4} \left\{ \dfrac{m_e^2 c^4}{u} - \absVal{\chi_{e,n}} \left( \dfrac{pc}{E_\star} \right)^n p^2 c^2 + (n + 1) \absVal{\chi_{e,n}} \left( \dfrac{pc}{E_\star} \right)^n p^2 c^2 \, u \right\} \,,
\end{equation}
where $\chi_{e,n} = - \absVal{\chi_{e,n}}$ was used. The function in brackets is a sum of a decreasing and an increasing term in $u$, with a minimum at 
\begin{equation}
    u_\star = m_e c^2 \left[ (n + 1) \absVal{\chi_{e,n}} \left( \dfrac{pc}{E_\star} \right)^n p^2 c^2 \right]^{-\tfrac{1}{2}} \,,
\end{equation}
as long as $u_\star \leq 1/4$. Its value at this point is 
\begin{equation}
    2 m_e c^2 \sqrt{(n + 1) \absVal{\chi_{e,n}} \left( \dfrac{pc}{E_\star} \right)^n p^2 c^2} - \absVal{\chi_{e,n}} \left( \dfrac{pc}{E_\star} \right)^n p^2 c^2 \,.
\end{equation}
The decay condition then reads
\begin{equation}
    \left( \chi_{\gamma,n} - \chi_{e,n} \right) \left( \dfrac{pc}{E_\star} \right)^n p^2 c^2 \ge 2 m_e c^2 \sqrt{(n + 1) \absVal{\chi_{e,n}} \left( \dfrac{pc}{E_\star} \right)^n p^2 c^2} \,.
\end{equation}
Both sides are positive for $\chi_{\gamma,n} > \chi_{e,n}$. After some manipulation (squaring and dividing by $\left( \dfrac{pc}{E_\star} \right)^n p^2 c^2$), the threshold momentum is found to be
\begin{equation}
    \left( \dfrac{p_\text{thr} c}{E_\star} \right)^n p_\text{thr}^2 c^2 = \dfrac{4 (n + 1) \, m_e^2 c^4 \, \absVal{\chi_{e,n}}}{\left( \chi_{\gamma,n} - \chi_{e,n} \right)^2} \,,
    \label{eq:gdec:asym}
\end{equation}
where
\begin{equation}
    \chi_{e,n} < \chi_{\gamma,n} < \dfrac{n - 1}{2} \absVal{\chi_{e,n}} \,.
\end{equation}
At threshold the momentum fractions follow from 
\begin{equation}
    u_\star = y (1 - y) = \dfrac{\left( \chi_{\gamma,n} - \chi_{e,n} \right)}{2 (n + 1) \absVal{\chi_{e,n}}} \,,
\end{equation}
and the upper bound on $\chi_{\gamma,n}$ in \refeq{eq:gdec:asym} is precisely the condition mentioned earlier, $u_\star \le 1/4$. Therefore, at that bound the two formulas match, as expected. 

Two features are worth stressing. First, a \emph{subluminal} photon can decay ($n = 1$: $\chi_{e,1} < \chi_{\gamma,1} < 0$), provided the electrons are even more subluminal. Second, a naive use of the symmetric formula in this region would give a wrong threshold, or none at all. For $n = 1$, $\chi_{e,1} = -1$, and $\chi_{\gamma,1} = -0.6$, for instance, the symmetric formula forbids the decay (it requires $\chi_{\gamma,1} > -0.5$), whereas \refeq{eq:gdec:asym} gives $p_\text{thr} c \simeq 54 \; \text{TeV}$, with one lepton carrying roughly $90\%$ of the parent's momentum.

\medskip
Combining the results for the symmetric and the asymmetric cases (but not the general one with $\chi_{e^+, n} \neq \chi_{e^-, n}$), the photon decay is possible at sufficiently high energies if and only if
\begin{equation}
    \chi_{\gamma,n} > \min\left\{ \chi_{e,n}, \dfrac{\chi_{e,n}}{2^n} \right\} \,.
\end{equation}
The results of \refeq{eq:gdec:sym} and \refeq{eq:gdec:asym} reproduce the photon-decay thresholds of ref.~\cite{jacobson2003b}\footnote{\citet{jacobson2003b} investigated the cases they call $n=3$ and $n=4$, which correspond to the cases $n=1$ and $n=2$ in the convention adopted here.}. 

\bigskip
The kinematical considerations discussed above are sufficient to determine whether the decay is allowed or forbidden, and to compute the threshold momentum. However, the actual decay rate does not follow from kinematics alone. It would require a specific model of the interaction, which is not provided by the \gls{MDR} alone. To compute that, one would need to know the matrix element of the interaction, integrate it over the (modified) phase space of \refeq{eq:lips}, and then apply \refeq{eq:basics:decayRate}.

The decay rate in \gls{LIV} scenarios has been computed in several works~\cite{jacobson2003b, mattingly2005a, altschul2006a, altschul2007a}, and it is found to be extremely fast above the threshold, growing with the photon energy~\cite{jacobson2003a}. A very crude estimate can be obtained by treating the superluminal photon as a particle with (squared) mass $\tilde{m}_{\gamma}^2$ that decays into a pair, for which the lab-frame rate is 
\begin{equation}
    \Gamma \approx \dfrac{\alpha \, \tilde{m}_{\gamma}^2 c^4}{3 \hbar E}
\end{equation}
with $\alpha$ denoting the fine-structure constant. This estimate is valid for $\tilde{m}_{\gamma}^2 \gg 4 m_e^2$.
For instance, for $n = 1$, $\chi_{\gamma,1} = 1$, and $\chi_{e,1} = 0$, this estimate gives a lifetime of order $10^{-12} \; \text{s}$ for a photon with $p c = 2 p_\text{thr} c \simeq 50 \; \text{TeV}$. This means that photons above threshold would decay almost instantaneously on any astrophysical scale.


\subsection{Vacuum Cherenkov radiation}
\label{sec:examples:vc}

When a charged particle moves through a medium faster than light does in that medium, it emits Cherenkov radiation. In dealing with \glspl{MDR}, a similar phenomenon can occur in vacuum\footnote{This analogy is not exactly accurate. The standard Cherenkov effect is a collective phenomenon due to electromagnetic interactions in a medium. Vacuum Cherenkov radiation, in contrast, is a fundamental effect applying to a single particle. Moreover, the vacuum does not necessarily have to play a role in the emission, unlike the usual Cherenkov effect.}. In the presence of \gls{LIV}, however, a charged particle may emit photons spontaneously,
\begin{equation*}
    f^\pm \rightarrow f^\pm + \gamma \,,
\end{equation*}
for any charged fermion $f^\pm$. 

Take, for instance, an electron. What is described here is essentially a type of inverse Compton scattering, discussed in  \refsec{sec:examples:ics}, but without the presence of a target photon. Let $y$ be the fraction of the momentum $p$ carried by the outgoing fermion, and $1 - y$ that of the photon. Setting $\varepsilon = 0$ in \refeq{eq:thresholds:ics:threshold}, the emission is allowed if, and only if, there is some $y \in (0, 1)$ such that
\begin{equation}
    m_e^2 c^4 \left( \dfrac{1 - y}{y} \right) + \left[ \chi_{e,n} \left( y^{n + 1} - 1 \right) + \chi_{\gamma,n} (1 - y)^{n + 1} \right] \left( \dfrac{pc}{E_\star} \right)^n p^2 c^2 < 0 \,.
    \label{eq:vc:condition}
\end{equation}
In \gls{SR}, the left-hand side is positive for all $y$. As noted in ref.~\cite{jacobson2003b}, the sum of a time-like and a null four-momentum cannot lie on the same mass shell as the time-like four-momentum. Since this is a decay with a massless product, the special-relativistic minimum is at the endpoint $y \to 1$, and the perturbative treatment of \refsec{sec:thresholdsComputation}, therefore, does not apply (see the case of a massless product discussed after \refeq{eq:thresholds:pert:sf_thr}). In this case, the endpoint must be analysed separately, as done for inverse Compton scattering in \refsec{sec:examples:ics:liv}.

\medskip
For $n=1$, writing $w = 1 - y$ for the fraction carried by the photon, the left-hand side of \refeq{eq:vc:condition} factorises as
\begin{equation}
    w \left[ \dfrac{m_e^2 c^4}{1 - w} - 2 \chi_{e,1} \left( \dfrac{pc}{E_\star} \right) p^2c^2 + \left( \chi_{e,1} + \chi_{\gamma,1} \right) \left( \dfrac{pc}{E_\star} \right) p^2c^2 \, w \right] \,,
\end{equation}
so that the emission is allowed if the bracket is negative for some value $w \in (0, 1)$. 
Two cases now arise.
\begin{itemize}[noitemsep, nolistsep]
    \item \textit{Soft photons} ($w \to 0$). The bracket is negative if $2 \chi_{e,1} p^3 c^3 / E_\star > m_e^2 c^4$. This requires a superluminal fermion and gives the threshold 
    \begin{equation}
        \left( \dfrac{p_\text{thr} c}{E_\star} \right) p_\text{thr}^2 c^2  = \dfrac{m_e^2 c^4}{2 \chi_{e,1}} \,,
    \end{equation}
    independently of $\chi_{\gamma,1}$. This branch sets the threshold only if $\chi_{\gamma,1} \geq -3 \chi_{e,1}$; otherwise, hard photons can be emitted at lower momenta.
    \item \textit{Hard photons}. If $\chi_{e,1} + \chi_{\gamma,1} < 0$, the bracket has a minimum at 
    \begin{equation*}
        1 - w = m_e c^2 \left[ \absVal{\chi_{e,1} + \chi_{\gamma,1}} \dfrac{p c}{E_\star} p^2 c^2 \right]^{-\tfrac{1}{2}} \,.
    \end{equation*}
    Following the same steps as for the asymmetric photon decay, this gives 
    \begin{equation}
        \left( \dfrac{p_\text{thr} c}{E_\star} \right) p_\text{thr}^2 c^2 =- 4 m_e^2 c^4 \dfrac{\chi_{e,1} + \chi_{\gamma,1}}{(\chi_{e,1} - \chi_{\gamma,1})^2} \,,
    \end{equation}
    which is valid for $\chi_{\gamma,1} < \min\{ \chi_{e,1}, - 3 \chi_{e,1} \}$. 
\end{itemize}

Combining these two cases, the threshold momentum for vacuum Cherenkov radiation for $n=1$ is
\begin{equation}
    p_\text{thr} c = \left( m_e^2 c^4 E_\star \right)^{\tfrac{1}{3}}
        \begin{cases}
            \left( 2 \chi_{e,1} \right)^{-1/3} \quad & \text{if } \; \chi_{e,1} > 0 \;\; \wedge \;\; \chi_{\gamma,1} \ge -3 \chi_{e,1} \,, \\[6pt]
            \left[ - 4 \, \dfrac{\chi_{e,1} + \chi_{\gamma,1}}{\left( \chi_{e,1} - \chi_{\gamma,1} \right)^2} \right]^{1/3} \quad & \text{if } \; \chi_{\gamma,1} < \min\left\{ \chi_{e,1}, -3 \chi_{e,1} \right\} \,.
        \end{cases}
    \label{eq:vc:n1}
\end{equation}
The two branches coincide at $\chi_{\gamma,1} = -3 \chi_{e,1}$.

The soft branch has a clear physical interpretation. From \refeq{eq:thresholds:groupVelocity}, the group velocity of the electron is 
\begin{equation}
    \dfrac{v_e}{c} \simeq 1 - \dfrac{m_e^2 c^2}{2 p^2} + \dfrac{(n + 1) \chi_{e,n}}{2} \left( \dfrac{pc}{E_\star} \right)^n \,,
\end{equation}
whereas a very soft photon travels at $c$ for any $\chi_{\gamma,n}$ with $n \geq 1$. The condition $v_e > c$ is precisely
\begin{equation}
    (n + 1) \chi_{e,n} \left( \dfrac{pc}{E_\star} \right)^n p^2 c^2 > m_e^2 c^4 \,,
\end{equation}
which, for $n = 1$, is the soft threshold above: the electron (or any charged fermion) must move faster than the light it emits --- which now does sound like the classical Cherenkov effect.

Another simple and illustrative case is $n = 0$. In this case, the emission is allowed above
\begin{equation}
	p_\text{thr} = \dfrac{m_e c}{\sqrt{\chi_{e,0} - \chi_{\gamma,0}}} \,, \qquad \chi_{e,0} > \chi_{\gamma,0} \,,
    \label{eq:vc:n0}
\end{equation}
which is, again, the condition that the maximal attainable speed of the electron exceeds the speed of light. This case shows up recurrently within the framework of modified Maxwell theory~\cite{klinkhamer2008a, klinkhamer2008b, klinkhamer2010a}.

The results presented here agree with ref.~\cite{saveliev2025a}. Note also that, as in the case of photon decay, discussed in \refsec{sec:examples:pd}, the rate at which vacuum Cherenkov radiation occurs is model-dependent; only its occurrence can be determined based solely on the \gls{MDR} and threshold value.


\subsection{Pion decay}
\label{sec:examples:pidec}

The previous two subsections, \refsec{sec:examples:pd} and \refsec{sec:examples:vc}, dealt with decays that are forbidden in \gls{SR} and that \gls{LIV} may allow. In this section the opposite case is discussed: decays that are allowed in \gls{SR} but that \gls{LIV} may forbid (the second case discussed after \refeq{eq:thresholds:generic:decayPert}).

Consider the decay of a pion:
\begin{align*}
    \pi^0 &\to \gamma + \gamma \,, \\
    \pi^\pm &\to \mu^\pm + \nu_\mu (\bar{\nu}_\mu) \,.
\end{align*}
These decays are responsible for the production of cosmogenic photons and neutrinos (\refsec{sec:examples:ppp}), for the gamma rays and neutrinos produced in hadronic interactions in astrophysical sources, and for the electromagnetic and muonic components of air showers.

\subsubsection{Neutral pion decay}

Consider first the decay of a neutral pion into two photons. The initial state has 
\begin{equation}
    \tilde{s}_\text{i} = \tilde{m}_{\pi}^2 c^4 = m_\pi^2 c^4 + \chi_{\pi,n} \left( \dfrac{pc}{E_\star} \right)^n p^2 c^2 \,,
\end{equation}
following from \refeq{eq:thresholds:decay:si}. The final state consists of two photons, sharing the momentum fractions $y$ and $1 - y$: 
\begin{equation}
    \tilde{s}_\text{f}(y; p) = \chi_{\gamma,n} \left[ y^{n + 1} + (1 - y)^{n + 1} \right]  \left( \dfrac{pc}{E_\star} \right)^n p^2 c^2 \,.
\end{equation}

Consider first $\chi_{\gamma,n} = 0$. Then $\tilde{s}_\text{f} = 0$ in the collinear configuration of corollary~\ref{corollary:colinearityParallel}, and the decay is allowed if and only if $\tilde{m}_{\pi}^2 \geq 0$. For a subluminal pion ($\chi_{\pi,n} < 0$), the squared effective mass becomes negative above
\begin{equation}
    p_\text{thr} c = \left( \dfrac{m_\pi^2 c^4 \, E_\star^n}{\absVal{\chi_{\pi,n}}} \right)^{\tfrac{1}{n + 2}} \,,
    \label{eq:pidec:pi0:stability}
\end{equation}
and the neutral pion becomes stable because there is no combination of four-momenta whose sum is enough to satisfy energy-momentum conservation. For $\absVal{\chi_{\pi,n}} = 1$, this happens at $6.1 \times 10^{14} \; \text{eV}$ for $n = 1$, and at $1.3 \times 10^{18} \; \text{eV}$ for $n = 2$, as estimated in ref.~\cite{aloisio2014a}. 

If $\chi_{\gamma,n} \neq 0$, the same argument gives the stability condition:
\begin{equation}
    \left[ \min\left\{ \chi_{\gamma,n}, \dfrac{\chi_{\gamma,n}}{2^n} \right\} - \chi_{\pi,n} \right] \left( \dfrac{pc}{E_\star} \right)^n p^2 c^2 > m_\pi^2 c^4 \,.
\end{equation}
For a strictly negative coefficient ($\chi_{\gamma,n} < 0$), the infimum of $\tilde{s}_\text{f}$ corresponds to one of the photons carrying all of the momentum, which is the odd case of pion decaying into a single photon.

The case $n = 0$ can be easily calculated, giving
\begin{equation}
    (\chi_{\gamma,0} - \chi_{\pi,0}) \, p^2 > m_\pi^2 c^2 \,.
\end{equation}

\subsubsection{Charged pion decay}

The decay of a charged pion into a muon and a neutrino is more complicated because the final state consists of two particles with different masses. Let $y$ be the fraction carried by the muon and neglect, for simplicity, the mass and the \gls{LIV} of the neutrino. Then
\begin{equation}
    \tilde{s}_\text{f}(y; p) = \dfrac{m_\mu^2 c^4}{y} + \chi_{\mu,n} y^{n + 1} \left( \dfrac{p c}{E_\star} \right)^n p^2 c^2 \,.
\end{equation}
If the momentum of the muon is such that it is below its vacuum Cherenkov threshold, outlined in \refsec{sec:examples:vc}, this function decreases monotonically with $y$, and its infimum is the limit $y \to 1$, in which the energy of the neutrino is infinitesimally small: 
\begin{equation}
    \tilde{s}_\text{f,thr} = \lim_{y \to 1} \tilde{s}_\text{f}(y; p) = m_\mu^2 c^4 + \chi_{\mu,n} \left( \dfrac{p c}{E_\star} \right)^n p^2 c^2 \,.
\end{equation}
The decay is not possible when $\tilde{s}_\text{i} < \tilde{s}_\text{f,thr}$, i.e., when
\begin{equation}
    \left( \chi_{\mu,n} - \chi_{\pi,n} \right) \left( \dfrac{pc}{E_\star} \right)^n p^2 c^2 > \left( m_\pi^2 - m_\mu^2 \right) c^4 \,.
    \label{eq:pic:closing}
\end{equation}


\subsubsection[DSR]{Pion decay: DSR}
\label{sec:examples:pidec:dsr}

In \gls{DSR}, if a decay is allowed in the rest frame of the parent, the relativity principle guarantees that it is allowed in every other frame. What can change, however, is the lifetime measured in the laboratory. Since the transformation between the rest frame of the particle and the laboratory is deformed, time dilation is also deformed~\cite{lobo2021a, lobo2022a, morais2024a}.

\citet{lobo2021a, lobo2022a} and \citet{morais2024a} derived, from first principles, the modified time dilation in $\kappa$-Poincaré-inspired models. To first order, and for $E \gg m c^2$, it has the form
\begin{equation}
    t \simeq \dfrac{E}{m c^2} \left[ 1 + \dfrac{n \xi}{2} \left( \dfrac{p c}{m c^2} \right)^2 \left( \dfrac{p c}{E_\star} \right)^n \right] \tau \,,
\end{equation}
wherein $\tau$ denotes the proper lifetime of the particle and $\xi$ is a dimensionless parameter~\cite{lobo2024a}. The correction is amplified by $(E / m c^2)^2$, and the same parameter combination that controls the onset energy of \refeq{eq:onsetEnergy} also becomes relevant here; the correction becomes of order unity at $E \sim (m^2 c^4 E_\star^n)^{1/(n + 2)}$. 


How does this amplification square with the statement, made in \refsec{sec:qgPheno:dsr} and \refsec{sec:examples:ppp:dsr}, that threshold conditions in \gls{DSR} must be comparisons between invariants and therefore cannot be amplified? The answer is that a lifetime in the laboratory is not an invariant: it compares two frames, the rest frame of the particle and the laboratory, related by a boost with Lorentz factor $\sim E / m c^2$. Nothing prevents frame-dependent quantities from being amplified by powers of $E / m c^2$. In my view, it is then important to check that the effect is not a spurious artefact stemming from the choice of momentum variables, which, for time delays, is known to be a subtle issue in \gls{DSR}~\cite{carmona2022c, alvesbatista2026a}.

\subsection{Vacuum electron-positron pair emission}
\label{sec:examples:vpe}

In \gls{SR}, a neutrino cannot decay into a neutrino and an electron-positron pair through
\begin{equation*}
    \nu_i \to \nu_i + e^- + e^+  \,,
\end{equation*}
because neutrinos are lighter than electrons. However, in \gls{LIV} scenarios, the neutrino may be superluminal, and the decay becomes possible if the neutrino carries enough energy~\cite{cohen2011a, maccione2013a}.

Consider a propagation eigenstate $i$ and assume that the dispersion relation is diagonal in the basis under consideration; flavour-changing coefficients require a separate treatment. For the threshold estimates below, I neglect the neutrino mass, while retaining the electron mass.

In the preceding sections I have not presented results for three-particle final states, but the same reasoning applies based on \refeq{eq:threshold:generic_Ef}. Let $y = y_\nu$ be the fraction of the parent neutrino momentum retained by the outgoing neutrino, and let the electron and positron carry $y_{e^-} = (1 - y_\nu) z$ and $y_{e^+} = (1 - y_\nu) (1 - z)$, respectively, with $z$ denoting the momentum partition between the electron and the positron.
All three momenta are parallel at the boundary, under the isotropy and monotonicity assumptions of \refsec{sec:thresholds:LIV:theorems} (corollary~\ref{corollary:colinearityParallel}). Multiplying the difference between final and initial energies by $2 p c$ gives, to the order retained in \refeq{eq:mdr:ultrarelativistic},
\begin{equation}
    \begin{split}
        F_n(y, z; p) =  
            &\dfrac{m_e^2 c^4}{(1 - y) z (1 - z)} + \Big[ \chi_{\nu_i,n} \left[ y^{n + 1} - 1 \right] + \\
            &(1 - y)^{n + 1} \left[ \chi_{e^-,n} z^{n + 1} + \chi_{e^+,n} (1 - z)^{n + 1} \right] \Big] \, \left( \dfrac{pc}{E_\star} \right)^n p^2 c^2 \,,
    \end{split}
    \label{eq:examples:vpe:Fn}
\end{equation}
where $y_\nu > 0$ and $0 < z < 1$. The channel has available phase space when
\begin{equation}
    \inf_{\substack{0 < y < 1\\0 < z < 1}} \{ F_n(y, z; p) \} < 0 \,,
    \label{eq:vpeCondition}
\end{equation}
with the equality defining the limiting boundary. This is the three-body counterpart of \refeq{eq:thresholds:decay:m_eff}.

If the electrons and positrons are Lorentz-invariant, $z = 1/2$ minimises the mass term. The condition then becomes
\begin{equation}
    \chi_{\nu_i,n} \left( \dfrac{pc}{E_\star} \right)^n p^2 c^2  > \inf_{0 < y < 1} \left\{ \dfrac{4 m_e^2 c^4}{(1 - y) \left( 1 - y^{n + 1} \right)} \right\} = 4 m_e^2 c^4 \,,
\end{equation}
because both factors in the denominator decrease as $y$ increases. The infimum occurs for an arbitrarily low-energy neutrino in the final state, that is, $y \to 0$. Therefore, the threshold becomes
\begin{equation}
    p_\text{thr} c = \left( \dfrac{4 m_e^2 c^4 E_\star^n}{\chi_{\nu_i,n}} \right)^{\tfrac{1}{n + 2}} 
    \label{eq:vpeThreshold}
\end{equation}
for $\chi_{\nu_i,n} > 0$, which is essentially the massless-neutrino limit from ref.~\cite{maccione2013a}.  If the neutrino is considered to be massive, the full calculation must be performed.

It is worth stressing that a complete self-consistent treatment of Lorentz non-symmetric phenomenology would likely require the inclusion of this process in combination with the pion decay modifications discussed in \refsec{sec:examples:pidec}. 

\section{Modelling astroparticle propagation}
\label{sec:modelling}

So far, I have focused on addressing a single question: \textit{is a given reaction kinematically allowed?} While this is a relevant question from a phenomenological perspective, thresholds are not really the observables directly measured. Observatories measure fluxes, spectra, arrival directions, arrival times, and type of particle.

To connect a threshold condition to an observable, there are additional layers of calculations that include the computation of the interaction rates (see \refsec{sec:propagation:interactionRate}), their transport in the universe, and even the detection process itself. 

In this section I describe how this calculation can be modelled in practice. I start by (re)formulating the transport problem and identifying where modified kinematics enters it (\refsec{sec:modelling:transport}). Next, I briefly review the numerical methods and the codes most commonly used (\refsec{sec:modelling:methods}), focusing on the CRPropa framework (\refsec{sec:modelling:crpropa}) and on its plugin LIVpropa, which implements Lorentz-violating electromagnetic cascades (\refsec{sec:modelling:livpropa}). 

\medskip
The problem has been recognised by the community at large. The white paper on \gls{QG} phenomenology in the multi-messenger era~\cite{alvesbatista2025a} devotes an entire section to astrophysical modelling, organising the uncertainties in four groups: those from the modelling of source emission processes, from background radiation fields, from interaction cross sections and magnetic fields, and from propagation through the intergalactic medium. It also emphasises that all of them have to be accounted for in searches for \gls{QG} effects, which is computationally challenging and requires software tools able to scan the complete parameter space efficiently. From a broader perspective, the EuCAPT white paper~\cite{alvesbatista2021c}, which collected contributions from more than a hundred theorists, identifies ``travelling and interacting messengers'' as one of the central themes for theoretical astroparticle physics in the coming decade, with the micro-physics of astroparticle transport, the problem of tracing messengers back to their sources, and the connections with fundamental physics among its main open questions.

\subsection{The transport problem}
\label{sec:modelling:transport}

\begin{figure}[htb!]
    \centering
    \resizebox{\columnwidth}{!}{%
            \begin{tikzpicture}[
            node distance = 0.55cm and 0.55cm,
            box/.style = {draw, rounded corners = 2pt, thick, align = center, minimum height = 1.7cm, text width = 2.7cm, font = \small},
            liv/.style = {align = left, font = \scriptsize, text width = 2.75cm, text = red!60!black},
            arr/.style = {-{Stealth[length = 2.2mm]}, thick}
        ]
        \node[box, fill = MonzaGreen!10]  (source)  {
            \textbf{source}\\
            };
        \node[box, fill = NormalOrange!20, right = of source] (propagation) {
            \textbf{propagation}\\ (reactions + trajectories)
        };
        \node[box, fill = PlumWine!20, right = of propagation] (detection)  {
            \textbf{detection}
        };
        \node[box, fill = DarkGrey!10, right = of detection]  (inference)  {
            \textbf{inference}
        };
        \draw[arr] (source) -- (propagation);
        \draw[arr] (propagation) -- (detection);
        \draw[arr] (detection) -- (inference);
    \end{tikzpicture}%
    }
    \caption{Schematic representation of the full pipeline for modelling the type of effects discussed here, from the astrophysical source to observations. 
    }
    \label{fig:modelling:chain}
\end{figure}
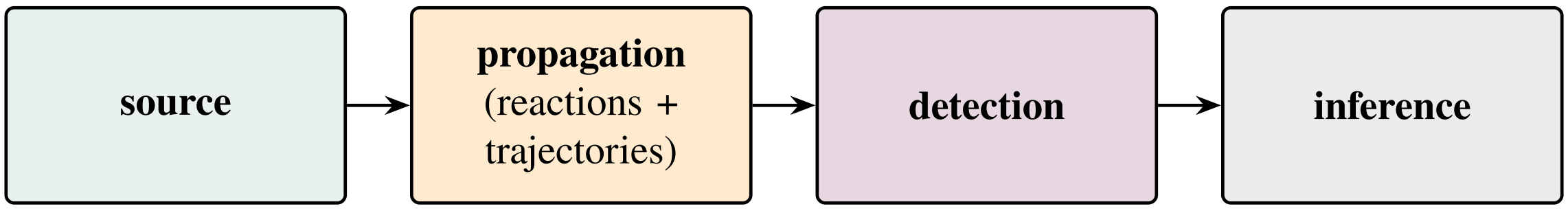

The steps for building a model and interpreting the observation are shown schematically in \reffig{fig:modelling:chain}. It is useful to keep it in mind, because the threshold modifications such as those from \refsec{sec:thresholds:examples} enter at several of its links, not only in one.

\medskip
Let me now formulate the propagation mathematically. Consider a population of particles of species $a$ (e.g., photons, electrons, neutrinos, \glspl{CR} of a given nuclear species, etc), and let $N_a(E, t)$ denote their number per unit energy per unit comoving volume. 

\medskip
\textit{Where does Lorentz violation enter the Boltzmann equation (\refeq{eq:propagation:boltzmann})?} Under the assumptions of \refsec{sec:thresholds:liv}, in at least six places.
\begin{enumerate}[noitemsep, nolistsep, label=(\roman*)]
    \item In the total rates ($\Gamma_{a,\text{tot}}$), through the modified thresholds and kinematic variables. This is the subject of \refsec{sec:modelling:rates}.
    \item In the differential rates of the gain term, $\dd \Gamma_{b \to a} / \dd^3 p$, since the momentum partition among the products can differ dramatically from the \gls{SR} scenario, as illustrated by the asymmetric photon decay of \refsec{sec:examples:pd} and by the spontaneous emission of nucleons of \refsec{sec:examples:pdA:liv}.
    \item Through new channels in the rate $\Gamma_{a,\text{tot}}$, which now encompasses new processes that are not allowed in \gls{SR} (e.g., photon decay, vacuum Cherenkov radiation, vacuum pair emission, and spontaneous emission of pions or nucleons), or some channels that close under \gls{LIV} (e.g., the pions in \refsec{sec:examples:pidec}).
    \item In the continuous energy losses, through the adiabatic term, $- H(t) \, \vec{\nabla}_{\!p} \cdot \left( \vec{p} \, f_a \right)$, which acts on the momentum rather than on the energy. 
    \item In the source term ($Q_a$) because the particles used as probes are produced at the sources by the very interactions whose kinematics is being modified.
    \item In the velocities, $\vec{v}_a = \vec{\nabla}_{\!p} E_a$, which determine arrival times and, through the Lorentz force, the trajectories of charged particles in magnetic fields.
\end{enumerate}
Item~(i) is where the large amplification of \refsec{sec:thresholds} acts. Items~(iv) and~(vi) contain the same Lorentz-violating terms, but without the near cancellation that makes them competitive with the masses, so that their effect on, for example, the Møller velocity or the Larmor radius is utterly negligible. Items~(ii), (iii), and~(v), on the other hand, inherit the amplification, because they are controlled by the same minimisation that determines the thresholds.

\medskip
The problem of particle transport over cosmological distances has already been outlined in \refsec{sec:propagation}. What remains to be discussed is how the interaction rates must be recomputed when the kinematics is modified, and how this affects the modelling of the propagation. This is the subject of \refsec{sec:modelling:rates}.

\subsection{Interaction rates with modified kinematics}
\label{sec:modelling:rates}

In \refsec{sec:propagation:interactionRate}, the interaction rate of a particle propagating through an isotropic photon background was derived in two equivalent forms, given by eqs.~\ref{eq:interactionRateIsotropicPhoton} and~\ref{eq:interactionRateIsotropicPhoton_s}. The latter relied explicitly on Lorentz invariance: the cross section was assumed to depend on the momenta only through $s$. It is instructive to redo this derivation with modified kinematics.

Consider an ultrarelativistic projectile of momentum $p$ colliding with a massless target of energy $\varepsilon$ at an angle $\theta$. Under the assumptions of \refsec{sec:thresholdsComputation}, the Mandelstam-like variable for the initial state is given by \refeq{eq:thresholds:siEffective}:
\begin{equation}
    \tilde{s} \simeq \tilde{m}_1^2(p) \, c^4 + 2 p c \, \varepsilon \left( 1 - \cos\theta \right) \,,
    \label{eq:modelling:sTilde}
\end{equation}
where $\tilde{m}_1^2(p)$ is the squared effective mass of the projectile, \refeq{eq:thresholds:effectiveMass}. For a photon target, the Møller velocity (\refeq{eq:relativeVelocity}) is, $v_\text{M} = c \left( 1 - \beta \cos\theta \right)$. Since the projectile is, by hypothesis, ultrarelativistic, and because the Lorentz-breaking correction to the velocity is supposedly small, the approximation $\beta \simeq 1$ holds.

Having done these consideration, \refeq{eq:interactionRateIsotropicPhoton} can be rewritten by performing a change of variables from $\cos\theta$ to $\tilde{s}$, which gives $\dd\tilde{s} = - 2 p c \, \varepsilon \, \dd\!\cos\theta$ and $1 - \cos\theta = \frac{1}{2 p c \varepsilon} \left[ \tilde{s} - \tilde{m}_1^2(p) c^4 \right]$. This leads to:
\begin{equation}
    \boxed{
        \Gamma\!\left( p \right) \simeq \dfrac{c}{8 \, p^2 c^2} \int\limits_0^\infty \int\limits_{\tilde{s}_{-}}^{\tilde{s}_+} \dd\varepsilon \, \dd\tilde{s} \;  \dfrac{1}{\varepsilon^2} \dfrac{\dd n\!\left( \varepsilon \right)}{\dd\varepsilon}
        \left[ \tilde{s} - \tilde{m}_1^2(p) \, c^4 \right] \sigma\!\left( \tilde{s}; p \right)
    } \,,
    \label{eq:modelling:rateLIV}
\end{equation}
with
\begin{equation}
    \tilde{s}_+\!(p) = {\tilde{m}_1^2(p) c^4 + 4 p c \, \varepsilon}
\end{equation}
and
\begin{equation}
    \tilde{s}_{-}\!(p) = \max\left\{ \tilde{m}_1^2(p) \, c^4, \; \tilde{s}_\text{f,thr}(p) \right\} \,,
\end{equation}
where $\tilde{s}_\text{f,thr}(p)$ is the minimum of the final-state quantity, \refeq{eq:thresholds:sf_generalThreshold}. Note that this structure is identical to that of \refeq{eq:interactionRateIsotropicPhoton_s}, but using the modified kinematic variables, $\tilde{s}$ and $\tilde{m}(p)$. In fact, it is straightforward to show that \refeq{eq:modelling:rateLIV} reduces to \refeq{eq:interactionRateIsotropicPhoton_s} in the limit of no Lorentz violation ($\chi_{a,n} \to 0$).

Only background photons with energies above
\begin{equation}
    \boxed{
        \varepsilon_\text{thr}(p) = \dfrac{\tilde{s}_\text{f,thr}(p) - \tilde{m}_{1}^2(p) c^4}{4 p c}
    }
    \label{eq:modelling:epsThrLIV}
\end{equation}
contribute, which is the Lorentz-violating counterpart of \refeq{eq:propagation:epsilonThreshold}, and, within the perturbative treatment of \refsec{sec:thresholdsComputation}, just a rewriting of \refeq{eq:thresholds:pert:threshold}. If $\varepsilon_\text{thr}(p) \leq 0$, the reaction can be seen as a scattering without a target, i.e., a decay, and it must be treated separately.

Another form of \refeq{eq:modelling:rateLIV} was presented by \citet{saveliev2024a}:
\begin{equation}
    \Gamma\!\left( p \right) \simeq \dfrac{1}{2 p} \int\limits_{\tilde{s}_\text{thr}}^{\infty} \int\limits_{\mathfrak{S}(p)}^{\tilde{s}^\prime} \dd\tilde{s}^\prime \, \dd\tilde{s} \; 
    \dfrac{\dd n}{\dd\varepsilon}\!\left( \dfrac{\tilde{s}^\prime - \mathfrak{S}(p)}{4 p c} \right) \dfrac{ \tilde{s} - \mathfrak{S}\!(p) }{\left[  \tilde{s}^\prime - \mathfrak{S}\!(p) \right]^{2}} \, \sigma(\tilde{s})  \,,
    \label{eq:modelling:rateLIV_alt}
\end{equation}
wherein~\cite{saveliev2023a}
\begin{equation}
    \mathfrak{S}(p) \equiv m^2 c^4 + \chi_{a,n} \left( \dfrac{pc}{E_\star} \right)^n \, p^2 c^2 \,.
\end{equation}

While equations~\ref{eq:modelling:rateLIV} and~\ref{eq:modelling:rateLIV_alt} are completely equivalent, the former is more compact and intuitive, being a generalisation of the standard expression of \refeq{eq:interactionRateIsotropicPhoton_s}, whereas the latter can be more convenient for numerical implementations.

\bigskip
The cross section in \refeq{eq:modelling:rateLIV} is taken to be a function of $\tilde{s}$, but this is an assumption. The correct treatment would require a full recalculation of the cross section assuming \gls{LIV}, as done by \citet{rubtsov2012a} and, with fewer assumptions, by \citet{carmona2024b} for Breit-Wheeler pair production; the latter found that the common practice underestimates the effect of \gls{LIV} in the cases studied (\refsec{sec:examples:bwpp:liv}). However, since many \gls{LIV} works are intended to be manifestly phenomenological, computing the cross section from first principles limits the generality of the results, tying them to a specific Lagrangian. On the other hand, there is no guarantee that the common practice of using the \gls{SR} cross section with the modified kinematic variable ($\tilde{s}$) is a good approximation. This is a genuine dilemma, and I do not think it has a general solution: the honest procedure is to state which prescription is used and to quantify how much the results change under alternative ones.

A practical remark is in order. In \gls{SR}, the inner integral of \refeq{eq:interactionRateIsotropicPhoton_s} depends only on its upper limit, $s_+ = m^2 c^4 + 4 E \varepsilon$, being a universal function of a single variable. This allows the function to be tabulated only once for each process, after which the rate for any background spectrum follows from a single outer integral. In \refeq{eq:modelling:rateLIV}, both the limits and the integrand depend on $p$ through $\tilde{m}_1^2(p)$ and $\tilde{s}_\text{f,thr}(p)$, which greatly increases the cost of computing the rates for a wide range of momenta. The form of \refeq{eq:modelling:rateLIV_alt} is handy for this reason.

\subsection{Numerical methods and codes}
\label{sec:modelling:methods}

All the methods described below are ways of solving the same kinetic equation, \refeq{eq:propagation:boltzmann}. Two strategies are commonly employed to solve it. The first one is to reduce the dimensionality of the problem with appropriate assumptions, and then solve the transport equation. The second is to track a large number of individual particles along their trajectories and reconstruct the distribution function from them. The first approach is deterministic, whereas the second is stochastic, but if they can be applied to a problem, they should provide the same results in the limit of infinite statistics and resolution. The decision on which parameters to use depend on the problem at hand and on the available computational resources. Below I briefly review the main methods and codes used in the literature, with a focus on those that can be adapted to Lorentz-violating kinematics.

\subsection{Transport equations}
\label{sec:modelling:methods:transport}

The Boltzmann equation (\refeq{eq:propagation:boltzmann}), reduced to one dimension, can be discretised on a grid, with different energies (or conversely, momenta), and integrated numerically, for all species involved in the propagation process simultaneously. 

The most common problems related to astroparticles often span several orders of magnitude in energy. As a consequence, the resulting system of equations are often quite complex and requires non-trivial numerical methods to solve them, such as implicit integration schemes. 

This type of methods has been employed for the propagation of electromagnetic cascades, pioneered by ref.~\cite{lee1998a}. For \glspl{UHECR} propagation, transport-equation--based methods have bee used to solve the coupled equations for nuclear cascades, as in the case of the codes \texttt{TransportCR}~\cite{kalashev2015a} and \texttt{PriNCe}~\cite{heinze2019a}. They have also been employed in codes such as GALPROP~\cite{strong1999a, moskalenko2011a, porter2022a} and DRAGON~\cite{evoli2017a, evoli2018a} for Galactic \gls{CR} propagation in a higher-dimensional setting, by solving equations involving diffusion and convection on a grid using a finite-difference scheme\footnote{It is beyond the scope of these notes to provide detailed information on numerical methods for solving transport equations. For details, the reader is referred to textbooks on this subject, such as refs.~\cite{morton2005a, bodenheimer2007a, lemeshevsky2016a}.}. 

The main advantages of methods based on transport equations is their speed and convergence: the fact that the simulations are (semi-)deterministic removes possible statistical noise. On the other hand, they are limited by their reduced dimensionality, which makes it difficult to include information that has been integrated out, such as magnetic deflections of individual particles. Moreover, the cost of grid-based methods grows exponentially with the number of phase-space dimensions, making it unfeasible to solve the full six-dimensional --- time-dependent spatial and momentum coordinates --- equation on a grid.

\bigskip
A related method is the \emph{semi-analytical} approach, in which the transport equation is solved analytically under simplifying assumptions. If the gain term is neglected, the solution of \refeq{eq:propagation:boltzmann} is simply the exponential attenuation of \refeq{eq:fluxObserved}, with the optical depth of \refeq{eq:opticalDepth}. This approach is adequate whenever cascade effects can be neglected. But if this contribution is relevant, it can redistribute the energy of the absorbed particles to lower energies.

\subsection{Monte Carlo approach}
\label{sec:modelling:methods:mc}

The Monte Carlo method for solving \refeq{eq:propagation:boltzmann} enables its solution without the need for reducing the dimensionality of the problem --- at the expense of introducing statistical noise and increased computational cost. The idea is to solve the equation at each step, including all relevant physics. In other words, the strategy is to sample the formal solution of the transport equation, given by \refeq{eq:propagation:formalSolution}.

Each term of the general transport equation (\refeq{eq:propagation:boltzmann}) has a direct algorithmic counterpart. The linearity of the equation guarantees that each particle can be followed \emph{independently} of all the others, and that the distribution function can be accurately estimated if a large number of trajectories are simulated. The survival probability is sampled to decide when a particle interacts and, when appropriate, secondary particles are added.

Many astroparticle transport codes implement this approach. They usually focus on one or a few types of messengers, and they are optimised for specific energy ranges. For \glspl{CR}, widely-used codes include CRPropa~\cite{armengaud2007a, kampert2013a, alvesbatista2016a, alvesbatista2022a} and SimProp~\cite{aloisio2012b, aloisio2017a}. For modelling electromagnetic cascades, there are, for example, ELMAG~\cite{kachelriess2012a, blytt2020a} and CRbeam~\cite{kalashev2023a}, both focused in the GeV--TeV range, EleCa~\cite{settimo2015a} at ultra-high energies, as well as CRPropa~\cite{alvesbatista2022a}. CRPropa stands out as (arguably) the most comprehensive one, covering a wide energy range and including all relevant messengers, from \glspl{CR} to photons, electrons, and neutrinos. It is also fully three-dimensional.

Note that the simulation cost grows with the number of partcles, instead of the number of dimensions of the simulation or volume of the parameter space. Therefore, a more detailed treatment of the problem is possible, including the full three-dimensional phase space, without a significant increase in computational cost.

The computational cost of a Monte Carlo simulation can be rather high. An electromagnetic cascade initiated by a single photon of $\sim 1 \; \text{PeV}$ and tracked down to lower energies, say $\sim 1 \; \text{GeV}$, can contain up to $\sim 10^6$ particles. There are workarounds to this problem, the most common one being \emph{thinning}, which consists in following only a fraction of the secondary particles with a different weight to account for those that were not tracked.

The independence of each event also allows for a posteriori reweighting, which makes it possible to explore a wide range of models for different initial conditions without having to repeatdly rerun the simulations.

\subsection{Numerical simulations of astroparticle propagation with \gls{LIV}}

\subsubsection{The CRPropa framework}
\label{sec:modelling:crpropa}

CRPropa\footnote{\url{https://crpropa.desy.de/}} is a public framework for the propagation of high-energy messengers --- \glspl{CR}, photons, electrons, and neutrinos --- in both extragalactic and Galactic environments. Its first versions~\cite{armengaud2007a, kampert2013a} were designed focusing on \glspl{UHECR}. CRPropa~3~\cite{alvesbatista2016a} marked a complete redesign of the code architecture. Version~3.1~\cite{merten2017a} added the treatment of diffusive transport with \glspl{SDE}, and version~3.2~\cite{alvesbatista2022a} added native treatment of electromagnetic cascades and unified the treatment for energy ranges between GeV and ZeV.

The framework is written in C++ with Python bindings, and it is designed to be modular and extensible through the use of plugins, such as LIVpropa (see \refsec{sec:modelling:livpropa}). A particularly appealing feature of CRPropa is that it treats all messengers self-consistently (\glspl{CR}, photons, electrons, and neutrinos) ensuring that they are subject to the same uncertainties and guaranteeing the consistency required by multi-messenger analyses.

\bigskip
The central object of CRPropa is the \emph{candidate}: a particle, together with its current and previous states (type, energy, position, direction, redshift, weight) and its list of secondaries. A simulation is a list of \emph{modules}, each of which acts on the candidate once per propagation step. A typical module list contains, in this order, a propagation module, which moves the candidate and proposes the size of the next step; interaction modules, each of which may limit that step, modify the candidate, or create secondaries; break conditions, which stop the propagation, for example when the energy drops below a threshold; and observers, which record candidates that reach a detector. Sources are defined separately, by combining properties such as position, spectrum, composition, and redshift. The core is written in C++, for performance, and it is steered from Python~\cite{vanrossum2009a}, through an interface generated automatically with SWIG~\cite{beazley1996a}.

Each interaction module is initialised with a photon field (\gls{CMB}, one of several \gls{EBL} models, \gls{CRB} models, or a user-defined field) and reads precomputed tables of total and cumulative differential rates. These tables are generated by a separate set of Python scripts, distributed in the repository \texttt{CRPropa3-data}\footnote{\url{https://github.com/CRPropa/CRPropa3-data}}.

This architecture has direct consequences for Lorentz-violating phenomenology (see \refsec{sec:modelling:livpropa}): the kinematics of each process is encoded in two places only, the tables and the routine that samples the secondaries. As a consequence, modifying a process does not necessarily requires changes in the core of the code. It requires recomputing the tables with the modified kinematics, as in \refeq{eq:modelling:rateLIV}, and adapting the sampling of the products, while new processes, such as photon decay, can be added as new modules. This is precisely what a plugin does.

\subsection{Lorentz violation in electromagnetic cascades: LIVpropa}
\label{sec:modelling:livpropa}

LIVpropa~\cite{saveliev2023a, saveliev2024a, saveliev2025a, saveliev2025b} is a plugin for CRPropa that enables simulations of astroparticles with Lorentz-violating kinematics. To my knowledge, it is the first public Monte Carlo code to do so. As CRPropa, it is written in C++, with a Python interface. In its current form, it implements four \gls{QED} processes:
\begin{itemize}[noitemsep, nolistsep]
    \item Breit-Wheeler pair production (\texttt{PairProduction}), \refsec{sec:examples:bwpp};
    \item inverse Compton scattering (\texttt{InverseComptonScattering}), \refsec{sec:examples:ics};
    \item photon decay (\texttt{PhotonDecay}), \refsec{sec:examples:pd};
    \item vacuum Cherenkov radiation by electrons and positrons (\texttt{VacuumCherenkov}), \refsec{sec:examples:vc}.
\end{itemize}

The kinematics is specified separately for each type of particle. A \texttt{KinematicsMap} assigns to each particle, identified by its \gls{PDG} code, either special-relativistic kinematics or a ``monochromatic'' Lorentz-violating one, i.e., an \gls{MDR} of the form of \refeq{eq:mdr:isotropic_expansionn} truncated to a single order $n \in \{0, 1, 2\}$, with its own coefficient $\chi_{a,n}$ and $E_\star = E_\text{Pl}$. Particles that are not specified are treated with a special-relativistic kinematics. This structure makes it possible to simulate both universal and non-universal scenarios.

An interesting implementation detail connects back to a remark made in \refsec{sec:basics}. Since the \gls{MDR} is a polynomial equation in the momentum, a given energy may correspond to more than one positive momentum, i.e., to several branches $p_{(b)}(E)$. A code that tracks energies, as CRPropa does, must then choose one of them whenever it needs the momentum. LIVpropa offers several prescriptions --- the branch closest to the \gls{SR} result (the default), the smallest, the largest, the average, or a random branch. This choice is, in fact, a small piece of physics that the \gls{MDR} alone does not fix.

The modified scattering processes, pair production and inverse Compton scattering, use precomputed tables of the rates of \refeq{eq:modelling:rateLIV}, with the special-relativistic cross section evaluated with the modified kinematics and the thresholds obtained from the minimisation of \refsec{sec:thresholdsComputation}. 

Photon decay and vacuum Cherenkov radiation are new processes that do not exist in \gls{SR}. They are implemented as separate modules. In the simplest, ``binary'' treatment adopted in ref.~\cite{saveliev2024a}, a photon above the decay threshold is removed and replaced by an electron-positron pair, while an electron above the vacuum Cherenkov threshold emits a single photon carrying the excess energy, $E - E_\text{thr}$, stopping at the threshold energy. This approximation produces sharp cut-offs and neglects the detailed spectrum of the emitted particles, as well as the finite decay length just above threshold. The exception is the case $n=2$ of vacuum Cherenkov, which implements the detailed spectrum of emitted photons~\cite{saveliev2025a}. 

Future releases of LIVpropa will include neutrino-related processes and, in the future, possibly the treatment of composite particles, as discussed in \refsec{sec:examples:pdA}. The code does not treat \gls{DSR}. To my knowledge, there is no publicly-available propagation code that does that, although LIVpropa explicitly mentions plans to implement it~\cite{saveliev2024a}.

\begin{figure}
    \centering
    \includegraphics[width=0.495\columnwidth]{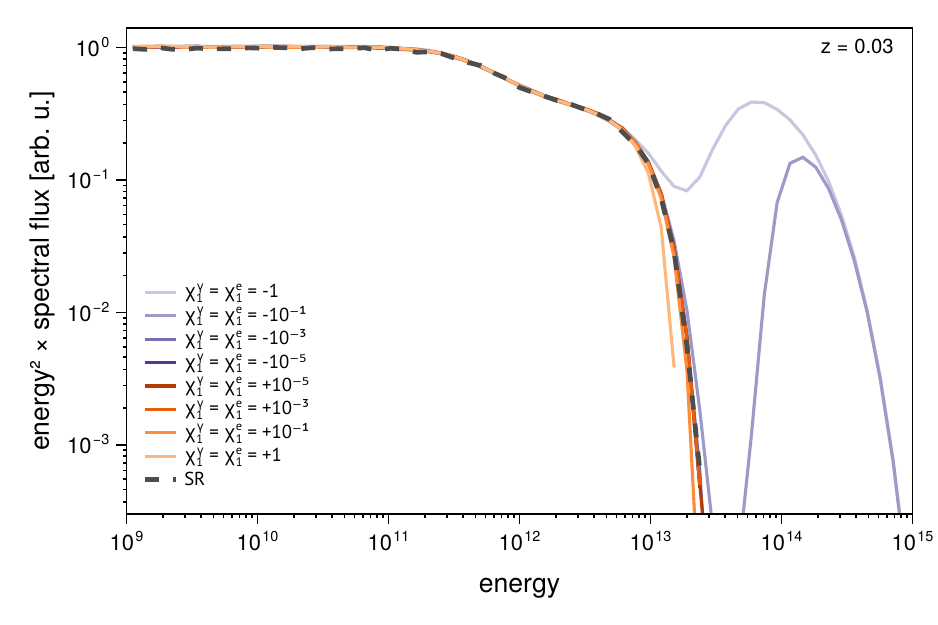}
    \includegraphics[width=0.495\columnwidth]{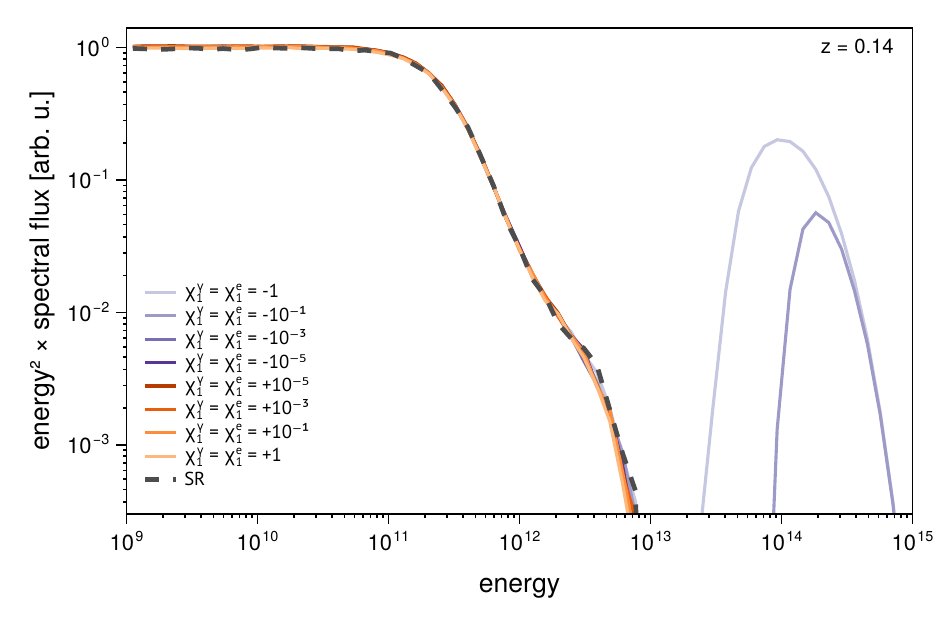}
    \caption{Simulated gamma-ray spectra expected at Earth, assuming \gls{LIV} with $n=1$, for the coefficients indicated in the legend. The left panel shows the results for $z=0.03$, whereas the right panel corresponds to a source at $z=0.14$. Orange lines represent the superluminal case, and the purple lines depict the subluminal case. The dashed dark line corresponds to the special-relativistic case. Pair production, inverse Compton scattering, photon decay, and vacuum Cherenkov are included in the simulations. The \gls{EBL} model of ref.~\cite{saldanalopez2021a} is used. Figure taken from ref.~\cite{alvesbatista2026a}.}
    \label{fig:livpropa_example}
\end{figure}

\bigskip
An example of LIVpropa is presented in \reffig{fig:livpropa_example}, for two blazars, 1ES~0229+200 and Mrk~421, located at redshifts $z = 0.14$ and $z = 0.030$, respectively. The simulations consider a simple power-law spectrum of the form $E^{-1}$, up to $E_\text{max} = 1 \; \text{PeV}$ with a hard cut-off at 1~PeV. While this is not realistic, it does illustrate the capabilities of LIVpropa, and they are particularly useful for the hands-on activities of \refsec{app:exercises:handson}.



\section{Discussion \& Outlook}
\label{sec:discussion}

The previous sections were built around a single question --- \textit{is a given reaction kinematically allowed?} --- and around the machinery needed to answer it when the kinematics is modified. In this section I take a step back and ask what this machinery has actually taught us. 

\bigskip
The energy of an ultra-relativistic particle is dominated by $pc$, next to which any Lorentz-violating correction is minute. In a threshold, however, the correction never competes with $pc$; since energy and momentum are both conserved, $pc$ appears on both sides of the balance and cancels out, leaving only the mass budget of the reaction set against the energy supplied by the target. The correction grows with momentum, whereas the available budget does not, so that eventually the two terms become comparable to each other. This defines the onset energy (see \refeq{eq:onsetEnergy} and \reftab{tab:onsetEnergy}), far below $E_\star$. This \emph{amplification effect} requires neither Planckian energies nor access to the underlying structure of spacetime (if such a structure exists at all).

A tiny effect can be made visible in three ways: 
\begin{itemize}[noitemsep, nolistsep]
    \item by \emph{accumulating} it over long distances, as time-of-flight tests do~\cite{coleman1997a,  amelinocamelia1998a, bertolami2000a, bertolami2002a};
    \item by \emph{multiplying} it over an enormous number of systems, as proton-decay searches do~\cite{georgi1974a, georgi1974b, weinberg1979a, goldhaber1980a}; 
    \item by \emph{subtracting} the bulk of what is not of interest, as thresholds analyses~\cite{ coleman1999a, kifune1999a}.
\end{itemize}
The third route is special because its outcome is qualitative: a reaction that should happen but does not, or one that should not happen but does.

The amplification of the effect also depends on the frame of choice. It works because a high-energy particle acquires an effective mass (squared), $\tilde{m}^2(p)$, that grows with its momentum --- and the momentum is necessarily measured in some frame. In \gls{LIV}, thresholds thus probe physics in a preferred frame, rather than how ``odd'' a \acrlong{MDR} might look like. In \gls{DSR}, where an analogue of the invariant mass is shared by all observers, this route is less viable (\refsec{sec:thresholds:dsr:theorem}). In this case, the simple amplification effect may not lead to measurable observational consequences, and one may have to rely on the other strategies that are more sensitive to the details of the dynamics, such as anomalous lifetimes of particles~\cite{lobo2021a, lobo2022a, lobo2024a, morais2024a, lobo2025a}.

\bigskip
A threshold says whether a reaction can happen, not how often. The rate (\refsec{sec:propagation:interactionRate} and \refsec{sec:modelling:rates}) also requires the distribution of targets and knowledge of the cross section, computed within the same theory for consistency~\cite{rubtsov2012a, carmona2024b}. 

In practice, the main strategies rely either on processes that would rapidly destroy particles that are nevertheless observed, or on spectral modifications. Each messenger probes a specific combination of coefficients, fixed by the minimisation of \refsec{sec:thresholdsComputation}. Gamma rays in the TeV--PeV band~\cite{hess2012a, guedeslang2018a, anchordoqui2018c, guedeslang2019a, hess2019a, magic2020c, lhaaso2022a, bolmont2022a, lhaaso2024f, song2025c} constrain a fixed relation of photon and electron coefficients, $\chi_{\gamma,n}$ and $\chi_{e,n} / 2^n$. \Gls{UHE} nuclei~\cite{saveliev2011a, martinezhuerta2017a, guedeslang2018a, anchordoqui2018c,  guedeslang2019a} probe the hadronic coefficients, but only through a model relating the coefficients of composite particles to those of their constituents. High-energy neutrinos~\cite{stecker2014a, diaz2014a, amelinocamelia2016a, ellis2019b, carmona2019a, stecker2023a, km3net2025a, km3net2025g, bustamante2025a, satunin2025a, yang2025a} constrain superluminal neutrino coefficients, through vacuum pair emission and neutrino splitting, as well as the difference $\chi_{\mu,n} - \chi_{\pi,n}$, through the decay of their parent pions. Few studies~\cite{mattingly2010a, gorham2012a, guedeslang2018a, auger2022a, reyeshung2023b, sasse2026a} truly explore the multi-messenger aspect of these constraints, which is a promising direction for future work~\cite{alvesbatista2025a, alvesbatista2026a}.
A methodological asymmetry is worth keeping in mind here: since the perturbative evaluation yields an upper bound on the minimal final-state energy (\refsec{sec:thresholdsComputation}), constraints based on the \emph{non-occurrence} of a reaction are robust against it, whereas those based on its \emph{occurrence} are not.

These signatures depend on several astrophysical factors, including source properties and propagation ingredients. Note, however, that some of these signatures, especially spectral changes, do not necessarily refelect propagation effects, since the same modification may also change the \glspl{EAS} used to reconstruct the primary messenger\cite{antonov2001a, dedenko2003a, diaz2016a, klinkhamer2017a, rubtsov2017a, satunin2021a, duenkel2021a, duenkel2023a, risse2023a, satunin2024a, martynenko2025a, auger2026a}. Moreover, the (astro)physics responsible for generating the messengers are also subject to the same kinematics, such that any deviations from Lorentz symmetry could also affect particle acceleration and emission~\cite{duarte2024a, duarte2026a}.

\bigskip
Throughout these notes, in particular in the context of nucleon-photon interactions, discussed in \refsec{sec:examples:pdA}, the phenomenological frameworks discussed here are applied to known composite systems. This raises an important question: \textit{what constitutes a particle?} 
Whether the nucleus, its nucleons, or their partons count as ``the particle'' depends on the resolution of the probe. A coefficient in a dispersion relation is can be seen as an empirical label, but it could also originate from a more fundamental theory.
The challenge is to find out how the coefficients of a composite system follow from those of its constituents (if they do at all), from the way they share momentum, and from the interactions that bind them. Assigning an effective coefficient to a nucleus is phenomenologically legitimate, but it does not offer an explanation of what is happening at the level of the nucleons or quarks and potentially at something more fundamental.

In \gls{DSR}, compositeness appears as the \textit{soccer-ball problem}~\cite{amelinocamelia2011a, amelinocamelia2013d, hossenfelder2013b, hossenfelder2014a}. Take, for instance, a football kicked by an average player. Typically, the ball carries an energy a few times higher than the Planck energy. However, if the \gls{DSR} framework is applied to the ball as a whole, the deformation of its dispersion relation would be enormous, and the ball would ultimately behave in a wild way. The absence of macroscopic signatures such as this pose a challenge to the \gls{DSR} framework; however, one could also argue that the deformation should be restricted to fundamental particles, and that the composition law should explain why macroscopic bodies remain, to an excellent approximation, additive and ordinarily relativistic. For more details on this issue, see, for example, refs.~\cite{hossenfelder2007a, quesne2010a, gnatenko2013a, amelinocamelia2017c, kumar2020a, amelinocamelia2021a}

\bigskip
The field has already lived through several false alarms --- \glspl{CR} beyond the \gls{GZK} energy~\cite{takeda1998a, coleman1999a}, the infrared background ``crisis''~\cite{protheroe2000a, kifune1999a}, and superluminal neutrinos~\cite{opera2012a, opera2013a, cohen2011a} --- and each of them taught us something about how the threshold logic should, and should not, be used. These episodes suggest that a credible detection of a departure from Lorentz symmetry would have to exhibit a coherent set of signatures, all predicted by the same theoretical~/~phenomenological framework:
\begin{enumerate}[noitemsep, nolistsep, label=(\roman*)]
    \item an energy dependence consistent with a definite order of the correction;
    \item a dependence on the target, such that an effect seen on one background predicts its impact on another;
    \item correlations between channels that share coefficients --- a raised pair-production threshold, for instance, rules out photon decay at the same order, unless the leptons are even more subluminal than the photons;
    \item multi-messenger consistency for secondaries from a common primary particle subject to Lorentz-violating or Lorentz-deformed kinematics;
    \item agreement with timing, polarisation, and atmospheric tests interpreted with the same dispersion relations.
\end{enumerate}
None of these is conclusive on its own; together, they are hard to mimic with astrophysics.

A single observational claim is not enough, because a hypothesis about Lorentz symmetry and the nature of spacetime is never tested in isolation, but always together with auxiliary assumptions about sources, backgrounds, magnetic fields, and detectors. The philosophically-inclined readers will recognise this matter as the Duhem-Quine hypothesis~\cite{duhem1906a, quine1951a}. Whenever a prediction fails, logic alone can hardly ever point to the faulty assumption. What can actually strengthen the case for one interpretation or another is the notion of consilience~\cite{whewell1840a}, i.e., the collection of evidences from seemingly independent classes of facts that point to the same direction. The list I presented above is, in this sense, a programme of consilience.



\bigskip
Finally, I would like to wrap up these notes where they began.
A threshold is perhaps the most economical observable of particle physics: it depends only on how energy and momentum are related and combined, not on the details of the interaction. Combined with special-relativistic kinematics and a conventional picture of astroparticle propagation (\refsec{sec:basics} and \refsec{sec:propagation}), this simplicity is what allowed the opacity of the universe to gamma rays and the \gls{GZK} effect, both mentioned in the introduction, to be predicted prior to their actual observation. Once the kinematics is modified, this seeming simplicity becomes an asset: transformations between reference frames can magnify tiny departures from Lorentz symmetry, opening or closing decay channels, shifting interaction thresholds, and even switching off some reactions at sufficiently high energies (\refsec{sec:thresholds} and \refsec{sec:thresholds:examples}). 

The next decades may be promising for this infant field of \gls{QG} phenomenology using high-energy cosmic messengers as probes. Current \gls{UHECR}~\cite{auger2015b, auger2022a, auger2026a}, gamma-ray~\cite{hess2011a, magic2017a, hess2019c, magic2020c, lhaaso2022a, lhaaso2024f}, and neutrino~\cite{icecube2010b, icecube2018f, km3net2025g} observatories have already reached energies that are sensitive to part of the parameter space (see \reftab{tab:onsetEnergy}). The landscape looks even more promising considering the forthcoming gamma-ray observatories such as \gls{CTAO}~\cite{cta2019a, cta2021b} and \gls{SWGO}~\cite{swgo2019a, swgo2025a}, \gls{UHECR} instruments like \gls{GCOS}~\cite{hoerandel2022a, alvesbatista2023b, gcos2025a}, and high-energy neutrino detectors such as IceCube-Gen2~\cite{icecubegen22021a}, \gls{KM3NeT}~\cite{km3net2016a, km3net2025a}, P-ONE~\cite{pone2020a}, \gls{HERON}~\cite{kotera2025b}, and \gls{GRAND}~\cite{grand2020a}. These instruments will  will reach higher energies, collect larger samples, and refine measurements. 

\smallskip
I suspect, however, that progress will be limited less by the data themselves than by our ability to interpret them. This will require theoretical frameworks, whether Lorentz-violating or Lorentz-deforming, in which thresholds, rates, and other observables are computed \emph{consistently}, and joint multi-messenger analyses that apply one such framework throughout the whole analysis pipeline, from the sources, through propagation, to the detector~\cite{alvesbatista2025a}.

Realism is also needed. Because the Lorentz group is non-compact, however large the boosts at which Lorentz symmetry has been tested, there is always a larger one; no finite set of observations will ever establish it once and for all. What threshold analyses of the kind discussed in these notes offer, instead, is a series of questions that can, at least in principle, be answered with yes or no: either a reaction occurs or it does not. But none of this might be directly linked to \gls{QG}. In fact, Lorentz (as)symmetry may have not do with \gls{QG}~\cite{hagar2009a}, as \gls{QG} may not be the long-sought theory of everything~\cite{callender2001a, zinkernagel2006a}.

All of this reminds me of a remark by \citet{rosenfeld1963a}: \textit{``Even the legendary Chicago machine cannot deliver the sausages if it is not supplied with hogs.''}\footnote{Rosenfeld's central argument is that the range of application of \gls{QFT}, including the question of whether the gravitational field must be quantised at all, can only be decided by experience, not by formal argumentation~\cite{carlip2008a, holman2014a}.} The imagery of this metaphor is, admittedly, unappetising, so let me offer a more palatable one. Think of the search for \gls{QG} as a criminal investigation with many suspects --- the various candidate theories and the models inspired by them. For much of the history of the field, the only available clues have been the internal consistency of the suspects' stories. \Gls{QG} phenomenology provides what is missing: evidence. Even negative evidence is useful. An alibi does not reveal who the culprit is, but it does remove a suspect from the list; a null result does exactly this to a model. But not all pieces of evidence are equally trustworthy: a blurry sighting, or a witness of doubtful reliability can mislead the entire investigation rather than advance it. This means that a single event of uncertain energy, a source whose emission is poorly understood, and a detector calibrated under the very assumptions being tested, can be misleading. Rosenfeld's point, thus, cuts both ways: a theory without evidence is a story nobody can check; evidence without a theory is a collection of clues nobody can interpret.

Interaction thresholds will not, by themselves, reveal the quantum nature of spacetime; what they can do is shorten the list of suspects. Because each threshold poses a yes-or-no question, it provides something close to an alibi, although the answer is only as trustworthy as the framework in which the threshold is computed --- which is why I insisted on the requirement of consistency. With this caveat in mind, I consider thresholds to be among the most reliable pieces of evidence currently available. Whether the investigation will eventually identify a culprit, or instead find no departure from Lorentz symmetry at some energy, this remains to be seen. Either way, the verdict will come from weighing the evidence against the suspects' stories, not from the stories alone.

\newpage
\begingroup
    \small
    \section*{Acknowledgements}
    \noindent This work was supported by the Agence Nationale de la Recherche (ANR), project ANR-23-CPJ1-0103-01, and partially by the São Paulo Research Foundation (FAPESP), Brazil, process number \#2025/10607-7.

    \smallskip
    \noindent I thank the organisers and participants of the school ``Searching for Quantum Gravity in the Sky'', held at Bad Honnef, Germany, from 16 to 21 February 2025, financially supported by the COST Action CA23130 ``Bridging high and low energies in search of quantum gravity'', funded by the European Cooperation in Science and Technology (COST), and in part by the Deutsche Physikalische Gesellschaft (DPG) through the Wilhelm und Else Heraeus-Foundation.

    \smallskip
    \noindent I am especially grateful to Prajwal Hassan Puttasiddappa, Johanna Velinova, and Hendrik Mennenga for their input at early stages of these lecture notes.

    \section*{Statement of AI usage}
    \noindent I acknowledge the use of generative AI tools strictly for language polishing and grammatical editing of parts of the manuscript text, as well as for producing the source codes for \reffig{fig:dispersionCurves} and \reffig{fig:thresholds:allowedRegion}. The entire manuscript was written by me, and I reviewed and edited the AI-assisted outputs as needed. I take full responsibility for the scientific contents of the final publication.

\endgroup

\newpage
\appendix
\section{Exercises}
\label{app:exercises}

\subsection{Pen-and-paper exercises}

\subsubsection{Special-relativistic kinematics: decays}
\noindent
Consider the decay of a massive particle of mass $m_0$ into two particles of masses $m_1$ and $m_2$. 
\begin{enumerate}[noitemsep, nolistsep, label=(\alph*)]
	\item Suppose the initial particle is at rest. Compute the energy and momentum of the final particles in the rest frame of the initial particle.
	\item If the initial particle moves with energy $E_0$ and momentum $\vec{p}_0 = p_0 \hat{z}$ in a given frame, express the energies and momentum components of the final particles in terms of the emission angle $\theta_*$ of particle~1 in the parent rest frame.
	\item Discuss what happens if the decaying particle is massless, and determine the conditions under which the decay is kinematically allowed.
\end{enumerate}

\subsubsection{Special-relativistic kinematics: fixed-target scatterings}
\noindent
A particle of mass $m_1 > 0$ collides with a stationary target of mass $m_2 > 0$, producing particles of masses $m_3 > 0$ and $m_4 > 0$. Assume $m_3 + m_4 > m_1 + m_2$.
\begin{enumerate}[noitemsep, nolistsep, label=(\alph*)]
    \item Express the \gls{CoM} squared energy ($s$) in terms of the energy of the projectile in the rest frame of the target. Derive the total and kinetic energy of the projectile at the threshold.
    \item Determine the outgoing momenta at threshold in the \gls{CoM} frame. Transform the threshold configuration to the target rest frame, and calculate the daughter energies and momenta there.
    \item Suppose that both daughters are at rest in the target frame. Is this configuration compatible with momentum conservation at the threshold found in part~(a)? What if both daughters have equal and opposite momenta in that frame, are they still compatible with momentum conservation?
\end{enumerate}

\subsubsection{Threshold configurations from energy minimisation}
\label{app:exercises:minimisation}
\noindent
Two outgoing particles have isotropic energies $E_3\!\left( \left| \vec{q}_3 \right| \right)$ and $E_4\!\left( \left| \vec{q}_4 \right| \right)$, and fixed total momentum $\vec{p}_\text{tot}$. Suppose these $E_3$ and $E_4$ are differentiable functions of the momentum, with $\dd E_j / \dd q_j > 0$, and work within a range of momenta that ensures that the energy is a monotonically increasing function of the momentum.
\begin{enumerate}[noitemsep, nolistsep, label=(\alph*)]
    \item Minimise the total energy $E_{\text{tot}} = E_3(q_3) + E_4(q_4)$, considering the total-momentum constraint using a (vector) Lagrange multiplier. Show that at an interior minimum, the daughter group velocities, $\vec{v}_j = \vec{\nabla}_{\vec{q}_j} E_j$, must be equal: $\vec{v}_3 = \vec{v}_4$.
    \item For non-zero daughter momenta, show that equal group velocities force $\vec{q}_3$ and $\vec{q}_4$ to point in the same direction along $\vec{p}_{\text{tot}}$. Under what additional condition do identical daughter dispersion relations imply equal daughter momenta?
    \item Express the total energy as a one-dimensional function of the momentum fraction, $y \in [0,1]$, where $\vec{q}_3 = y \vec{p}_{\text{tot}}$ and $\vec{q}_4 = (1-y)\vec{p}_{\text{tot}}$:
    \begin{equation}
        E_{\text{tot}}(y) = E_3(y p_{\text{tot}}) + E_4\left( (1-y) p_{\text{tot}} \right) \,.
    \end{equation}
    Explain why stationary points, endpoints, and competing minima must all be examined.
    \item Discuss how the argument changes for a massless daughter particle with momentum approaching zero. Distinguish between an attained minimum (reached on the boundary) and an infimum (approached asymptotically), and explain the physical significance of this distinction for threshold calculations.
\end{enumerate}

\subsubsection{Photon decay with a modified dispersion relation}
\noindent
In a preferred inertial frame, photons obey the following \gls{MDR}:
\begin{equation}
	E^2 = p^2 c^2 + \chi_{\gamma,1} \left(\dfrac{pc}{E_\star} \right) p^2 c^2 \,.
\end{equation}
Suppose electrons and positrons obey the standard special-relativistic dispersion relation. Assume the usual additive conservation laws for energy and momentum, as well as rotational symmetry in the preferred frame, and further suppose $\left| \chi_{\gamma,1} \right| p c / E_\star \ll 1$.
\begin{enumerate}[noitemsep, nolistsep, label=(\alph*)]
    \item Suppose the total momentum is fixed, $\vec{p}_\text{tot}$. What is the minimum total energy of the electron-positron pair for which photon decay is possible? Determine the momentum configuration that occurs at the threshold, including the momentum partition.
    \item For which values of $\chi_{\gamma,1}$ is photon decay allowed? Derive the threshold photon momentum and its energy.
    \item Suppose a photon of energy $E_{\text{obs}}$ is observed in the preferred frame wherein the \gls{MDR} above is described. Assuming that photon decay takes place very rapidly if it is kinematically allowed, derive the resulting constraint on $\chi_{\gamma,1} / E_\star$. Explain why the assumption about the decay rate is needed.
\end{enumerate}

\subsubsection{The OPERA case: vacuum pair emission and neutrino splitting}
\noindent
In 2011, the OPERA collaboration reported~\cite{opera2012a} an apparent neutrino speed excess of approximately
\begin{equation*}
	\dfrac{v_\nu - c}{c} \simeq 2.5 \times 10^{-5}
\end{equation*}
at a representative energy $E_0 = 17 \; \text{GeV}$ over a baseline $L = 730 \; \text{km}$. Although the anomaly was subsequently traced to instrumental problems~\cite{opera2013a}, suppose, for the sake of this exercise, that it can be attributed to \gls{LIV}.
Suppose that, in the preferred frame, neutrinos obey a modified dispersion relation of the form
\begin{equation}
	E_\nu \left( p \right) \simeq p c \left[ 1 + \dfrac{\chi_{\nu,n}}{2} \left( \dfrac{p c}{E_\star} \right)^n \right] \,,
\end{equation}
with $\chi_{\nu,n} > 0$ and $\chi_{\nu,n} (pc / E_\star)^n \ll 1$.
Neglect neutrino masses and oscillations, assume ordinary additive energy and momentum conservation, and take electrons and positrons to obey the standard special-relativistic dispersion relation.
\begin{enumerate}[noitemsep, nolistsep, label=(\alph*)]
    \item Calculate the neutrino group velocity and determine the value of $\chi_{\nu,n}$ required to reproduce the reported speed excess at $E_0$ for $n=0$ and $n=2$. Estimate the corresponding arrival-time advance relative to light over the baseline $L$.
    \item Consider vacuum electron-positron pair emission, $\nu_\mu \rightarrow \nu_\mu + e^- + e^+$. At fixed incoming momentum, minimise the total final-state energy to determine the threshold configuration. Derive the threshold incoming momentum and energy, for both $n = 0$ and $n = 2$, to leading order in the dispersion correction.
    \item Consider neutrino splitting, $\nu_\mu \rightarrow \nu_\mu + \nu_e + \bar{\nu}_e$. For $n = 0$, determine the momentum configurations compatible with energy and momentum conservation, and discuss whether they provide a viable phase space for decay.
    \item Using the values of $\chi_{\nu,n}$ obtained in part (a), evaluate the threshold for pair-emission numerically. Determine whether neutrinos with energy $E_0$ are above or below this threshold, for $n=0$ and $n=2$. Discuss the implications for the OPERA observation.
\end{enumerate}

\subsubsection{Cosmic-ray protons and the GZK effect}
\noindent
A cosmic-ray proton collides head-on with a background photon of energy $\varepsilon$, producing a proton and a neutral pion through $p + \gamma \rightarrow p + \pi^0$. 
Suppose the proton and pion obey a modified dispersion relation of the form
\begin{equation}
    E^2 = p^2 c^2 + m_a^2 c^4 + \chi_{a,n} \left( \dfrac{p c}{E_\star} \right)^n p^2 c^2 \,.
\end{equation}
Assume $E_\star = E_\text{Pl}$.
\begin{enumerate}[noitemsep, nolistsep, label=(\alph*)]
    \item First, neglect \gls{LIV} effects. Derive the threshold energy for this process. Evaluate it for a \gls{CMB} photon ($\varepsilon \approx 0.6 \; \text{meV}$). This is clearly a simplified treatment. What would a more realistic treatment require, and how would it affect the threshold?
    \item Let $p_\text{tot}$ be the momentum of the incoming \gls{CR}, and let the outgoing proton carry a fraction $y$ (and the pion $1 - y$) of the total final momentum, $p_\text{tot} - \varepsilon / c$, as in \refsec{sec:examples:ppp:liv}. Derive a threshold condition for this reaction, in terms of $p_\text{tot}$ and $y$, retaining the leading contribution of the target photon, for $n=1$.
    \item Using the result of part~(b), derive the condition that determines the minimum-energy momentum partition $y$.
    \item In the regime where the \gls{LIV} term only weakly perturbs the \gls{SR} threshold, calculate the leading-order change of the threshold energy. Determine which combination of $\chi_{p,1}$ and $\chi_{\pi,1}$ raises or lowers the threshold. Explain why the first-order energy shift can be evaluated at the unperturbed momentum partition.
    \item Take $\chi_{\pi,1} = 0$, and separately $\chi_{p,1} = \pm 10^{-16}$ (both cases). Estimate the relative change of the threshold energy and of the momentum partition ($y$). Is the perturbative treatment adequate and self-consistent?
    \item A suppression of the \gls{UHECR} flux is observed at $E \sim 50 \; \text{EeV}$~\cite{auger2008a, hires2008a}. Can this suppression be attributed to the \gls{GZK} cutoff? Would the non-observation of the \gls{GZK} suppression put constraints on the \gls{LIV} coefficients, and under which conditions could this be done?
\end{enumerate}

\subsubsection{Thresholds in deformed special relativity}
\noindent
Consider a realisation of \gls{DSR} in which the physical four-momentum $p^\mu = \left( E / c , \vec{p} \right)$ is related to an auxiliary four-momentum $\mathcal{P}^\mu$ by
\begin{equation}
    \mathcal{P}^\mu = \mathcal{U}^\mu\!\left( p \right) = \dfrac{p^\mu}{1 - \dfrac{E}{E_\star}} \,,
\end{equation}
where $E_\star > E > 0$ is an invariant energy scale. The auxiliary momenta transform under ordinary Lorentz transformations and satisfy
\begin{equation}
    \mathcal{P}^\mu \mathcal{P}_\mu = -\mathpzc{m}^2 c^2 \,.
\end{equation}
Here $\mathpzc{m}$ is an invariant mass parameter, whose relation to the physical rest energy must be determined. Physical momenta compose according to
\begin{equation}
    p \oplus q = \mathcal{U}^{-1}\!\left[ \mathcal{U}\!\left( p \right) + \mathcal{U}\!\left( q \right) \right] \,.
\end{equation}
Conservation requires equality of the composed incoming and outgoing momenta. Use this prescription for every particle, including photons, electrons, and positrons.
\begin{enumerate}[noitemsep, nolistsep, label=(\alph*)]
    \item Derive the physical dispersion relation and the relation between $\mathpzc{m}$ and the physical rest energy. Obtain the energy and momentum composition laws to first order in $1 / E_\star$, and verify their special-relativistic limit.
    \item Consider head-on collision of two photons producing an electron-positron pair, with incoming physical energies $E$ and $\varepsilon$. Using the auxiliary momenta, determine the threshold final-state configuration and derive the exact threshold energy $E_{\text{thr}}$ at fixed $\varepsilon$.
    \item Expand your result to first order in $1 / E_\star$, holding $m_e$ and $\varepsilon$ fixed. Compare it with the \gls{SR} threshold and identify a dimensionless parameter controlling the relative correction. 
    \item Using the result of the previous item and the exact threshold condition, determine whether an increasing energy of the projectile can close the reaction channel again.
    \item Determine whether photon decay ($\gamma \rightarrow e^- + e^+$), or vacuum Cherenkov emission ($e^\pm \rightarrow e^\pm + \gamma$), can occur with non-zero daughter energies in this model. 
    \item Revisit your answer to the previous item, considering now the usual additive composition law for energy and momentum. Discuss the implications of your findings for the phenomenology of \gls{DSR}.
\end{enumerate}

\subsection{Hands-on activities with CRPropa and LIVpropa}
\label{app:exercises:handson}

It is possible to perform full Monte Carlo simulations of gamma-ray and electron propagation using the CRPropa code and its plugin, LIVpropa (see \refsec{sec:modelling:crpropa} and \refsec{sec:modelling:livpropa}). 
A detailed tutorial, including installation, configuration, and usage instructions, is available in the repository: {\url{https://github.com/rafaelab/BadHonnefSchool2025/}}. 

Below I propose two activities that can be done with the codes, to explore the phenomenology of Lorentz violation in the electromagnetic sector. The first one is a simple exercise to get familiar with the code and its outputs, while the second one is a more open-ended problem that requires some creativity and critical thinking.

\subsubsection{Thresholds and their signatures in an electromagnetic cascade}
\noindent
Simulate the propagation of gamma rays from a source at $z=0.05$, emitted in the energy range between 1~GeV and 50~TeV with a power-law spectrum ($\dd N / \dd E \propto E^{-2}$). Include two photon backgrounds, \gls{CMB} and one \gls{EBL} model of your choice. Neglect magnetic fields. Consider the \gls{LIV} case $n=1$, with $\chi = \chi_{\gamma,1} = \chi_{e^-,1} = \chi_{e^+,1}$, for $\chi \; \in \; \{ +10, -10 \}$.
\begin{enumerate}[noitemsep, nolistsep, label=(\alph*)]
    \item Determine whether vacuum Cherenkov radiation and photon decay should be included in the simulation by verifying whether they are kinematically allowed for the chosen values of $\chi$. 
    \item Run a complete one-dimensional simulation of the electromagnetic cascade for each of the three cases: special relativity, $\chi = +10$, and $\chi = -10$. Plot the arriving photon spectrum for each case, and compare them. Discuss the differences and their physical origin.
\end{enumerate}

\subsubsection{A distant photon at $10 \; \text{PeV}$}
\noindent 
Suppose we detect a 10~PeV photon apparently correlating with an object 500~kpc away. Can you explain this scenario within the framework of special relativity? What about \gls{LIV}? Support your argument with a simulation.

\subsection{Supplementary exercises}
\label{app:exercises:supplementary}

\subsubsection{Different forms of the interaction rate equation}
\noindent
A particle of mass $m$, energy $E$, and speed $\beta c > 0$ propagates through an isotropic photon background with differential number density $\dd n / \dd \varepsilon$. Assume standard special-relativistic kinematics and a total cross section that depends only on $s$.
\begin{enumerate}[noitemsep, nolistsep, label=(\alph*)]
    \item Derive \refeq{eq:interactionRateIsotropicPhoton_s} from \refeq{eq:interactionRateIsotropicPhoton}. Calculate the Jacobian and both angular integration limits explicitly.
    \item Suppose the cross section vanishes below $s_{\text{thr}} > m^2 c^4$. Determine the contributing region in the $\left( \varepsilon , s \right)$ plane and the minimum background-photon energy for a projectile of energy $E$.
    \item Explain which assumptions would have to be reconsidered before applying the same change of variables in a Lorentz-violating model.
\end{enumerate}

\subsubsection{Interaction rate in a monochromatic photon field}
\noindent
A high-energy photon propagates through a homogeneous, isotropic background with total number density $n_0$ and differential spectrum
\begin{equation}
    \dfrac{\dd n}{\dd \varepsilon} = n_0 \, \delta\!\left( \varepsilon - \varepsilon_0 \right),
\end{equation}
where $\delta$ is the Dirac delta function. Assume standard kinematics and approximate the pair-production cross section by
\begin{equation}
    \sigma\!\left( s \right) = \sigma_0 \, \Theta\!\left( s - 4 m_e^2 c^4 \right),
\end{equation}
where $\sigma_0 > 0$ and $\Theta$ is the Heaviside function.
\begin{enumerate}[noitemsep, nolistsep, label=(\alph*)]
    \item Derive the allowed collision-angle interval for a high-energy photon of energy $E$. Starting from the isotropic angular distribution and the flux factor $c \left( 1 - \cos \theta \right)$, compute the interaction rate.
    \item Evaluate the angular integral and obtain the mean free path as a function of $E$. Identify the threshold energy and distinguish a head-on threshold configuration from a non-zero angle-averaged rate.
    \item Determine the behaviour of the rate immediately above threshold and at asymptotically large energies. Explain the role of the collision angles in both limits.
\end{enumerate}

\subsubsection{Interaction lengths and energy-loss lengths}
\noindent
A relativistic particle of energy $E$ travels at approximately the speed of light ($c$), through a homogeneous and isotropic medium. The probability that it interacts follows a Poisson distribution with constant rate $\Gamma$. Suppose that each time it interacts its energy is reduced by $\kappa E$, where $0 < \kappa < 1$. Suppose there are no other energy-loss processes.
\begin{enumerate}[noitemsep, nolistsep, label=(\alph*)]
    \item Derive the probability that the particle undergoes exactly $N$ interactions after travelling a distance $L$.
    \item For initial energy $E_0$, calculate the mean and variance of the particle energy after travelling this distance.
    \item Define the interaction length as the mean distance between interactions, and the energy-loss length as the distance over which the mean energy decreases by a factor of $e^{-1}$. Compare these lengths, and discuss when a continuous energy-loss approximation adequately describes individual particles.
\end{enumerate}

\newpage
\begingroup
    \small
    \setstretch{1} 
    \printglossary[type=\acronymtype, title={List of Acronyms}]
\endgroup

\newpage
\begingroup
    \footnotesize
    \setstretch{1} 
    \bibliographystyle{BibStyleRAB}
    \bibliography{/Users/rab/Library/CloudStorage/Dropbox/library/references.bib}
\endgroup

\end{document}